\documentclass[reprint,twocolumn,flushbottom,secnumarabic,amssymb, aps, prx]{revtex4-2}
\usepackage{etoolbox}
\makeatletter
\patchcmd{\doauthor}{\@listcomma}{}{}{}
\patchcmd{\doauthor}{\space\@listand}{\@listcomma\space\@listand}{}{}
\makeatother
\usepackage{graphicx}
\usepackage{gensymb}
\usepackage{placeins}
\usepackage{amsmath, amssymb, amsthm}
\usepackage{braket}
\usepackage{lipsum}
\usepackage[colorlinks,linkcolor=black,citecolor=black,urlcolor=black,filecolor=black]{hyperref}
\usepackage{wrapfig}
\usepackage{listings}
\lstdefinestyle{mystyle}{
    basicstyle=\ttfamily\footnotesize,
    breakatwhitespace=false,         
    breaklines=true,                 
    captionpos=b,                    
    keepspaces=true,                 
    numbers=left,                    
    numbersep=5pt,                  
    showspaces=false,                
    showstringspaces=false,
    showtabs=false,                  
    tabsize=2
}
\usepackage[dvipsnames]{xcolor}
\usepackage{wasysym}
\usepackage{outlines}
\usepackage{enumerate}
\usepackage{booktabs}
\usepackage[normalem]{ulem}
\usepackage{xcolor}
\usepackage[export]{adjustbox}
\usepackage{tikz-cd}
\usepackage{multirow}
\usetikzlibrary{decorations.pathreplacing}
\usetikzlibrary{arrows,arrows.meta,calc,shapes.geometric,shapes.misc}
\usetikzlibrary{positioning,decorations.markings,shadows,shadows.blur,fadings,backgrounds,fit,bending,3d}
\tikzset{
	>=stealth',
	help lines/.style={dashed, thick},
su	connection/.style={thick, dotted},
}
\renewcommand\thesection{\arabic{section}}
\DeclareMathAlphabet{\mymathbb}{U}{BOONDOX-ds}{m}{n}
\usepackage{dsfont}
\usepackage{float}
\usepackage{algorithm}
\usepackage{algpseudocode}
\usepackage[utf8]{inputenc}
\usepackage{verbatim}

\newtheorem{theorem}{Theorem}
\newtheorem{repeatedtheorem}{Theorem}
\newenvironment{theoremrepeat}[1]{%
  \renewcommand{\therepeatedtheorem}{\getrefnumber{#1}}%
  \begin{repeatedtheorem}%
}{\end{repeatedtheorem}}
\newtheorem{lemma}{Lemma}
\newtheorem{proposition}{Proposition}
\newtheorem{corollary}{Corollary}
\newtheorem{remark}{Remark}

\theoremstyle{definition}
\newtheorem{definition}{Definition}
\newtheorem{procedure}{Procedure}
\usepackage{stmaryrd}

\usepackage[labelfont=bf]{caption}
\makeatletter
\let\saved@includegraphics\includegraphics
\AtBeginDocument{\let\includegraphics\saved@includegraphics}
\makeatother
\AddToHook{env/procedure/begin}{\settowidth{\leftmargini}{10.\hspace{\labelsep}}}

\begin{document}

\title{Single-shot universal computation with high-rate codes in the gigaquop regime}

\author{Ian Gill$^{1,2,}$}
\email[Corresponding author: ]{ian.gill@yale.edu}
\author{Muzhou Ma$^{2}$}
\author{Hsin-Yuan Huang$^{3,2}$}
\author{John Preskill$^{2,3}$}
\author{Madelyn Cain$^{3}$}

\affiliation{
\mbox{$^1$ Yale University, New Haven, Connecticut 06501, USA}\\
\mbox{$^2$ California Institute of Technology, Pasadena, California 91125, USA}\\
\mbox{$^3$ Oratomic, Pasadena, California 91105, USA}\\
}

\date{\today}

\begin{abstract}
Quantum error correction is required for large-scale computation but comes with substantial overheads in both space and time. High-rate quantum low-density parity-check (qLDPC) codes reduce space overhead, but practical constructions for universal logic typically require O($d$) syndrome extraction rounds per gate, where $d$ is the code distance. Here, we use new finite instances of univariate quadracycle (UQ) codes to develop a high-rate fault-tolerant architecture supporting universal single-shot logic in which each required surgery and magic state injection may be performed in at most two syndrome extraction rounds. These new instances include codes with weight-$12$ checks and parameters $[[210,24,15]]$, $[[306,54,18]]$, and $[[510,54,24]]$, with the $[[306,54,18]]$ code obtaining a per-round memory error rate below $10^{-10}$ under circuit-level noise at a physical error rate of $p=0.1\%$. For universal Clifford operations, we present \emph{path-graph surgery}, a novel fast surgery technique well suited to single-shot codes, with which weight-one and weight-two logical Pauli measurements for the $[[306,54,18]]$ code achieve error rates of $\lesssim 10^{-9}$ at $p=0.1\%$. For non-Clifford gates, we construct single-shot magic state factories by concatenating the $[[8,3,2]]$ color code with novel tricycle codes supporting intra- or inter-code logical CCZ circuits. Under exact simulation, these factories prepare logical CCZ states of infidelity $\sim 10^{-10}$ using physical $T$ gates. These states are transferred to high-distance UQ codes via a dimension-jump CNOT and can then be directly injected into target high-rate UQ codes via three $ZZ$ measurements implemented by path-graph surgery. We observe no failures in $10^9$ simulation shots of one such $ZZ$ measurement. Together, these results establish a practical route to fast universal quantum computation with high-rate codes. 
\end{abstract}

\maketitle

\clearpage 
\newpage 
\section{Introduction}
Quantum computers promise to solve problems believed to be intractable for classical machines~\cite{Lloyd1996QuantumSimulation,Shor1997Factoring}, but only if they can carry out large-scale computations reliably on inherently noisy hardware. Recent experimental works \cite{MarxerEtAl2026Above999,EveredEtAl2026HighFidelity,HughesEtAl2025TrappedIon} have demonstrated high-fidelity two-qubit gate operations across a variety of platforms. However, achieving high success rates for useful algorithms typically requires logical error rates several orders of magnitude lower than current physical error rates. This gap can be bridged with quantum error correction, where logical information is protected by introducing physical redundancy. Standard approaches such as the toric code \cite{DennisEtAl2002TopologicalMemory,Kitaev2003Anyons} introduce significant space and time overheads \cite{Litinski2019Game,Gidney2025Factoring} to store logical qubits and perform operations on them.  High-rate quantum low-density parity-check (qLDPC) codes offer a significantly lower spatial overhead option for storing quantum information, and recent work has provided several approaches \cite{CohenEtAl2022LowOverhead,xu2025fast,CainEtAl2026Shor,ZhengEtAl2026CanonicalLP, Hong2026RateOneFifth,BhardwajEtAl2026Mitten,lu2026modular} for implementing universal logical operations on finite-size instances of such codes.

\begin{figure*}[t]
    \centering
    \resizebox{\linewidth}{!}{%
        \input{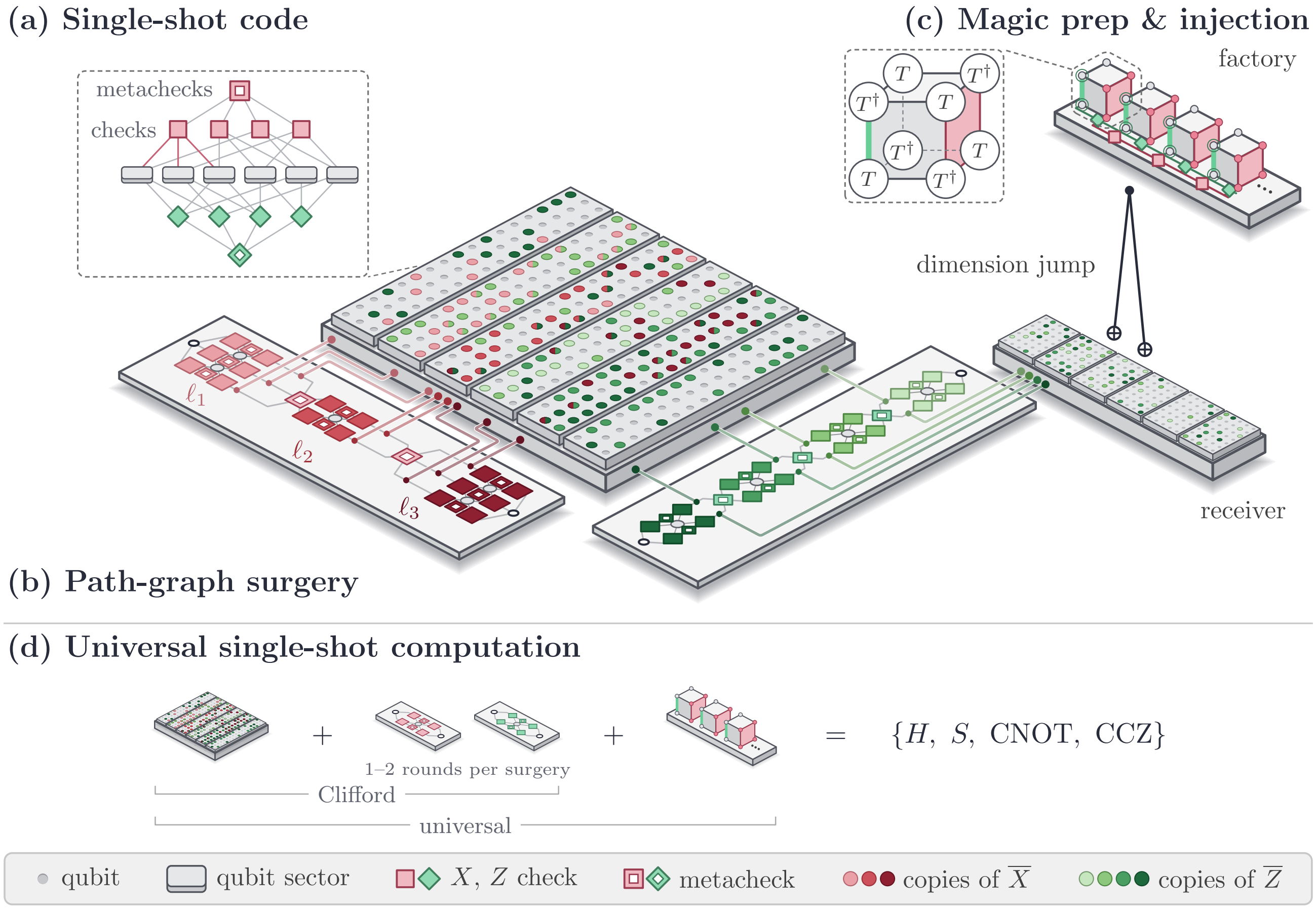}%
    }
    \caption{\textbf{Single-shot universal quantum computation with high-rate codes.} \textbf{(a)}~One block of a high-rate univariate quadracycle (UQ) code. The inset represents the 4D chain complex structure of the code, with the horizontal rows representing direct summand terms and the lines representing boundary maps. Four sectors of $X$ checks (squares) and four sectors of $Z$ checks (diamonds) act on the six sectors of data qubits, with each check sector acting on three data qubit sectors. One sector of $X$ metachecks and one of $Z$ metachecks act in turn on all four check sectors of their respective types. Red (green) colored qubits mark equivalent copies of an X (Z) logical operator. \textbf{(b)}~Path-graph surgery gadgets non-transversally attach to multiple representatives of a single logical qubit, exploiting the redundant check structure of the single-shot code to make this surgery fault-tolerant in only one or two rounds. The red gadget measures $\overline{X}_1$, while the green gadget measures a joint $\overline{Z}\,\overline{Z}$ between two distinct codes. Each line connecting a gadget to a code block schematically represents its attachments within one data qubit sector.  \textbf{(c)}~A lifted cube code factory, built by concatenating $\llbracket8,3,2\rrbracket$ cells with a tricycle code supporting a CCZ circuit, prepares a logical $|\mathrm{CCZ}\rangle$ using transversal $T$ and $T^\dagger$ gates (inset). For the two-round injection protocol, a dimension jump implemented by a low-degree CNOT circuit distributes the CCZ state between three high-distance UQ receiver blocks, each paired with a distinct processor block. For clarity, only one of the three receiver--processor block pairs is shown. The two-round $ZZ$ surgery illustrated in (b) is performed in parallel on all three pairs, followed by $X$-basis readout of the receiver blocks to complete the injection. \textbf{(d)}~Path-graph surgery combined with the single-shot properties of the UQ code enables addressed logical $H$, $S$ and CNOT gates. Adding CCZ-state preparation and injection gives a universal fault-tolerant gate set, with no operation requiring $d$ repeated syndrome extraction rounds.}
    \label{fig:placeholder}
\end{figure*}

While many approaches for universal computation with low-rate topological codes rely on transversal Clifford gates \cite{Bombin2006Topological,Kubica2015Universal,Jochym2016Stacked}, such gates cannot generate the full logical Clifford group within a stabilizer code block encoding multiple logical qubits \cite{chakraborty2026nogo}. Consequently, many of the aforementioned qLDPC approaches realize individually addressable logical Clifford gates by performing a sequence of nondestructive logical Pauli product measurements on data and ancilla qubits, with corrections determined by measurement outcomes. Implementing universal quantum computation on qLDPC codes with a measurement-based approach~\cite{Barenco_1995, boykin1999universalfaulttolerantquantumcomputing, bravyi2005magicstatedistillation, Bravyi_2016, fowler2019lowoverheadquantumcomputation, Litinski2019Game} breaks down into two main tasks: developing ancilla systems which can be used to fault-tolerantly measure logical Pauli products, and identifying a high-fidelity magic state preparation and injection protocol to move beyond Clifford computation \cite{Gottesman1999Heisenberg}. To accomplish the first task, standard methods introduce a time overhead of O($d$) syndrome extraction rounds in order to protect against measurement errors, where $d$ is the code distance. For the second task, standard magic state distillation \cite{bravyi2005magicstatedistillation}  and cultivation \cite{gidney2024magicstatecultivation} protocols introduce a spacetime volume overhead which can be a large fraction of the total cost of fault-tolerant computation. 

Significant work has been done to resolve both of these problems. Fast surgery, which measures logical Pauli products using a small number of repeated rounds, has been studied both asymptotically \cite{baspin2025fast,cowtan2025fast,chang2026constant,baspin2026twofasttwosurgery}  and in certain finite-size instances \cite{BerentEtAl2026LiftedSurgery,maskara2026efficient}, while CCZ state preparation schemes \cite{li2026transversal,menon2026magictricycles} using tricycle codes have recently been shown to yield high-fidelity CCZ states \cite{menon2026singleshotfactories,hirasaki2026logicalcczcultivation} with overhead costs that compare favorably with those of prior methods. These results motivate the development of a scheme for performing universal operations on finite-size qLDPC codes where each basic operation requires a number of repeated rounds which is small compared to the code distance. 
\begin{figure*}
    \centering
    \includegraphics[width=\linewidth]{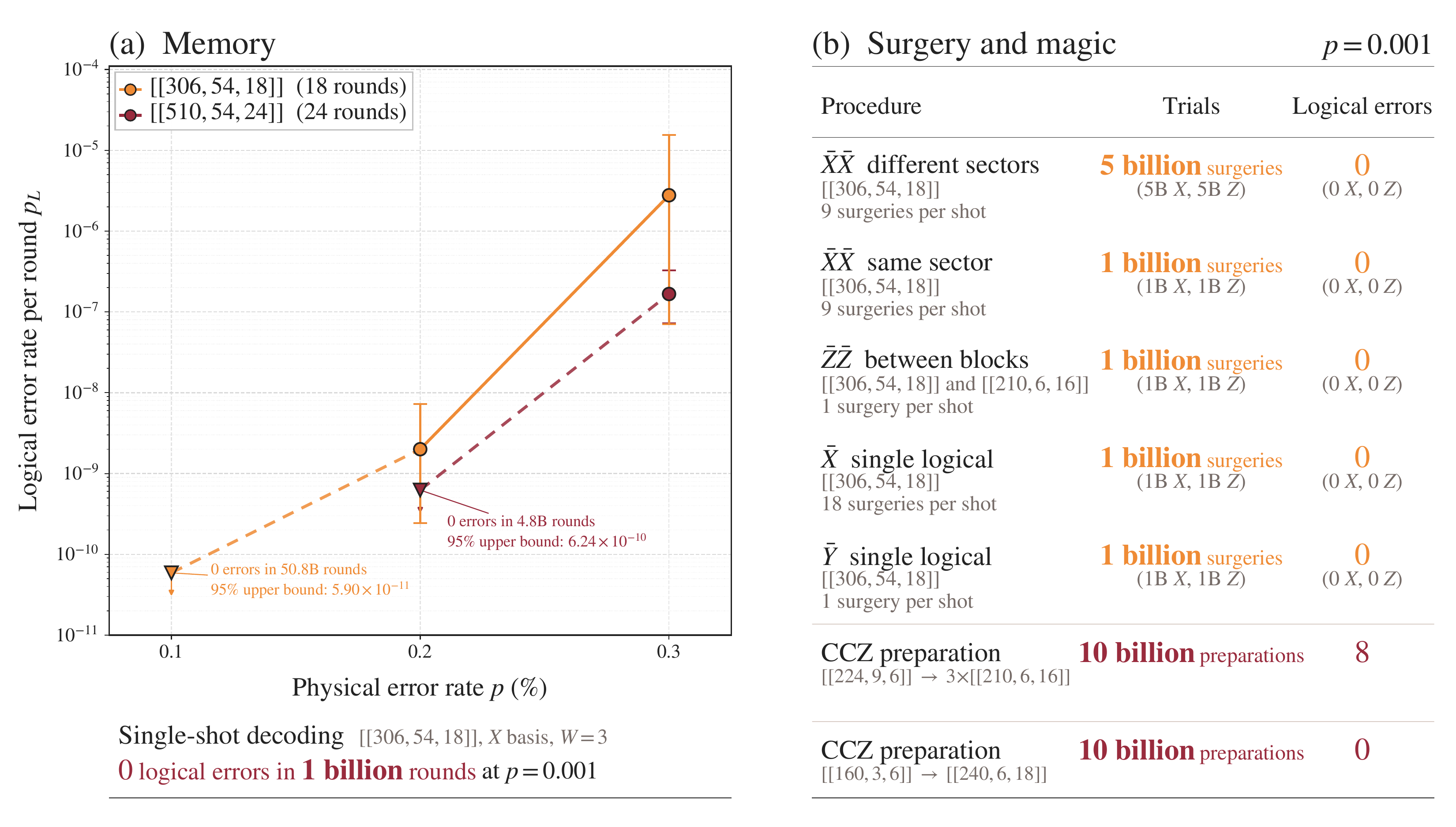}
    \caption{\textbf{Performance of Single-Shot Logic.} \textbf{(a)}~$d$-round memory for high-rate UQ codes across a range of two-qubit depolarizing error rates $p$, with no idling errors and measurement/reset errors of single-qubit depolarizing strength $p$. Plotted points are an average of an equal number of X- and Z-basis initializations, decoded using the hierarchical belief propagation (BP) approach of Ref.~\cite{BhardwajEtAl2026Mitten}. Logical block error rates are normalized per syndrome extraction round. Error bars show 95\% confidence intervals, and downward triangles indicate one-sided 95\% upper bounds. Also included are the results of an experiment consisting of 25 million shots of 40 X-basis-initialized rounds of memory decoded under a sliding window of size three. The decoding window advances by its full width at each step, so successive windows cover disjoint sets of rounds. \textbf{(b)}~Results for fast surgery for the $\llbracket 306,54,18 \rrbracket$ code and single-shot CCZ state preparation. Single logical and product-Pauli surgeries require one and two syndrome extraction rounds per surgery, respectively. For the X-type surgery experiments, within each shot, distinct surgeries from a common automorphism orbit are performed consecutively without intervening rounds of syndrome extraction on the unmerged UQ code. Surgery experiments use the memory noise model and a hierarchical BP-based decoder. The between-block surgery is meant to facilitate single-shot magic state injection, so only logical errors on the subspace which would contain a prepared CCZ state are counted. Single-shot CCZ preparation is simulated exactly using the method of Ref.~\cite{Takada2026ExactSimulation}, with a given preparation producing a single CCZ state. The noise model for the cases presented assumes native CNOT gates with two-qubit depolarizing strength $p$, independent measurement/reset flip probability $p$, and single-qubit gate error probability $p/10$. }
    \label{fig:numerics}
\end{figure*}
Universal fault-tolerant computation where each logical operation introduces a constant-round time overhead has been studied in the asymptotic regime for several constructions. In Ref.~\cite{Bombin2015SingleShot}, it was shown that transversal Hadamard and CNOT gates in 3D gauge color codes can be combined with gauge fixing for a transversal non-Clifford gate to enable universal computation with constant depth per logical operation. However, the codes used in this scheme encode only one logical qubit per block, giving a vanishing encoding rate as the block size increases. More recently, Ref.~\cite{Tan2025SingleShotUniversality} proposed a scheme for single-shot universality through constant-depth code switching between high-rate 2D and 3D hypergraph product codes. While this result establishes that high encoding rates can be compatible with universal, single-shot computation, the suitability of such asymptotic schemes for near-term implementation depends strongly on the associated constants. Consequently, it is natural to seek an alternative code family which has improved finite-size parameters, while still maintaining the within-round measurement redundancy present in these asymptotic code families.

 Lifted product codes~\cite{PanteleevKalachev2022LiftedProduct, breuckmann2021balanced} are a particularly promising class of qLDPC codes that encompasses a wide variety of known families such as bivariate bicycle codes \cite{BravyiEtAl2024HighThreshold}, hypergraph product codes \cite{TillichZemor2014HypergraphProduct}, and Mitten codes \cite{BhardwajEtAl2026Mitten}.  In this work, we present new finite instances of high-rate lifted product codes which are uniquely suited to take advantage of the aforementioned recent advances to achieve the goal of single-shot universal computation with a practically sized scheme. Without an asymptotic parameter, what we mean by single-shot computation in this context is that every elementary operation, in our case consisting of surgery, code state preparation, and resource state preparation, requires substantially fewer than $d$ rounds to achieve fault tolerance. The new instances we construct belong to the class of Univariate Quadracycle (UQ) codes,  a subfamily of the previously explored Abelian Multicycle (AMC) family \cite{LinEtAl2025AMC,MianGwilliamKrastanov2026}, and arise as lifted products of four classical scalar group algebra codes over a cyclic group.  These codes are related to well-studied bicycle \cite{BravyiEtAl2024HighThreshold} and tricycle codes \cite{menon2026magictricycles, Jacob2025SingleShot}, which instead arise as lifted products of two and three classical scalar group algebra codes respectively. The names bicycle, tricycle, and quadracycle thus refer to the number of factors in the lifted product.

 Prior interest in  UQ codes stemmed from the fact that their standard check presentation is overcomplete, with relations among the checks referred to as metachecks. The metachecks impose consistency conditions on the measured syndrome which can detect measurement errors, but do not by themselves ensure that a consistent syndrome can be reliably interpreted. The finite-size UQ codes we construct have two additional properties that enable the single-shot protocols we construct. Soundness \cite{Campbell2019Theory} says that a valid syndrome of small weight can be explained by a small error. Hence soundness prevents a few faulty measurements from mistakenly forcing a large correction. Confinement \cite{QuintavalleEtAl2021SingleShot} provides a lower bound on the weight of the syndrome produced by a sufficiently small error in terms of the minimum number of qubits on which one must act to return to the codespace. Together, metachecks, soundness, and confinement allow state preparation and logical operations to proceed reliably using only a small number of rounds of syndrome extraction. 

Previously known AMC codes of dimension greater than two had significantly lower encoding rates than other known codes at comparable block sizes, making this single-shot property a substantial tradeoff with spatial overhead. The UQ codes we present negate the need to make this tradeoff, with certain instances nearly matching or exceeding the encoding rate of recently discovered non-abelian lifted product codes at comparable block sizes and higher distance \cite{BhardwajEtAl2026Mitten,Hong2026RateOneFifth}.

 Beyond parameters and stabilizer redundancy, a subset of the UQ codes we discover have several further properties which make them amenable to logical computation. The first of these properties is a low-weight canonical basis for the logical operators, which can reduce the number of ancillas necessary for performing a measurement of a given logical. The second property is that physical code automorphisms divide the representatives of this logical basis into only two orbits. Using this property, we can construct surgery gadgets for only a small number of ``seed logicals'' for each of the orbits and subsequently automorphically transport these gadgets. We call the code to which the surgery gadget is attached the \emph{base code}. We refer to its chosen stabilizer checks as \emph{native checks} and to a round of syndrome extraction on the base code alone as a \emph{native round}.

 With these codes in mind, we prove a strengthened version of the fast surgery fault tolerance theorem of Ref.~\cite{baspin2025fast} which assumes that the base code has sufficient single-shot properties rather than assuming perfect syndrome extraction in native rounds adjacent to the surgery. We then employ a new technique, \emph{path-graph surgery}, to construct seed gadgets satisfying the conditions of this theorem for the $\llbracket306,54,18 \rrbracket$ code using  $\lesssim 360$ qubits each. Together, these gadgets are capable of measuring arbitrary weight-one and weight-two CSS logical Paulis in the canonical basis using one and two rounds of syndrome extraction, respectively. In conjunction with fold-transversal physical Clifford operations to enable a logical $Y$ measurement, these surgery operations are sufficient to implement arbitrary logical Clifford gates.

In order to implement non-Clifford gates, we first construct new instances of tricycle codes which admit a logical CCZ circuit implemented by a smaller number of physical CCZs than previously known codes require. After modifying these tricycle codes with X- and Z-basis repetition concatenation to improve CCZ fault distance and make the CCZ circuit fully transversal, we then replace each CCZ triple with an $\llbracket 8,3,2 \rrbracket$ code \cite{CampbellHoward2017Unified}, which is capable of implementing a logical CCZ gate via physical $T$ and $T^\dag$ gates. This procedure produces several magic factories with logical CCZ implemented via transversal $T$ and $T^\dag$, with examples having parameters $\llbracket 80,3,4 \rrbracket$ and $\llbracket 120,3,6 \rrbracket$.  Through a generalization of the dimension jump procedures of Refs.~\cite{li2026transversal,menon2026singleshotfactories}, we can teleport the high-fidelity CCZ states produced by these factories to UQ codes with high distance, with one example having parameters $\llbracket210,6,18\rrbracket $. Notably, these factories produce a single CCZ state, rather than hypergraph magic states, so no additional spacetime cost is incurred to make the non-Clifford resource consumable. For a particular dimension jump receiver code, we develop fast surgery gadgets which can perform gate teleportation using this CCZ resource into a high-rate $\llbracket 306,54,18 \rrbracket$ UQ code. In conjunction with path-graph surgery, this is sufficient to enable universal single-shot computation in the $\llbracket 306,54,18 \rrbracket$ code, as illustrated in Fig.~\ref{fig:placeholder}.

 We simulate the key aspects of our protocol, including within-block fast surgery, window-decoded memory, and  magic state preparation/fast surgery for injection under circuit-level depolarizing noise. The results are shown in Fig.~\ref{fig:numerics}. For operations targeted at the [[306,54,18]] UQ code instance, the observed logical error rates are on the order of $10^{-10}$ per round for memory, $10^{-10}$ per resource for magic state preparation and $10^{-9}$ per operation for surgery. These results indicate that UQ codes offer a practical, low spacetime overhead option for achieving universal quantum computation capable of performing on the order of a billion logical operations. 

\section{High-rate UQ Codes}
\subsection{Definition and code search}
The focus of this work is to introduce an approach for fast universal quantum computation with univariate quadracycle (UQ) codes. We introduce the necessary preliminaries of homological product codes in Appendix \ref{app:preliminaries}; with the notation of this appendix, we can define UQ codes as follows.
\begin{definition}[UQ code]
Let $R=\mathbb{F}_2[C_{\ell}]$, where $C_{\ell}$ is the cyclic group with $\ell$ elements. Letting $g_1,g_2,g_3,g_4 \in R$, we can consider the two-term chain complexes $(C_\bullet)_i:R\xrightarrow{g_i}R$ for $i\in\{1,2,3,4\}$. We then say that UQ$(g_1,g_2,g_3,g_4,\ell)$ is the lifted product code associated to $(C_\bullet)_1 \otimes_R (C_\bullet)_2 \otimes_R (C_\bullet)_3  \otimes_R (C_\bullet)_4 $, where the qubits are placed in the middle term.
\end{definition}
UQ codes are a subset of AMC codes, and finite-size code searches have previously been performed to find promising instances \cite{LinEtAl2025AMC,MianGwilliamKrastanov2026,AasenEtAl2025GeometricallyEnhanced}. However, the examples which have been studied, while having desirable single-shot properties, have either significantly lower rate or smaller distance than other known finite-size lifted product constructions of similar block size and check-weight \cite{BhardwajEtAl2026Mitten,Hong2026RateOneFifth}. By targeting our code search specifically for high-rate codes and using a fast distance estimator tool, sQetch \cite{Ma2026sQetch}, we discover several high-rate UQ codes with parameters comparable to or exceeding those of Mitten codes.

\begin{figure*}[t]
  \centering
  \input{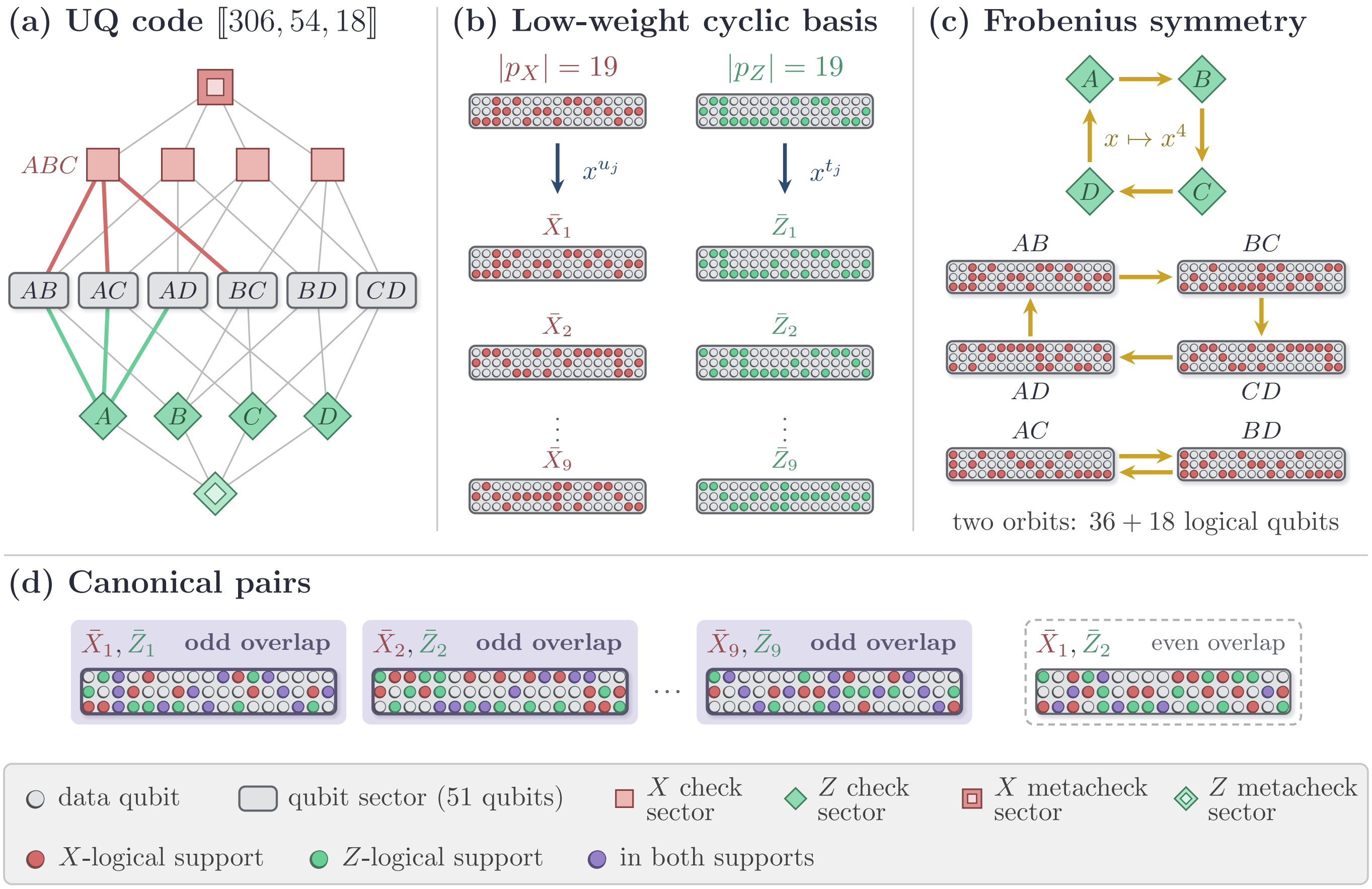}
  \caption{\textbf{Canonical logical basis of the $\llbracket 306,54,18\rrbracket$ univariate quadracycle (UQ) code.} \textbf{(a)}~The code is a four-dimensional lifted product of four cyclic polynomials $A$, $B$, $C$, $D$ of weight 4 over $R=\mathbb{F}_2[x]/(x^{51}-1)$. The diagram shows the associated five-term chain complex, with each node representing a copy of $R$ and lines indicating boundary maps. Qubits are supported on the six sectors $\{AB,AC,AD,BC,BD,CD\}$ in the middle term, and individual qubits within a sector are labeled by an element of $C_{51}$. The four sectors immediately above and below the qubit sectors label $X$ and $Z$ checks, respectively, while the top and bottom sectors label the corresponding metachecks. \textbf{(b)}~For a suitably chosen basis, all $X$ and $Z$ logicals of the code can be realized with a weight-19 representative. Each representative is confined to one of the six sectors, and each sector supports nine distinct logicals in this basis. Within its sector, the support of a given logical is a cyclic translation of the support of a fixed polynomial, $p_X$ for the $X$ basis or $p_Z$ for the $Z$ basis. \textbf{(c)}~The Frobenius map $x\mapsto x^4$, combined with the sector permutation $A\mapsto B\mapsto C\mapsto D\mapsto A$, induces a physical code automorphism. It partitions the qubit sectors into two orbits, $\{AB,BC,CD,AD\}$ and $\{AC,BD\}$, supporting 36 and 18 logical qubits, respectively. Together with cyclic translations, this symmetry allows every chosen $X$ representative to be obtained from one of two seed operators, one per sector orbit. \textbf{(d)}~The logical basis specified in (b) is canonical, meaning that each X representative anticommutes with exactly one Z representative and commutes with all others. }
  \label{fig:uq306}
\end{figure*}

 As was proven by Ref.~\cite{LinEtAl2025AMC}, the number of logical qubits in UQ$(g_1,g_2,g_3,g_4,\ell)$ can be written as
\begin{equation}
    k=6\deg\left( \gcd(g_1,g_2,g_3,g_4,x^\ell-1) \right), 
    \label{eq:logical_qubit_UQ}
\end{equation}
where we identify $\mathbb{F}_2[C_\ell]$ with $\mathbb{F}_2[x]/(x^\ell-1)$. Consequently, the task of constructing high-rate UQ codes reduces to searching for quadruples of polynomials over $\mathbb{F}_2[x]/(x^\ell-1)$ for which the greatest common divisor given in Eq. \ref{eq:logical_qubit_UQ} has high degree. A particular ansatz we consider in this search is that of the \emph{Frobenius-type} UQ codes. Such a UQ code is given over a cyclic group where $|C_\ell|$ is odd, and the input polynomials are written as
\begin{equation}
    (g_1,g_2,g_3,g_4)=(p,p^r,p^{r^2},p^{r^3})
\end{equation}
where $r$ is a power of 2. Writing $p=\sum_{s\in S}x^s$, the Frobenius identity gives
\begin{equation}
p^{r^j}=\sum_{s\in S}x^{r^js\bmod\ell}.
\end{equation}
Since $\gcd(r,\ell)=1$, multiplication by $r^j$ permutes the exponents modulo $\ell$, so all four input polynomials have the same Hamming weight. Since $\ell$ is odd, $x^\ell-1$ is square free, so since exponentiation preserves a polynomial's irreducible factors, if $h=\gcd(p,x^\ell-1)$, we have that
\begin{equation}
\gcd(g_1,g_2,g_3,g_4,x^\ell-1)=h.
\end{equation}
Thus, for this family, only a single $\gcd$ calculation is needed to establish the rate of the corresponding UQ code. Furthermore, as we will see in the next subsection, certain UQ codes which are of the Frobenius type have favorable automorphism properties. We focus our search on codes with check-weights between 9 and 15, which correspond to polynomials of Hamming weights between 3 and 5, and block sizes under one thousand qubits.  A detailed description of the procedure we use to sample high-rate UQ codes is given in Appendix \ref{sec:UQ_codes}. A subset of the most promising codes found in this search is given in Table~\ref{tab:code-parameters-main}. Notably, we can see that these codes have high encoding rates and distances, at the cost of a somewhat higher check-weight than other recently studied qLDPC codes \cite{BravyiEtAl2024HighThreshold,BhardwajEtAl2026Mitten,OkadaKasai2026PairPartition}.
\begin{table*}[t]
\centering
\scriptsize
\setlength{\tabcolsep}{3pt}
\renewcommand{\arraystretch}{1.2}
\begin{adjustbox}{scale=1.07,max width=\textwidth}
\begin{tabular}{lcccccllc}
\hline
Code parameters & Group & $W_X$ & $W_Z$ & Rate
& \begin{tabular}{@{}c@{}}Frobenius-\\type\end{tabular}
& Confinement: $\beta_H(w)$
& Soundness: $q\mapsto F_H(q)$
& $d_{\rm SS}$ \\
\hline
$[[510,144,15]]$ & $C_{85}$ & $15$ & $15$ & $28.24\%$ & Yes &
$10,18,24,28,30,30,30$ &
$\begin{gathered}
10\mapsto1,\quad18\mapsto2\quad(q\le19)
\end{gathered}$ & $6$ \\[3pt]
\hline
$[[510,54,24]]$ & $C_{85}$ & $12$ & $12$ & $10.59\%$ & Yes &
$\begin{gathered}
8,12,14,16,16,18,20,\\
{}[20,22],[20,22],[20,24],[20,22]
\end{gathered}$ &
$\begin{gathered}
8\mapsto1,\quad12\mapsto2\\
14\mapsto3,\quad16\mapsto5\\
18\mapsto6\quad(q\le19)\\
F_H(20)\ge12
\end{gathered}$ & $8$ \\[3pt]
\hline
$[[378,42,23]]$ & $C_{63}$ & $12$ & $12$ & $11.11\%$ & No &
$\begin{gathered}
8,12,14,16,16,18,18,\\
{}[10,20],[8,22],[8,22],[8,22]
\end{gathered}$ &
$\begin{gathered}
8\mapsto1,\quad12\mapsto2\\
14\mapsto3\quad(q\le15)\\
F_H(16)\ge10,\quad F_H(22)\ge12
\end{gathered}$ & $7$ \\[3pt]
\hline
$[[306,66,15]]$ & $C_{51}$ & $12$ & $12$ & $21.57\%$ & Yes &
$8,14,18,20,20,20,18$ &
$\begin{gathered}
8\mapsto1,\quad14\mapsto2\quad(q\le14)
\end{gathered}$ & $5$ \\[3pt]
\hline
$[[306,54,18]]$ & $C_{51}$ & $12$ & $12$ & $17.65\%$ & Yes &
$8,12,14,16,18,18,20,18$ &
$\begin{gathered}
8\mapsto1,\quad12\mapsto2\\
14\mapsto3,\quad16\mapsto4\quad(q\le17)
\end{gathered}$ & $6$ \\[3pt]
\hline
$[[210,24,15]]$ & $C_{35}$ & $12$ & $12$ & $11.43\%$ & Yes &
$8,12,12,12,12,12,12$ &
$\begin{gathered}
8\mapsto12\quad(q\le11)\\
F_H(q)\in[13,33]\quad(12\le q\le13)\\
F_H(q)\in[13,37]\quad(14\le q\le15)
\end{gathered}$ & $5$ \\[3pt]
\hline
$[[210,18,15]]$ & $C_{35}$ & $9$ & $9$ & $8.57\%$ & Yes &
$6,10,12,12,12,10,12$ &
$\begin{gathered}
6\mapsto1,\quad8\mapsto12\\
10\mapsto13,\quad12\mapsto15\quad(q\le13)\\
F_H(q)\in[15,34]\quad(14\le q\le15)
\end{gathered}$ & $6$ \\[3pt]
\hline
\end{tabular}
\end{adjustbox}
\caption{Parameters, confinement, soundness, and single-shot distances of selected novel UQ codes presented in this work. $W_X,W_Z$ denote stabilizer check weights, while ``Frobenius-type'' means the input polynomials have the form $(A,A^r,A^{r^2},A^{r^3})$ for some $r=2^s$, $s\ge1$. For $H=H_X$ or $H_Z$, define $\rho_H(s)=\min_{He=s}|e|$, $\beta_H(w)=\min_{s\in\operatorname{im}H,\,\rho_H(s)=w}|s|$, and $F_H(q)=\max_{s\in\operatorname{im}H,\,|s|\le q}\rho_H(s)$. Confinement sequences list $\beta_H(w)$ starting at $w=1$, and brackets denote lower and upper bounds. Soundness is specified by the weights at which the soundness profile increases. The soundness function $F_H(q)$ is zero before the first increase, and each value persists until the next increase. All displayed profiles apply to both CSS sectors. The single-shot distance is defined by the lowest-weight readout syndrome which would not be detected by the natural metachecks and is not realizable by any data error. All code distances are exact. The defining polynomials are given in Appendix \ref{app:C}.}
\label{tab:code-parameters-main}
\end{table*}
\subsection{Logical basis and automorphisms }
 We now describe key properties of UQ codes which make them particularly amenable to logical computation. Each of the four constituent two-term chain complexes has one copy of $R$ in degree zero and one in degree one. The degree-two term of their lifted product therefore contains one copy of $R$ for each choice of two factors contributing degree one:
\begin{equation}
    D_2 = \bigoplus_{1 \leq i < j \leq 4} R e_{ij}.
\end{equation}
We call these $\binom{4}{2}=6$ components \emph{qubit sectors}, labeled $12,13,14,23,24,34$. Since each copy of $R$ has $\ell$ binary coordinates, each sector contains $\ell$ physical qubits. UQ codes over odd lift order $\ell$ possess a structured logical basis where each logical $X$ representative can be chosen to have support only in a given qubit sector, which simplifies the construction of addressed logical measurements. Conjugate $Z$ representatives can likewise be chosen within the corresponding sectors, giving canonical pairs satisfying
\begin{equation}  
\mathbf{x}_{I,a}\cdot\mathbf{z}_{J,b}
=\delta_{I,J}\delta_{a,b}.
\end{equation} 
This canonical basis for a Frobenius-type UQ code may not necessarily be of low weight; fortunately for certain promising instances identified in the code search, this basis is indeed low-weight. Concretely, for the [[306,54,18]] UQ code, we identify a canonical basis such that each logical representative has weight only 19. This basis is illustrated in Fig.~\ref{fig:uq306}.

For Frobenius-type UQ codes with $r^4\equiv1\pmod{\ell}$, there exists a physical code automorphism which can permute logical representatives between these sectors. Writing the input polynomials in Frobenius order as $g_i=A^{r^{i-1}}$, the Frobenius map $x\mapsto x^r$ takes each $g_i$ to $g_{i+1}$. Combined with the sector permutation $\pi=(1\,2\,3\,4)$, it acts on the physical qubits as
\begin{equation}
    \Phi_2(x^a e_I)=x^{ra}e_{\pi(I)},
\end{equation}
where exponents are taken modulo $\ell$. Since this map carries each input polynomial to the next, it permutes the qubits and stabilizer checks while preserving the codespace.

 This code automorphism divides the six qubit sectors into two orbits containing sector labels $ \{12,23,34,14\}$ and $\{13,24\}$, respectively. Together with the cyclic translations, this enables UQ codes equipped with Frobenius automorphisms to have all representatives of $X$ logicals in the aforementioned canonical basis be obtained as automorphic translates of only two seed logical representatives. The explicit construction and analysis of the canonical basis for UQ codes and its behavior under automorphism are described in detail in Appendix \ref{sec:UQ_codes}.
 
\subsection{Single-shot properties: metachecks, soundness, confinement }
 Beyond this basis, the other key property of UQ codes stems from the check redundancy in their native stabilizer presentation arising from a 5-term chain complex. Such redundancy can be  particularly useful in the context of state preparation, where the metachecks generated by relations among the syndrome measurements can be used to detect readout errors even when the initial syndrome is nondeterministic in the absence of data errors. However, the mere presence of this redundancy is not sufficient to conclude that a code can support single-shot protocols. Our single-shot protocols rely on the \emph{soundness} and \emph{confinement} of the codes we construct. For valid syndromes of weight at most $w_s$, the soundness filling function $F_H(w_s)$ gives the worst-case weight of the lightest error that produces the syndrome. Conversely, the confinement $\beta_H(w_e)$ at error weight $w_e$ gives the smallest syndrome weight among syndromes whose lightest compatible error has weight $w_e$. Thus, good soundness means that small syndromes can be explained by small errors, while good confinement means that errors of increasing weight necessarily produce sufficiently large syndromes. We numerically study the confinement and soundness profiles of the codes we present to verify their single-shot capabilities, with the results presented in Table \ref{tab:code-parameters-main}.

 Notably, the $[[306,66,15]]$ and $[[306,54,18]]$ UQ codes have soundness profiles bounded above by $F_H(w)\leq \frac{w}{4}$ for $w<d$, which is a sufficient condition for supporting single-shot state preparation, as proven in Ref.~\cite{xu2025fast}. Additionally, the higher check weight codes have confinement profiles which match or exceed those of the highest confining codes presented in Ref.~\cite{MianGwilliamKrastanov2026}, while having significantly improved rate and distance, indicating that the observed parameter improvements compared to previously known quadracycle codes did not come at the cost of their single-shot properties.

 \subsection{Memory circuit construction and decoding}

 A cost that is associated with this single-shot property is that for these codes, the data qubit degrees are generally higher than the weight of the stabilizer ancilla.  For the instances with four weight-four defining polynomials, each data qubit participates in eight $X$ checks and eight $Z$ checks, giving a maximum data degree of $16$. We construct memory syndrome extraction circuits with $16$ CNOT layers, attaining the minimum depth imposed by this degree. The details of this construction are described in Appendix~\ref{sec:UQ_codes}.

 The higher check weights of these codes do present difficulties for decoding, but as seen in Figure \ref{fig:numerics}, this does not prevent the achievement of low logical error rates at $p=0.001$ and $p=0.002$ using the telescoping decoder \cite{BhardwajEtAl2026Mitten}. However, this decoder frequently fails to converge at higher physical error rates, which suggests that decoder development targeted at this regime may be a promising direction for future study.  One approach in this direction is to use recent results in decoupling higher-dimensional translationally invariant codes \cite{li2026classification} into copies of higher-dimensional toric codes and to use this correspondence to lift a matching decoder to the more general UQ setting \cite{tan2026generalized,sahay2026matching}.

\section{Fast Surgery}
\label{sec:fast_surgery}
\subsection{Setting: base code, merged code, ancilla complex }
Previous work studying fast surgery \cite{cowtan2025fast,baspin2025fast,chang2026constant} has operated without the assumption that the underlying codes are single-shot. In this work, we study fast surgery assuming that the base code does have strong single-shot properties. To this end, we prove fast surgery fault tolerance statements which use base code confinement and soundness to allow for the surgery gadget to have a higher degree of non-transversal attachment while preserving the phenomenological distance of the protocol.

We briefly recall the homological description of surgery \cite{ide2025homological}. For an $X$-type logical measurement, the ancilla gadget is represented by a four-term chain complex
\begin{equation}
    A_4\xrightarrow{\partial_4^A}
    A_3\xrightarrow{\partial_3^A}
    A_2\xrightarrow{\partial_2^A}A_1,
\end{equation}
where $A_1$ labels ancilla $Z$ checks,  $A_2$ labels ancilla data qubits, $A_3$ labels added $X$ checks, and $A_4$ supplies relations among check outcomes. We assume $H_2(A_\bullet)=0$ and $H_3(A_\bullet)\cong\mathbb F_2$. Let $C_\bullet$ denote the chain complex of the base code, with $\partial_3^C=H_X^T$ and $\partial_2^C=H_Z$. The attachment consists of maps $\Gamma_i:A_i\to C_{i-1}$ satisfying $\partial_{i-1}^C\Gamma_i=\Gamma_{i-1}\partial_i^A$. The merged code is defined by the mapping cone $M_\bullet=\operatorname{cone}(\Gamma)$ (see Appendix~\ref{app:preliminaries}), with
\begin{equation*}
    M_i=A_i\oplus C_i,\qquad
    \partial_i^M=\begin{pmatrix}\partial_i^A&0\\\Gamma_i&\partial_i^C\end{pmatrix}.
\end{equation*}
The columns of $\Gamma_3$ give the native data support of each added $X$ check, and the rows of $\Gamma_2$ specify the ancilla data qubit dressing of each native $Z$ check. The columns of $\Gamma_4$ specify which native $X$-check outcomes enter each ancilla metacheck. A generator $[h]$ of $H_3(A_\bullet)$ maps to the class $[L]$ of the target logical operator $L=\Gamma_3h$. Consequently, the target logical is now in the stabilizer group of the merged code and its measured value may be obtained by a product of the ancilla X check outcomes.  Concretely, to measure an $X$-type logical, we initialize the  ancilla data qubits, which we call carriers, in the $|0\rangle$ state. We then perform $r$ rounds of measurement of the merged code stabilizers, maintaining the same carriers throughout.  Finally, we destructively read out the carriers in the $Z$ basis and apply a measurement-dependent Pauli correction to the base code.  The record of ancilla $X$ check outcomes from the merged rounds can then be used to infer the logical measurement.

A set of faulty added-check outcomes corrupts the parity without being noticed only if it satisfies every ancilla metacheck and is not the signature of a Z error on the carrier qubits (which leaves the logical parity unchanged). The ancilla cosystolic distance $d_A$ is the smallest number of added-check outcomes in such a set, ignoring data errors and native-check outcomes (see Definition~\ref{def:ancilla-cosystolic-distance}).   
\subsection{Fault-tolerance theorems}
We now present our results on fast surgery for single-shot base codes. For the definition of phenomenological fault distance used here, see Definition \ref{def:fault_dist} in Appendix \ref{sec:surgery}. For these theorems we assume that the surgery measurement is preceded and followed by a round of native syndrome extraction in the base code. We call these rounds boundary rounds.
\begin{theorem}[Non-transversal fast surgery, informal]
\label{thm:informal_fast}
Let the base code be a CSS code of distance $d$. Suppose the merged code has $X$ distance at least $d$ and
\begin{equation}
    rd_A\geq d.
    \label{Eq:cosystolic distance}
\end{equation}
Assume further that
\begin{equation}
    \min_{c\in A_2}
    \left|\Gamma_3^Tq+(\partial_3^A)^Tc\right|
    \leq \frac{2}{r}|q|+|H_Xq|
    \label{Eq:attachment_condition}
\end{equation}
for every minimum-weight representative $q$ of a native $Z$-error syndrome with $|q|\leq F_{H_X}(d-1)$. Then $r$ merged syndrome extraction rounds enclosed by perfect boundary rounds have phenomenological fault distance at least $d$, protecting both the measurement outcome and the unmeasured logicals.
\end{theorem}
Theorem 1 says that a few-round surgery gadget can be made fault tolerant if three things hold. First, in the absence of data errors,  the gadget reports an undetected faulty outcome only if many of its measurements are corrupted. Second, attaching the gadget does not introduce new logical operators with weight lower than the base code distance, so that unmeasured logical operators remain protected. Third, attachment does not let small errors slip by. Soundness means only low-weight errors need to be considered, and confinement means low-weight errors trigger many of the base code’s checks; hence each data qubit can connect to several gadget checks without losing protection. Under the stated conditions, assuming perfect boundary rounds both before and after the merged rounds, no fewer than a total of $d$ data and measurement faults combined can flip the measured logical value or cause a logical error on any unmeasured logical qubit without triggering a detector.

This statement is to be contrasted with Theorem 14 of Ref.~\cite{baspin2025fast}, where under a similar setup for $r=1$ round, the condition $|\Gamma_3^Tq|\leq \omega |q|$ for all $q \in F_2^n$ was used to show that the fault distance is at least $\frac{d_A}{\omega}$. In our case, if we assume that the base code has confinement profile $\beta_H(w)\geq cw$ for $ 1 \leq w \leq F_{H_X}(d-1)$, a sufficient condition for Eq. \ref{Eq:attachment_condition} and thus for phenomenological distance preservation of the protocol  is
\begin{equation}
    |\Gamma_3^Tq| \leq (\frac{2}{r}+c)|q|,
\end{equation}
which, assuming the code has high confinement, is significantly weaker than the requirement of $|\Gamma_3^Tq|\leq |q|$.

 The above statement assumes that the boundary rounds are perfect, which is not a realistic assumption. Previous works \cite{cowtan2025fast,chang2026constant} had addressed this issue by repeating $d$ rounds before and after the surgery, and carrying out many distinct fast surgery rounds in the interval between them to obtain amortized constant time. Theorem \ref{thm:exrec-correction} shows these $O(d)$ repetitions are not needed for codes with checks that satisfy suitable conditions: the metachecks are complete (an accepted syndrome is realized by some data error), and the checks are sound (a realizable syndrome of weight $u$ can be explained by a data error of weight at most $u/2$).  Under these conditions, boundary rounds with a few measurement errors can be repaired, and once repaired, they behave as assumed in Theorem 1.  In the following, we consider a surgery rectangle consisting of $r$ merged rounds enclosed by a boundary round on both ends. 

\begin{theorem}[Fault tolerance with noisy boundary rounds, informal]
\label{thm:informal_noisy}
Under the preceding assumptions, suppose all native syndrome relations are enforced in decoding and
\begin{equation}
    2F_{H_X}(u)\leq u,\qquad
    2F_{H_Z}(u)\leq u,\qquad 0\leq u<d.
\end{equation}

Then the boundary rounds may also be noisy. There exists a decoder implementing the ideal logical measurement and preserving all unmeasured logical information whenever
\begin{equation}
    w_{\mathrm{in}}+f
    \leq \left\lfloor\frac{d-1}{2}\right\rfloor.
\end{equation}
Here $w_{\mathrm{in}}$ is the incoming error weight modulo native stabilizers, and $f$ counts all phenomenological faults in the procedure, including preparation, readout, and both native rounds. The outgoing residual weight modulo native stabilizers and the measured logical satisfies
\begin{equation}
    w_{\mathrm{out}}\leq f_{\mathrm{out}},
\end{equation}
where $f_{\mathrm{out}}$ counts faults in the outgoing native round, including its terminal data fault location.
\end{theorem}
Under the stated assumptions, the theorem guarantees a decoder that returns the correct measurement outcome, causes no logical error, and leaves a residual error of weight no greater than the number of faults in the outgoing round whenever the total number of faults in the procedure plus the weight of the incoming error is at most $\lfloor(d-1)/2\rfloor$. That residual is passed to the next operation, so a sequence of surgeries needs only a single round of native padding between consecutive surgeries. The decoder in Theorem \ref{thm:exrec-correction} is defined by an exhaustive minimum-weight search and is not claimed to be efficient, nor is it the decoder that we use in the simulated cases.

We can observe that several of the newly presented UQ codes satisfy the hypotheses imposed on the base code by these theorems. While the soundness condition used here is needed for our proof, which provides a fault tolerance statement at the level of an ($r+2$)-round extended rectangle, recent works \cite{BerentEtAl2026LiftedSurgery,maskara2026efficient} have obtained strong numerical results by jointly decoding many adjacent surgery rounds with no native rounds between them. The simulations we perform in this work use this method as well, even though it means that the guarantee given by this theorem does not apply. This may work in practice even if the extended rectangle fault-tolerance statement doesn't hold because joint decoding allows one to exploit syndrome information which is not available in a single extended rectangle. Nonetheless, the above theorem provides a strong theoretical basis for performing fast surgery on single-shot codes without introducing an O($d$) native round overhead.

\subsection{Path-graph surgery}
The ability to use non-transversal attachment given by Theorem \ref{thm:fault-distance} allows one to take a more ``brute-force'' approach to fast surgery, where a given logical representative may be measured multiple times in the same round by different ancillas.  This ability enables a new technique which we call \emph{path-graph surgery} to produce low-overhead logical Pauli surgery gadgets for measuring all canonical $X_i,Z_i,X_iX_j,Z_iZ_j$ logicals in the $\llbracket306,54,18 \rrbracket$ code. The gadgets require one and two rounds of measurement for the weight-one and weight-two Paulis, respectively. While several recent works have utilized the group algebra structure of the underlying code to produce fast and parallel surgery gadgets \cite{BerentEtAl2026LiftedSurgery,maskara2026efficient,ZhouEtAl2026AlgebraicSurgery}, the construction we present uses only the binary structure of the code. This has the advantage of allowing a greater degree of individual logical addressability, at the cost of requiring a significantly higher attachment degree than lifted constructions require.
 \begin{figure*}[t]
\centering
\input{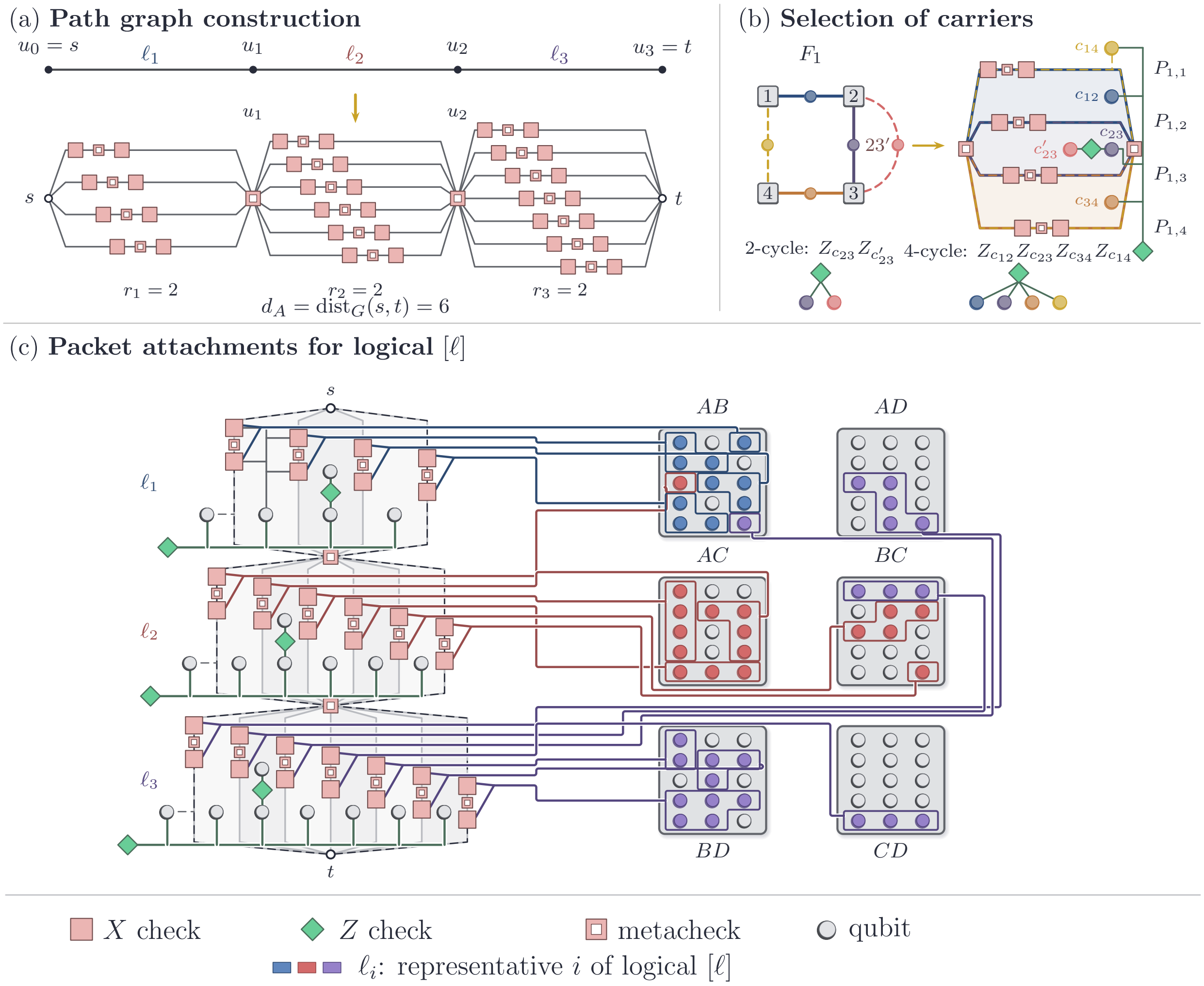}%
\caption{\textbf{Construction and attachment of a path-graph surgery gadget.} \textbf{(a)}~A path between terminal vertices $s$ and $t$ is expanded with $k_i$ parallel paths of length $r_i$ replacing the edge from $u_{i-1}$ to $u_i$. Edges on this graph represent ancilla measurement qubits measuring stabilizer operators of the same type as the measurement; nonterminal vertices represent metachecks between these measurement outcomes. Each block is associated to a representative $\ell_i$ of the target logical $L$. The cosystolic distance $d_A$ of the ancilla complex is the length of the shortest path from $s$ to $t$. \textbf{(b)}~Data qubits of the ancilla (carriers) are given by a spanning family of cycles on the path graph. In block $i$, any two parallel paths from $u_{i-1}$ to $u_i$ form a cycle, so we specify the family by choosing pairs of paths. We define a multigraph $F_i$ on the parallel paths with one edge for each chosen pair. Parallel edges of $F_i$ give multiple carriers on the same cycle, and connectivity of $F_i$ ensures that the chosen cycles span the cycle space of block $i$.  The edges of a cycle in $F_i$ select path-graph cycles whose binary sum vanishes, giving a relation among the carrier cycles. Each cycle in a cycle basis of $F_i$ defines a carrier-only $Z$ check acting on the carriers assigned to its edges. \textbf{(c)}~Attachment of a path-graph ancilla complex to a toy UQ code. Each color represents a different representative of $L$ which is partitioned into packets represented by the boxed selections of qubits. Each packet of representative $\ell_i$ is attached to all meters along a chosen path from $u_{i-1}$ to $u_i$. All edge ancillas measure the carriers associated with cycles containing that edge in addition to the displayed qubits of the base code. }
\label{fig:path_graph_surgery}
\end{figure*}
The idea behind path-graph surgery is to consider a structured class of ancilla complexes with high cosystolic distance. This class arises by considering the chain complex associated to the graph obtained by taking a path between two terminal vertices and replacing each intermediate edge with several parallel paths of a specified length, where the nonterminal vertices represent metachecks and edges represent measurement ancillas of the surgery gadget used to measure the base code. These graph complexes will have cosystolic distance equal to the length of the shortest path between the two terminals. The intuition for this is easy to see, since an ancilla measurement error will trigger its adjacent metachecks, so considering readout errors only, a path of errors spanning between the two terminals is necessary for the logical readout to be changed while triggering no metachecks. The idea for the attachment of these complexes is that we want each bundle of parallel paths to partition a given representative of the target logical, ideally with each bundle being associated with a representative which is disjoint from all other selected representatives. We wish to choose these representatives to be disjoint in order to increase the cosystolic distance by adding more of these parallel path bundles without increasing the attachment degree.  This is illustrated in Fig. \ref{fig:path_graph_surgery}.

To produce a concrete surgery gadget, we numerically search for particular finite instances of this class and the corresponding attachment maps to the base code.  Consequently, path-graph surgery should be understood as providing a template which can be used to produce useful surgery gadgets conditional on positive results from a numerical search, rather than a construction whose desired properties can all be guaranteed analytically.  We now describe the general construction more formally for $X$-type logical measurements; the $Z$-type case follows by exchanging the two Pauli sectors.

In order to construct the four-term ancilla chain complex $A_\bullet$, we begin with a path on vertices $u_0=s,u_1,\ldots,u_m=t$ between the terminal vertices $s,t$. Each segment between vertices $u_{i-1}$ and $u_i$ is replaced by $k_i$ parallel paths of length $r_i$, forming block $i$. In conventional graph surgery, vertices label added checks and edges label ancilla data qubits. In this case, as mentioned previously, edges instead label added $X$ checks and their measurement qubits, or meters, and index the basis of $A_3$, while nonterminal vertices label metachecks and index the basis of $A_4$. Ancilla data qubits index the basis of $A_2$ and are associated with a chosen spanning family of graph cycles. The final space, $A_1$, is then given by the relations among the chosen spanning family of cycles. The relevant maps between these spaces are the standard ones associated to a graph complex. Specifically, $\partial_4^A$ sends each nonterminal vertex to the sum of its incident edges, $\partial_3^A$ sends each edge to the sum of the carriers whose cycles contain it, and the rows of $\partial_2^A$ form a basis of the binary relations among the chosen spanning family of cycles. Each basis element of the binary relation space is interpreted as a Z check which measures the carriers. 

To attach this complex to a given code, choose a representative $\ell_i$ of the target logical to be measured for each graph block $i$. Partition its support into $k_i$ disjoint packets and assign one packet to each parallel path between $u_{i-1}$ and $u_i$. If $p_{i,a}$ is the indicator vector of the packet assigned to path $a$, set $\Gamma_3 e=p_{i,a}$ for every edge $e$ on that path. The added $X$ check on $e$ then acts on the carriers given by $\partial_3^A e$ and the native data qubits given by $\Gamma_3 e$. The length $r_i$ of each parallel path determines the added data degree on each of the $k_i$ packets, while the check weight of the meters along a given path is determined by the size of that path's packet and the number of basis cycles involving that path. 

We now describe how the metachecks of the ancilla system interact with the attachment, which is expressed by the map $\Gamma_4$. At an internal vertex on a parallel path between $u_{i-1}$ and $u_i$, the data supports of the two incident checks cancel, so $\Gamma_4 v=0$. At a vertex $u_i$ between blocks, the incident checks have combined data support $\ell_i+\ell_{i+1}$. Since the two representatives differ by a native $X$ stabilizer, we choose $\Gamma_4 u_i$ so that $H_X^T\Gamma_4 u_i=\ell_i+\ell_{i+1}$. The two maps therefore agree on every nonterminal vertex, giving the chain-map identity $\Gamma_3\partial_4^A=H_X^T\Gamma_4$. Since the sum of the $k_i$ packets forms the logical $\ell_i$, we know a $Z$ check $z$ will anticommute with an even number of packets. Since each check on a given parallel path is attached to the same packet, $z$ will anticommute with all of the added $X$-checks from an even number of parallel paths in block $i$. Thus, we can express the union of these anticommuting paths as a binary sum of cycles from the chosen spanning family and dress $z$ on the carrier qubits corresponding to the nonzero entries in this sum. The selected carriers form row $z$ of $\Gamma_2$, giving $\Gamma_2\partial_3^A=H_Z\Gamma_3$. 

As we stated earlier, the cosystolic distance of these graph complexes will be $d_A=\sum_{i=1}^m r_i$. Consequently, such a graph can be made to satisfy Eq. \ref{Eq:cosystolic distance} by construction. The remaining  surgery gadget desiderata and conditions of Theorem \ref{thm:fault-distance} are achieved by a constrained search over graph and attachment choices. For each candidate graph, we fix the number of blocks $m$, the path lengths $r_i$, the path multiplicities $k_i$, and multigraphs $F_i$ which specify a spanning family of cycles for block $i$. Given representatives $\ell_i$, we use a binary constraint solver to determine a partition of each representative into packets, the carrier dressings of the native $Z$ checks, and a basis of carrier-only $Z$ checks, subject to input check-weight and qubit-degree bounds. Once a solution has been found satisfying these bounds, we attempt to verify numerically that the merged code preserves the distance of the base code, and rerun the optimization process with different input parameters and constraints if it does not. We provide a detailed description of this search process in Appendix \ref{sec:surgery}.

\begin{table*}[t]
\centering
\small
\setlength{\tabcolsep}{4pt}
\begin{tabular}{lrrcrrrrrrr}
\toprule
Seed & $N$ & $d_A$ & $(k_1,k_2,k_3)$ & $n_c$ & $m_X$ & $m_Z^{c}$ & $n_{\rm add}$ & $(w_q,w_m)$ & $(\Delta_d,\Delta_c)$ & $(N_X,N_Z)$ \\
\midrule
\multicolumn{11}{l}{\emph{Single logicals}} \\
$\overline X_{18}$ & 36 & 18 & (5,4,5) & 42 & 84 & 31 & 157 & (15,16) & (21,20) & (204,185) \\
$\overline X_{9}$ & 18 & 18 & (4,3,4) & 31 & 66 & 23 & 120 & (15,15) & (21,20) & (204,145) \\
\midrule
\multicolumn{11}{l}{\emph{Independently rewirable products}} \\
$\overline X_{9}\overline X_{36}$ & 81 & 12 & (10,10,10) & 125 & 120 & 98 & 343 & (15,36) & (22,22) & (204,204) \\
$\overline X_{18}\overline X_{27}$ & 162 & 12 & (10,10,10) & 135 & 120 & 108 & 363 & (15,34) & (22,20) & (204,204) \\
$\overline X_{18}\overline X_{9}$ & 324 & 12 & (10,7,10) & 112 & 102 & 88 & 302 & (15,34) & (22,22) & (204,204) \\
$\overline X_{18}\overline X_{36}$ & 324 & 12 & (12,7,13) & 129 & 117 & 100 & 346 & (15,37) & (22,22) & (204,204) \\
$\overline X_{18}\overline X_{0}$ & 324 & 12 & (12,7,12) & 126 & 114 & 98 & 338 & (15,38) & (22,22) & (204,204) \\
\midrule
\multicolumn{11}{l}{\emph{Same-sector products}} \\
$\overline X_{18}\overline X_{19}$ & 36 & 12 & (6,4,6) & 48 & 64 & 35 & 147 & (15,20) & (20,21) & (204,204) \\
$\overline X_{18}\overline X_{20}$ & 36 & 12 & (6,4,6) & 48 & 64 & 35 & 147 & (15,20) & (20,21) & (204,204) \\
$\overline X_{18}\overline X_{23}$ & 36 & 12 & (6,4,6) & 48 & 64 & 35 & 147 & (15,21) & (20,21) & (204,204) \\
$\overline X_{18}\overline X_{26}$ & 36 & 12 & (6,4,6) & 48 & 64 & 35 & 147 & (15,21) & (20,21) & (204,204) \\
$\overline X_{9}\overline X_{10}$ & 18 & 12 & (6,4,6) & 48 & 64 & 35 & 147 & (15,19) & (20,21) & (204,204) \\
$\overline X_{9}\overline X_{11}$ & 18 & 12 & (6,4,6) & 48 & 64 & 35 & 147 & (15,21) & (20,21) & (204,204) \\
$\overline X_{9}\overline X_{14}$ & 18 & 12 & (6,4,6) & 48 & 64 & 35 & 147 & (15,22) & (20,21) & (204,204) \\
$\overline X_{9}\overline X_{17}$ & 18 & 12 & (6,4,6) & 48 & 64 & 35 & 147 & (15,22) & (20,21) & (204,204) \\
\bottomrule
\end{tabular}
\caption{Surgery gadgets for the $\llbracket306,54,18\rrbracket$ code in the canonical basis of Table~\ref{tab:canonical-logical-bases}. $N$ counts the distinct canonical logicals covered by each seed family. $d_A$ is the cosystolic distance of the ancilla complex. $(k_1,k_2,k_3)$ gives the packet counts of the three representative blocks, ordered along the path. $n_c$, $m_X$, and $m_Z^c$ count carriers, added $X$ checks, and explicitly measured carrier-only $Z$ checks, respectively. With one dedicated ancilla per added measured check, $n_{\rm add}=n_c+m_X+m_Z^c$. $w_q,w_m$ are the maximum measured quantum check and metacheck weights; $\Delta_d,\Delta_c$ are the maximum data- and carrier-qubit degrees. For independently rewirable families, these weight and degree entries are maxima over choices of independent rewirings. The original native-check subsets have sizes $N_X,N_Z$. Single-logical gadgets use one merged round, and product gadgets use two. Logical indices are $9a+j-1$, where $a=0,\ldots,5$ indexes the sectors $(12,13,14,23,24,34)$ and $j=1,\ldots,9$ indexes the ordered canonical basis. }
\label{tab:surgery_gadgets}
\end{table*}
\subsection{Seed gadgets for the $\llbracket306,54,18\rrbracket$ code}
For the $\llbracket306,54,18\rrbracket$ code, we construct three classes of seed gadgets: single logical measurements, products of logicals in different qubit sectors, and products of logicals within the same sector. For single logical measurements, the two automorphism orbits identified in the previous section imply that only two seeds are needed. Applying a code automorphism to a seed gadget transports its attachment to another logical in the same orbit while preserving the gadget's distance and resource requirements. In the case of product measurements, applying an automorphism moves both logical representatives simultaneously. For example, a cyclic translation shifts the coordinate of both representatives by the same amount, which preserves their relative displacement. Thus, the fact that the representatives split into two automorphism orbits does not automatically imply that arbitrary products can be obtained from only two seed gadgets.

For the class of seed gadgets measuring products between sectors,  we construct \emph{independently rewirable attachments} \cite{ZhengEtAl2026CanonicalLP,BhardwajEtAl2026Mitten}. This means that each gadget is associated with a pair of attachment maps $(\Gamma^1,\Gamma^2)$ such that the attachment map $\pi_1\Gamma^1 + \pi_2\Gamma^2$, where $\pi_1,\pi_2$ belong to a chosen class of Frobenius and cyclic translation automorphisms, results in a gadget which respects chosen check weight/qubit degree bounds and preserves the distance of the base code.  These are constructed using a variant of the same numerical search procedure mentioned above, only one must check the satisfaction of the surgery desiderata for each distinct relative displacement. Achieving this is made significantly easier by the fact that the canonical logical representatives in different sectors are disjoint. 

Using these independently rewirable attachments, a single ancilla gadget with internally fixed connectivity can support measurement of multiple products which do not share the same relative displacement, which greatly reduces the number of seed gadgets required for arbitrary products. Concretely, this reduces the number of seed gadgets needed from 198 to five  for between-sector measurements for the $\llbracket 306,54,18 \rrbracket$ code. Under standard automorphic translation of a seed gadget, the surgery circuit is transported by relabeling its qubits and checks. An important caveat for independently rewirable attachments is that one may wish to separately optimize the circuit associated with the surgery for each distinct relative displacement, since the relative placement of the two attachments can affect the choice of CNOT scheduling which is preferable for fault propagation. That said, since the internal ancilla system connectivity remains the same,  we expect this optimization to be easier than constructing the circuit for a new gadget from scratch.

For products within the same sector, the canonical representatives generally overlap, and independently changing the two attachments can change that overlap and the resulting qubit degrees, making it more difficult to construct independently rewirable attachment maps. Consequently, we construct dedicated seeds for these products and transport each only by a global automorphism. Since there are only eight same-sector product orbits, eight seeds are sufficient to capture all same-sector products. The three classes discussed above cover all weight-one and weight-two $X$-type logical measurements in the canonical basis. We also verify that the independently rewirable gadgets preserve the code distance when applied to measure a product of logicals in two distinct code blocks. The single logical gadgets are chosen to have $d_A=18$ and use one merged syndrome extraction round, while product gadgets have $d_A=12$ and use two. Relevant parameters describing these gadgets are given in Table~\ref{tab:surgery_gadgets}.

As an example, the $\overline{X}_{18}$ gadget uses three disjoint representatives of its canonical logical, with these representatives being partitioned into five, four, and five packets respectively. Each packet is assigned to a path of length six, giving $84$ added meters and the desired $d_A=18$. Combined with the carriers and carrier-only Z-checks, this gives a total ancilla size of 157 qubits.  For the $\llbracket306,54,18\rrbracket$ code, Table \ref{tab:code-parameters-main} gives $F_{H_X}(17)=4$ and $\beta_{H_X}(w)\geq 4w$ for $1\leq w\leq4$. Consequently, for $r=1$, this gadget's added attachment degree of six satisfies Eq. \ref{Eq:attachment_condition}. 
\subsection{$Z$ and $Y$ measurements}
To achieve universal computation, we need more than the X-type surgery gadgets. The corresponding $Z$-type measurements follow from the $ZX$-duality of the $\llbracket306,54,18\rrbracket$ code established in Appendix \ref{sec:UQ_codes}. This duality identifies the native $X$- and $Z$-check structures through a permutation of physical qubits that complements the sector label and reverses the cyclic coordinate. Relabeling the native-data attachments by this permutation, exchanging $X$ and $Z$ throughout the gadget, and applying a cyclic translation converts our $X$-measurement gadgets into the corresponding $Z$-measurement gadgets. The resulting constructions retain the same resource requirements and fault tolerance properties. Thus, the seeds constructed above also provide all weight-one and weight-two $Z$-type logical measurements in the canonical basis, without requiring a separate  search.

We obtain logical $Y$ measurements for the $\llbracket306,54,18\rrbracket$ code from the $X$ gadgets by employing a diagonal fold-transversal Clifford $D$ possessed by the code, implemented by CZ, S, and S$^\dag$ gates, following Ref.~\cite{ZhengEtAl2026CanonicalLP}. The construction of this Clifford is described in Appendix \ref{sec:surgery}. On the encoded space, the gate acts as $D=\overline S_{18}\otimes W$, where $W$ is a possibly nontrivial Clifford on the remaining logical qubits and the subscript $18$ labels the seed logical qubit $(I,j)=(14,1)$ in the canonical basis given in Appendix \ref{app:C}. Thus, although the fold acts on the spectators, its action on the target logical satisfies $D\overline X_{18}D^\dagger=\overline Y_{18}$. Consequently, we measure $\overline Y_{18}$ by applying $D^\dagger$, performing the fast surgery $X$ measurement, and applying $D$, with the spectator Clifford canceling from the two applications of the fold-transversal gate. Transporting both the fold and the $X$-measurement gadget by the cyclic and Frobenius code automorphisms gives direct measurements of $12$ canonical logical $Y$ operators, with the same resource requirements as the seed construction.

\subsection{Surgery circuit construction and decoding}

As important as constructing the surgery gadget is developing a circuit which can preserve the gadget's fault tolerance properties.  Consequently, we develop a procedure for constructing circuits for path-graph surgery which aims to avoid the low-weight circuit faults which might otherwise naturally arise in such a high-degree circuit. This procedure is then applied to produce a circuit for one surgery seed gadget of each of the three types. These circuits have entangling depth 27 per merged round, which is higher than what is required by the degree bound. The reason for this is that the excess depth allows us to satisfy certain heuristics which aim to limit dangerous fault propagation,  as described in the circuit construction in Appendix \ref{sec:surgery}. We leave developing a circuit construction for depth-optimal path-graph surgery to future work.

We simulate consecutive automorphic translates of one surgery seed from each of the three categories (eighteen for $X$ measurements and nine for $XX$ measurements) with no intervening memory rounds. We assume a two-qubit depolarizing error rate $p=0.001$, measurement errors given by single-qubit depolarizing strength $p$, and no idling errors. We do not separately simulate the within-block $Z$ and $ZZ$ surgeries, since the $ZX$-duality relating them to the simulated $X$ and $XX$ surgeries preserves the circuit-level noise model considered here. For the $Y$ and between-block $ZZ$ measurements, we simulate only one surgery per shot. In these cases dressed and undressed base code checks continue to provide syndrome information for both Pauli sectors, so we expect that jointly decoding adjacent surgeries will allow us to dispense with intermediate rounds, as in the $X$ and $XX$ measurement cases. The results of our simulations are shown in Fig.~\ref{fig:numerics}. 

Due to the high circuit degree and high-weight metachecks involved in path-graph surgery, decoding can be more challenging than in the memory setting. Consequently, we develop a modification of the telescoping decoder which is tailored to this setting. The general principles of this decoder are described in Appendix \ref{sec:numerics}. The main limitation of this decoder is that while it is faster than maximum likelihood (ML) decoding methods used for other studies in fast surgery \cite{BerentEtAl2026LiftedSurgery}, it is not real-time.  We leave further surgery decoder development to future work.

\section{Magic State Preparation and Injection}
\begin{figure*}[tbp]
  \centering
  \input{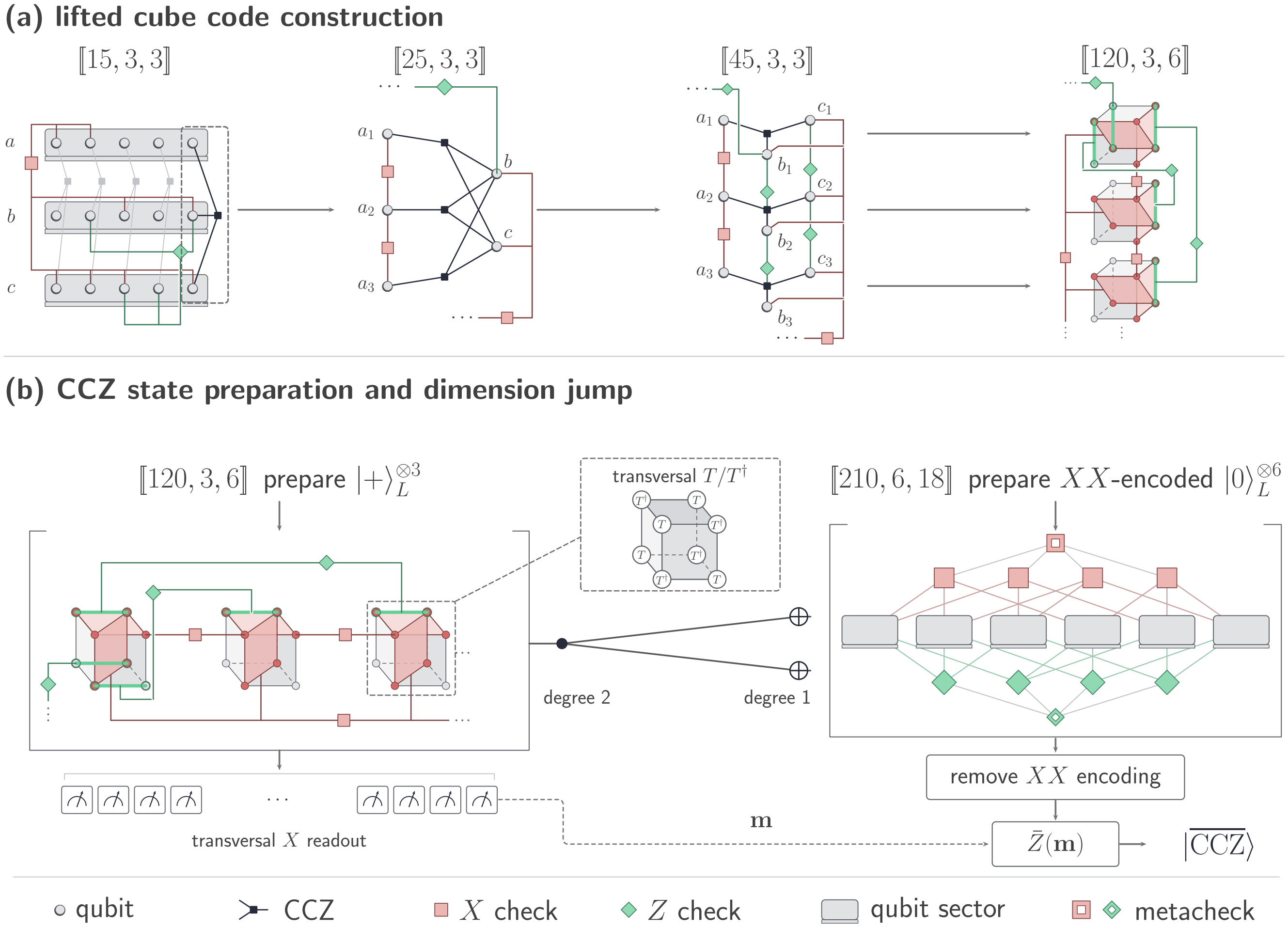}

\caption{\textbf{Lifted cube code construction and CCZ state escape.} \textbf{(a)}~Construction of the $\llbracket 120,3,6 \rrbracket$ code, which has an internal CCZ implemented by applying physical $T/T^\dag$ gates. The base code is a $\llbracket 15,3,3 \rrbracket$ tricycle code over $C_5$, which is equipped with a logical CCZ implemented by five disjoint CCZ gates. This circuit has fault distance one; to improve the fault distance, we expand each qubit in $E=\{A_0,A_1,A_2,A_3,B_2\}$ by a threefold $X$ repetition encoding, increasing the CCZ count to 15, where $A_i,B_i$ denote the $i$th qubits in sectors A and B, respectively. To make this CCZ circuit disjoint, we expand the remaining native coordinates by a threefold $Z$ repetition encoding. Each disjoint CCZ triple is then replaced by an $\llbracket8,3,2\rrbracket$ code which implements CCZ via transversal $T/T^\dag$, forming the $\llbracket 120,3,6 \rrbracket$ code. \textbf{(b)}~To produce a high-fidelity CCZ state, the $\llbracket120,3,6 \rrbracket$ code is first prepared in  $|+\rangle^{\otimes 3}_L$; a logical CCZ gate is then applied via transversal $T/T^\dag$. A dimension-jump CNOT \cite{li2026transversal,menon2026singleshotfactories} controlled by the $\llbracket 120,3,6 \rrbracket$ code and targeted at the $\llbracket 210,6,18 \rrbracket$ UQ code enables state teleportation of the produced CCZ resource to a $\llbracket 210,6,18\rrbracket$ code prepared in $|0\rangle^{\otimes 6}_L$ followed by transversal X-basis readout of the source and logical Z feedforward. An $X$-basis repetition encoding is performed in the $\llbracket 210,6,18 \rrbracket$ code to make the receiver degree one and preserve the fault distance of the circuit. This repetition is removed after the teleportation so that the final CCZ state resides in an unaltered $\llbracket 210,6,18 \rrbracket$ code.}
\label{fig:magic}
\end{figure*}
\begin{table*}[tbp]
\centering
\small
\setlength{\tabcolsep}{5pt}
\renewcommand{\arraystretch}{1.35}
\begin{tabular}{lcrrc|crr}
\toprule
Type & CCZ code $[[n,k,d]]$ & $d_{\rm CCZ}$ & $N_{\mathrm{CCZ}}$ & $w_X/w_Z$ & Lifted cube code $[[n,k,d]]$ & $T+T^\dagger$ & $w_X/w_Z$ \\
\midrule
Internal & $[[30,3,3]]$ & 2 & 10 & 16/6 & $[[80,3,4]]$ & 80 & 32/6 \\
Internal & $[[45,3,3]]$ & 3 & 15 & 22/14 & $[[120,3,6]]$ & 120 & 48/12 \\
Internal & $[[60,3,3]]$ & 3 & 20 & 24/8 & $[[160,3,6]]$ & 160 & 64/8 \\
Internal & $[[81,3,3]]$ & 3 & 27 & 24/6 & $[[216,3,6]]$ & 216 & 76/4 \\
Internal & $[[120,3,5]]$ & 4 & 40 & 40/12 & $[[320,3,8]]$ & 320 & 96/12 \\
External & $[[91,9,3]]$ & 3 & 21 & 16/6 & $[[224,9,6]]$ & 168 & 56/12 \\
External~\cite{li2026transversal,menon2026singleshotfactories} & $[[162,9,3]]$ & 3 & 54 & 12/4 & $[[432,9,6]]$ & 432 & 48/8 \\
\bottomrule
\end{tabular}
\caption{Repetition-modified tricycle codes with logical CCZ implemented by fully transversal physical CCZs and associated $\llbracket 8,3,2 \rrbracket $ concatenated codes with logical CCZ implemented by transversal $T/T^\dag $ gates. For the $\llbracket224,9,6\rrbracket$ code, the 28 outer-code coordinates that do not participate in any physical CCZ gate are paired and encoded in $\llbracket4,2,2\rrbracket$ blocks. Whether the underlying CCZ circuit acts within a given code block or between three code blocks is specified by the type. All codes other than the last produce a single CCZ state, while the last code is known from the literature and produces a hypergraph magic state which can be converted to two disjoint CCZ states. $d_{CCZ}$ denotes the fault distance allowing three-qubit Pauli faults on each CCZ, while $N_{CCZ}$ gives the number of physical CCZs needed to implement the logical CCZ. Check-weights given for the CCZ codes arise from the standard chain complex check presentation, while the check weights for the cell codes arise from optimized  check presentations for both redundancy and weight. The details of the repetition modifications are given in Appendix \ref{app:C}. }
\label{tab:ccz-comparison}
\end{table*}
Recent work has shown that magic can be injected into UQ codes \cite{menon2026singleshotfactories} via transversal teleportation from tricycle codes which support low-degree physical CCZ circuits. A drawback of this approach is that CCZ gates which have been experimentally demonstrated in neutral atoms have had low fidelity \cite{Evered2023HighFidelity}, and theoretical proposals for improved CCZ pulses still have error rates above those of two-qubit gates \cite{Locher2026Multiqubit}. We present a magic state factory which also takes advantage of CCZ circuits in tricycle codes. However, instead of initially preparing the logical CCZ in a tricycle code by physically applying CCZ gates, we first prepare a CCZ resource in a code formed by concatenating an inner $\llbracket 8,3,2 \rrbracket$ code with an outer tricycle code supporting a transversal CCZ circuit, as described in subsection \ref{subsec:factory}. The logical CCZ gate implemented by transversal $T/T^\dag$ in the $\llbracket 8,3,2 \rrbracket$ code combined with the physical CCZ circuit of the tricycle code results in the concatenated code also having logical CCZ implemented by transversal $T/T^\dag$.  This idea has been previously explored in the context of the 3D toric code transversal CCZ \cite{VasmerBrowne2019}; one key advantage in this setting is the higher code distance for a given block size afforded by a more general choice of tricycle code.

Once the CCZ states have been prepared in this concatenated code, we use the same general principles present in Ref.~\cite{menon2026singleshotfactories} to enable CNOT-based teleportation to a UQ code, although the details of this CNOT construction must be modified to account for our smaller choice of tricycle code and the $\llbracket 8,3,2 \rrbracket$ concatenation. This is described in subsection \ref{subsec: dimension-jump}.  Finally, these magic states can be consumed by directly performing path-graph surgery between a resource UQ code containing a CCZ state and a UQ code containing computational data, as described in subsection \ref{subsec:injection}. We note that all tricycle codes discussed are understood to have their qubits placed in degree 1, while quadracycle codes have their qubits in degree 2, as in the previous sections.

\subsection{Lifted cube code factories}
\label{subsec:factory}
The connectivity of the $\llbracket 8,3,2 \rrbracket$ code is easily described by placing physical qubits on the vertices of a cube so that the Z stabilizer generators act on faces; through the described concatenation with a tricycle code, which we recall arises as a lifted product, we obtain what we call a \emph{lifted cube code}. In order for lifted cube codes to be practical, we desire that their preparation circuits require a small CNOT volume so that we may use full postselection to generate high-fidelity resource states without incurring a very large acceptance penalty. To achieve this, we base the finite instances we construct on a new set of tricycle codes where the logical CCZ is implemented by a small number of physical CCZ gates. The primary method used to construct these new CCZ circuits involves directly performing a numerical search over very small tricycle codes in order to generate both internal and external CCZ circuits, following approaches in Refs.~\cite{WebsterEtAl2023DiagonalLogical,Bauer2026DiagonalGates}. Here, internal CCZ circuits act within a single tricycle code block, while external CCZ circuits act across three distinct tricycle code blocks. We also consider the cup product formalism introduced in Ref.~\cite{Breuckmann2026CupsAndGatesII} for generating a logical CCZ gate internally to a given tricycle code, although the resultant circuits we obtain using this method have less favorable properties than the ones derived from numerical search.

For internal CCZ circuits, faults within a single gate can produce correlated errors on several qubits of the same code block, reducing the CCZ fault distance below the ordinary code distance. Consequently, before concatenation with the $\llbracket 8,3,2 \rrbracket$ code,  we replace certain individual qubits in the tricycle code with $X$-basis repetition codes and expand the CCZ circuit accordingly. The repeated coordinates represent their original $Z$ operators by products over the repetition qubits, increasing the number of faulty CCZ locations required to produce an undetected logical error. The location of the repetition is chosen to increase the number of faulty CCZs needed to produce a logical error while minimizing the number of added CCZs.

Before we can replace each physical CCZ gate with an $\llbracket 8,3,2 \rrbracket$ code block, the CCZ circuit must be fully transversal, which is generally not the case for bare tricycle code circuits and necessarily not the case for the X-basis repetition-modified circuits described above.  We use $Z$-basis repetition on qubits involved in multiple CCZs to make the gates disjoint while preserving their logical action \cite{Moore1998ParallelQuantum,menon2026singleshotfactories}. A subset of the codes produced from this procedure is shown in Table~\ref{tab:ccz-comparison}. Notably, all of the new codes we introduce in this table use fewer CCZs and require fewer qubits than the smallest known previous implementation from Refs.~\cite{li2026transversal,menon2026singleshotfactories}, which is included in the table as a reference. Since each CCZ must be replaced by an $\llbracket 8,3,2 \rrbracket $ code block, this results in significantly smaller final factories compared to factories of this sort which could be created using previously known CCZ circuits. The construction of an example lifted cube code factory which uses the described repetition modification is shown in Fig.~\ref{fig:magic}.
\subsection{Dimension jump and receivers}
\label{subsec: dimension-jump}
In order for the CCZ states produced by lifted cube code factories to be usable, they must be transferred to a high-distance code. The dimension jump procedure in Ref.~\cite{menon2026singleshotfactories} is a state teleportation protocol implemented by a transversal CNOT  controlled by a tricycle code and targeted to an instance of a certain subset of compatible quadracycle codes, followed by transversal X-basis readout of the tricycle code and the application of a measurement-dependent logical Pauli correction to the quadracycle code. We generalize this procedure to enable the teleportation of the CCZ states produced by lifted cube code factories to high-distance UQ codes. The dimension jump in Ref.~\cite{menon2026singleshotfactories} requires that the tricycle and quadracycle codes are generated over the same lift, which would be unsuitable for our case where the underlying tricycle code lift group is of very small order, meaning that the corresponding quadracycle code would be very small and thus unable to achieve high distances. Consequently, we develop a modified construction for a transversal tricycle controlled and quadracycle targeted CNOT  when the two codes are generated over distinct cyclic groups, as long as the order of the tricycle code lift group divides the order of the quadracycle code lift group. Additionally, we consider a broader space of possible dimension-jump partners for a given tricycle code by composing the chain map which generates the CNOT described above with non-basis-preserving automorphisms of the quadracycle complex, which provides access to higher-distance receivers for a given tricycle code at the cost of making the dimension-jump CNOT non-transversal. These constructions are described in detail in Appendix \ref{sec:magic}. 

The previous modifications concern only the construction of a logical CNOT between the bare tricycle and quadracycle codes; we then lift this construction through the $\llbracket 8,3,2 \rrbracket$ and repetition concatenation in the tricycle code so that it applies to the final lifted cube code factory. For the factories of interest given in Table~\ref{tab:magic_performance}, we jointly search for high-distance quadracycle receiver codes and dimension jump maps such that after lifting through source concatenation, the source CNOT degree is at most two and the receiver degree is at most six. To mitigate the higher receiver degree, we encode each receiver qubit with multiple incoming CNOTs into an $X$-basis repetition code, using one copy per incoming CNOT, and assign the CNOTs to distinct copies. Since an $X$ operator on any copy implements the same encoded $X$, this preserves the logical action of the CNOT while making the physical implementation degree one at the receiver. After the CNOT circuit has been executed, we measure every added qubit in the Z basis and update the Pauli frame of the original qubit accordingly in order to return to the unconcatenated receiver code.

One may also wish to make the jump fully transversal, in which case one can apply $ZZ$ repetition encoding to multiply coupled source qubits after the $T/T^\dagger$ layer and assign their outgoing CNOTs to different repetition qubits. Using this teleportation procedure, we avoid directly measuring the high-weight $X$ stabilizers of the concatenated source, as they can be inferred from its transversal readout. For a between-code CCZ factory, the jump leaves the CCZ encoded across three separate UQ blocks, while for an internal factory it is encoded within a single UQ block. All the considered factories produce a single CCZ state, so no further conversion of the logical resource state is required before consumption.

\subsection{Preparation circuits and simulation}
\begin{table*}[tbp]
\centering
\small
\setlength{\tabcolsep}{4pt}
\renewcommand{\arraystretch}{1.35}
\resizebox{\textwidth}{!}{%
\begin{tabular}{llrrrrrrclr}
\toprule
Source & Receiver & $d_f$
& \shortstack{Peak\\qubits}
& \shortstack{Entangling depth\\source / receiver}
& $P_S$ & $P_R$ & $P_{\rm out}$
& \shortstack{Failures /\\accepted outputs}
& \shortstack{Mean\\infidelity}
& \shortstack{Spacetime\\volume} \\
\midrule
\multicolumn{11}{l}{\textit{CNOT-native circuit}} \\
\midrule
$\llbracket 80,3,4\rrbracket$
& $\llbracket 90,6,10\rrbracket$
& 4 & 363 & 25 / 12
& 64.20\% & 58.66\% & 44.19\%
& $137/10^9$
& $1.215\times10^{-7}$
& 16,239 \\
$\llbracket 120,3,6\rrbracket$
& $\llbracket 210,6,18\rrbracket$
& 5 & 845 & 24 / 16
& 37.88\% & 23.07\% & 24.36\%
& $3/10^{10}$
& $3.00\times10^{-10}$
& 85,914 \\
$\llbracket 224,9,6\rrbracket$
& $3\times\llbracket 210,6,16\rrbracket$
& 5 & 1,728 & 26 / 13
& 7.85\% & 28.41\% & 3.53\%
& $8/10^{10}$
& $7.50\times10^{-10}$
& 438,588 \\
$\llbracket 160,3,6\rrbracket$
& $\llbracket 240,6,18\rrbracket$
& 6 & 1,007 & 33 / 16
& 15.98\% & 17.46\% & 10.43\%
& $0/10^{10}$ & $0$
& 170,578 \\
\midrule
\multicolumn{11}{l}{\textit{CZ-native circuit}} \\
\midrule
$\llbracket 120,3,6\rrbracket$
& $\llbracket 210,6,18\rrbracket$
& 5 & 828 & 24 / 16
& 32.89\% & 19.49\% & 20.53\%
& $2/10^{10}$
& $2.00\times10^{-10}$
& 103,252\\
\bottomrule
\end{tabular}%
}
\caption{Performance of lifted cube code magic factories under exact non-Clifford simulation using the method of Ref.~\cite{Takada2026ExactSimulation}. $d_f$ gives the exact fault distance of the simulated circuit, which is the number of faults required for an ideal decoder to produce a logical error at the fictitious perfect syndrome boundary in the receiver under the chosen postselection rules. All simulations were performed assuming a two-qubit depolarizing error rate of $p=0.001$, $p_{\mathrm{measure}}=p_{\mathrm{reset}}=p$, and a single-qubit gate error rate of $10^{-4}$. In the CNOT-native model, two-qubit noise follows each CNOT. In the CZ-native model, each CNOT is implemented as $H$--CZ--$H$, with two-qubit noise following CZ and independent single-qubit noise following each Hadamard. Entangling depths count CNOT or CZ layers, respectively. $P_S$ denotes the source preparation acceptance rate conditional on being supplied verified cells, $P_R$ denotes the receiver preparation acceptance rate, and $P_{\text{out}}$ denotes the final factory acceptance rate conditional on a supplied receiver and verified cells. Mean infidelity is the average of $1-F$ over accepted outputs, while failures count outputs with $F<1$. For the CNOT-native simulations, spacetime volume is the estimated sum of live qubit counts over all circuit layers and attempts per accepted CCZ state, where each layer is one time step in which each qubit undergoes at most one elementary gate, reset, or measurement. The CZ-native calculation follows the same rule except for treating $H$--CZ--$H$ as one time step. These calculations assume sufficient parallelism such that a prepared source need not idle until a prepared receiver becomes available.}
\label{tab:magic_performance} 
\end{table*}
A complication in using these codes as magic factories is preserving the single-shot state preparability of the underlying tricycle codes under the repetition and $\llbracket 8,3,2 \rrbracket$ concatenation.   We address this by first preparing each cell in its encoded logical plus state using a small Clifford circuit with postselected verification, following previous constructions for the $\llbracket 8,3,2\rrbracket$ code \cite{HonciucMenendez2024NonClifford,Wang2024OneBitAddition, Itogawa2026ZeroLevelCCZ}.  Starting from these cells, we prepare the full code by measuring the encoded $Z$ checks of the underlying tricycle code together with the equality checks introduced by computational-basis repetition.

One can choose these measurements as arising from the encoded versions of the standard chain complex check presentation together with the added $ZZ$ repetition checks. This retains the standard metacheck relations, with inner check outcomes included where required by the chosen encoded representatives. However, the soundness properties that guarantee single-shot state preparation are not necessarily inherited, and the encoded checks may be larger in weight.  We therefore provide a general procedure for constructing an optimized redundant check presentation for these lifted cube codes, based on numerically searching for low-weight stabilizer products whose measurement outcomes can detect a prescribed number of readout errors, as described in Appendix \ref{sec:magic}. We use a check bank generated by this procedure for all factories other than the $\llbracket 224,9,6 \rrbracket$ code, which uses the standard chain complex check presentation. 

Using these optimized check presentations, we construct flagged single-shot magic state preparation circuits for the factory codes and UQ receivers given in Table~\ref{tab:magic_performance}. With the verified cube cells prepared in $|+++\rangle$ as inputs, this circuit measures the chosen outer code $Z$ stabilizers once to prepare the lifted cube code in ${|+\rangle}^{\otimes k_s}_L$, where $k_s$ is the number of logical qubits of the source. The transversal T/T$^\dag$ circuit is then applied, followed by the dimension jump CNOT to the UQ receiver code which has been prepared in ${|0\rangle}^{\otimes k_r}_L$, where $k_r$ is the number of logical qubits in the receiver, with the receiver XX repetition encoding applied. To complete the teleportation, we transversally read out the lifted cube code in X and apply a Pauli feedforward correction. This is illustrated in Fig. \ref{fig:magic}.

We postselect the source and receiver preparations independently, accepting each only when no metachecks are activated, and also requiring no flags to be triggered for the source preparation. After the dimension-jump CNOTs, we further require for acceptance that the final $X$-basis readout of the source gives a trivial source stabilizer syndrome. For these circuits and postselection rules, we prove the fault distance lower bounds given in Table \ref{tab:magic_performance}, including faults during preparation, noisy $T$-state application, and the dimension jump. These guarantees assume a final round of noiseless stabilizer measurements in the receiver, used for recovery and CCZ fidelity evaluation but not for postselection.

We then simulate these circuits exactly, assuming a two-qubit depolarizing error rate of $p=0.001$, $p_{measure}=p_{reset}=p$, and a single-qubit gate error rate of $10^{-4}$. By exact we mean that the non-Clifford $T/T^\dagger$ layer is not approximated: for each sampled Pauli fault configuration, we compute exactly the probability of each postselection outcome and the resulting state of the three receiver logical qubits that hold the CCZ state using a Clifford-stabilizer method \cite{Takada2026ExactSimulation}. The only statistical error comes from sampling the fault configurations and whether a given error passes postselection. For these simulations, we consider the setting where CNOTs are implemented directly, as well as when they are implemented by CZ conjugated by H.  For decoding, we first use a lookup table to directly search for admissible fault histories containing a small number of faults, and then use a hierarchical BP-based decoder as a fallback. The results of these simulations are given in Table~\ref{tab:magic_performance}.

Ref. \cite{hirasaki2026logicalcczcultivation}  exactly simulates an approach for producing logical CCZ states which is based on degree-two circuits in tricycle codes, although they directly apply these physical CCZ circuits rather than modifying the tricycle code via concatenation, and also escape the produced state to a bicycle code rather than a quadracycle code. Since our CZ-native circuit uses the same noise model as this work, we can directly compare spacetime volume and fidelity results. Our fault-distance-five protocol requires roughly $8.35\times$ less spacetime volume and is able to demonstrate a $95\%$ confidence upper bound on the infidelity which is approximately $43 \times $ lower, although we note that the estimation of the performance of the $d_f=5$ factory in Ref. \cite{hirasaki2026logicalcczcultivation} was limited by the number of samples rather than the number of failures.

A more direct comparison for the results in Table~\ref{tab:magic_performance} would be with the protocol given in Ref. \cite{menon2026singleshotfactories}, where the physical CCZ circuit between copies of a tricycle code is made transversal via a repetition code encoding, but not replaced with an $\llbracket 8,3,2 \rrbracket$ code as in this work. However, Ref. \cite{menon2026singleshotfactories} does not simulate its CCZs exactly, and in particular does not capture the spread of CZ errors induced by propagation of $X$ errors through the CCZ gates. Since low-weight circuit faults can potentially produce many of these $X$ errors, the absence of this propagation from the simulated circuit may obscure a lower circuit distance of the protocol. For this reason, the numerics in Ref. \cite{menon2026singleshotfactories} are not directly comparable to those presented in Table~\ref{tab:magic_performance}, where the non-Clifford gates are simulated exactly. Comparing the $\llbracket 8,3,2\rrbracket$ concatenated factories arising from internal CCZ circuits presented in this work with the direct external CCZ circuits of Ref. \cite{menon2026singleshotfactories} under exact non-Clifford simulation would be promising future work. 

Another point of comparison is against the more standard fold-transversal surface code cultivation of Ref. \cite{SahayEtAl2026FoldTransversal}. As identified in Ref. \cite{mehta2026practical}, an important aspect of accurate simulation of a magic state cultivation protocol which was originally absent from earlier works \cite{gidney2024magicstatecultivation,SahayEtAl2026FoldTransversal} is that postselection decisions are not made with information that would not be available in practice, such as perfect terminal readout. While Ref. \cite{mehta2026practical} presents a method to achieve low magic state infidelities using cultivation without this information, such simulations are not performed in the physically motivated noise model considered in this work where idle noise and noise on single-qubit gates are suppressed, and the protocol is not simulated with exact non-Clifford gates. Fortunately, Ref. \cite{hirasaki2026logicalcczcultivation} does perform a simulation of surface code cultivation under the same CZ-native noise model we consider at $p=0.001$ which uses exact non-Clifford gates and performs postselection only on information available in practice. For the $d_f=5$ protocol, at one postselection setting, they obtain a $T$-state infidelity of approximately $10^{-8}$ and a spacetime volume of $2.04\times10^4$ qubit layers. Using the 4T to CCZ conversion overhead calculation of Ref. \cite{hirasaki2026logicalcczcultivation}, this translates to a spacetime volume of $1.32\times10^5$ qubit layers per CCZ state and an estimated CCZ-state infidelity of $4\times10^{-8}$, neglecting logical errors incurred during conversion. Consequently, the $d_f=5$ protocol of this work provides a $1.28 \times$ reduction in volume at a $200 \times$ decrease in infidelity. 

Finally, we remark that recent works have aimed to extend cultivation techniques to high-rate codes \cite{YuEtAl2026Cultivation,LiuEtAl2026Escape,ButtEtAl2026Embedding}, although the simulations performed in these works vary both amongst themselves and with respect to our work in terms of the noise model used, how the non-Clifford simulation is handled, and what information is provided in making postselection decisions. It would be worthwhile to simulate these approaches under the same assumptions as our work to make a direct comparison.   
\subsection{Injection by path-graph surgery}
\label{subsec:injection}
An advantage of our protocol over conventional surface code cultivation is that the prepared magic state at the end of the protocol resides in a UQ receiver code which supports fast injection by path-graph surgery. This fast injection into the final destination code containing computational data is essential for single-shot universal computation. For the $\llbracket224,9,6\rrbracket$ protocol, which is based on an external CCZ circuit,  we construct path-graph surgery seed gadgets that couple each of the three $\llbracket210,6,16\rrbracket$ receiver blocks to a distinct high-rate $\llbracket306,54,18\rrbracket$ block. To teleport a CCZ onto one chosen logical qubit in each high-rate code block, the gadgets perform the three required logical $ZZ$ measurements in parallel over two merged syndrome extraction rounds. Figure~\ref{fig:numerics} shows the performance of one such seed gadget. Notably, this parallelism does not allow logical CCZs to be injected within a single $\llbracket306,54,18\rrbracket$ block, but this is not an obstruction to universal computation, since the constructed path-graph surgery gadgets enable universal Clifford computation across blocks. This ability to perform parallel injection stemming from the CCZ being distributed across code blocks is why we construct seed gadgets for the receiver of the  $\llbracket 224,9,6 \rrbracket$ factory despite its larger spacetime cost per CCZ compared to other factories in the table.  

Of course, the CCZ being distributed across code blocks is a main reason for the larger spatial overhead of the $\llbracket 224,9,6 \rrbracket$ factory protocol. For a lower spatial overhead option, we also construct seed gadgets for the injection from the $\llbracket210,6,18\rrbracket$ receiver of the $\llbracket 120,3,6 \rrbracket$ factory, which is based on an internal CCZ circuit. Due to the fact that the three distinct path-graph surgeries necessary for injection cannot be performed in parallel on the same code block, this method requires 6 syndrome extraction rounds. This does not obstruct our original claim of at most two rounds being required for every surgery and injection step, since this alternate protocol is not necessary for universal computation. Since the sizes of the surgery gadgets and code blocks are the same between the two receiver instances, the two injection methods give equal spacetime volume, although this volume is partitioned differently between space and time for the two options.

This obstruction to fast injection by path-graph surgery for cases where the CCZ is contained within a single code block motivates exploring different approaches for injection.  In Appendix \ref{sec:magic}, we present an alternate perspective for single-shot injection of a CCZ contained in a single code block based on gauge fixing and a low-degree CNOT construction. This approach has its own complications; in particular, the injection is not addressable or compatible with the standard canonical basis used for the surgery gadgets. We leave further development of this method and its simulation to future work.

\section{Universal Operations}
We now discuss how these tools can be put together to implement universal, single-shot computation. To achieve this, we combine the path-graph surgery gadgets, code automorphisms and ZX-duality, the diagonal fold-transversal Clifford $D$, and the lifted cube code magic state preparation procedure. In particular, we construct a protocol to perform addressable H, S, within-block CNOT, and between-block CNOT using four scratch logical qubits in each block; in conjunction with gate teleportation of CCZ states prepared by the lifted cube codes, this enables universal computation.

We provide the details of this compilation in Appendices \ref{sec:surgery} and \ref{sec:magic}. The space and time costs for producing these gates are given in Table~\ref{tab:compilation}. Compiling these gates can require more than the one or two rounds necessary for a single surgery since multiple distinct surgery measurements are necessary for each gate. Figure~\ref{fig:numerics} and Table~\ref{tab:magic_performance} give simulation results for most of the key operations used in this compilation,  including all three seed types of Pauli X surgery, the fold-transversal Clifford $D$ via the Y measurement, magic state preparation, and the between-code ZZ measurement necessary for injection. The only remaining classes of surgery gadgets we have yet to simulate are the XX measurement between two $\llbracket 306,54,18 \rrbracket$ code blocks and the Z and ZZ measurements within a $\llbracket 306,54,18 \rrbracket$ code block.  We expect their performance to be comparable to that of the simulated surgeries because between-block $XX$ uses the same ancilla gadget as within-block $XX$, with its two attachments on separate code blocks, and the within-block $Z$ and $ZZ$ gadgets follow from the simulated $X$ and $XX$ gadgets by $ZX$ duality.
\begin{table}[htbp]
\centering
\small
\setlength{\tabcolsep}{3.5pt}
\renewcommand{\arraystretch}{1.4}
\begin{tabular}{@{}lccl@{}}
\toprule
Operation & \shortstack{SE\\rounds} & \shortstack{Additional\\qubits} & Tools \\
\midrule
Addressed $H$
& $5$ & $363$
& $ZZ,\,XX,\,X,\ D$ \\
\midrule
Addressed $S$
& $3$ & $363$
& $ZZ,\,X,\ D$ \\
\midrule
\shortstack[l]{Within-block\\Addressed CNOT}
& $5$ & $363$
& $ZZ,\,XX,\,X \text{ or } Z$ \\
\midrule
\shortstack[l]{Between-block\\Addressed CNOT}
& $5$ & $363$
& $ZZ,\,XX,\,X\text{ or } Z$ \\
\midrule
\shortstack[l]{Addressed CCZ\\injection: $\llbracket224,9,6\rrbracket$}
& $2$ & $2{,}346$
& $ZZ$ \\
\midrule
\shortstack[l]{Addressed CCZ\\injection: $\llbracket120,3,6\rrbracket$}
& $6$ & $782$
& $ZZ$ \\
\bottomrule
\end{tabular}
\caption{Space and time costs of universal operations in the $\llbracket 306,54,18 \rrbracket$ code. Clifford operations assume four logical qubits per block are designated as scratch. Additional qubits for Clifford operations denote the maximum cost across all choices of logical qubits. The two injection options denote teleporting CCZ states from the receivers associated with the $\llbracket 224,9,6 \rrbracket$ and $\llbracket 120,3,6 \rrbracket$ factory protocols previously presented.  The costs associated with the addressed CCZ injections include all qubits in the receivers of the indicated factory and corresponding surgery gadgets, but not the space or time costs associated with CCZ preparation or completing the Clifford corrections associated with gate teleportation. ZZ, XX, and X denote the relevant path-graph surgery gadgets, while $D$ refers to the fold-transversal Clifford. All operations use the cyclic translation and Frobenius automorphism to obtain arbitrary addressability.}
\label{tab:compilation}
\end{table}

We note that in practice, one would likely tailor the surgery compilation to the algorithm being executed instead of first compiling the surgeries into the logical gates given in Table~\ref{tab:compilation}. Additionally, we note the approach of lifted surgery \cite{BerentEtAl2026LiftedSurgery} would likely work well for this code to enable fast, parallel surgery for measuring certain groups of logicals. Such parallel surgery would likely be useful for compilation in addition to the arbitrary addressability provided by path-graph surgery. As such, constructing such lifted surgery gadgets and determining how they might be used in addition to path-graph surgery in compiling practical algorithms on UQ codes would be an interesting line of inquiry.

An extractor architecture \cite{he2025extractors} compiles a circuit into Pauli product measurements, each implemented by an ancilla system that can address arbitrary Pauli products on a block; no explicit Clifford gates are applied. For Clifford-heavy circuits, this may need fewer total rounds than the 3-5 rounds per Clifford gate of Table V, though extractors may require more qubits than our gadgets \cite{ZhengEtAl2026CanonicalLP,BhardwajEtAl2026Mitten,lu2026modular}. Whether the confinement and soundness of UQ codes allow few-round extractors, and what space-time tradeoff this implies relative to path-graph surgery, is open.

\section{Outlook}
In this work, we introduced a novel set of  high-rate univariate quadracycle codes and verified that they possess strong single-shot properties. Leveraging these properties, we developed a scheme for performing single-shot universal quantum computation. This scheme is implemented by two novel techniques: \emph{path-graph surgery}, which enables low-overhead, addressable fast surgery, and \emph{lifted cube code} magic factories which produce and escape high-fidelity logical CCZ states prepared using physical T gates.  We proved fault tolerance guarantees in a simplified noise model and numerically verified the performance of key operations of our protocol with circuit-level simulation at two-qubit error rate $p=0.1\%$. The results of these simulations indicate that this scheme is capable of performing on the order of a billion logical operations under the simulated noise model.

The new techniques and codes introduced here open up several avenues for future work. For instance, it would be worthwhile to investigate whether the lifted cube code magic factories can reduce their spacetime overhead while maintaining fault distance under a less conservative preparation schedule. In our approach, most preparation checks are flagged, and all preparation metachecks trigger postselection; removing these conditions would decrease the qubit overhead and increase the acceptance rate. Such an analysis could also involve investigating alternative injection procedures from the receiver UQ codes, perhaps even into other high-rate code families such as Mitten or Pair-Partition codes \cite{BhardwajEtAl2026Mitten,OkadaKasai2026PairPartition}. A related question is whether depth-optimal path-graph surgery circuits can be constructed while maintaining strong fault-tolerance properties. Finally, given the strong confinement of the presented UQ codes, it would be interesting to study their potential as self-correcting memories under local decoding strategies similar to those in Ref.~\cite{guo2026toward}.

Beyond these potential improvements to the individual components of our scheme, several steps remain to fully establish the practicality of the architecture as a whole. These include real-time decoding, hardware-level analysis, compilation of full algorithms, and simulation of some operations not yet covered. In particular, it would be interesting to compare the resulting resource estimates of such a full algorithmic compilation on UQ codes with those of other proposed architectures \cite{CainEtAl2026Shor,webster2026pinnacle,YoderEtAl2025TourDeGross,Gidney2025Factoring,BeverlandEtAl2022Assessing}. Such an endeavor would be best undertaken in conjunction with the aforementioned approach of seeking out fast and parallel or extractor-based surgery to augment the path-graph method.  In terms of hardware implementation, neutral atoms and trapped ions are natural candidates for this architecture due to the high-degree qubit connectivity required. On either platform, however, further work is needed to determine how to realize this connectivity as simply as possible and to assess the performance of our scheme under realistic noise models. For neutral atoms, this would include constructing explicit atom movement schedules and decoding the resulting circuits under a noise model which includes atom loss. We hope that these results motivate a concerted effort to realize single-shot universal computation with high-rate codes in practice.

\section{Acknowledgments}
The authors thank Qian Xu, Ting-Chun Lin, and Aleksander Kubica for helpful discussion over the course of the project. IG acknowledges support from a Caltech SURF fellowship generously awarded by the Caltech SFP office and thanks Oratomic Inc. for providing compute resources used to perform the simulations presented. IG and JP acknowledge support from the U.S. Department of Energy, Office of Science, National Quantum Information Science Research Centers, Quantum Systems Accelerator, and the National Science Foundation (PHY-2317110). The Institute for Quantum Information and Matter is an NSF Physics Frontiers Center.

\emph{Competing interests:} MC, H-YH and JP are shareholders and employees of Oratomic, Inc., which is developing fault-tolerant quantum computers.

\emph{AI usage disclosure:} GPT 5.5, 5.6 Sol, and 6 Astra were used in the course of this work to assist with numerical simulations, decoder development, proof verification, figure construction, and manuscript editing. The authors take responsibility for all results presented.

\appendix
\renewcommand\thesection{\Alph{section}}
\section{Preliminaries}
\label{app:preliminaries}
In this section we will review the necessary background for the technical contributions of this work.
\subsection{Lifted product codes}
\begin{definition}
Given a group $G$, the group algebra $\mathbb{F}_2[G]$ is a ring with elements defined by
\begin{equation}
    \alpha=\sum_{g\in G}\alpha_g g,
\end{equation}
and addition and multiplication defined by
\begin{align}
    \alpha+\beta  &=
    \sum_{g\in G}(\alpha_g+\beta_g)g,  \\
    \alpha\beta  &=  \sum_{h,g\in G}(\alpha_g\beta_h)gh.
\end{align}    
\end{definition}
\begin{definition}[Homological Product]
Given two chain complexes $C_\bullet,D_\bullet$ over a ring $R$ of characteristic two, their homological product is the chain complex $C_\bullet\otimes_R D_\bullet$ with spaces
\begin{equation}
(C_\bullet\otimes_R D_\bullet)_j=\bigoplus_i C_i \otimes_R D_{j-i} ,
\end{equation}
and maps
\begin{equation}
\partial_j^{C\otimes_R D} = \bigoplus_{p+q=j} \left( \partial_p^C\otimes_R I_{D_q} + I_{C_p}\otimes_R\partial_q^D
\right).
\end{equation}
\end{definition}
\begin{definition}[Lifted Product Code]
Let $R=\mathbb{F}_2[G]$ for $G$ a finite abelian group. Let
\begin{equation}
  C_\bullet^i:  R^{n_i} \xrightarrow{\partial_1^i} R^{m_i}
\end{equation}
be a collection of two-term chain complexes over $R$, indexed by $i \in \{1,\dots,n\}$. Then let
\begin{equation}
    D_\bullet=C_\bullet^1 \otimes_R \dots\otimes_R C_\bullet^n.
\end{equation}
Any three-term subcomplex
\begin{equation}
    (D_\bullet)_i:D_{i+1} \xrightarrow{\partial_{i+1}} D_i \xrightarrow{\partial_i}D_{i-1}
\end{equation}
can be interpreted as a chain complex over $\mathbb{F}_2$, since $R$-modules are also $\mathbb{F}_2$ vector spaces and $R$-linear maps are also $\mathbb{F}_2$-linear. The corresponding lifted product code is the CSS code corresponding to this 3-term chain complex. The parameter $n$ is understood as the dimension of the lifted product code.
\end{definition}
An abelian multicycle code (AMC) \cite{LinEtAl2025AMC} is a special case of a lifted product code where each  $ C_\bullet^i$ can be written as $R\xrightarrow{\partial_i}R$, where $\partial_i$ is defined by multiplication by a single ring element $g_i$. We refer to three-dimensional AMC codes as tricycle codes. 
\begin{proposition}
\label{prop:AMC_logica}
Let $G=C_\ell$ for some $\ell$, and identify $R=\mathbb{F}_2[G]$ with $\mathbb{F}_2[x]/(x^\ell-1)$. Consider the AMC complex $D_\bullet$ defined by the elements $g_1\dots,g_m \in R$. Assume each $g_i$ has Hamming weight $w$.  Define
\begin{equation}
    \kappa=\deg\left(\gcd(g_1,\dots,g_m,x^\ell-1)\right)
\end{equation}
Then the AMC code associated with
\begin{equation}
    D_{i+1}\xrightarrow{\partial_{i+1}}D_i
    \xrightarrow{\partial_i}D_{i-1},
\end{equation}
has parameters
\begin{equation}
    n=\binom{m}{i}\ell,  \qquad k=\binom{m}{i}\kappa .
\end{equation}
Setting $H_X=\partial_{i+1}^{T}$ and $H_Z=\partial_i$, the X and Z check weights are given by
\begin{equation}
    w_X=(i+1)w, \qquad  w_Z=(m+1-i)w.
\end{equation}
\end{proposition}
\begin{proof}
The space $D_i$ contains one copy of $R$ for every choice of $i$ of the $m$ factors. Hence
\begin{equation}
    D_i\cong R^{\binom{m}{i}}.
\end{equation}
Since $\dim_{\mathbb{F}_2}R=|G|=\ell$, the number of physical qubits is
\begin{equation}
    \dim_{\mathbb{F}_2}D_i=\binom{m}{i}\ell.
\end{equation}
The claim concerning the number of logical qubits is shown in Statement 2 of Ref.~\cite{LinEtAl2025AMC}. Multiplication by a weight-$w$ element of $R$ is represented over $\mathbb{F}_2$ by a matrix whose rows and columns have weight $w$. Since $H_X=\partial_{i+1}^{T}$ and $H_Z=\partial_i$, the rows of $H_X$ are the columns of $\partial_{i+1}$, while the rows of $H_Z$ are the rows of $\partial_i$. Therefore,
\begin{equation}
    w_X=(i+1)w,
    \qquad
    w_Z=(m+1-i)w.
\end{equation}
\end{proof}

\subsection{Code automorphisms}
There are two notions of isomorphism from a code to itself which we will use in constructing a scheme for performing universal operations on our codes of interest. These notions are presented in the following definitions.

\begin{definition}[Code Automorphism]
We will consider the case of logical $X$ measurement; $Z$ measurements are analogous. Consider a CSS code associated with the chain complex equipped with the standard check and qubit basis
\begin{equation}
C_3\xrightarrow{H_X^T}C_2\xrightarrow{H_Z}C_1.
\end{equation}
A physical code automorphism is a basis-preserving chain isomorphism from the complex to itself. Explicitly, it is a triple of permutation maps
\begin{equation}
\Phi_1:C_1\longrightarrow C_1,
\qquad
\Phi_2:C_2\longrightarrow C_2,
\qquad
\Phi_3:C_3\longrightarrow C_3
\end{equation}
satisfying
\begin{equation}
\Phi_2H_X^T=H_X^T\Phi_3,
\qquad
\Phi_1H_Z=H_Z\Phi_2.
\end{equation}
\end{definition}

\begin{definition}[$ZX$-duality \cite{Breuckmann2024foldtransversal}]
Consider a CSS code associated with the chain complex equipped with the standard check and qubit basis
\begin{equation}
C_3\xrightarrow{H_X^T}C_2\xrightarrow{H_Z}C_1.
\end{equation}
Its transposed complex is
\begin{equation}
C_1\xrightarrow{H_Z^T}C_2\xrightarrow{H_X}C_3.
\end{equation}
A $ZX$-duality is a basis-preserving chain isomorphism from the first complex to its transposed complex. Explicitly, it is a triple of permutation maps
\begin{equation}
\vartheta_3:C_3\longrightarrow C_1,
\qquad
\vartheta_2:C_2\longrightarrow C_2,
\qquad
\vartheta_1:C_1\longrightarrow C_3
\end{equation}
satisfying
\begin{equation}
\vartheta_2H_X^T=H_Z^T\vartheta_3,
\qquad
\vartheta_1H_Z=H_X\vartheta_2.
\end{equation}
\end{definition}

\subsection{Single-shot properties}
A key justification for recent interest in higher dimensional AMC codes is that they inherit \emph{metachecks} from the longer chain complexes in which they occur, providing inherent protection against measurement errors. Concretely, assuming the AMC complex is at least 4D with the qubits being placed on an interior term, we can extract a 5-term complex containing the 3 terms defining the CSS code:
\[
D_{i+2}\xrightarrow{\partial_{i+2}}D_{i+1}
\xrightarrow{\partial_{i+1}}D_i
\xrightarrow{\partial_i}D_{i-1}
\xrightarrow{\partial_{i-1}}D_{i-2}.
\]
With
\begin{equation}
H_X=\partial_{i+1}^{T},
\qquad
H_Z=\partial_i,
\end{equation}
the chain complex relations give
\begin{equation}
\underbrace{\partial_{i+2}^{T}}_{M_X}H_X=0,
\qquad
\underbrace{\partial_{i-1}}_{M_Z}H_Z=0.
\end{equation}
Thus $M_X$ and $M_Z$ impose parity constraints on valid measured syndromes, allowing measurement errors that violate these constraints to be detected. Quantifying the degree of protection afforded by metachecks leads to the following definition.
\begin{definition}[Single-shot distance~\cite{Campbell2019Theory}]
Consider a CSS code with check matrices $H_X,H_Z$ and metacheck matrices $M_X,M_Z$. The single-shot distances $d_{SS}^X$ and $d_{SS}^Z$ are defined by
\begin{align}
    d_{SS}^X&=\min \{|s|: s \in \mathbb{F}_2^{r_x},\ M_Xs=0 \text{ and } s \notin \text{im} H_X\},\\
    d_{SS}^Z&=\min \{|s|: s \in \mathbb{F}_2^{r_z},\ M_Zs=0 \text{ and } s \notin \text{im} H_Z\}.
\end{align}
\end{definition}
The metacheck matrices inherited from a longer chain complex are not unique; in particular, one can always extend them to obtain $d_{SS}=\infty$, which is the content of the following lemma.
\begin{lemma}[\cite{Campbell2019Theory}]
\label{lem:metacheck_extension}
Let $H\in\mathbb{F}_2^{r\times n}$ be a parity check matrix, and let $M\in\mathbb{F}_2^{m\times r}$ be a metacheck matrix satisfying $MH=0$. Then $M$ can be extended by additional rows to a metacheck matrix $\widetilde{M}$ such that
\begin{equation}
    \ker \widetilde{M}=\operatorname{im} H.
\end{equation}
Consequently, the single-shot distance associated with $\widetilde{M}$ is infinite.
\end{lemma}
The drawback of this procedure is that the resultant metachecks may be high weight, which is impractical for decoding. Unlike single-shot distance, the following properties are fixed by the choice of stabilizer checks.
\begin{proof}
Since $MH=0$, every row of $M$ lies in $\ker H^{\mathsf T}$, so $\operatorname{row} M\subseteq\ker H^{\mathsf T}$. Extend the row space of $M$ to all of $\ker H^{\mathsf T}$, and let $\widetilde{M}$ be the matrix obtained by appending the corresponding rows. Then $\operatorname{row}\widetilde{M}=\ker H^{\mathsf T}$, and hence
\begin{equation}
    \ker\widetilde{M}=\left(\operatorname{row}\widetilde{M}\right)^\perp
    =\left(\ker H^{\mathsf T}\right)^\perp
    =\operatorname{im}H.
\end{equation}
Therefore $\ker\widetilde{M}\setminus\operatorname{im}H$ is empty, so, with the convention that the minimum over the empty set is infinite, the corresponding single-shot distance satisfies $d_{\mathrm{SS}}=\infty$.
\end{proof}
We now rigorously define what it means for a check set to have single-shot error correction or single-shot state preparation.
\begin{definition}[Reduced error]
  For $E \in \mathcal{P}_n$, define
  \begin{equation}
      |E|^{\text{red}}=\min\{|E'|: \sigma(E')=\sigma(E), E' \in \mathcal{P}_n\}
  \end{equation}
\end{definition}
\begin{definition}[Single-shot error correction \cite{Campbell2019Theory}]
Let $p,q$ be integers and $f$ a map $\mathbb{Z}\rightarrow \mathbb{R}$ with $f(0)=0$. A check set is $(p,q,f)$-single-shot if there exists a decoder such that for all $u$ and $E$ such that
\begin{enumerate}
    \item $|u| < p$
    \item $f(2|u|)+\text{wt}(E) < q$
\end{enumerate}
the decoder takes in syndrome $s=\sigma(E)+u$ and outputs a recovery operation $E_{\text{rec}}$ such that $\min_{S\in\mathcal S}\operatorname{wt}(E_{\text{rec}}ES)\leq f(2|u|)$, where $\mathcal S$ is the code's stabilizer group.
\end{definition}
\begin{definition}[Single-shot state preparation \cite{xu2025fast}] 
Consider a state preparation protocol that prepares a $|0\rangle_L$ ($|+\rangle_L$) state by measuring one round of $X$ ($Z$) checks associated with $H_X$ ($H_Z$) and applying a corresponding correction. We say that such a protocol is $(q, f)$-single-shot if, for any syndrome error $s_e$ with $|s_e| < q$ that occurs during the check measurement, the corrected output differs from $\ket{0}_L$ ($\ket{+}_L$) by an error $E$ that satisfies
\begin{equation}
    |E|^{\text{red}} \leq f(2|s_e|).
\end{equation}
\end{definition}
The distinction between these two settings is that in the error correction case, one assumes that the incoming state is close to the codespace, while in the state preparation case after measuring the stabilizers the state could differ from the codespace by a high-weight vector. Notably, the presence of metachecks generated by a longer chain complex is neither sufficient nor necessary to satisfy either property.  The following properties can be used to make sufficiency statements for single-shot error correction and state preparation respectively.
\begin{definition}[Soundness \cite{Campbell2019Theory}]
Let $t$ be an integer and $f$ a nondecreasing map $\mathbb{Z} \rightarrow \mathbb{R}$ with $f(0)=0$. Given some set of Pauli checks $\mathcal{M}$ on a quantum code, we say $\mathcal{M}$  is $(t,f)-$sound if for all Pauli errors $E \in \mathcal{P}_n$ such that $|\sigma(E)| < t$,
\begin{equation}
    |E|^{\text{red}} \leq f(|\sigma(E)|)
\end{equation}
\end{definition}
\begin{definition}[Confinement \cite{QuintavalleEtAl2021SingleShot}]
Let $t$ be an integer and $f$ a map $\mathbb{Z} \rightarrow \mathbb{R}$ with $f(0)=0$.   Given some set of Pauli checks $\mathcal{M}$ on a quantum code, we say $\mathcal{M}$  has $(t,f)-$confinement if for all Pauli errors $E$ with $|E|^\text{red} \leq t$,
\begin{equation}
     |E|^\text{red} \leq f\left(|\sigma(E)|\right)
\end{equation}
\end{definition}
In the asymptotic regime, growing $(t,f)$ confinement, with $t \in \Omega(n^b)$ for some $b>0$ and $f$ monotonically increasing and independent of $n$, is shown to be sufficient for single-shot error correction in Ref.~\cite{QuintavalleEtAl2021SingleShot}. For state preparation, the following lemma from Ref.~\cite{xu2025fast} gives a sufficient condition.
\begin{lemma}[Soundness implies single-shot state preparation \cite{xu2025fast}]
For a CSS code with a $(t,f)$-sound $X$ ($Z$) check matrix $H_X$ ($H_Z$) of single-shot distance $d_{SS}$, there exists a $(q, f)$-single-shot protocol for preparing $\ket{0}_L$ ($\ket{+}_L$), where $q = \frac{1}{2} \min\{t, d_{SS}\}$.
\label{lemma:soundness_imply_singleshot}
\end{lemma}
Recent work \cite{LinEtAl2025AMC,MianGwilliamKrastanov2026} has numerically evaluated the confinement profiles of various finite-size AMC codes for $t= \lfloor \frac{d-1}{2} \rfloor$, yielding strong results in comparison to known single-shot codes such as the 4D toric code. Single-shot state preparation of tricycle codes has also been shown to perform well under simulation in a circuit-level noise model in Ref.~\cite{li2026transversal}, although no provable guarantees were shown.
\subsection{Homological measurement}
\label{subsec{hom measurement}}
Given that high-rate codes cannot fault-tolerantly realize the full Clifford group with transversal gates and code automorphisms alone \cite{chakraborty2026nogo}, alternate methods are needed to perform universal Clifford computation. One such approach is known as code surgery, where an ancilla system is merged with the base code to turn logical operators into stabilizers of the merged code, allowing them to be fault-tolerantly measured.
\begin{definition}(Mapping cone)
 Let $A_\bullet$ and $C_\bullet$ be chain complexes, and let $\Gamma: A_\bullet \rightarrow C_\bullet$ be a degree-1 chain map which induces maps on the spaces $\Gamma_{i}: A_i \rightarrow C_{i-1}$. Define cone($\Gamma$) to be the chain complex described by
 \begin{align}
    \text{cone}(\Gamma)_i&= A_i \oplus C_i\\
    \partial_i^{\text{cone}(\Gamma)}&=\begin{pmatrix}
        \partial_i^A & 0 \\ \Gamma_i & \partial^C_i
    \end{pmatrix}
 \end{align}
\end{definition}
\begin{lemma}[Snake, Lemma 1.5.3 of Ref.~\cite{weibel1994introduction}]
Let $\Gamma:A_\bullet\rightarrow C_\bullet$ be a degree-1 chain map and $\text{cone}(\Gamma)$ be the cone. Then the following sequence is exact:
\begin{equation}
\begin{tikzcd}[column sep=small,row sep=large]
& H_{i+1}(A_\bullet)\arrow[dd,"{\overline{\Gamma}}"'] && H_i(A_\bullet)\arrow[dd,"{\overline{\Gamma}}"] & \\
\cdots\arrow[ur] && H_i(\text{cone}(\Gamma))\arrow[ur,"{[\pi]}"'] && \cdots\\
& H_i(C_\bullet)\arrow[ur,"{[\iota]}"'] && H_{i-1}(C_\bullet)\arrow[ur] &
\end{tikzcd}
\end{equation}
where $\iota:C_\bullet\rightarrow\text{cone}(\Gamma)$ is the inclusion chain map and $\pi:\text{cone}(\Gamma)\rightarrow A_\bullet$ is the projection chain map. $\overline{\Gamma}$ denotes the map induced by $\Gamma$ on homology. Similarly, $[\iota]$ and $[\pi]$ denote the maps induced by $\iota$ and $\pi$, respectively.
\end{lemma}
Applying this lemma, if we assume that $H_i(A_\bullet)=0$, exactness at $H_i(\text{cone}(\Gamma))$ implies that $[\iota]$ is surjective, and thus exactness at $H_i(C_\bullet)$ implies that $H_i(C_\bullet)/\text{im}(\overline{\Gamma})\cong H_i(\text{cone}(\Gamma))$. Assuming that $A_\bullet$ and $C_\bullet$ are both 3-term complexes over $\mathbb{F}_2$, and $\Gamma$ is a chain map, the complex cone($\Gamma$), which can be written as
\begin{equation}
\begin{tikzcd}[
    column sep=large,
    row sep=1em
]
A_3
    \arrow[r, "\partial_3^A"]
    \arrow[ddr, "\Gamma_3"']
&
A_2
    \arrow[r, "\partial_2^A"]
    \arrow[ddr, "\Gamma_2"']
&
A_1
\\
\oplus & \oplus & \oplus
\\
C_3
    \arrow[r, "H_X^{\mathsf T}"']
&
C_2
    \arrow[r, "H_Z"']
&
C_1
\end{tikzcd}
\end{equation}
is also a CSS code. In particular, one can choose $\Gamma$ such that a target logical class $[L]_C$ satisfies $[L]_C \in \text{im}\,\overline{\Gamma}_3$, implying that $[(0,L)]_{\text{cone}(\Gamma)}=0$. In this case, assuming $H_2(A_\bullet)=0$, measuring the stabilizers of $\text{cone}(\Gamma)$ measures the logical operator $[L]_C$. There are two barriers to the fault tolerance of  this procedure: incorrect stabilizer measurements may result in an incorrect logical measurement, and the same Pauli type distance of the cone code might be lower than that of the base code due to the added stabilizers from $\Gamma_3$. The standard approach to resolving these issues is for the measurement of the cone code stabilizers to be repeated for O($d$) rounds, and to require that $\partial_3^A$, interpreted as an edge-vertex incidence matrix, is sufficiently expanding.

We add a fourth term $A_4$ to our complex which encodes relations among the ancilla check outcomes, as in Ref. \cite{baspin2025fast}, so that the cone code may be written as
\begin{equation}
\begin{tikzcd}[
    column sep=large,
    row sep=1em
]
A_4
    \arrow[r, "\partial_4^A"]
    \arrow[ddr, "\Gamma_4"']
&
A_3
    \arrow[r, "\partial_3^A"]
    \arrow[ddr, "\Gamma_3"']
&
A_2
    \arrow[r, "\partial_2^A"]
    \arrow[ddr, "\Gamma_2"']
&
A_1
\\
& \oplus & \oplus & \oplus
\\
&
C_3
    \arrow[r, "H_X^{\mathsf T}"']
&
C_2
    \arrow[r, "H_Z"']
&
C_1
\end{tikzcd}.
\end{equation}

  Let us consider in more detail the source of logical measurement errors during the surgery. Assuming that $[h]\in H_3(A_\bullet)$ satisfies $\overline{\Gamma}_3([h])=[L]$ and the observed syndrome is $v_{\mathrm{obs}}\in A_3\oplus C_3$, the recorded measurement outcome is $m_{\mathrm{out}}=(h,0)\cdot v_{\mathrm{obs}}$. If  $v_\text{obs}=v_{ideal}+e$ for some measurement error $e \in A_3 \oplus C_3$ that occurred during syndrome extraction, the measured outcome will be $m_{\text{out}}=(h,0)\cdot (v_{ideal}+e)=m_{\text{ideal}}+(h,0)\cdot e$. Letting $M_X^{\mathrm{cone}}$ denote the matrix of parity relations among the merged $X$-check outcomes, a logical measurement error occurs if $(h,0)\cdot e=1$, and it is undetected by these relations if $M_X^{\mathrm{cone}}e=0$. Consequently, we want to avoid the existence of low-weight measurement errors satisfying $(h,0)\cdot e=1$. For $e=(a,0)$ with $a\in A_3$, the degree to which this is satisfied is expressed by the following property.
\begin{definition}[Cosystolic distance]\label{def:ancilla-cosystolic-distance}
The cosystolic distance associated to $A_\bullet$ is given as
\begin{equation}
d_A=\min\{ |a| : a \in \ker((\partial_4^A)^T)\setminus \text{im}((\partial_3^A)^T)\}.
\end{equation}
Note that this is the $Z$ distance we would obtain if we treated $A_\bullet$ as a CSS code with qubits in $A_3$. \end{definition} 
To see that the cosystolic distance is the correct parameter to characterize the number of faults needed on the ancilla complex to corrupt the measurement outcome, first note that if $a \in \text{im}((\partial_3^A)^T)$, then
\begin{equation}
  (h,0)\cdot e=(h,0)\cdot  ((\partial_3^A)^Tb,0)=\partial_3^A h\cdot b=0,
\end{equation}
so the logical effect is trivial. If $a \in \ker((\partial_4^A)^T)\setminus \text{im}((\partial_3^A)^T)$, then no relation detects it as a measurement error and it has nontrivial action on $H_3(A_\bullet)$, which would imply that it corrupts the measured outcome if $\dim(H_3(A_\bullet))=1$. Notably, unlike code metacheck distance, $d_A$ cannot be arbitrarily increased because that would require setting $\ker((\partial_4^A)^T)=\operatorname{im}((\partial_3^A)^T)$, meaning $\dim(H_3(A_\bullet))=0$ and thus no nontrivial logical operator of the base code could be measured. 

 Recent work \cite{baspin2025fast,cowtan2025fast,chang2026constant} has shown the fault tolerance of various schemes for performing constant-time surgery based on ancilla complexes with high cosystolic distance. In order to prove these fault tolerance statements, these works either assume perfect syndrome boundaries before and after the merge round \cite{baspin2025fast} or consider amortized fast surgery where O(d) surgeries are performed in O(d) rounds \cite{cowtan2025fast,chang2026constant}. Concretely, for non-amortized fast surgery, the statement proven in Ref.~\cite{baspin2025fast} can be stated in our notation as the following.
\begin{theorem}[Fast Surgery \cite{baspin2025fast}]
\label{thm:baspinfastsurgery}
Let $A_\bullet$ and $C_\bullet$ be chain complexes, and let $\Gamma:A_\bullet\rightarrow C_\bullet$ be a degree-$1$ chain map. Assume that:
\begin{enumerate}
    \item $\partial_3^A$, $H_X^{\mathsf T}$, $H_Z$, $\Gamma_3$, and their transposes are $\omega$-bounded for some $\omega$.
    \item The merged code $\operatorname{cone}(\Gamma)$ is static distance preserving, so that
    \begin{equation}
        d_X(\operatorname{cone}(\Gamma))\geq d_X(C_\bullet),\qquad d_Z(\operatorname{cone}(\Gamma))\geq d_Z(C_\bullet).
    \end{equation}
\end{enumerate}
Then, assuming perfect native syndrome extraction measurements around a single merged round, the surgery procedure measures the logical subspace
\begin{equation}
\overline{\Gamma}_3\left(H_3(A_\bullet)\right)\subseteq H_2(C_\bullet),
\end{equation}
and has fault distance at least
\begin{equation}
d_{\mathrm{fault}}\geq\min\left\{d(C_\bullet),\frac{d_A}{\omega}\right\}.
\end{equation}
\end{theorem}
\subsection{Magic in tricycle codes}
An insightful perspective used to understand low-degree magic gates in product codes introduced by Ref.~\cite{breuckmann2026cups} is that of cohomological invariants.
\begin{definition}[Cohomological invariant]
Let $C^\bullet$ be a cochain complex. Letting $p_1,\dots,p_\Lambda$ be integers, a degree-$\Lambda$, $\mathbb{F}_2$ cohomological invariant is an $\mathbb{F}_2$ multilinear map
\begin{equation}
    \Psi_\Lambda: C^{p_1} \times \dots \times C^{p_\Lambda} \rightarrow \mathbb{F}_2,
\end{equation}
which induces a well-defined map on cohomology
\begin{equation}
    \overline{\Psi_\Lambda}: H^{p_1}(C^\bullet)\times \dots \times H^{p_\Lambda}(C^\bullet) \rightarrow \mathbb{F}_2.
\end{equation}
\end{definition}
To see why this notion is useful, consider the following lemma.
\begin{lemma}
Let $C^\bullet: C^0\xrightarrow{H_X^T}C^1 \xrightarrow{H_Z}C^2$ be a cochain complex corresponding to a CSS code $\mathcal{C}$, equipped with a chosen basis $X^1$ for $C^1$. Let $\Psi_\Lambda: \underbrace{C^1 \times\dots \times C^1}_{\Lambda \text{ times}} \rightarrow \mathbb{F}_2$ be a cohomological invariant. Then, the physical gate set between $\Lambda$ copies of $\mathcal{C}$ given by
\begin{equation}
  U= \prod_{u_1,\dots,u_\Lambda \in X^1}C^{\Lambda-1}Z_{u_1,\dots,u_\Lambda}^{\Psi_{\Lambda}(u_1,\dots,u_\Lambda)}
\end{equation}
defines a (potentially trivial) product of logical $C^{\Lambda-1}Z$ gates between the  $\Lambda$ copies of $\mathcal{C}$.
\end{lemma}
\begin{proof}
Let $c_i\in C^1$ label a computational-basis state of the $i$th code block. Write
\begin{equation}
    c_i=\sum_{u\in X^1}c_{i,u}u,\qquad c_{i,u}\in\mathbb{F}_2.
\end{equation}
Let $\mathbf{c}=(c_1,\dots,c_\Lambda)$ and $\mathbf{u}=(u_1,\dots,u_\Lambda)$. By the action of the controlled-$Z$ gates,
\begin{align}
    U\ket{\mathbf{c}}&=(-1)^{\Phi(\mathbf{c})}\ket{\mathbf{c}}, \\  \Phi(\mathbf{c})&=\sum_{\mathbf{u}\in(X^1)^\Lambda}\Psi_\Lambda(\mathbf{u})\prod_{i=1}^\Lambda c_{i,u_i}=\Psi_\Lambda(\mathbf{c}),
\end{align}
where the final equality follows from the multilinearity of $\Psi_\Lambda$. Let $B^1=\operatorname{im}H_X^T$. For each cocycle $\gamma_i\in\ker H_Z$, the corresponding logical basis state is
\begin{equation}
    \ket{[\gamma_i]}=\frac{1}{\sqrt{|B^1|}}\sum_{b_i\in B^1}\ket{\gamma_i+b_i}.
\end{equation}
Since $\Psi_\Lambda$ descends to cohomology,
\begin{equation}
    \Psi_\Lambda(\gamma_1+b_1,\dots,\gamma_\Lambda+b_\Lambda)=\overline{\Psi_\Lambda}([\gamma_1],\dots,[\gamma_\Lambda])
\end{equation}
for every $b_1,\dots,b_\Lambda\in B^1$. Therefore,
\begin{equation}
    U\ket{[\gamma_1],\dots,[\gamma_\Lambda]}=(-1)^{\overline{\Psi_\Lambda}([\gamma_1],\dots,[\gamma_\Lambda])}\ket{[\gamma_1],\dots,[\gamma_\Lambda]},
\end{equation}
so $U$ preserves the codespace. Choose a basis $\{[\ell_a]\}_{a=1}^k$ of $H^1(C^\bullet)$ and write
\begin{equation}
    [\gamma_i]=\sum_{a=1}^k x_a^{(i)}[\ell_a].
\end{equation}
Multilinearity gives
\begin{equation}
    \overline{\Psi_\Lambda}([\gamma_1],\dots,[\gamma_\Lambda])=\sum_{a_1,\dots,a_\Lambda=1}^k\overline{\Psi_\Lambda}([\ell_{a_1}],\dots,[\ell_{a_\Lambda}])\prod_{i=1}^\Lambda x_{a_i}^{(i)}.
\end{equation}
Each monomial $\prod_{i=1}^\Lambda x_{a_i}^{(i)}$ is the phase function of a logical $C^{\Lambda-1}Z$ gate acting on logical qubit $a_i$ in the $i$th code block. Hence, $U$ induces a product of logical $C^{\Lambda-1}Z$ gates, which is trivial precisely when all the corresponding coefficients of $\overline{\Psi_\Lambda}$ vanish.
\end{proof}
Consequently, the problem of finding magical logical gates in a given CSS code reduces to finding an appropriate cohomological invariant. Fortunately, for certain product codes, there is a natural way to construct such cohomological invariants using the cup product.
\begin{definition}[Pre-orientation] \label{defn: preorientation}
    Consider a based cochain complex $A$ with terms in the cochain complex $\{A^i\}$, basis $\{X_i^A\}$, and coboundary operators $\delta$. Let us identify $i$-cochains with their support as binary vectors. A \emph{pre-orientation} specifies how to decompose the coboundary of any basis $0-$cochain $a^0$ into the form
    \begin{equation}
        \delta(a^0) = \delta_{in}(a^0)\uplus \delta_{out}(a^0)\uplus\delta_{free}(a^0)
    \end{equation}
for every $a^0\in X_0^A$. The disjoint union $\uplus$ indicates the relation
\begin{equation}
    \delta_{\alpha}(a^0)\cap\delta_{\beta}(a^0) = \emptyset,
\end{equation}
for $\alpha,\beta\in\{in,out,free\},\alpha\neq\beta$, where $\cap$ indicates the set intersection on the vector supports.
\end{definition}
\begin{definition}[Cup product on 0- and 1-cochains] \label{defn: cup product}
    Let 1-cochains  be indexed by superscripts $^1$ and 0-cochains be indexed by superscripts $^0$, and let a basis $X_i$ be defined for $i$-cochains. Then the \emph{cup product} between $x^i\in X_i$ and $y^j\in X_j$, $i,j\in \{0,1\}$, is defined by
    \begin{subequations}
        \begin{align}
            x^1\cup x^0&=x^1,\qquad x^1\in\delta_{in}(x^0),\\
            x^0\cup x^1&=x^1,\qquad x^1\in\delta_{out}(x^0),\\
            x^0\cup y^0&=x^0,\qquad x^0=y^0
        \end{align}
    \end{subequations}
and zero otherwise. The product extends by linearity to all $i$-cochains.

Cup products on tensor product cochains can similarly be defined by distributing the cup product across the tensor product. Explicitly, for cochains $a,b,c,d$, we have that
    \begin{equation}
            a\otimes b \cup c\otimes d := (a\cup c) \otimes (b\cup d).
    \end{equation}
\end{definition}

\begin{definition}[$n$-dimensional Integral] \label{integral}
An \emph{$n$-dimensional integral} on $n$-cochains from an $\mathbb{F}_2$ cochain complex $A^\bullet$ is defined as a linear map
\begin{equation}
    \int^A_n:A^n\to \mathbb{F}_2
\end{equation}
such that the integral maps any coboundary $b\in \operatorname{im} \delta^{n-1}$ to 0. A candidate for an integral on 1-cochains is the Hamming weight of the cochain modulo 2, i.e.
\begin{subequations}\label{eqn: 1d integral}
   \begin{align} 
    \int^A_1:A^1&\to \mathbb{F}_2,\\
    b&\mapsto |b|\mod 2,
\end{align}
\end{subequations}
\end{definition}
\begin{definition}[Integrals on tensor product cochain complexes] \label{defn: tensor product cochain}
Let $A^\bullet$ and $B^\bullet$ be cochain complexes equipped with an $i$-dimensional integral $\int_i^A:A^i\to\mathbb{F}_2$ and a $j$-dimensional integral $\int_j^B:B^j\to\mathbb{F}_2$, respectively. The tensor product complex is equipped with an $(i+j)$-dimensional integral
\begin{subequations}
\begin{align}
    \int_{i+j}^{A\otimes B}:(A^\bullet\otimes B^\bullet)^{i+j}&\to\mathbb{F}_2,\\
    a\otimes b&\mapsto\left(\int_i^A a\right)\left(\int_j^B b\right),
\end{align}
\end{subequations}
for $a\in A^i$ and $b\in B^j$, extended linearly and defined to vanish on every summand $A^p\otimes B^q$ with $(p,q)\neq(i,j)$.
\end{definition}
When tensor products are taken over $R=\mathbb F_2[G]$ with $G$ abelian, we write $\cup_R$ for the cup product over $R$. Concretely, if $D^\bullet=C_1^\bullet\otimes_R\cdots\otimes_R C_d^\bullet$, let $\pi$ be the projection from the ordinary tensor product over $\mathbb F_2$ to $D^\bullet$, and write $\pi^{-1}_{\mathrm{bas}}(x)$ for the basis lifts of a quotient basis element $x$. Fixing any $\widetilde x_1\in\pi^{-1}_{\mathrm{bas}}(x_1)$, define
\begin{equation}
\begin{aligned}
 x_1\cup_Rx_2\cup_Rx_3={}&\sum_{\widetilde x_2\in\pi^{-1}_{\mathrm{bas}}(x_2)}\sum_{\widetilde x_3\in\pi^{-1}_{\mathrm{bas}}(x_3)}\\
 &\pi(\widetilde x_1\cup\widetilde x_2\cup\widetilde x_3),
 \label{eq:cup_product}
\end{aligned}
\end{equation}
which is independent of the chosen lift $\widetilde x_1$ for the abelian group-algebra products considered here. The cup product is non-associative, so for Eq. \ref{eq:cup_product} to be well defined, one must specify an ordering. For the cases considered in this work, the ordering will not matter, so one can assume that the cup product is evaluated from left to right. The purpose of this formalism is to produce the following lemma, which was proven in Ref.~\cite{breuckmann2026cups}.
\begin{lemma}[Cup Product Cohomology] Let $C_1^\bullet,C_2^\bullet,C_3^\bullet$ be based two-term cochain complexes over $R=\mathbb F_2[G]$, where $G$ is a finite abelian group. Suppose each complex is equipped with a preorientation and a $1$-integral preserved by the group action, and that, for each $j\in\{1,2,3\}$ and all $a_1,a_2,a_3\in(X^0)_j$,
\begin{equation}
\sum_{i=1}^{3}\int_1a_1\cup\cdots\cup\delta(a_i)\cup\cdots\cup a_3=0\mod2.
\end{equation}
We refer to this condition as the integrated Leibniz rule (ILR). Then the product complex
\begin{equation}
    D^\bullet=C_1^\bullet\otimes_R C_2^\bullet\otimes_R C_3^\bullet
\end{equation}
is equipped with the induced 3-dimensional integral, and
\begin{equation}
    \Psi_\cup(x_1,x_2,x_3)=\int_3x_1\cup_Rx_2\cup_Rx_3
\end{equation}
is a cohomology invariant on $(D^1)^3$.
\end{lemma}
The key insight here is that by ensuring that each classical code satisfies an independent condition, we can produce a cohomology invariant and associated logical gate in the product code. This approach has been used to great success in Refs.~\cite{menon2026magictricycles, Jacob2025SingleShot,li2026transversal,Tiew2026CopyCup} to produce finite-size tricycle codes with low-degree CCZ gates.

Finally, we note that when we discuss magic state preparation in this work, we will use the cochain complex convention to be consistent with the magic state preparation literature rather than the chain complex convention used for surgery.
\section{High-Rate Univariate Quadracycle Codes}
\label{sec:UQ_codes}   
\subsection{Code search procedure}
Fixing a target rate $R_{\text{target}},$ there are two approaches we take to finding UQ codes with $\frac{k}{n} \geq R_{\text{target}}$, where $n=6\ell$. The first searches for four independent factors and proceeds as follows.
\begin{procedure}[General UQ code search]
\leavevmode
\label{proc:general_search}
\begin{enumerate}
    \item Fix a target group $C_\ell$ and polynomial Hamming weight $w$.  Represent each polynomial of Hamming weight $w$,  $x^{a_0}+x^{a_1}+\dots+x^{a_{w-1}}$, up to cyclic translation by a support
    \begin{equation}
        S=\{0,a_1-a_0,\dots,a_{w-1}-a_0\}\subseteq\mathbb Z/\ell\mathbb Z,
    \end{equation}
    and enumerate all such supports.
    \item For each support, let $f_S(x)=\sum_{a\in S}x^a$ be a fixed representative polynomial, and  compute
    \begin{equation}
        h_S=\gcd(x^\ell-1,f_S(x)).
    \end{equation}
     Place all choices of $S,S'$ such that $h_S=h_{S'}$ in the same bucket. Discard buckets such that $\frac{\deg(h_S)}{\ell} < R_{\text{target}}$. Label each remaining bucket with an index $i$. Let $h_i$ be the common gcd for bucket $i$.
    \item  Enumerate nondecreasing tuples of bucket indices $i_1 \leq i_2 \leq i_3 \leq i_4$, and for each partial tuple $(i_1,\dots,i_j)$, compute
    \begin{equation}
        h^{(j)}=\gcd(h_{i_1},\dots, h_{i_j}).
    \end{equation}
    If $\frac{\deg(h^{(j)})}{\ell} <R_{\text{target}}$, discard any tuple of buckets containing this partial tuple.
    \item Sample randomly an admissible tuple of buckets $i_1 \leq i_2 \leq i_3 \leq i_4$. Sample polynomial supports $S_j$ from the corresponding buckets $i_j$, construct the parity check matrices of UQ$(f_{S_1}(x),f_{S_2}(x),f_{S_3}(x),f_{S_4}(x),\ell)$,  and estimate its distance using 1 million trials of the sQetch algorithm.
\end{enumerate}   
\end{procedure}
Notably, if $S_j$ is in bucket $i_j$ and $p_j=f_{S_j}(x)$, we have that
\begin{equation}
 \gcd(x^\ell-1,p_1,\dots, p_4)=   \gcd(h_{i_1},\dots, h_{i_4})=h^{(4)}.
\end{equation}
 Consequently, all codes sampled in step four will meet the target rate by construction, and will have check-weight $3w$ by proposition \ref{prop:AMC_logica}.  The second approach is specialized to searching for Frobenius-type UQ codes.
\begin{procedure}[Frobenius UQ code search]
\leavevmode
\begin{enumerate}
    \item Perform steps 1 and 2 of Procedure \ref{proc:general_search} with $\ell$ odd.
    \item Fix a power of two $r=2^s$, $s\geq1$. Sample randomly a bucket $i$. Sample a polynomial support $S$ from bucket $i$, construct the parity check matrices of UQ$(f_S(x),f_S(x)^r,f_S(x)^{r^2},f_S(x)^{r^3},\ell)$ and estimate its distance using 1 million trials of the sQetch algorithm.
\end{enumerate}
\end{procedure}
For promising instances where sQetch returns a high quantum code distance upper bound, we use the irreducible-cluster distance calculation approach of Ref.~\cite{DumerKovalevPryadko2017} to produce distance lower bounds.  An expanded list of codes found in our search is shown in Table~\ref{tab:code-parameters-frobenius}, and compared against previously known multivariate quadracycle codes. We also note that a similar code search approach was used in Ref. \cite{lu2026divisordriven} to look for high-rate bicycle codes, although all of the codes found in that study have relatively low distance.
\begin{table*}[t]
\centering
\small
\setlength{\tabcolsep}{8pt}
\renewcommand{\arraystretch}{1.15}
\begin{tabular}{lccccc}
\hline
Code parameters & Group & $W_X$ & $W_Z$ & Rate & Frobenius-type \\
\hline
$[[510,144,15]]$         & $C_{85}$ & $15$ & $15$ & $28.24\%$ & Yes \\
$[[306,66,15]]$          & $C_{51}$ & $12$ & $12$ & $21.57\%$ & Yes \\
$[[306,54,18]]$          & $C_{51}$ & $12$ & $12$ & $17.65\%$ & Yes \\
$[[378,42,23]]$          & $C_{63}$ & $12$ & $12$ & $11.11\%$ & No  \\
$[[510,54,d]]^{\dagger}$ & $C_{85}$ & $12$ & $12$ & $10.59\%$ & No  \\
$[[546,96,16]]$          & $C_{91}$ & $12$ & $12$ & $17.58\%$ & Yes \\
$[[510,54,24]]$          & $C_{85}$ & $12$ & $12$ & $10.59\%$ & Yes \\
$[[210,24,15]]$          & $C_{35}$ & $12$ & $12$ & $11.43\%$ & Yes \\
$[[378,36,14]]$          & $C_{63}$ & $10$ & $10$ & $9.52\%$  & No  \\
$[[378,48,13]]$          & $C_{63}$ & $10$ & $10$ & $12.70\%$ & No  \\
$[[210,18,15]]$          & $C_{35}$ & $9$  & $9$  & $8.57\%$  & Yes \\
$[[510,48,13]]$          & $C_{85}$ & $9$  & $9$  & $9.41\%$  & Yes \\
\hline
$[[324,12,18]]$ \cite{MianGwilliamKrastanov2026}
& $C_2 \times C_3^3$ & $9$ & $9$ & $3.70\%$ & No \\
$[[486,24,12]]$ \cite{MianGwilliamKrastanov2026}
& $C_3^4$ & $9$ & $9$ & $4.94\%$ & No \\
$[[486,66,9]]$ \cite{MianGwilliamKrastanov2026}
& $C_3^4$ & $12$ & $12$ & $13.58\%$ & No \\
$[[576,64,6]]$ \cite{MianGwilliamKrastanov2026}
& $C_2 \times C_3 \times C_4^2$ & $12$ & $12$ & $11.11\%$ & No \\
\hline
\end{tabular}
\caption{An expanded list of novel high-rate UQ codes presented in this work. $W_X,W_Z$ denote stabilizer check weights, while ``Frobenius-type'' means the input polynomials have the form $(A,A^r,A^{r^2},A^{r^3})$ for some $r=2^s$, $s\ge1$. The bottom four codes are previously known multivariate quadracycle codes, presented to serve as a reference point for the new codes. $^{\dagger}$For this code, $25\le d\le28$. }
\label{tab:code-parameters-frobenius}
\end{table*}
\subsection{Properties of UQ codes}
The first property we are interested in characterizing is the extent to which the UQ codes have a logical basis which is conducive to operations via code surgery. The desiderata we have for this basis are that (1) each logical has a low-weight representative and (2) the representatives of the basis split into as few code automorphism orbits as possible.
\subsubsection{Logical basis and automorphisms}
 \begin{lemma}
\label{lem:cyclic-scalar-middle-degree-homology}
Let $\ell$ be odd, let
\begin{align}R&=\mathbb F_2[C_\ell]\cong\mathbb F_2[x]/(x^\ell+1),\qquad M=x^\ell+1,\\ h&=\gcd(g_1,\ldots,g_{2m},M),\end{align}
and let $D_\bullet$ be the $2m$-dimensional  chain complex determined by AMC($g_1,\ldots,g_{2m},\ell)$ for $ g_1,\ldots,g_{2m} \in R$, with
\begin{equation}
D_p=\bigoplus_{\substack{I\subseteq\{1,\ldots,2m\}\\|I|=p}}Re_I,\qquad \partial_p(e_I)=\sum_{i\in I}g_i e_{I\setminus\{i\}}.
\end{equation}
Then, as an $R$-module,
\begin{equation}
\label{eq:cyclic-scalar-middle-homology}H_m(D_\bullet)\cong\left(\mathbb F_2[x]/(h)\right)^{\binom{2m}{m}}.
\end{equation}
In particular, if $h=(x+1)q$, then
\begin{align}\label{eq:cyclic-scalar-middle-special}H_m(D_\bullet)&\cong\left(\mathbb F_2[x]/(x+1)\right)^{\binom{2m}{m}}\oplus\left(\mathbb F_2[x]/(q)\right)^{\binom{2m}{m}} \\  \alpha_I&=[h_\ell e_I],\qquad h_\ell=1+x+\cdots+x^{\ell-1} \notag.\end{align}
The classes $\alpha_I$, indexed by the subsets $I\subseteq\{1,\ldots,2m\}$ with $|I|=m$, form a basis of the first summand. The two summands have binary dimensions $\binom{2m}{m}$ and $\binom{2m}{m}\deg q$, respectively.
\end{lemma}
\begin{proof}
Since $\ell$ is odd, $M=x^\ell+1$ is square-free. Write $M=\prod_{b\in\mathcal B}b$, where $\mathcal B$ is the set of monic irreducible factors of $M$. For each $b\in\mathcal B$, let $R_b=\mathbb F_2[x]/(b)$ and define $D_\bullet^{(b)}$ by taking $D_p^{(b)}=D_p/bD_p$ in each degree. Writing $\bar e_I$ for the image of $e_I$ in this quotient, the induced boundary map is
\[
\partial_p^{(b)}(\bar e_I)=\sum_{i\in I}\bar g_{i,b}\,\bar e_{I\setminus\{i\}},\qquad \bar g_{i,b}=g_i\bmod b\in R_b.
\]

The module form of the Chinese remainder theorem (see Ref.~\cite[Lemmas B.11 and B.14]{ZhengEtAl2026CanonicalLP}) identifies $D_p$ with $\bigoplus_{b\in\mathcal B}D_p^{(b)}$ via $v\mapsto(v+bD_p)_{b\in\mathcal B}$. The quotient maps commute with the differentials, giving
\begin{equation}
D_\bullet\cong\bigoplus_{b\in\mathcal B}D_\bullet^{(b)},\qquad H_m(D_\bullet)\cong\bigoplus_{b\in\mathcal B}H_m(D_\bullet^{(b)}).
\end{equation}

If $b\mid h$, then $b$ divides every $g_i$, so all the $\bar g_{i,b}$ vanish. Thus the differential on $D_\bullet^{(b)}$ is zero and
\begin{equation}
H_m(D_\bullet^{(b)})=D_m^{(b)}\cong R_b^{\binom{2m}{m}}.
\end{equation}

If $b\nmid h$, then some $\bar g_{i,b}$ is nonzero. The displayed boundary map identifies $D_\bullet^{(b)}$ with the tensor product over $R_b$ of the two-term complexes $K_{i,\bullet}^{(b)}=(R_b\xrightarrow{\bar g_{i,b}}R_b)$ in degrees $1$ and $0$. The factor with nonzero $\bar g_{i,b}$ has invertible differential and hence zero homology. The Künneth formula over the field $R_b$ gives
\begin{equation}
H_m(D_\bullet^{(b)})\cong\bigoplus_{p_1+\cdots+p_{2m}=m}\bigotimes_{i=1}^{2m}H_{p_i}(K_{i,\bullet}^{(b)})=0.
\end{equation}

Collecting the summands with $b\mid h$ and applying the Chinese remainder theorem to $h$ gives
\begin{equation}
H_m(D_\bullet)\cong\bigoplus_{\substack{b\in\mathcal B\\b\mid h}}R_b^{\binom{2m}{m}}\cong\left(\mathbb F_2[x]/(h)\right)^{\binom{2m}{m}}.
\end{equation}

Now suppose $h=(x+1)q$. The factors $x+1$ and $q$ are coprime because $h$ is square-free, giving the two summands in Eq.~\ref{eq:cyclic-scalar-middle-special}. To identify representatives of the first summand, note that $h_\ell=M/(x+1)$ is $1$ modulo $x+1$ because $\ell$ is odd, and $0$ modulo every other factor of $M$. Thus $h_\ell e_I$ reduces to $\bar e_I$ in $D_m^{(x+1)}$ and to zero in every other component. Since $x+1\mid h$, the differential vanishes on $D_\bullet^{(x+1)}$, so the classes $[h_\ell e_I]$ lift the basis of $H_m(D_\bullet^{(x+1)})$ given by the $\bar e_I$ with $|I|=m$. This gives binary dimension $\binom{2m}{m}$ for the first summand, while the summand corresponding to $q$ has binary dimension $\binom{2m}{m}\deg q$.
\end{proof}
For odd $\ell$, the preceding lemma refines the dimension formula recalled in Proposition~\ref{prop:AMC_logica} by identifying the homology as an $R$-module. Much of the underlying algebra is already present in the proof of the AMC dimension formula in Ref.~\cite{LinEtAl2025AMC}; here we make the module structure and the representatives of the $x+1$ summand explicit. The additional splitting in Eq.~\ref{eq:cyclic-scalar-middle-special} will be used in the alternative magic-state injection construction of Appendix~\ref{sec:magic} which is based on gauge fixing and a logically selective low-degree CNOT rather than surgery. For the basis construction with which we presently are concerned, this additional splitting is unnecessary. The general description in Eq.~\ref{eq:cyclic-scalar-middle-homology} gives the following corollary.
\begin{corollary}
\label{cor:cyclic-generator-basis}
Under the assumptions and notation of Lemma~\ref{lem:cyclic-scalar-middle-degree-homology}, let $s=\frac{M}{h}$ and let $p\in R$ satisfy $\gcd(p,M)=s.$ Let $T\subseteq\mathbb Z_\ell$ have cardinality $\kappa=\deg h$, and suppose that the elements $\{x^tp:t\in T\}$ are linearly independent. Then the classes
\begin{equation}
\mathcal B_X=\left\{[x^tp e_I]:I\subseteq\{1,\ldots,2m\},\quad|I|=m,\quad
t\in T \right\}
\end{equation}
form a binary basis of $H_m(D_\bullet)$. If $p$ has weight $w$, then every representative in this basis has weight $w$.
\end{corollary}
\begin{proof}
First, note that we have an isomorphism
\begin{equation}
\phi:\mathbb{F}_2[x]/(h)\rightarrow (s) \qquad [f]_h\mapsto [fs]_M.
\end{equation}
The condition $\gcd(p,M)=s$ implies $(p)=(s)$ as ideals of $R$. Indeed, $s\mid p$ gives $(p)\subseteq(s)$, while Bézout's identity gives polynomials $a,b\in\mathbb F_2[x]$ satisfying $ap+bM=s,$ so $s=ap$ in $R$ and hence $(s)\subseteq(p)$. Since every element of $R$ is a binary linear combination of $1,x,\ldots,x^{\ell-1}$, it follows that
\begin{equation}
(s) = (p) = \operatorname{span}_{\mathbb F_2}
\{x^tp:t\in\mathbb Z_\ell\}.
\end{equation}
Moreover,
\begin{equation}
\dim_{\mathbb F_2}(s)=\deg h=\kappa.
\end{equation}
Therefore, any $\kappa$ linearly independent cyclic translates of $p$ form a binary basis of $(s)$. Applying this basis in every middle-degree sector and using Lemma~\ref{lem:cyclic-scalar-middle-degree-homology} gives the claimed basis of $H_m(D_\bullet)$.
\end{proof}
\begin{remark}[Dual cyclic basis]
\label{rem:dual-cyclic-basis}
For $f\in R$, let $f^\dagger(x)=f(x^{-1})$. If $p=us$ is a cyclic generator, then $p^\dagger=u^\dagger s^\dagger$ is a cyclic generator for the dual chain complex. Since inversion and cyclic shifts preserve weight, any $\kappa$ linearly independent translates of $p^\dagger$ give a dual logical basis with the same weight as the basis generated by $p$.

This basis need not be termwise conjugate to a prescribed basis generated by $p$. The pairing matrix between the two bases is invertible, so a conjugate dual basis is obtained by an invertible change of basis, although its representatives may have larger weight.
\end{remark}
Corollary \ref{cor:cyclic-generator-basis} allows us to find a low-weight basis if we can find a low-weight polynomial $p$ with $\gcd(p,M)=s$. For each degree $q$, define the cyclic translation automorphism by
\begin{equation}
\tau_q(fe_I)=xfe_I.
\end{equation}
We now show that there exists an appropriate choice of $p$ such that this basis splits into two orbits under code automorphisms for certain UQ codes of the Frobenius type.
\begin{lemma}
\label{lem:frobenius-factor-automorphism}
Let
\begin{equation}
R=\mathbb F_2[x]/(x^\ell-1),
\end{equation}
let $r$ be a power of $2$ satisfying
\begin{equation}
\gcd(r,\ell)=1, \qquad r^4=1\pmod\ell,
\end{equation}
and let $D_\bullet$ be the UQ complex determined by
\begin{equation}
g_1=A, \qquad g_2=A^r, \qquad g_3=A^{r^2}, \qquad g_4=A^{r^3}.
\end{equation}
Let $\pi=(1\,2\,3\,4)$. Then
\begin{equation}
\Phi_q(fe_I) = f(x^r)e_{\pi(I)}
\end{equation}
defines a binary chain automorphism of $D_\bullet$,  which induces a physical code automorphism on the corresponding UQ code.
\end{lemma}
\begin{proof}
Define the binary linear map
\begin{equation}
\sigma:R\longrightarrow R,\qquad \sigma(f(x))=f(x^r).
\end{equation}
Since $\gcd(r,\ell)=1$, multiplication by $r$ permutes the elements of $\mathbb Z/\ell\mathbb Z$. Hence $\sigma$ permutes the binary basis $\{1,x,\ldots,x^{\ell-1}\}$ of $R$ and is therefore an automorphism of the binary vector space underlying $R$. It is also a ring automorphism, since
\begin{equation}
\sigma(fg)=\sigma(f)\sigma(g).
\end{equation}
Moreover, $r^4=1\pmod\ell$ implies
\begin{equation}
\sigma^4(f(x))=f(x^{r^4})=f(x),
\end{equation}
so $\sigma$ is invertible.

For each degree $q$, define
\begin{equation}
\Phi_q(fe_I)=\sigma(f)e_{\pi(I)}=f(x^r)e_{\pi(I)}.
\end{equation}
Because both $\sigma$ and $\pi$ are invertible, each $\Phi_q$ is an invertible binary-linear map. The definitions of $g_1,\ldots,g_4$ and the condition $r^4=1\pmod\ell$ give
\begin{equation}
\sigma(g_i)=g_i(x^r)=g_{\pi(i)}
\end{equation}
for every $i\in\{1,2,3,4\}$, with indices taken cyclically.

It remains to verify compatibility with the boundary maps. For $f\in R$ and $I\subseteq\{1,2,3,4\}$ with $|I|=q$, we have
\begin{align}
\Phi_{q-1}\partial_q(fe_I)
&=\Phi_{q-1}\left(\sum_{i\in I}fg_i e_{I\setminus\{i\}}\right)\\
&=\sum_{i\in I}\sigma(fg_i)e_{\pi(I\setminus\{i\})}\\
&=\sum_{i\in I}\sigma(f)\sigma(g_i)e_{\pi(I)\setminus\{\pi(i)\}}\\
&=\sum_{i\in I}\sigma(f)g_{\pi(i)}e_{\pi(I)\setminus\{\pi(i)\}}\\
&=\partial_q\left(\sigma(f)e_{\pi(I)}\right)\\
&=\partial_q\Phi_q(fe_I).
\end{align}
Therefore,
\begin{equation}
\Phi_{q-1}\partial_q=\partial_q\Phi_q
\end{equation}
in every degree, so $\Phi_\bullet$ is a binary chain automorphism of $D_\bullet$.

In degrees one, two, and three, the maps $\Phi_1,\Phi_2,\Phi_3$ respectively permute the binary coordinates associated with the $Z$ checks, physical qubits, and $X$ checks. Consequently, since they satisfy the chain map identities, $\Phi_2$ induces a physical permutation automorphism of the corresponding UQ code.
\end{proof}
\begin{proposition}
\label{lem:frobenius-logical-orbits}
Under the assumptions and notation of Corollary \ref{cor:cyclic-generator-basis} and Lemma \ref{lem:frobenius-factor-automorphism}, with $m=2$, assuming $\kappa >0$, there exists a choice of $p\in R$ satisfying
\begin{equation}
\gcd(p,M)=s,\qquad p(x^r)=p(x),
\label{eq:basis_condition}
\end{equation}
and a set $T\subseteq\mathbb Z_\ell$ with $|T|=\kappa$ such that
\begin{equation}
\mathcal B_X=\left\{[x^tpe_I]:I\subseteq\{1,\ldots,4\},\quad |I|=2,\quad t\in T\right\}
\end{equation}
is a binary basis of $H_2(D_\bullet)$. The elements of $\mathcal B_X$ lie in two distinct orbits under the physical code automorphisms generated by $\Phi_2$ and $\tau_2$, represented by $[pe_{12}]$ and $[pe_{13}]$.
\end{proposition}
\begin{proof}
Since $\ell$ is odd, $M$ is square-free. Since $M=hs$, it follows that $\gcd(h,s)=1$. Bézout's identity therefore gives $a,b\in\mathbb F_2[x]$ such that
\begin{equation}
as+bh=1.
\end{equation}
Set $p=as$ in $R$. Since $s\mid p$ and $p=1\pmod h$, the only factors of $M=hs$ dividing $p$ are those dividing $s$. Hence
\begin{equation}
\gcd(p,M)=s.
\end{equation}
Moreover, $as-1=bh$, so in $R$,
\begin{equation}
p^2-p=as(as-1)=abhs=abM=0.
\end{equation}
Thus $p^2=p$. Since $r$ is a power of $2$, repeated squaring gives
\begin{equation}
p(x^r)=p(x)^r=p(x).
\end{equation}
Corollary \ref{cor:cyclic-generator-basis}   shows that
\begin{equation}
\left\{[x^tpe_I]:I\subseteq\{1,\ldots,4\},\quad |I|=2,\quad t\in T\right\}
\end{equation}
is a binary basis of $H_2(D_\bullet)$. By Lemma \ref{lem:frobenius-factor-automorphism} and the identity $p(x^r)=p(x)$,
\begin{equation}
\Phi_2^j([pe_I])=[pe_{\pi^j(I)}],\qquad \tau_2^t([pe_I])=[x^tpe_I].
\end{equation}
The permutation $\pi=(1\,2\,3\,4)$ has two orbits on the two-element subsets of $\{1,2,3,4\}$:
\begin{equation}
\{12,23,34,14\},\qquad \{13,24\}.
\end{equation}
Consequently, every basis element supported in one of the sectors $12,23,34,14$ is obtained from $[pe_{12}]$ by applying powers of $\Phi_2$ and $\tau_2$, while every basis element supported in one of the sectors $13,24$ is obtained from $[pe_{13}]$. Since $\tau_2$ does not change the sector and $\Phi_2$ does not map one of these two sector orbits into the other, the two orbits are distinct.
\end{proof}
\begin{remark}
Notably, the polynomial $p$ provided by this proposition need not be low weight. Fortunately, for some of the codes given in Table~\ref{tab:code-parameters-frobenius}, such a low-weight choice of polynomial does exist. Concretely, a choice of polynomials which equips the [[306,54,18]] and [[210,24,15]] codes given in Table~\ref{tab:code-parameters-frobenius} with a low-weight X basis and a conjugate Z basis is given in Appendix \ref{app:C}.
\end{remark}

 Finally, one can also observe the following ZX duality in UQ codes, which will become useful for the construction of surgery gadgets later in the work.
 \begin{lemma}
\label{lemma:uq-zx-duality}
Let $D_\bullet$ be a UQ complex, and let $Q(D)$ be the corresponding UQ code. For $0\leq q\leq4$, define $\vartheta_q:D_q\rightarrow D_{4-q}$ by
\begin{equation}
\vartheta_q(fe_I)=f^\dagger e_{I^c},
\qquad
f^\dagger(x)=f(x^{-1}).
\end{equation}
Then $\vartheta=(\vartheta_3,\vartheta_2,\vartheta_1):Q(D)\rightarrow Q(D)^T$ is a $ZX$-duality. Consequently, the Hadamard fold-transversal gate $H_\vartheta=\vartheta_2\circ H^{\otimes n}$ is a logical gate.
\end{lemma}
\begin{proof}
Both $x^a\mapsto x^{-a}$ and $I\mapsto I^c$ are involutive permutations, so each $\vartheta_q$ is basis preserving. Transposition of multiplication by $g_i$ is multiplication by $g_i^\dagger$. Therefore, for $|I|=3$,
\begin{equation}
\vartheta_2\partial_3(fe_I)=
\sum_{i\in I}f^\dagger g_i^\dagger e_{I^c\cup\{i\}} = \partial_2^T\vartheta_3(fe_I).
\end{equation}
Moreover, $\vartheta_2^T=\vartheta_2$ and $\vartheta_3^T=\vartheta_1$, so transposing this identity gives
\begin{equation}
\vartheta_1\partial_2=\partial_3^T\vartheta_2.
\end{equation}
Thus $\vartheta$ exchanges the $X$- and $Z$-stabilizer spaces and is a $ZX$-duality. Finally, conjugation by $H_\vartheta$ sends $X(v)$ to $Z(\vartheta_2v)$ and $Z(v)$ to $X(\vartheta_2v)$. It therefore preserves the stabilizer group and hence the codespace, so $H_\vartheta$ is an encoded logical gate.
\end{proof}
\subsubsection{Single-shot properties}
We now focus on numerically computing the confinement, soundness, and single-shot distance of the UQ codes. In order to compute a soundness profile, we want to compute $\rho_H(s)=\min\{|e|:He=s\}$ for each choice of syndrome of weight $\leq t$ for some $t$. One might wish to accomplish this by enumerating all valid syndromes and solving a minimum-weight decoding problem for each.  The following lemma makes this tractable for syndromes of small weight.
\begin{lemma}[Valid syndrome enumeration]
\label{lem:valid-syndrome-enumeration}
For a UQ code over $R=\mathbb F_2[x]/(M)$ with $M=x^\ell+1$, let $H_X=\partial_3^T$. Set $a_i=g_i^\dagger$ for $i=1,\ldots,4$, $h=\gcd(a_1,a_2,a_3,a_4,M)$, and $J=(h)\subseteq R$. Every syndrome $s=(s_{123},s_{124},s_{134},s_{234})$ in $\operatorname{im}H_X$ has all four components in $J$ and satisfies
\begin{equation}
\label{eq:valid-syndrome-characterization}
a_4s_{123}+a_3s_{124}+a_2s_{134}+a_1s_{234}=0.
\end{equation}
For odd $\ell$, these two conditions characterize $\operatorname{im}H_X$.

Fix any three components in $J$. The equation for the remaining component $u$ is $a_i u=y$, where $a_i$ is the coefficient of $u$ in Eq.~\eqref{eq:valid-syndrome-characterization} and $y\in J$ is the sum of the three fixed terms. Set $c_i=\gcd(a_i,M/h)$. Given one solution $u_0\in J$, all solutions in $J$ are given by
\begin{equation}
\label{eq:syndrome-component-fibre}
u\equiv u_0+\frac{M}{c_i}v\pmod{M},
\end{equation}
where $v \in \mathbb{F}_2[x]$ has degree less than $\deg c_i$, including the zero polynomial.
\end{lemma}

\begin{proof}
Every component of a vector in $\operatorname{im}\partial_3^T$ is a sum of multiples of $a_1,a_2,a_3,a_4$, each of which is divisible by $h$. Hence
\begin{equation}
\operatorname{im}\partial_3^T\subseteq J^4.
\end{equation}
Moreover, in the sector ordering $(123,124,134,234)$,
\begin{equation}
\partial_4^T=\begin{pmatrix}a_4&a_3&a_2&a_1\end{pmatrix}.
\end{equation}
The identity $\partial_3\partial_4=0$ therefore shows that every vector in $\operatorname{im}\partial_3^T$ satisfies the relation in Eq.~\eqref{eq:valid-syndrome-characterization}.

For the converse, assume $\ell$ is odd and factor $M=\prod_{r\in\mathcal R}r$ into distinct irreducible polynomials. Fix a vector $s\in J^4$ satisfying the relation in Eq.~\eqref{eq:valid-syndrome-characterization}, and reduce modulo one factor $r$. If $r\mid h$, then every component of $s$ vanishes modulo $r$. If $r\nmid h$, then at least one of $a_1,a_2,a_3,a_4$ is nonzero modulo $r$ and hence invertible in $\mathbb F_2[x]/(r)$. For example, if $a_1$ is invertible, then the degree-two vector
\begin{equation}
e_r=\left(0,0,0,a_1^{-1}s_{123},a_1^{-1}s_{124},a_1^{-1}s_{134}\right)
\end{equation}
satisfies $\partial_3^Te_r=s$ modulo $r$. If a different $a_i$ is invertible, the same construction applies by permuting the indices. Applying the Chinese remainder theorem coordinate by coordinate over the irreducible factors of $M$ gives $e\in D_2$ satisfying $\partial_3^Te=s$. Hence every $s\in J^4$ satisfying Eq.~\eqref{eq:valid-syndrome-characterization} is valid for odd $\ell$.

For any lift order, write $u=hz$ and $y=hw$ in $R$ with $z,w\in\mathbb F_2[x]$. Since $h$ divides $M$, the equation $a_i u=y$ in $R$ is equivalent to
\begin{equation}
a_i z\equiv w\pmod{M/h}.
\end{equation}
Since $c_i$ divides both $a_i$ and $M/h$, a solution requires $c_i\mid w$. If this holds, division by $c_i$ gives
\begin{equation}
\frac{a_i}{c_i}z\equiv \frac{w}{c_i}\pmod{M/(hc_i)}.
\end{equation}
The coefficient $a_i/c_i$ is coprime to $M/(hc_i)$, so this congruence determines a unique residue modulo $M/(hc_i)$. Let $z_0\in\mathbb F_2[x]$ be a representative of that residue. All polynomial representatives can then be obtained as
\begin{equation}
z=z_0+\frac{M}{hc_i}v,\qquad v\in\mathbb F_2[x].
\end{equation}
Multiplying by $h$ and setting $u_0=hz_0$ in $R$ gives Eq.~\eqref{eq:syndrome-component-fibre}. Since $M=(M/c_i)c_i$, two choices of $v$ give the same value of $u$ exactly when they agree modulo $c_i$. Taking the zero polynomial and the nonzero polynomials of degree less than $\deg c_i$ therefore gives $2^{\deg c_i}$ possible solutions.
\end{proof}
Thus, there are at most $2^{\deg c_i}$ candidates for the fourth component in the syndrome enumeration once the other three are fixed. Whenever $c_i=1$ for some $i$, we choose the corresponding component so that the completion is unique. This leads to the following procedure for computing the soundness profile $F_H$ up to some maximum weight $t$. We provide the calculation for $H_X$. The results for $H_Z$ are the same by the UQ code ZX duality.
\begin{procedure}[Soundness profile computation]
\leavevmode

\begin{enumerate}
    \item Fix some target weight $t$. Enumerate tuples $(s_1,s_2,s_3) \in J^3$ such that $|s_1|+|s_2|+|s_3| \leq t$
    \item For each tuple $(s_1,s_2,s_3)\in J^3$, apply Lemma~\ref{lem:valid-syndrome-enumeration} to enumerate the possible values of the dependent component, retaining the candidates $s\in J^4$ of total weight at most $t$. For even $\ell$, retain only candidates which belong to $\operatorname{im}H$.
    \item For each $s$, solve the minimum-weight decoding problem to obtain $\rho_H(s)=\min\{|e|:He=s\}$, where $H$ is either $H_X$ or $H_Z$. Then compute
    \begin{equation}
        F_H(q)=\max_{s\in\operatorname{im}H,\,|s|\le q}\rho_H(s),\qquad 0\le q\le t.
    \end{equation}
\end{enumerate}
\end{procedure}
Ideally, we would want to compute $F_H(q)$ up to the code distance; for some of the higher-distance codes the above procedure becomes intractable before this point.  One might also be interested in understanding the single-shot error correction capabilities for these codes by computing the confinement profiles $\beta_H(w)=\min_{s\in\operatorname{im}H,\rho_H(s)=w}|s|$, meaning the minimum syndrome weight produced for a given reduced error weight, up to $\lfloor \frac{d-1}{2}\rfloor$, as was done in Refs.~\cite{LinEtAl2025AMC,MianGwilliamKrastanov2026}.
\begin{procedure}[Confinement profile computation]
\leavevmode
\begin{enumerate}
    \item Set $W=\lfloor \frac{d-1}{2}\rfloor$ as the maximum reduced weight considered. Let
    \begin{equation}
        \mathcal{S}_t=\{s\in\operatorname{im}H:|s|\le t\}
    \end{equation}
    be the complete syndrome list obtained in the soundness  computation, together with its minimum filling weights    $\rho_H(s)$.
    \item For each $1\le w\le W$, we can produce a lower bound on $\beta_H(w)$ as
    \begin{equation}
               L_w= \min\Bigl(  \{t+1\}\cup \{|s|:s\in\mathcal{S}_t,\, \rho_H(s)=w\} \Bigr).
    \end{equation}
    If the latter set is nonempty, this minimum is also an upper bound and gives $\beta_H(w)$. Otherwise, set the upper bound $U_w=\infty$.
    \item For unresolved weights, search for errors $e$ of  weight $w$ with small syndrome weight. For each candidate, certify $\rho_H(He)=w$ by excluding all solutions of
    \begin{equation}
        He'=He,\qquad |e'|\le w-1.
    \end{equation}
    Each candidate updates $U_w\leftarrow\min\{U_w,|He|\}$. Stop when either the upper bound meets the lower bound or all errors of weight $w$ have been considered modulo code symmetries.
\end{enumerate}
\end{procedure}
Finally, we compute the single-shot distance of each new code in Table~\ref{tab:code-parameters-frobenius} using the connected cluster method. All single-shot parameters are listed in Table~\ref{tab:uq-combined-profiles} and Table~\ref{tab:code-parameters-main}. Table~\ref{tab:uq-combined-profiles} also includes the single-shot data for several identified dimension-jump magic state receiver codes for the lifted cube code magic state preparation protocol.  One consequence of the soundness  data in this table is that by Lemmas  \ref{lem:metacheck_extension} and \ref{lemma:soundness_imply_singleshot}, there exist $(\lfloor \frac{d-1}{2} \rfloor, f(x)=x/2)$-single-shot state preparation protocols for the $[[306,66,15]]$, $[[306,54,18]]$, and $[[546,96,16]]$ codes.

\begin{table*}[t]
\centering
\begingroup
\scriptsize
\setlength{\tabcolsep}{4pt}
\renewcommand{\arraystretch}{1.05}
\setlength{\jot}{1pt}
\begin{adjustbox}{scale=1.07,max width=\textwidth}
\begin{tabular}{@{}lllc@{}}
\hline
Code parameters
& $\beta_H(1),\beta_H(2),\ldots$
& Soundness jumps: $q\mapsto F_H(q)$
& $d_{\rm SS}$ \\
\hline
$[[510,54,d]]^{\dagger}$ &
$\begin{gathered}
8,12,16,18,18,20,22,\\
{}[14,24],[8,24],[8,28],\\
{}[8,28],[8,30]
\end{gathered}$ &
$\begin{gathered}
8\mapsto1,\quad12\mapsto2\\
16\mapsto3\quad(q\le16)\\
F_H(22)\ge12
\end{gathered}$ & $8$ \\[3pt]
\hline
$[[546,96,16]]$ &
$8,14,18,20,20,22,24$ &
$\begin{gathered}
8\mapsto1,\quad14\mapsto2\quad(q\le15)
\end{gathered}$ & $5$ \\[3pt]
\hline
$[[378,36,14]]$ &
$6,9,12,12,12,12$ &
$\begin{gathered}
6\mapsto1,\quad9\mapsto9\\
12\mapsto12\quad(q\le13)
\end{gathered}$ & $4$ \\[3pt]
\hline
$[[378,48,13]]$ &
$6,10,12,12,14,14$ &
$\begin{gathered}
6\mapsto1,\quad10\mapsto2\\
12\mapsto4\quad(q\le12)
\end{gathered}$ & $4$ \\[3pt]
\hline
$[[510,48,13]]$ &
$6,10,12,12,14,14$ &
$\begin{gathered}
6\mapsto1,\quad10\mapsto2\\
12\mapsto4,\quad14\mapsto6\quad(q\le15)
\end{gathered}$ & $4$ \\[3pt]

\noalign{\hrule height 1.2pt}

$[[90,6,10]]$ &
$4,6,8,8$ &
$\begin{gathered}
4\mapsto1,\quad6\mapsto7,\quad8\mapsto9
\quad(q\le9)
\end{gathered}$ & $4$ \\[3pt]
\hline
$[[210,6,18]]$ &
$6,8,8,8,8,8,8,8$ &
$\begin{gathered}
6\mapsto1,\quad8\mapsto16\quad(q\le9)\\
F_H(10)\in[16,22],\quad F_H(12)\in[16,40]\\
F_H(17)\ge16
\end{gathered}$ & $6$ \\[3pt]
\hline
$[[210,6,16]]$ &
$8,10,8,8,10,10,10$ &
$\begin{gathered}
F_H(q)=0\quad(q\le7)\\
F_H(8)\in[13,18],\quad F_H(10)\in[13,33]\\
F_H(12)\in[13,42],\quad F_H(15)\ge13
\end{gathered}$ & $6$ \\[3pt]
\hline
$[[240,6,18]]$ &
$8,10,12,8,12,10,12,8$ &
$\begin{gathered}
4\mapsto15\quad(q\le7)\\
F_H(8)\in[15,18],\quad F_H(10)\in[15,38]\\
F_H(17)\ge15
\end{gathered}$ & $7$ \\[3pt]
\hline
$[[306,6,15]]$ &
$4,6,8,8,8,10,10$ &
$\begin{gathered}
4\mapsto1,\quad6\mapsto2,\quad8\mapsto12
\quad(q\le9)\\
F_H(10)\in[17,23],\quad F_H(12)\in[17,52]\\
F_H(14)\ge17
\end{gathered}$ & $6$ \\[3pt]
\hline
\end{tabular}
\end{adjustbox}
\endgroup
\caption{Confinement, soundness, and single-shot distances for additional high-rate UQ codes and magic state receiver UQ codes. Profiles already given in Table~\ref{tab:code-parameters-main} are omitted. Here $\rho_H(s)=\min_{He=s}|e|$, $F_H(q)=\max_{s\in\operatorname{im}H,\,|s|\le q}\rho_H(s)$, and $\beta_H(w)=\min_{s\in\operatorname{im}H,\,\rho_H(s)=w}|s|$. Confinement sequences start at $w=1$. Soundness is specified by the weights at which the soundness profile increases. The soundness function $F_H(q)$ is zero before the first increase, and each value persists until the next increase. Bounds beyond that cutoff are listed separately. Brackets denote lower and upper bounds, and $\ge$ denotes a lower bound. For the receivers, each displayed even-$q$ value or bound also holds at the following odd $q$ through $q=13$. All displayed results apply to both CSS axes. $^{\dagger}$For this row, $25\le d\le28$ and the confinement cutoff uses the lower bound $d\ge25$.}
\label{tab:uq-combined-profiles}
\end{table*}

\subsection{Construction of syndrome extraction circuits}
A drawback of these codes is that the most promising examples have input polynomials of weight 4, and consequently the check-weight is $12$ and the maximum degree of a data qubit is 16. To mitigate these drawbacks, we construct depth-optimal syndrome extraction circuits with interleaved X and Z stabilizer measurements and certain additional constraints which aim to mitigate hook errors. The approach presented below is to reduce the scheduling problem to a small number of representative data--ancilla CNOTs whose cyclic translates give the full syndrome extraction circuit, and then to solve each reduced problem using SAT, following approaches taken in Refs.~\cite{NguyenRimbachRussBosco2026,ZhangEtAl2026ASC}.

 Let $D_\bullet$ be the complex defining $\mathrm{UQ}(g_1,g_2,g_3,g_4,\ell)$, where
\begin{equation}
    R=\mathbb F_2[x]/(x^\ell-1),
    \qquad
    g_i=\sum_{s\in S_i}x^s.
\end{equation}
Recall that the qubits are indexed by $x^t e_I\in D_2$,  $H_X=\partial_3^T$ and $H_Z=\partial_2$, the $X$ checks are indexed by the binary basis of $D_3$, and the $Z$ checks by that of $D_1$. We restrict to schedules in which CNOTs related by the translation automorphism $e_I\mapsto xe_{I}$ occur in the same layer. An orbit of data--check incidences under translation will be called a \emph{contact type}.

Write $q_{I,t}$ for a data qubit and $a^\sigma_{J,t}$ for the ancilla measuring a check of type $\sigma\in\{X,Z\}$. The contact types are
\begin{align}
 \mathcal E_X
 &=\{(X,J,i,s): |J|=3,\ i\in J,\ s\in S_i\},\\
 \mathcal E_Z
 &=\{(Z,J,i,s): |J|=1,\ i\notin J,\ s\in S_i\},
\end{align}
where $J\subseteq\{1,2,3,4\}$. A type in $\mathcal E_X$ represents the $\ell$ gates
\begin{equation}
    \operatorname{CNOT}
    \bigl(a^X_{J,t},q_{J\setminus\{i\},t+s}\bigr),
    \qquad t\in\mathbb Z_\ell,
\end{equation}
while a type in $\mathcal E_Z$ represents
\begin{equation}
    \operatorname{CNOT}
    \bigl(q_{J\cup\{i\},t-s},a^Z_{J,t}\bigr).
\end{equation}
The opposite signs of the shifts follow from $H_X=\partial_3^T$ and $H_Z=\partial_2$. Each polynomial occurs in three contact families in each Pauli sector, giving
\begin{equation}
    |\mathcal E_X|+|\mathcal E_Z|
    =6\sum_{i=1}^4 |S_i|.
\end{equation}
Thus there are 96 contact types when every polynomial has weight four, independently of $\ell$.

\begin{procedure}[UQ Syndrome Extraction Circuit Construction]
    \leavevmode
    \begin{enumerate}
          \item Construct the contact types $\mathcal E=\mathcal E_X\cup\mathcal E_Z$. Allocate one ancilla for each of the $4\ell$  checks in each Pauli sector, retaining all   checks, including dependent rows.  Prepare the $X$ ancillas in $\ket{+}$ and the $Z$ ancillas in $\ket{0}$.

   \item Assign each contact type $e\in\mathcal E$ a layer variable $c_e\in\{0,\ldots,15\}$. The cyclic shift is a bijection, so the CNOTs of each contact type use every data qubit in its data sector and every ancilla in its check summand exactly once. Two types sharing a data sector or a check summand would therefore use each shared qubit twice if assigned to the same layer. For distinct $e,f\in\mathcal E$ that share either set, require
\begin{equation}
    c_e\ne c_f.
\end{equation}
    \item For physical $X$ and $Z$ checks $a,b$, define
    \begin{equation}
        O_{ab}
        =\operatorname{supp}(H_{X,a})
         \cap\operatorname{supp}(H_{Z,b}).
    \end{equation}
    Let $t_X(a,q)$ and $t_Z(b,q)$ denote the layers of their contacts with qubit $q$. Impose
    \begin{equation}
        K_{ab}:=
        \sum_{q\in O_{ab}}
        \mathbf 1\{t_X(a,q)<t_Z(b,q)\}
        =0\pmod 2.
        \label{Eq:commutation}
    \end{equation}
    These constraints cancel the additional  ancilla-to-ancilla couplings induced by interleaving opposite-direction CNOTs.

    \item Fix finite sets $\mathcal L_X,\mathcal L_Z$ of  nontrivial logical representatives and a target circuit distance $d_0$. For each check summand, enumerate the $\binom{12}{2}=66$ choices for the final two contact types. Each choice determines $\ell$ translated two-qubit hook supports $h$, where $h$ is the set of data qubits involved in the final two CNOTs of a check measurement, to which a single ancilla error can propagate.

    Reject a choice if a hook support $h$ is contained in the support of a logical $L$ of the same Pauli type and
    \begin{equation}
        1+|L\setminus h|<d_0.
    \end{equation}
    Also reject a choice, or a pair of choices, if two disjoint hook supports $h_1,h_2$ from distinct ancillas satisfy
    \begin{align}
        h_1\cup h_2&\subseteq L,\\
        2+|L\setminus(h_1\cup h_2)|&<d_0.
    \end{align}
    Require the final two contacts on every check summand to be a surviving choice, with  compatible choices on different summands.
  \item Encode all of the above constraints as  a Boolean satisfiability problem and then run a SAT solver. A satisfying assignment specifies a layer $c_e$ for each contact type, with the final two contacts in each check family satisfying the single-hook and two-hook exclusions above.

\item Extend this satisfying assignment to the entire circuit by placing the $\ell$ cyclic shifts of contact type $e$ in layer $c_e$.
    \end{enumerate}
\end{procedure}

\section{Fast Surgery}
\label{sec:surgery}
\subsection{Fault tolerance proofs}
 Consider a CSS code associated with a 5-term chain complex $C_\bullet$ over $\mathbb{F}_2$ given by
\begin{equation}
    C_4 \xrightarrow{\partial_4^C} C_3 \xrightarrow{H_X^T} C_2\xrightarrow{H_Z}C_1\xrightarrow{\partial_1^C}C_0.
\end{equation}
Additionally, consider a 4-term ancilla complex $A_\bullet$ equipped with an attachment map $\Gamma$ as described in Appendix \ref{app:preliminaries}. We assume $\operatorname{im}\partial_3^A=\ker\partial_2^A$, meaning $H_2(A_\bullet)=0$, as well as $H_3(A_\bullet)\cong \mathbb{F}_2$ generated by $[h]$, with $h\in A_3$ such that $\overline\Gamma_3([h])=[L]$ for a target $[L]\in H_2(C_\bullet)$. Here $\overline\Gamma_3$ is the map on homology induced by $\Gamma_3$. We choose the physical representative $L=\Gamma_3h$ and fix a linear map
\begin{equation}
    S:A_2\longrightarrow A_3,
    \qquad
    \left.\partial_3^A S\right|_{\ker\partial_2^A}
    =\operatorname{id}_{\ker\partial_2^A},
    \label{eq:readout-section}
\end{equation}
whose restriction to $\ker\partial_2^A$ exists by exactness at $A_2$ and which is extended arbitrarily to the rest of $A_2$. The fast surgery algorithm we consider is that of Baspin et al., except that we consider measuring the native X stabilizers during the merged round as well as the added ones\ \cite{baspin2025fast}. In particular, the $X$-type measurement procedure whose fault tolerance we will prove is the following:
\begin{enumerate}
    \item Perform one round of syndrome extraction in the base code in both bases.
    \item Initialize carrier qubits represented by basis elements of $A_2$ in $|0\rangle$. For each of $r$ consecutive rounds, prepare the meter qubits represented by basis elements of $A_3$ in $|+\rangle$ and measure the merged $X$ stabilizers given by the boundary map of the corresponding cone code,
    \begin{equation}
        \tilde{H}_X^T=\begin{pmatrix}
          \partial_3^A & 0 \\ \Gamma_3 & H_X^T 
        \end{pmatrix}.
    \end{equation}
    The native $X$ checks are extracted in every merged round, with their measurement ancillas prepared in each round. Retain the same carrier qubits throughout the merged block, and read out the carrier qubits in the $Z$ basis only after its final round.
    \item Perform one round of native syndrome extraction in both bases. For a valid carrier $Z$-readout bit string $b\in\ker\partial_2^A$, $Sb$ selects a product of added $X$ checks with carrier support $b$ by Eq.~\ref{eq:readout-section}.  The merged $X$ measurements result in the joint state being an eigenstate of this product, so applying this product acts by a sign. The part of this product acting on the carriers maps the basis state $|b\rangle$ to the all-zero carrier state, and the part acting on the data applies an $X$-type Pauli with support $\Gamma_3Sb$. Thus, the data in branch $b$ have this $X$ byproduct relative to the all-zero branch.
\end{enumerate}
To be more explicit about what is meant by fault tolerance in this case, consider the following definition.
\begin{definition}[Phenomenological fault distance]
\label{def:fault_dist}
Consider a logical measurement protocol under phenomenological noise, and let a fault consist of data Pauli errors and measurement errors occurring during the protocol. The phenomenological fault distance $d_{\mathrm{fault}}$ is the minimum number of faults which can either produce a nontrivial logical error on a protected output logical qubit or flip the reported logical measurement outcome without triggering any detector.
\end{definition}
With this, we can now state the theorems. 
\begin{definition}[Quotient-overlap profile]
We define
\begin{equation}
    \eta_\Gamma: C_2 \rightarrow\mathbb{N} \qquad \eta_\Gamma(q)=\min_{c \in A_2}|\Gamma_3^Tq+(\partial_3^A)^Tc|
\end{equation}
\end{definition}
\begin{definition}[d-good single Pauli ancilla complex]
We say that a four-term chain complex $A_\bullet$ is a d-good single Pauli ancilla complex if the following conditions hold:
\begin{enumerate}
    \item $\text{im }\partial_3^A=\text{ker }\partial_2^A$,
    \item $H_3(A_\bullet) \cong \mathbb{F}_2$
    \item $A_\bullet$ has cosystolic distance at least d.
\end{enumerate}  
\end{definition}
\begin{theoremrepeat}{thm:informal_fast}
\label{thm:fault-distance}
Consider a 4-term chain complex $A_\bullet$ equipped with an associated degree-1 chain map $\Gamma:A_\bullet \rightarrow C_\bullet $  where $C_\bullet$ is a five-term chain complex, with the latter understood as a CSS code with qubits on $C_2$. Fix an integer $r\geq1$. Assume the following conditions hold:
\begin{enumerate}
    \item The CSS code associated to $C_\bullet$ has distance $d$.
    \item $A_\bullet$ is a $\lceil d/r\rceil$-good single Pauli ancilla complex
    \item Letting $h$ be a representative of the nontrivial homology class of $H_3(A_\bullet)$, we have $\overline{\Gamma}_3([h])=[L]\in H_2(C_\bullet)$, where $\overline{\Gamma}_3$ is the map induced on homology by $\Gamma_3$.
    \item cone$(\Gamma)$ satisfies $d_X^{\operatorname{cone}}\geq d$
    \item $H_X$ has nondecreasing $(d,f)$-soundness such that $f(d-1)=r_0$. Then assume that for all $q \in C_2$ such that $|q|=|q|^{\text{red}}$ and $|q| \leq r_0$, we have that
\begin{equation}
        \label{eq:gamma_condition}
        \eta_{\Gamma}(q) \leq \frac{2}{r}|q|+|H_Xq|
    \end{equation}
. 
\end{enumerate}
Then the fast surgery procedure with $r$ consecutive merged rounds measures $[L]$; assuming one perfect native boundary round before and after the merged block, the procedure has fault distance $d_{\mathrm{fault}}\geq d$.
\end{theoremrepeat}
For the statement of the second theorem, we will use the following notation
\begin{equation}
\Phi(E)=\min_{s\in\mathcal S}|E+s|.
\end{equation}
\begin{theoremrepeat}{thm:informal_noisy}
\label{thm:exrec-correction}
Consider a four-term chain complex $A_\bullet$ equipped with an associated degree-$1$ chain map $\Gamma:A_\bullet\rightarrow C_\bullet$, where $C_\bullet$ is a five-term chain complex, with the latter understood as a CSS code with qubits on $C_2$. Assume all the conditions of Theorem \ref{thm:fault-distance} hold for the chosen repetition count $r$. In addition, we assume that
\begin{align}
    d_{SS}^X=d_{SS}^Z=\infty,\qquad 2F_{H_X}(u)\leq u, \\ 
    2F_{H_Z}(u)\leq u,   \qquad 0\leq u\leq d-1.
    \label{eq:half-syndrome-soundness}
\end{align}
Let $t=\left\lfloor\frac{d-1}{2}\right\rfloor$. Then the fast-surgery procedure with $r$ consecutive merged rounds and one noisy native syndrome extraction round before and after the merged block is a fault-tolerant measurement rectangle for $[L]$. In particular, there exists a decoder such that every actual fault history satisfying
\begin{equation}
    \Phi(e_{\mathrm{in}})+|F|\leq t
\end{equation}
is decoded as the ideal projective measurement of $[L]$ on the ideally decoded input, produces no logical error on the output or on any spectator logical qubit, and leaves a decoded outgoing residual satisfying
\begin{equation}
\min_{s\in\mathcal S,\,b\in\mathbb F_2}
    \left|e_{\mathrm{out}}^{\mathrm{dec}}+s+bL\right|
    \leq |F_{\mathrm{out}}|.
\end{equation}
Here $F$ includes faults in all $r$ merged rounds, the intervening data fault locations, and the preparation, readout, and boundary rounds. The error $e_{\mathrm{out}}^{\mathrm{dec}}$ is the residual Pauli after the decoder's frame update, and $F_{\mathrm{out}}$ is the set of faults in the outgoing native round, including its terminal data fault location.
\end{theoremrepeat}

In contrast to Theorem \ref{thm:baspinfastsurgery},  Theorem \ref{thm:fault-distance} allows the fault distance to be preserved even if the attachment between the surgery gadget and the base code is highly non-transversal, provided that $|H_Xq|$ is large for small $|q|$; that is, when the base code has high confinement, as all of our code examples do. Theorem \ref{thm:exrec-correction} then shows that this protocol is fault-tolerant under adversarial noise with the perfect syndrome extraction hypothesis removed by assuming that the base code has sufficiently high soundness. Notably, this soundness condition is satisfied by several of the codes presented.

We now prove Theorems~\ref{thm:fault-distance} and~\ref{thm:exrec-correction}. We begin by recalling some facts about homological measurement. Let $S$ be the chosen map in Eq.~\ref{eq:readout-section}, and let $F=\Gamma_3S:A_2\rightarrow C_2$ be the frame map applied to the data block. Its right-inverse property is used only on valid ancilla readout cycles. The following is shown in the proofs given in Ref.~\cite{baspin2025fast}. We provide a proof for completeness.
\begin{lemma}
 Let $(b,x)$ be an X-type cone stabilizer. After applying the readout frame, the native Pauli $x+Fb$ is a native stabilizer, potentially multiplied by the physical representative $L$ of the measured logical.
 \label{lem:cone-stabilizer-frame}

\end{lemma}
\begin{proof}
There are $k \in C_3, a \in A_3$ such that
\begin{equation}
    (b,x)=(\partial_3^A a,H_X^Tk+\Gamma_3a),
\end{equation}
so
\begin{equation}
x+Fb=H_X^Tk+\Gamma_3(a+S\partial_3^Aa).
\end{equation}
Then, we note that $a+S\partial_3^Aa$ is an $A_3$ cycle, and since $H_3(A_\bullet)\cong\langle h \rangle$, we can choose $\epsilon \in \mathbb{F}_2, y \in A_4$ such that
\begin{equation}
a+S\partial_3^Aa=\partial_4^Ay+\epsilon h.
\end{equation}
The chain map identity then gives
\begin{equation}
x+Fb=H_X^T(k+\Gamma_4y)+\epsilon L,
\end{equation}
and after the measurement of $[L]$, both terms have trivial action on the base code.
\end{proof}
\begin{proposition}[Requested outcome error conditions]
\label{Prop:outcome_conditions}
Assume that some undetected fault history has weight $W<d$ and flips the outcome of the logical being measured during the fast surgery procedure with $r$ merged rounds referred to in Theorem \ref{thm:fault-distance}. Then, there are
\begin{equation}
    k_i \in C_3, \qquad a_i \in A_3, \qquad 1\leq i\leq r,
\end{equation}
representing native record faults and added $X$ check measurement faults in each merged round, where $i$ labels the merged round. There are also data faults $e_0,\dots,e_r\in C_2$ before, between, and after the merged rounds. Write
\begin{align}
    u_i&=\sum_{j=0}^{i-1}e_j, \qquad
    v_i=\sum_{j=i}^{r}e_j, \\
    D&=\sum_{j=0}^{r}|e_j|.
\end{align}
For every $1\leq i\leq r$, we have
\begin{align}
k_i&=H_Xu_i \label{eq:u_syn} \\
\Gamma_4^Tk_i + (\partial_4^A)^Ta_i&=0 \label{eq:meta-consistency} \\
H_X(u_i+v_i)&=0\label{eq:u-v detector} \\
L^Tu_i+h^Ta_i&=1 \label{eq:logical-flip}
\end{align}
and
\begin{equation}
\label{Eq:weight}
    D+\sum_{i=1}^{r}(|a_i|+|k_i|) \leq W.
\end{equation}
Moreover, $|u_i|+|v_i|\leq D$ for every $i$.
\end{proposition}
\begin{proof}
For data and carrier Paulis, only the $Z$ component affects the $X$-check outcomes, so we work in that sector. Since the pre-merge round has perfect syndrome extraction, if an error $e$ occurs before this round, it must have $H_Xe=0$; it is either a stabilizer or a nontrivial logical of the base code, and in the latter case we would have $|e| \geq d$, which contradicts our assumption that the fault history has $W<d$. Thus, we can ignore errors occurring before the pre-merge round. Let $e_0$ be the net native data error after this round and before the first merged round, let $e_j$ for $1\leq j<r$ be the net native data error between merged rounds $j$ and $j+1$, and let $e_r$ be the net native data error after the final merged round but before the final native syndrome extraction round. Then $u_i$ and $v_i$ represent the cumulative native data errors before and after merged round $i$, respectively. Eq. \ref{eq:u_syn} follows from the native stabilizer detectors being silent between the perfect pre-merge round and every merged round. Eq. \ref{eq:u-v detector} similarly follows immediately from the post-merge detector having no measurement faults and being silent. Letting $p_i \in A_2$ represent the cumulative $Z$ error on the carriers before merged round $i$, the deviation of the added $X$ check record from its fault-free value is
 \begin{equation}
    \epsilon_i=\Gamma_3^Tu_i+(\partial_3^A)^Tp_i+a_i.
 \end{equation}
The corresponding spatial detector is
 \begin{align}
    D_{A,i}&=\Gamma_4^T(H_Xu_i+k_i)\notag\\
    &\quad +(\partial_4^A)^T\bigl(\Gamma_3^Tu_i+(\partial_3^A)^Tp_i+a_i\bigr).
 \end{align}
 Using the fact that $(\partial_4^A)^T\Gamma_3^T=\Gamma_4^TH_X$ from the chain map relations, this reduces to
  \begin{equation}
    D_{A,i}=\Gamma_4^Tk_i+(\partial_4^A)^Ta_i,
 \end{equation}
 so silence of this detector reduces to Eq. \ref{eq:meta-consistency}. Silence of the temporal detectors for the added checks implies $\epsilon_i=\epsilon_{i-1}$ for $2\leq i\leq r$. Consequently, if the requested logical parity from the first merged round is flipped, then $h^T\epsilon_i=1$ in every merged round. We then use that $h^T(\partial_3^A)^Tp_i=(\partial_3^Ah)^Tp_i=0$ and $h^T\Gamma_3^T=(\Gamma_3h)^T=L^T$ to obtain Eq. \ref{eq:logical-flip}. Eq. \ref{Eq:weight} follows because the data faults in distinct intervals and the measurement faults in distinct rounds occur at distinct locations, and we assumed that the fault history has weight $W$. Carrier faults can only increase this weight. Finally, the triangle inequality gives $|u_i|+|v_i|\leq\sum_{j=0}^{r}|e_j|=D$.
\end{proof}
\begin{lemma}
    Under the assumptions of Theorem \ref{thm:fault-distance}, there is no solution to the criteria of Proposition \ref{Prop:outcome_conditions}.
    \label{lem:no-outcome-flip}
\end{lemma}
\begin{proof}
 For each $1\leq i\leq r$, choose a $q_i \in C_2$ such that $H_Xq_i=H_Xu_i$, $|q_i|=|q_i|^{\text{red}}$. Since $|H_Xq_i|=|k_i|<d$, by the soundness assumption we have
 \begin{equation}
     |q_i| \leq f(d-1)=r_0.
 \end{equation}
 Eq. \ref{eq:u-v detector} implies that $H_Xv_i=H_Xu_i$, so $|u_i|,|v_i|\geq|q_i|$. In particular,
 \begin{equation}
     2|q_i|\leq |u_i|+|v_i|\leq D.
     \label{eq:round-filling-bound}
 \end{equation}
 We have that $\ell_i=u_i+q_i$ is a native cycle. Suppose $L^T\ell_i=1$ for some $i$, so that $\ell_i$ is a native nontrivial logical. Thus,
 \begin{equation}
 \label{eq:u_v_lower_bound}
    |u_i|+|q_i| \geq d.
 \end{equation}
But since $|v_i|\geq|q_i|$, we have that
\begin{equation}
    W\geq D\geq |u_i|+|v_i|\geq |u_i|+|q_i|\geq d.
\end{equation}
This contradicts our fault weight assumption. It remains to consider the case $L^T\ell_i=0$ for every $i$. Setting $z_i=a_i+\Gamma_3^Tq_i$, we have that
\begin{align}
(\partial_4^A)^Tz_i
&=(\partial_4^A)^Ta_i+(\Gamma_3\partial_4^A)^Tq_i\notag\\
&=(\partial_4^A)^Ta_i+\Gamma_4^TH_Xq_i\notag\\
&=(\partial_4^A)^Ta_i+\Gamma_4^Tk_i=0,
\end{align}
by the chain map relations and Eq. \ref{eq:meta-consistency}. Additionally,
\begin{equation}
h^Tz_i=h^Ta_i+h^T\Gamma_3^Tq_i=h^Ta_i+L^Tq_i=1
\end{equation}
using Eq. \ref{eq:logical-flip} and $L^T\ell_i=0$, so $L^Tu_i=L^Tq_i$. Thus $z_i$ is a nonzero cohomology class, so
\begin{equation}
    d_A\leq |a_i+\Gamma_3^Tq_i+(\partial_3^A)^Tc|
\end{equation}
for all $c\in A_2$. This implies
\begin{equation}
    |a_i|\geq d_A-\eta_\Gamma(q_i).
\end{equation}
So in particular
\begin{align}
    W&\geq D+\sum_{i=1}^{r}(|a_i|+|k_i|)\notag\\
    &\geq D+rd_A+\sum_{i=1}^{r}\bigl(|H_Xq_i|-\eta_\Gamma(q_i)\bigr)\notag\\
    &\geq D+rd_A-\frac{2}{r}\sum_{i=1}^{r}|q_i|\notag\\
    &\geq rd_A\geq d,
\end{align}
where we use Eq. \ref{eq:gamma_condition}, Eq. \ref{eq:round-filling-bound}, and the assumption that the cosystolic distance satisfies $rd_A\geq d$. This contradicts $W<d$.
\end{proof}
\begin{proposition}[Spectator logical error condition]
 Under the assumptions of Theorem \ref{thm:fault-distance}, assume that there is some undetectable fault history of weight $W$ which produces a logical error on one of the unmeasured logical qubits. Then $W\geq d.$
 \label{Prop:spectator_conditions}
\end{proposition}
\begin{proof}
First consider the $X$ sector.  Let $x\in C_2$ be the net native data error accumulated throughout the merged block before application of the readout frame, and let $b\in A_2$ be the effective carrier readout error, including accumulated carrier $X$ errors and final readout faults. Silence of the readout and outgoing-syndrome detectors gives
\begin{equation}
    \partial_2^A b=0,
    \qquad
    H_Z(x+Fb)=0.
\end{equation}
We then use that $H_ZFb=H_Z\Gamma_3Sb=\Gamma_2\partial_3^ASb=\Gamma_2b$ to conclude that $H_Zx+\Gamma_2b=0$.  Thus $(b,x)$ is an $X$ normalizer of $\operatorname{Cone}(\Gamma)$, with
\begin{equation}
    |x|+|b|\leq W.
\end{equation}
If $(b,x)$ is a nontrivial cone logical, then assumption~(4) gives
\begin{equation}
    W\geq |x|+|b|
      \geq d_X^{\operatorname{Cone}(\Gamma)}
      \geq d.
\end{equation}
Otherwise, $(b,x)$ is a cone stabilizer.  By Lemma \ref{lem:cone-stabilizer-frame}, the Pauli remaining after application of the readout frame satisfies
\begin{equation}
    x+Fb\in\operatorname{im}H_X^T+\langle L\rangle .
\end{equation}
It therefore acts trivially on every unmeasured logical qubit.  Hence an $X$-type spectator logical error is possible only in the first case, which already requires $W\geq d$. Now consider the $Z$ sector.  Let $z\in C_2$ be the net native $Z$ error accumulated throughout the history and remaining at the output.  The readout frame is $X$-type and therefore does not modify $z$.  Since the outgoing syndrome round is perfect and the fault history is undetected, we have $H_Xz=0.$ If $z$ acts nontrivially on an unmeasured logical qubit, it is a nontrivial native $Z$ logical.  Consequently,
\begin{equation}
    W\geq |z|\geq d_Z\geq d.
\end{equation}
Thus every undetectable fault history producing a spectator logical error has weight at least $d$.
\end{proof}
\begin{proof}[Proof of Theorem~\ref{thm:fault-distance}] That the fault-free surgery procedure measures $[L]$ follows from the homological-measurement construction of Baspin et al.\ \cite{baspin2025fast} and the identity $\overline{\Gamma}_3([h])=[L]$.

By Proposition \ref{Prop:outcome_conditions} and Lemma \ref{lem:no-outcome-flip}, no undetected fault history of weight less than $d$ can flip the reported measurement outcome.  By Proposition \ref{Prop:spectator_conditions}, no such history can induce a nontrivial logical error on an unmeasured output logical qubit.  These exhaust the protected failure modes, and therefore $d_{\mathrm{fault}}\geq d.$

\end{proof}
We now move on to the proof of Theorem~\ref{thm:exrec-correction}. We first prove a general measurement error cleaning lemma.
\begin{lemma}[Native round cleaning]
\label{lemma:collar-reduction}
Let $H_X,H_Z$ be the native syndrome maps of a CSS code with $d_{SS}^X=d_{SS}^Z=\infty$, and assume
\begin{equation}
    2F_{H_X}(\left\lfloor\frac{u}{R}\right\rfloor) \leq u,
    \qquad
    2F_{H_Z}(\left\lfloor\frac{u}{R}\right\rfloor)\leq u,
    \qquad
    0\leq u\leq d-1.
    \label{eq:cleaning-soundness}
\end{equation}
Consider $R\geq1$ native syndrome extraction rounds. Let $E_i=X(x_i)Z(z_i)$ denote the physical data errors occurring before round $i$, let $E_{R+1}=X(x_{R+1})Z(z_{R+1})$ denote the data error occurring after round $R$, and let $m_i^X,m_i^Z$ denote the $X$- and $Z$-check measurement errors in round $i$. Let $P=X(p_X)Z(p_Z)$ be a separate pre-existing Pauli error of arbitrary weight. Suppose
\begin{equation}
    M=\sum_{i=1}^R\left(|m_i^X|+|m_i^Z|\right)<d
\end{equation}
and all temporal and metacheck detectors are silent. Then the history is equivalent to a history with $ {m_i^X}'={m_i^Z}'=0,  1\leq i\leq R,$ and $ E_i'=0, 2\leq i\leq R,$ whose boundary round errors satisfy
\begin{equation}
    |E_1'|+|E_{R+1}'|
    \leq
    \sum_{i=1}^{R+1}|E_i|+M.
    \label{eq:cleaning-nonexpansion}
\end{equation}
\end{lemma}

\begin{proof}
Silence of the temporal detectors implies that all raw native records are constant in time, so there are syndromes $s_X,s_Z$ such that
\begin{align}
    H_X\left(p_Z+\sum_{r=1}^i z_r\right)+m_i^X&=s_X,\\
    H_Z\left(p_X+\sum_{r=1}^i x_r\right)+m_i^Z&=s_Z,
    \qquad 1\leq i\leq R.
    \label{eq:silent-native-records}
\end{align}
Silence of the metacheck detectors and $d_{SS}^X=d_{SS}^Z=\infty$ imply $s_X\in \text{im}H_X,s_Z\in \text{im}H_Z$. Consequently, $m_i^X\in\text{im}H_X,m_i^Z\in\text{im}H_Z$ for every $i$. Choose $j$ minimizing $|m_j^X|+|m_j^Z|$. Then
\begin{equation}
    |m_j^X|+|m_j^Z|
    \leq
    \left\lfloor\frac{M}{R}\right\rfloor.
\end{equation}
By Eq.~\ref{eq:cleaning-soundness}, there are $q_X,q_Z\in C_2$ such that
\begin{align}
    H_Zq_X&=m_j^Z, \qquad 
    2|q_X|\leq R|m_j^Z|,\\
    H_Xq_Z&=m_j^X,
   \qquad  2|q_Z|\leq R|m_j^X|.
\end{align}
Let  $Q=X(q_X)Z(q_Z).$ Since overlap between the $X$ and $Z$ components contributes only one physical Pauli error,
\begin{equation}
    |Q|\leq |q_X|+|q_Z|.
\end{equation}
Hence
\begin{equation}
    2|Q|
    \leq R|m_j^X|+R|m_j^Z|
    \leq M.
    \label{eq:cleaning-filling}
\end{equation}
Set all primed measurement errors to zero, set $E_i'=0$ for $2\leq i\leq R$, and define
\begin{align}
    E_1'&=\sum_{i=1}^jE_i+Q,\\
    E_{R+1}'&=Q+\sum_{i=j+1}^{R+1}E_i.
\end{align}
The $Z$ component of $P+E_1'$ is $p_Z+\sum_{i=1}^jz_i+q_Z$, and therefore
\begin{equation}
    H_X\left(p_Z+\sum_{i=1}^jz_i+q_Z\right)
    =
    H_X\left(p_Z+\sum_{i=1}^jz_i\right)+m_j^X
    =
    s_X.
\end{equation}
Similarly, the $X$ component satisfies
\begin{equation}
    H_Z\left(p_X+\sum_{i=1}^jx_i+q_X\right)
    =
    H_Z\left(p_X+\sum_{i=1}^jx_i\right)+m_j^Z
    =
    s_Z.
\end{equation}
Thus every repaired native round reproduces the original pair of raw syndrome records. Moreover,
\begin{equation}
    E_1'+E_{R+1}'=\sum_{i=1}^{R+1}E_i,
\end{equation}
so the outgoing Pauli is unchanged. Finally, using physical Pauli weight throughout,
\begin{equation}
    |E_1'|+|E_{R+1}'|
  \leq \sum_{i=1}^{R+1}|E_i|+2|Q| \leq
    \sum_{i=1}^{R+1}|E_i|+M,
\end{equation}
which proves Eq.~\ref{eq:cleaning-nonexpansion}.
\end{proof}
The assumption Eq.~\ref{eq:half-syndrome-soundness} is Eq.~\ref{eq:cleaning-soundness} for one round. Hence Lemma~\ref{lemma:collar-reduction} applies with $R=1$ to each of the two boundary rounds in Theorem~\ref{thm:exrec-correction}. Note that the division of errors between $e_1$ and $P$ is purely notational; it permits $P$ to contain the potentially large frame produced by destructive ancilla readout. We now define the decoder used in the proof. Let $\rho$ denote the complete collection of all boundary round, all $r$ merged round, and carrier readout measurement records. A history $g$ explaining $\rho$ consists of an incoming Pauli error $e_{\mathrm{in}}(g)$ and a set of phenomenological faults $F(g)$, including data faults between merged rounds. Define
\begin{equation}
    \omega(g)=\Phi(e_{\mathrm{in}}(g))+|F(g)|
\end{equation}
and
\begin{equation}
    \mathcal A_t(\rho)
    =
    \left\{
        g:g\text{ explains }\rho,\quad \omega(g)\leq t
    \right\}.
\end{equation}
For a history $g$ explaining $\rho$, let $ \chi_L(g)\in\mathbb F_2$ denote the change in the logical measurement parity taken from the first merged round caused by the faults in $g$. In the perfect native round form of Proposition \ref{Prop:outcome_conditions}, it is given by
\begin{equation}
    \chi_L(g)=L^Tu_1(g)+h^Ta_1(g).
\end{equation}
Let $\lambda_{\mathrm{raw}}(\rho)$ be the logical parity computed from the raw added check outcomes in the first merged round. The carrier-readout outcomes determine the readout frame, and all merged-round records are used to select an explaining history. The reference round is fixed for every history; equality of the parity deviations across rounds is used only for histories with silent temporal detectors. If $\mathcal A_t(\rho)\neq\varnothing$, let $m_{\mathrm{out}}(g)$ denote the measurement-error word in the single outgoing native round of a history $g$, and choose
\begin{equation}
    \widehat g
    \in
    \underset{g\in\mathcal A_t(\rho)}{\operatorname{argmin}}
    |m_{\mathrm{out}}(g)|,
    \label{eq:minimum-outgoing-history}
\end{equation}
using a fixed rule to break ties. Note that $m_{\mathrm{out}}=(m_{\mathrm{out}}^X,m_{\mathrm{out}}^Z)$, so the minimization is over both CSS sectors. Since the terminal data fault location does not affect $\rho$, the chosen history is taken to have no terminal data fault. Let $e_{\mathrm{out}}(g)$ denote the output Pauli determined by a history, after propagation of the carrier-readout frame and immediately after the outgoing native round.  The decoder uses the Pauli frame update
\begin{equation}
    \mathcal R(\rho)=e_{\mathrm{out}}(\widehat g)
    \label{eq:history-frame}
\end{equation}
and reports
\begin{equation}
    \lambda_{\mathrm{dec}}(\rho)
    =
    \lambda_{\mathrm{raw}}(\rho)+\chi_L(\widehat g).
\end{equation}
All additions are in $\mathbb F_2$. If $\mathcal A_t(\rho)$ is empty, the decoder may return arbitrary outputs, since the theorem makes no assertion in this case.  At the output, $\Phi$ will be understood with respect to the post-measurement stabilizer group generated by the native stabilizers together with the physical representative $L$ of the measured logical.

\begin{lemma}
\label{lemma:record-consistency}
Let $\rho$ be a raw measurement history for which $\mathcal A_t(\rho)$ is nonempty. Then, for every pair $g,g'\in\mathcal A_t(\rho)$,
\begin{equation}
    \chi_L(g)=\chi_L(g').
\end{equation}
\end{lemma}
\begin{proof}
Choose representatives of the incoming errors associated to $g$ and $g'$ having weights $\Phi(e_{\mathrm{in}}(g))$ and $\Phi(e_{\mathrm{in}}(g'))$, respectively. Since the two histories produce the same raw measurement record, their sum is a fault history for which all detectors are silent. The weight charged to the fault budget is at most
\begin{equation}
    \omega(g)+\omega(g')
    \leq 2t
    \leq d-1.
\end{equation}
In particular, the total measurement-error weight in either native round is less than $d$. Equation~\ref{eq:half-syndrome-soundness} supplies the soundness assumption of Lemma~\ref{lemma:collar-reduction} with $R=1$. We therefore apply Lemma~\ref{lemma:collar-reduction} separately to the incoming and outgoing native rounds of the comparison history. The resulting history has perfect syndrome extraction in both native rounds and no greater weight charged to the fault budget. Cleaning preserves the raw record in each native round and the net data Pauli entering the first merged round.

Truncate the cleaned comparison history immediately after its perfect outgoing native round. Its first-round parity response is still $\chi_L(g)+\chi_L(g')$. Since the truncated history has weight less than $d$ and all its detectors are silent, Theorem~\ref{thm:fault-distance} for $r$ merged rounds implies that it cannot flip the requested measurement result. It follows that
\begin{equation}
    \chi_L(g)=\chi_L(g').
\end{equation}
\end{proof}

We next bound the weight of the error on the outgoing native round.
\begin{lemma}
\label{lemma:output-validity}
Let $g\in\mathcal A_t(\rho)$, and let $F_{\mathrm{out}}(g)$ be the faults in the outgoing native round, including the terminal data fault location. Immediately before that location, the residual after the frame update agrees modulo $\mathcal S+\langle L\rangle$ with a data Pauli $q$ of weight at most $|m_{\mathrm{out}}(g)|$. Including the terminal data error therefore gives
\begin{equation}
    \Phi\left(e_{\mathrm{out}}(g)+\mathcal R(\rho)\right)
    \leq |F_{\mathrm{out}}(g)|.
\end{equation}
\end{lemma}
\begin{proof}
Write
\begin{equation}
    m=m_{\mathrm{out}}(g),
    \quad
    \widehat m=m_{\mathrm{out}}(\widehat g),
    \quad
    k=m+\widehat m,
    \quad
    M=|k|,
\end{equation}
where the measurement-error vectors contain both CSS sectors. Since $\widehat g$ minimizes the outgoing measurement-error weight over $\mathcal A_t(\rho)$ and $g\in\mathcal A_t(\rho)$, $|\widehat m|\leq |m|$. Hence
\begin{equation}
    M\leq |m|+|\widehat m|
    \leq 2|m|
    \leq 2t
    \leq d-1.
    \label{eq:comparison-record-weight}
\end{equation}

Since $g$ and $\widehat g$ have the same raw measurement record, the comparison $g+\widehat g$ has silent detectors. Apply Lemma~\ref{lemma:collar-reduction} with $R=1$ to its outgoing native round. Let $q$ be the data Pauli with native syndrome $k$ produced by the lemma. Then $2|q|\leq M$, and therefore
\begin{equation}
    |q|\leq \frac{M}{2}\leq |m|.
    \label{eq:outgoing-q-bound}
\end{equation}

Choose minimum-weight representatives of the incoming errors of $g$ and $\widehat g$. Since the measurement-error weight in the incoming native round of the comparison is at most $2t<d$, apply Lemma~\ref{lemma:collar-reduction} with $R=1$ to that round as well. Cleaning each native round preserves its raw syndrome record and the net data Pauli across the round. The resulting comparison history has perfect native syndrome extraction before and after the $r$-round merged block, with no greater weight charged to the fault budget. In particular,
\begin{equation}
    W_{\mathrm{clean}}
    \leq
    \omega(g)+\omega(\widehat g)
    \leq 2t<d.
\end{equation}

Let
\begin{equation}
    P=E_-(g),
    \qquad
    \widehat P=E_-(\widehat g),
\end{equation}
where $E_-(g)$ and $E_-(\widehat g)$ are the predicted Paulis immediately after the outgoing native syndrome extraction and before the terminal data fault location. Truncate the cleaned comparison immediately after its perfect outgoing native round and before the outer-boundary round error introduced by the cleaning lemma. This preserves detector silence and can only decrease the weight. By the $R=1$ construction of Lemma~\ref{lemma:collar-reduction}, the Pauli at this perfect output boundary round is $P+\widehat P+q$ and has trivial native syndrome. By the $X$-sector argument in the proof of Proposition~\ref{Prop:spectator_conditions}, its $X$ component lies in $\operatorname{im}H_X^T+\langle L\rangle$. The Pauli correction determined by the carrier readout is $X$-type, so the $Z$ component of $P+\widehat P+q$ comes entirely from data errors counted in $W_{\mathrm{clean}}$. Its weight is therefore less than $d_Z$, and its trivial native syndrome implies that it is a native stabilizer. Thus
\begin{equation}
    P+\widehat P+q
    \in\mathcal S+\langle L\rangle.
    \label{eq:perfect-boundary-stabilizer}
\end{equation}
Since $\widehat g$ has no terminal data fault, $\mathcal R(\rho)=\widehat P$. Thus the residual $P+\mathcal R(\rho)$ immediately before the terminal data fault location agrees with $q$ modulo $\mathcal S+\langle L\rangle$, with $|q|\leq |m_{\mathrm{out}}(g)|$ by Eq.~\eqref{eq:outgoing-q-bound}. Since $\Phi$ is evaluated modulo this group,
\begin{equation}
    \Phi\left(P+\mathcal R(\rho)\right)
    \leq |q|
    \leq |m|.
    \label{eq:preterminal-residual}
\end{equation}

Finally, let $e_{\mathrm{term}}(g)$ be the data error after the outgoing native round. Since it is not visible in $\rho$, it passes directly to the output, so $e_{\mathrm{out}}(g)=P+e_{\mathrm{term}}(g)$. Thus
\begin{align}
    \Phi\left(e_{\mathrm{out}}(g)+\mathcal R(\rho)\right)
    &\leq
    \Phi\left(P+\mathcal R(\rho)\right)
    +|e_{\mathrm{term}}(g)|\\
    &\leq |m|+|e_{\mathrm{term}}(g)|\\
    &\leq |F_{\mathrm{out}}(g)|,
\end{align}
which proves the result.
\end{proof}

\begin{proof}[Proof of Theorem~\ref{thm:exrec-correction}]
Let $g$ be the actual fault history with raw measurement record $\rho$, and suppose that
\begin{equation}
    \Phi(e_{\mathrm{in}}(g))+|F(g)|\leq t.
\end{equation}
Then $g\in\mathcal A_t(\rho)$, so the decoder selects a history $\widehat g\in\mathcal A_t(\rho)$. By Lemma~\ref{lemma:record-consistency}, $\chi_L(\widehat g)=\chi_L(g)$. Thus the decoded outcome agrees with the outcome of measuring $[L]$ on the ideally decoded input.

Before the decoder's frame update, the output for history $g$ is $e_{\mathrm{out}}(g)$ applied to the ideal postmeasurement state for this outcome. After the frame update, the outgoing residual is
\begin{equation}
    e_{\mathrm{out}}^{\mathrm{dec}}
    =
    e_{\mathrm{out}}(g)+\mathcal R(\rho).
\end{equation}
Lemma~\ref{lemma:output-validity} gives
\begin{equation}
    \Phi(e_{\mathrm{out}}^{\mathrm{dec}})
    \leq |F_{\mathrm{out}}(g)|
    \leq t.
\end{equation}
Thus $g$ is decoded as the ideal projective measurement of $[L]$ on the ideally decoded input and produces no logical error on any spectator logical qubit.
\end{proof}

\begin{corollary}
    \label{cor:shared-round-composition}
Let $\mathfrak R_1,\ldots,\mathfrak R_N$ be consecutive surgery rectangles satisfying the assumptions of Theorem~\ref{thm:exrec-correction} for the same target distance $d$, with $\mathfrak R_j$ using $r_j\geq1$ merged rounds, where the outgoing native round $B_j$ of $\mathfrak R_j$ is also the incoming native round of $\mathfrak R_{j+1}$. Let $G_j$ denote the fault locations strictly between the incoming and outgoing native rounds of $\mathfrak R_j$, and define
\begin{equation}
b_j=|F\cap B_j|,\qquad g_j=|F\cap G_j|.
\end{equation}
Suppose that
\begin{equation}
\Phi(e_{\mathrm{in}})+b_0+g_1+b_1\leq t
\end{equation}
and, for every $2\leq j\leq N$,
\begin{equation}
b_{j-1}+g_j+b_j\leq t.
\end{equation}
Then the decoded composite procedure implements the corresponding sequence of ideal logical measurements, induces no nontrivial logical error on any output or spectator logical qubit, and, after each rectangle $\mathfrak R_j$, leaves a decoded residual $e_j^{\mathrm{dec}}$ satisfying
\begin{equation}
\Phi(e_j^{\mathrm{dec}})\leq b_j.
\end{equation}
\end{corollary}
\begin{proof}
Theorem~\ref{thm:exrec-correction} applied to $\mathfrak R_1$ gives the correct logical measurement, no logical error, and
\begin{equation}
\Phi(e_1^{\mathrm{dec}})\leq b_1.
\end{equation}
The decoder also supplies the repaired, frame-adjusted record at $B_1$. Thus $\mathfrak R_2$ may be regarded as a truncated rectangle beginning immediately after this decoded boundary round. Equivalently, one may prepend a fault-free native round and place a minimum-weight representative of $e_1^{\mathrm{dec}}$ immediately after it. Consequently,
\begin{equation}
\Phi(e_1^{\mathrm{dec}})+g_2+b_2
\leq b_1+g_2+b_2
\leq t,
\end{equation}
so Theorem~\ref{thm:exrec-correction} applies to $\mathfrak R_2$ and gives $\Phi(e_2^{\mathrm{dec}})\leq b_2$. Iterating this argument proves the result. At step $j+1$, the faults in $B_j$ are not included in its new fault set; only the residual satisfying $\Phi(e_j^{\mathrm{dec}})\leq b_j$ is passed forward. Hence every shared-round fault is counted only once.
\end{proof}

\subsection{Surgery gadget construction}
\label{subsec:gadget_construction}
Provided that the base code has sufficient syndrome redundancy, the above theorems provide significant freedom to allow non-transversal connection between the data block and surgery gadget; the approach we present takes advantage of this freedom. Although the phenomenological surgery theorem does not require it, we will also measure the $Z$ checks during each merged round, as this will be essential for maintaining a high circuit distance. With this in mind, let us outline our desiderata for a fast surgery ancilla complex $A_\bullet$ and attachment maps $\Gamma_\bullet$. 
\begin{enumerate}
    \item $A_\bullet$ and $\Gamma_\bullet$ satisfy conditions 2-5 of Theorem \ref{thm:fault-distance} for the desired logical measurement and chosen repetition count $r$.
    \item Each dressed native $Z$ check gains at most $\delta_w$ qubits, and every added check has weight at most $w+\delta_w$.
    \item The maximum total ancilla qubit degree does not exceed the maximum total data degree.
\end{enumerate}
Additionally, we wish to be able to measure arbitrary CSS logical Paulis of weights 1 and 2 in the UQ basis with as small a number of seed ancilla complexes as possible. We will provide a general framework through which one can construct fast surgery gadgets which satisfy the above desiderata. Notably, the final gadgets are produced via numerical optimization in this framework rather than being analytically delivered. As such, the following should be understood with the perspective of characterizing a family of ancilla complexes and attachment maps which may produce useful instances when paired with a particular finite code instance and numerical optimization approach. This construction will not be asymptotically LDPC, but this does not prevent it from yielding practical finite instances. 
\begin{definition}[Two-terminal graph]
\label{def:two_terminal_graph}
A two-terminal graph is a finite connected undirected graph $G=(V,E)$ equipped with two distinct vertices $s,t\in V$, called terminals. Parallel edges are allowed, but self-loops are excluded. We call $V_{\text{int}}=V\setminus\{s,t\}$ the internal vertices and define the terminal distance by
\begin{equation}
    d_G=\operatorname{dist}_G(s,t).
\end{equation}
Let $N\in\mathbb{F}_2^{|V|\times |E|}$ denote the vertex-edge incidence matrix, with $N_{v,e}=1$ precisely when $v$ is an endpoint of $e$, and let $N_{\text{int}}$ be its restriction to the internal vertex rows.
\end{definition}

\begin{lemma}[Cosystolic distance of a graph complex]
\label{lem:graph_cosystolic_distance}
Let $G$ be a two-terminal graph. Choose a spanning family $(b_j)_{j=1}^q$ of $\ker N$, indexed by the carrier qubits, with repetitions allowed, and define
\begin{equation}
    \partial_3^A=\begin{pmatrix}b_1^T\\ \vdots\\ b_q^T\end{pmatrix}.
\end{equation}
Let the rows of $\partial_2^A\in\mathbb{F}_2^{r\times q}$ form a basis of the cycle-relation space
\begin{equation}
    \ker(\partial_3^A)^T=\left\{\lambda\in\mathbb{F}_2^q:\sum_{i=1}^q\lambda_i b_i=0\right\}.
\end{equation}
Set $\partial_4^A=N_{\text{int}}^T$ and define
\begin{align}
    A_4&=\mathbb{F}_2^{V_{\text{int}}},\qquad A_3=\mathbb{F}_2^E,\\
    A_2&=\mathbb{F}_2^q,\qquad A_1=\mathbb{F}_2^r.
\end{align}
Then
\begin{equation}
    A_\bullet:A_4\xrightarrow{\partial_4^A}A_3\xrightarrow{\partial_3^A}A_2\xrightarrow{\partial_2^A}A_1
\end{equation}
is a chain complex satisfying
\begin{equation}
    H_2(A_\bullet)=0,\qquad H_3(A_\bullet)\cong\mathbb{F}_2,
\end{equation}
and its cosystolic distance is $d_A=d_G$.
\end{lemma}
\begin{proof}
Since every $b_i$ is a cycle, $N(\partial_3^A)^T=0$, which implies $\partial_3^A\partial_4^A=0$. By construction, the rows of $\partial_2^A$ are relations among the cycles, so $\partial_2^A\partial_3^A=0$. Thus $A_\bullet$ is a chain complex. Moreover, completeness of the cycle relations gives
\begin{equation}
    \ker\partial_2^A=\left(\ker(\partial_3^A)^T\right)^\perp=\text{im}\,\partial_3^A,
\end{equation}
and hence $H_2(A_\bullet)=0$.

Since the chosen cycles span $\ker N$ and $G$ is connected,
\begin{equation}
    \text{rank}\,\partial_3^A=|E|-|V|+1.
\end{equation}
The only nonzero relation among the rows of the incidence matrix of a connected graph is their total sum. Consequently, the rows of $N_{\text{int}}$ are independent, giving $\text{rank}\,\partial_4^A=|V|-2$. Therefore,
\begin{align}
    \dim H_3(A_\bullet)&=|E|-\text{rank}\,\partial_3^A-\text{rank}\,\partial_4^A\\
    &=1.
\end{align}

Now let $a\in\ker(\partial_4^A)^T=\ker N_{\text{int}}$. Since every internal vertex has even degree in its support and  the number of odd-degree vertices is even, we have that
\begin{equation}
    Na=0\qquad\text{or}\qquad Na=e_s+e_t,
\end{equation}
where $e_s,e_t\in\mathbb{F}_2^V$ are the corresponding standard basis vectors. The first case occurs when
\begin{equation}
    a\in\ker N=\text{im}(\partial_3^A)^T.
\end{equation}
Consequently,
\begin{equation}
    d_A=\min\{|a|:a\in\mathbb{F}_2^E,\ Na=e_s+e_t\}.
\end{equation}

Every edge set with boundary $e_s+e_t$ contains an $s$--$t$ path: the connected component of its support containing $s$ must also contain $t$, since each component has an even number of odd-degree vertices. Hence every such $a$ satisfies $|a|\geq d_G$. Conversely, the indicator vector of a shortest $s$--$t$ path has boundary $e_s+e_t$ and weight $d_G$. Therefore $d_A=d_G$.
\end{proof}
Consequently, two-terminal graphs produce $\operatorname{dist}_G(s,t)$-good single Pauli ancilla complexes. The two-terminal graphs we will consider to produce the desired surgery gadgets are produced as follows.
\begin{procedure}[Path graph construction]
\label{proc:packet_paths}
\leavevmode
\begin{enumerate}
    \item Start with the path on vertices $u_0=s,u_1,\dots,u_m=t$, with edges $e_i=\{u_{i-1},u_i\}$ labelled by $\ell_i$.
    \item Replace each $e_i$ by $k_i$ parallel edges $e_{i,a}$, labelled by $p_{i,a}$ for $1\leq a\leq k_i$.
    \item Subdivide each $e_{i,a}$ into a path with edges $e_{i,a,j}=\{v_{i,a,j-1},v_{i,a,j}\}$ for $1\leq j\leq r_i$, where $v_{i,a,0}=u_{i-1}$, $v_{i,a,r_i}=u_i$, and all internal vertices are distinct. Label every $e_{i,a,j}$ by $p_{i,a}$.
\end{enumerate}
Note that for this graph, we have $dist_G(s,t)=\sum_{i}r_i$.
\end{procedure}
We now describe how to produce an attachment from the complex associated to this graph to a target logical in the base code, and characterize the properties of the resulting surgery gadget.
\begin{lemma}[Path-graph surgery gadget]
\label{lem:packet_attachment}
Let $G$ be the graph of Procedure \ref{proc:packet_paths}, with $k_i$ paths of length $r_i$ in block $i$, and let $A_\bullet$ be its complex from Lemma \ref{lem:graph_cosystolic_distance}. Let $\ell_1,\dots,\ell_m$ represent the same nontrivial target logical $[L]$, with  decompositions into  $\ell_i=\sum_{a=1}^{k_i}p_{i,a}$, having pairwise disjoint supports within each decomposition. Choose native $X$-check coefficient vectors $g_i\in C_3$ such that $\ell_i+\ell_{i+1}=H_X^Tg_i$. Define
\begin{align}
    \Gamma_3(e_{i,a,j})&=p_{i,a},\\
    \Gamma_4(v)&=\begin{cases}g_i,&v=u_i,\quad 1\leq i<m,\\0,&\text{otherwise}.\end{cases}
\end{align}
Choose each row of $\Gamma_2$ to express the corresponding row of $H_Z\Gamma_3$ in the chosen cycle generators, and each row of $\Gamma_1$ to express the corresponding row of $\partial_1^C\Gamma_2$ in the cycle-relation basis.  These choices exist and define an attachment chain map satisfying
\begin{equation}
    \overline{\Gamma}_3([h_s])=[L],\qquad d_A=\sum_{i=1}^m r_i,
\end{equation}
where $h_s\in A_3$ is the sum of the basis vectors corresponding to edges incident to $s$, that is, $h_s=\sum_{a=1}^{k_1}e_{1,a,1}$. Define $h_t=\sum_{a=1}^{k_m}e_{m,a,r_m}$ analogously at $t$.

When all displayed merged checks are extracted, the added data degree and total carrier degree are
\begin{align}
    \deg_{\text{add}}(x)
    &=\sum_{i=1}^m r_i(\ell_i)_x,\\
    \deg(c)
    &=\sum_e(\partial_3^A)_{c,e}
      +\sum_z(\Gamma_2)_{z,c}
      +\sum_b(\partial_2^A)_{b,c}. \label{eq:carrier_degree}
\end{align}
The added $X$, dressed native $Z$, and carrier-only $Z$ check weights are respectively
\begin{align}
    w_X(e_{i,a,j})&=|p_{i,a}|+|(\partial_3^A)_{:,e_{i,a,j}}|,\\
    w_Z(z)&=|(H_Z)_{z,:}|+|(\Gamma_2)_{z,:}|,\\
    w_{Z,\text{carrier}}(b)&=|(\partial_2^A)_{b,:}|.
\end{align}
Native $X$ checks are unchanged. Subdivision vertices have metacheck weight two, while transition vertices have weight
\begin{equation}
    w_M(u_i)=k_i+k_{i+1}+|g_i|.
\end{equation}
Taking maxima gives the corresponding maximum degrees and weights. If the representatives have pairwise disjoint supports, then $\max_x\deg_{\text{add}}(x)=\max_i r_i$.
\end{lemma}
\begin{proof}
Identify internal vertices and edges with their corresponding basis vectors in $A_4$ and $A_3$. At a subdivision vertex $v_{i,a,j}$, the incidence map gives
\begin{equation}
    \partial_4^A(v_{i,a,j})=e_{i,a,j}+e_{i,a,j+1}.
\end{equation}
Hence, over $\mathbb{F}_2$,
\begin{equation}
    \Gamma_3\partial_4^A(v_{i,a,j})=p_{i,a}+p_{i,a}=0=H_X^T\Gamma_4(v_{i,a,j}).
\end{equation}
At a transition vertex $u_i$, the incident edges are the final edges of the paths from $u_{i-1}$ and the initial edges of the paths to $u_{i+1}$, so
\begin{align}
    \Gamma_3\partial_4^A(u_i)&=\sum_{a=1}^{k_i}p_{i,a}+\sum_{a=1}^{k_{i+1}}p_{i+1,a}\\
    &=\ell_i+\ell_{i+1}=H_X^Tg_i=H_X^T\Gamma_4(u_i).
\end{align}
Thus, $\Gamma_3\partial_4^A=H_X^T\Gamma_4$. Let $N$ be the vertex-edge incidence matrix of $G$, and let $N_{\text{int}}$ omit its terminal rows. Since $\partial_4^A=N_{\text{int}}^T$, the identity just proved gives
\begin{equation}
    H_Z\Gamma_3N_{\text{int}}^T=H_ZH_X^T\Gamma_4=0.
\end{equation}
At the terminals, the definitions give
\begin{align}
    H_Z\Gamma_3h_s&=H_Z\ell_1=0,\\
    H_Z\Gamma_3h_t&=H_Z\ell_m=0.
\end{align}
Together, these identities imply $H_Z\Gamma_3N^T=0$. Thus the transpose of every row of $H_Z\Gamma_3$ belongs to $\ker N$. Since the chosen cycle generators span $\ker N$, every row of $H_Z\Gamma_3$ is a linear combination of the rows of $\partial_3^A$. Taking these coefficients as the rows of $\Gamma_2$ gives
\begin{equation}
    \Gamma_2\partial_3^A=H_Z\Gamma_3.
\end{equation}

Next, the native chain complex identity $\partial_1^CH_Z=0$ implies
\begin{equation}
    (\partial_1^C\Gamma_2)\partial_3^A=\partial_1^CH_Z\Gamma_3=0.
\end{equation}
Hence each row of $\partial_1^C\Gamma_2$ specifies a linear relation among the rows of $\partial_3^A$. The rows of $\partial_2^A$ form a basis of these relations, so each row of $\partial_1^C\Gamma_2$ is a linear combination of the rows of $\partial_2^A$. Taking these coefficients as the rows of $\Gamma_1$ gives
\begin{equation}
    \Gamma_1\partial_2^A=\partial_1^C\Gamma_2.
\end{equation}
Together with $\Gamma_3\partial_4^A=H_X^T\Gamma_4$, these are the attachment chain-map identities.

Finally, since $h_s=\sum_{a=1}^{k_1}e_{1,a,1}$,
\begin{equation}
\Gamma_3h_s=\sum_{a=1}^{k_1}p_{1,a}=\ell_1.
\end{equation}
Since $[h_s]$ generates $H_3(A_\bullet)$, its image is $[\ell_1]=[L]$. Every $s$--$t$ path must pass through the successive vertices $u_0=s,u_1,\dots,u_m=t$, using at least $r_i$ edges between $u_{i-1}$ and $u_i$. Conversely, choosing one of the $k_i$ length-$r_i$ paths between each consecutive pair gives an $s$--$t$ path of length $\sum_i r_i$. Therefore Lemma \ref{lem:graph_cosystolic_distance} gives
\begin{equation}
    d_A=\operatorname{dist}_G(s,t)=\sum_{i=1}^m r_i.
\end{equation}
The degree and check-weight formulas follow by counting the qubits in each merged check and the checks acting on each qubit. Each subdivision vertex gives a relation between two added $X$ checks, while $u_i$ gives a relation involving $k_i+k_{i+1}$ added $X$ checks and the $|g_i|$ native $X$ checks selected by $g_i$.
\end{proof}

This construction is represented in Fig.~\ref{fig:path_graph_surgery}. As mentioned in Section \ref{sec:fast_surgery}, for the Frobenius UQ codes satisfying the conditions of Lemma \ref{lem:frobenius-factor-automorphism}, to measure arbitrary weight-one X or Z logical Paulis, one need only construct a single path-graph seed gadget for each of the two automorphism orbits for one sector. We now describe how path-graph surgery gadgets can be equipped with two independently rewirable attachment maps to allow weight-two Pauli product seed gadgets to cover more products under automorphism.

 Fix a two-terminal graph $G$ and its associated auxiliary complex $A_\bullet$, as in Lemma~\ref{lem:graph_cosystolic_distance}. Choose two attachment chain maps $\Gamma^{(1)},\Gamma^{(2)}:A_\bullet\rightarrow C_\bullet$ defined on this same complex. If $[h]$ generates $H_3(A_\bullet)$, assume that
\begin{equation}
    \overline{\Gamma}^{(j)}_3([h])=[L_j],
    \qquad j=1,2.
\end{equation}
For an allowed physical code automorphism $\pi_j$, let $\sigma_{X,j}$ and $\sigma_{Z,j}$ denote its induced permutations of the displayed native checks, satisfying
\begin{equation}
    \pi_jH_X^T=H_X^T\sigma_{X,j},
    \qquad
    H_Z\pi_j=\sigma_{Z,j}H_Z.
\end{equation}
Choose $\pi_1$ and $\pi_2$ independently and define, over $\mathbb F_2$,
\begin{align}
    \Gamma'_3
      &=\pi_1\Gamma^{(1)}_3+\pi_2\Gamma^{(2)}_3,\\
    \Gamma'_2
      &=\sigma_{Z,1}\Gamma^{(1)}_2
        +\sigma_{Z,2}\Gamma^{(2)}_2,\\
    \Gamma'_4
      &=\sigma_{X,1}\Gamma^{(1)}_4
        +\sigma_{X,2}\Gamma^{(2)}_4.
\end{align}
The attachment identities follow by linearity:
\begin{equation}
    \Gamma'_3\partial_4^A=H_X^T\Gamma'_4,
    \qquad
    \Gamma'_2\partial_3^A=H_Z\Gamma'_3.
\end{equation}
Since $(\partial_1^C\Gamma'_2)\partial_3^A=\partial_1^C H_Z\Gamma'_3=0$, each row of $\partial_1^C\Gamma'_2$ gives a linear relation among the cycles $b_j$. The rows of $\partial_2^A$ form a basis for these relations, so we can choose $\Gamma'_1$ such that $ \Gamma'_1\partial_2^A=\partial_1^C\Gamma'_2$. The induced map on homology obeys
\begin{equation}
    \overline{\Gamma}'_3([h])
      =[\pi_1L_1]+[\pi_2L_2].
\end{equation}
Consequently, whenever this class is nonzero, the resulting attachment measures the desired logical product. The auxiliary complex remains unchanged, so
\begin{equation}
    H_2(A_\bullet)=0,\qquad
    H_3(A_\bullet)\cong\mathbb F_2,\qquad
    d_A=\operatorname{dist}_G(s,t).
\end{equation}

The carrier presentation and both physical attachment templates are fixed before the transports are selected. Consequently, one must optimize the choice of cycles which form the graph complex so that the merged distance is preserved and the desired check weight and qubit degree bounds are satisfied for all allowed automorphisms $(\pi_1,\pi_2)$. 

 In Lemma \ref{lem:graph_cosystolic_distance}, we assume that a spanning family of cycles has been chosen; we now describe a formalism for making this choice which will allow us to construct gadgets with desirable properties. Note that we refer to subdivisions of the chosen representatives of the target logical as \emph{packets} and paths between vertices $u_{i-1}$ and $u_i$ as \emph{packet-paths}. We associate a multigraph $F_i$ to each block of the path graph. Its vertices are the packet labels $1,\ldots,k_i$. An edge $f\in E(F_i)$ with endpoints $a,b$ specifies a carrier whose cycle is the union of packet-paths $a$ and $b$:
\begin{equation}
    b_f=\sum_{j=1}^{r_i}
    \bigl(e_{i,a,j}+e_{i,b,j}\bigr).
\end{equation}
Parallel edges specify distinct physical carriers with the same cycle. Each of its edges contributes one carrier factor to every added $X$ check on each of the two associated packet-paths. The two-path cycles selected by $F_i$ span the cycle space of block $i$ precisely when $F_i$ is connected. Indeed, that cycle space consists of unions of an even number of packet-paths, and the image of the incidence matrix of a connected graph is the space of even-weight vectors on its vertices. We therefore require $F_i$ to be connected.

 The choice of $F_i$ determines how native $Z$ checks can be dressed. We denote the vertex-edge incidence matrix of $F_i$ by $T_i$. For a native check $z$, write
\begin{equation}
    \sigma_{z,i,a}=(H_Zp_{i,a})_z.
\end{equation}
Since $\ell_i=\sum_a p_{i,a}$ commutes with every native $Z$ check,
\begin{equation}
    \sum_a \sigma_{z,i,a}=0 \text{ mod } 2.
\end{equation}
Thus an even number of packets have odd overlap with $z$. If $\sigma_{z,i,a}=1,\sigma_{z,i,b}=1$,  multiplying $z$ by $Z$ on the carrier associated with $\{a,b\}$ toggles its commutation parity with every added $X$ check on packet-paths $a$ and $b$, resolving both defects. Concretely, if $y_{z,i}\in\mathbb F_2^{E(F_i)}$ specifies the carriers used to dress $z$ in block $i$, then $(T_i y_{z,i})_a$ counts, modulo two, the selected carriers acting on each added $X$ check on packet-path $a$. To cancel the data anticommutation, this must equal $\sigma_{z,i,a}$. Writing $\sigma_{z,i}=(\sigma_{z,i,1},\ldots,\sigma_{z,i,k_i})^T \in\mathbb F_2^{k_i}$, the required condition is
\begin{equation}
    T_i y_{z,i}=\sigma_{z,i}.
    \label{eq:packet_dressing_incidence}
\end{equation}
Such a solution is always possible: pair the vertices with odd overlap, choose a path in $F_i$ joining each pair, and take the binary sum of those paths. Concatenating the vectors $y_{z,i}$ over the blocks gives row $z$ of $\Gamma_2$. However, we desire in particular a low-weight solution. There is a straightforward lower bound to this weight:
\begin{equation}
    |y_{z,i}|\geq \frac12|\sigma_{z,i}|.
\end{equation}
If the chosen multigraph is complete, this lower bound can be attained by pairing the odd-overlap vertices directly.

 The choice of multigraph also determines the relations among the carrier cycles. For a vector $\lambda\in\mathbb F_2^{E(F_i)}$,
\begin{equation}
    \sum_{f\in E(F_i)}\lambda_f b_f=0
    \quad\Longleftrightarrow\quad
    T_i\lambda=0.
\end{equation}
Hence these relations form the cycle space of $F_i$. Two parallel edges give a weight-two carrier-only $Z$ check. Three edges forming a triangle give a weight-three check, since $b_{ab}+b_{bc}+b_{ac}=0$. More generally, every cycle in $F_i$ gives a carrier-only check supported on its edges. One can construct a complete relation basis as follows. First retain one carrier for each distinct packet pair and choose a spanning tree of the resulting connected simple graph. Each remaining edge, together with the unique tree path between its endpoints, gives one basis relation. For every additional parallel copy, add the weight-two relation joining it to the retained copy of the same pair. If $n_{c,i}=|E(F_i)|$, this gives
\begin{equation}
    n_{c,i}-k_i+1
\end{equation}
independent relations. Taking these bases over all blocks defines $\partial_2^A$.

 There are several competing resource costs in the choice of a multigraph and associated carrier dressing. For an added $X$ check on packet-path $a$, the weight is
\begin{equation}
    |p_{i,a}|+\deg_{F_i}(a).
\end{equation}
 Additionally, we will choose the multigraph to allow a choice of carrier dressing so that the carrier degree expressed in Eq. \ref{eq:carrier_degree} is bounded by a target constant. In particular, we will want
\begin{equation}
    2r_i
    +\sum_z (\Gamma_2)_{z,c}
    +\sum_b (\partial_2^A)_{b,c}
    \leq \Delta
    \label{eq:packet_carrier_capacity}
\end{equation}
for some target $\Delta$. Adding edges to $F_i$ can shorten native-check dressings but can increase the carrier contribution to the added $X$ checks. Parallel copies allow native-check assignments to be distributed among carriers, while introducing further carrier relations. The usefulness of either choice therefore depends on the remaining capacity in Eq.~\ref{eq:packet_carrier_capacity}.

We now move on to a general algorithmic approach for constructing path-graph surgery gadgets with desirable properties, first considering the case where we do not require independently rewirable attachment maps.
\begin{procedure}[Construction of path-graph gadget]
    \leavevmode
    \begin{enumerate}
        \item Fix the target logical representative $L$ and determine the choice of the measured native $X$ and $Z$-check bank. Let $d$ be the target merged distance, and specify the number $r$ of merged rounds and a cosystolic-distance target $\delta\ge\lceil d/r\rceil$. Fix maximum check weights $w_X,w_Z$, maximum metacheck weight $w_m$, and maximum data- and carrier-qubit degrees $\Delta_d,\Delta_c$. Also specify a representative-weight bound $W\ge|L|$ and a finite ordered list of graph choices $(m,(r_i),(k_i),(F_i))$, where each $F_i$ is a connected multigraph on the packet labels and the positive lengths satisfy $\sum_i r_i=\delta$.
        \item  Enumerate distinct representatives satisfying
\begin{equation}
    \ell=L+H_X^Ta,\qquad |\ell|\le W.
\end{equation}
Order the representatives by weight, breaking ties lexicographically. For each graph choice, consider ordered $m$-tuples $(\ell_1,\ldots,\ell_m)$ and reject those violating the data-degree bound. At each junction, find a minimum-weight solution of
\begin{equation}
    H_X^Tg_i=\ell_i+\ell_{i+1}.
\end{equation}
Break ties lexicographically and reject the tuple if $|g_i|+k_i+k_{i+1}>w_m$.
 \item Construct the path graph with the chosen lengths $r_i$ and packet counts $k_i$, and introduce the carriers prescribed by the multigraphs $F_i$. This gives $\sum_i k_i r_i$ added $X$ checks and $\sum_i |E(F_i)|$ carriers. 
\item For each surviving tuple, introduce binary variables $x_{i,q,a}$, assigning each qubit $q\in\operatorname{supp}\ell_i$ to exactly one nonempty packet $a$. Set $(p_{i,a})_q=x_{i,q,a}$ on $\operatorname{supp}\ell_i$ and zero elsewhere. Introduce binary vectors $y_{z,i}$ selecting the carriers used to dress native $Z$ check $z$ in block $i$, and impose
\begin{equation}
    T_i y_{z,i}=\sigma_{z,i},
    \label{eq:dressing}
\end{equation}
where $\sigma_{z,i}$ is computed from the packet variables. For every edge $e$ on packet-path $a$ in block $i$, impose the added $X$-check weight bound
\begin{equation}
\sum_{q\in\operatorname{supp}\ell_i}x_{i,q,a}+\sum_c(\partial_3^A)_{c,e}\le w_X.
\label{eq:X_constraint}
\end{equation}
The multigraphs $F_i$ fix the carrier incidences. For each native $Z$ check $z$, impose the dressed check weight bound
\begin{equation}
    |z|+\sum_i\sum_{f\in E(F_i)}(y_{z,i})_f\le w_Z.
    \label{eq:z_constraint}
\end{equation}
\item  Enumerate the cycles of each $F_i$ having length at most $w_Z$, including two-edge cycles formed by parallel edges, and denote this set by $\mathcal C_i$. Introduce binary variables $t_{i,\gamma}$ selecting the carrier relations, and require
\begin{equation}
    \sum_{\gamma\in\mathcal C_i}t_{i,\gamma}=\beta_i,\qquad \beta_i=|E(F_i)|-k_i+1.
    \label{eq:relation_constraint}
\end{equation}
Couple these choices to the dressing variables by imposing, for every carrier $f\in E(F_i)$,
\begin{equation}
\sum_z(y_{z,i})_f+\sum_{\substack{\gamma\in\mathcal C_i\\f\in\gamma}}t_{i,\gamma}\le\Delta_c-2r_i.
    \label{eq:carrier_constraint}
\end{equation}
Solve jointly for $x_{i,q,a}$, $y_{z,i}$, and $t_{i,\gamma}$ using CP-SAT, imposing all constraints from Eqs. \ref{eq:dressing},\ref{eq:X_constraint},\ref{eq:z_constraint},\ref{eq:relation_constraint}, and \ref{eq:carrier_constraint}. Compute the span $U_i$ of the selected cycles' edge-incidence vectors by Gaussian elimination over $\mathbb F_2$. If $\dim U_i<\beta_i$, add
\begin{equation}
    \sum_{\substack{\gamma\in\mathcal C_i\\\mathbf{1}_{\gamma}\notin U_i}}t_{i,\gamma}\ge\beta_i-\dim U_i
\end{equation}
and solve again. Repeat this process until the chosen cycles form a basis in all blocks or the constraints are proved infeasible. In the latter case, move on to the next input tuple or graph choice. 
\item Assume both native distances are at least $d$, and write $P=\Gamma_3$ and $B=\partial_3^A$. Choose a maximal independent set of columns of $B$ and enumerate their binary combinations $b=Ba$, taking $a$ supported on those columns and retaining only patterns with $0<|b|<d$. For each retained pattern, use an exact decoder to decide whether there exists a data vector $x$ satisfying
\begin{equation}
    \begin{gathered}
        H_Zx=H_ZPa,\\
        |x|+|b|<d,\\
        x+Pa\notin\operatorname{im}H_X^T+\langle L\rangle.
    \end{gathered}
\end{equation}
A solution gives a nontrivial merged $X$ logical of weight below $d$. In this case, reject that gadget and resume the search with a different tuple. The case $b=0$ is excluded by the native $X$ distance. Every nontrivial merged $Z$ logical projects to a nontrivial native $Z$ logical, so the merged $Z$ distance is already at least $d$. Consequently,  the merged distance is at least $d$ when every query is proved infeasible. 
    \end{enumerate}
\end{procedure}
In the independently rewirable case, we construct two attachments to the same ancilla complex, starting from one tuple of representatives for each template. The joint search gives each template its own packet assignments and dressings of the native $ Z$ checks. Either template may leave some packet labels unused. A single set of variables $ t_{i,\gamma}$ selects the $ Z$ checks measured on the carrier qubits alone. Since rewiring leaves $ B=\partial_3^A$ fixed, we enumerate the carrier supports $ b=Ba$ with $ 0<|b|<d$ once. For each allowed pair of automorphisms $ (\pi_1,\pi_2)$, we check the constraints above and test whether any such support extends to a nontrivial logical $ X$ of total weight below $ d$ in the resulting merged code. We note that the representative input choice generally requires iteration: an initial choice may admit no solution satisfying the resource bounds, or the resulting gadget may fail distance verification. We therefore revise these choices as needed and repeat the search and verification. In some cases, we also solve jointly for packet counts and multigraph edge multiplicities in addition to the constraints given in the above procedure rather than fixing them in advance.

We apply the above procedure to produce the gadgets for the $[[306,54,18]]$ code given in Table \ref{tab:surgery_gadgets}. For the product gadgets, we use $r=2$ merged rounds, while for the single-logical gadgets we use $r=1$ round. This choice stems from the added degree constraints imposed by independent rewireability and the heavier weights of the same-sector product logicals compared to the canonical basis logicals. Notably, this is a choice made to make the process of constructing the gadgets easier; in principle, path-graph surgery gadgets can perform product measurements in one round assuming that the base code has sufficient confinement and availability of disjoint representatives for a given logical. 

 For each gadget, we impose a maximum added degree of 6. This choice allows the quotient-overlap condition to follow from the native soundness and confinement profiles. Indeed, for the [[306,54,18]] code equipped with its standard check set, we have $F_{H_X}(17)=4$, so only reduced errors of weight $w\le4$ need to be considered, and $\beta_{H_X}(1),\ldots,\beta_{H_X}(4)=(8,12,14,16)$. For the single-logical gadgets, which use $r=1$, the degree bound gives
\begin{equation}
    \eta_\Gamma(q)\le6w\le2w+\beta_{H_X}(w)\le2|q|+|H_Xq|.
\end{equation}
For the product gadgets, reducing the overlap pattern by carrier cycles leaves at most one packet-path per block, giving the additional bound $\eta_\Gamma(q)\le\sum_i r_i=12$. Hence
\begin{equation}
    \eta_\Gamma(q)\le\min\{6w,12\}\le w+\beta_{H_X}(w)\le|q|+|H_Xq|.
\end{equation}
These inequalities hold for $w=1,\ldots,4$, with $q=0$ immediate. For independently rewirable gadgets, we impose the degree-six bound on the combined attachment under every allowed transport pair. 

 All of the constructions use three representative blocks. For the single-logical and same-sector gadgets, these contain three pairwise disjoint representatives of the measured logical class. Their path lengths are $(6,6,6)$ and $(4,4,4)$, giving added data degrees six and four, respectively. For independently rewirable products, we choose three representatives for each attachment template and use path lengths $(3,6,3)$. This gives cosystolic distance 18 for the single-logical gadgets, and cosystolic distance 12 for the product gadgets; targeting 18 is necessary for distance preservation for $r=1$ surgery, while we target cosystolic distance 12 for the product gadget to increase robustness to error spread from circuit faults.

 For the single-logical gadgets, at least three representative blocks are needed to attain cosystolic distance $18$ while satisfying the maximum added degree bound of $6$. We retain three representative blocks to limit the number of junction metachecks, which are typically substantially heavier than the internal metachecks because they include native $X$ checks relating consecutive representatives. Within the construction using disjoint representatives, lowering the added degree at fixed cosystolic distance requires more representative blocks and therefore more of these heavier metachecks. 

 We now discuss how these seed gadgets for X logical measurement can be used to construct corresponding $Z$ and $Y$ measurement gadgets in the $\llbracket 306,54,18 \rrbracket$ code.  The key ingredient to achieving this will be combining the previously identified code automorphisms and ZX duality to transform the Pauli basis of the measurements implemented by our seed gadgets.

\begin{lemma}[Canonical $Z$ measurements]
\label{lem:uq-z-surgery}
For the $\llbracket306,54,18\rrbracket$ code, the translated $ZX$-duality $\psi=\tau_2^{40}\vartheta_2$ satisfies
\begin{equation}
\begin{aligned}
 \psi(\mathbf x_{I,j})&=\mathbf z_{I^c,\sigma(j)},\\
 \sigma&=(1\,9)(2\,5)(3\,6)(4\,8).
\end{aligned}
\end{equation}
Relabeling the $X$ gadgets by $\psi$ and exchanging $X$ and $Z$ therefore gives every weight-one and weight-two canonical $Z$ measurement.
\end{lemma}
\begin{proof}
The exponents in Table~\ref{tab:canonical-logical-bases} satisfy $40-u_j=t_{\sigma(j)}$ and $\beta_I+\beta_{I^c}=21\pmod{51}$. Hence
\begin{equation}
\begin{aligned}
 \psi(\mathbf x_{I,j})
   &=x^{40-u_j+\beta_I}p_{51}^{\dagger}e_{I^c},\\
   &=x^{21+t_{\sigma(j)}-\beta_{I^c}}p_{51}^{\dagger}e_{I^c}
    =\mathbf z_{I^c,\sigma(j)}.
\end{aligned}
\end{equation}
The map $(I,j)\mapsto(I^c,\sigma(j))$ permutes the canonical labels.
\end{proof}
For the $Y$ measurement, we employ a fold-transversal S and CZ circuit by using the automorphisms native to the UQ codes to follow the construction in Ref.~\cite{ZhengEtAl2026CanonicalLP}.

\begin{lemma}[Fold-transversal phase gate]
\label{lem:fold-D}
For the $\llbracket306,54,18\rrbracket$ code, let
\begin{equation}
 \eta=\tau_2^{17}\Phi_2^2\vartheta_2.
\end{equation}
This map acts on the physical qubits as
\begin{equation}
 \eta(I,t)=\bigl(\pi^2(I^c),35t+17\bigr),
 \qquad \pi=(1\,2\,3\,4).
\end{equation}
It is an involution exchanging the $X$- and $Z$-stabilizer spaces. Its fixed points are
\begin{equation}
\begin{aligned}
 F_+&=\{(I,t):I\in\{12,34\},\ t\equiv1\pmod3\},\\
 F_-&=\{(I,t):I\in\{14,23\},\ t\equiv1\pmod3\}.
\end{aligned}
\end{equation}
Define the diagonal Clifford circuit
\begin{equation}
 D=
 \prod_{q<\eta(q)}\mathrm{CZ}_{q,\eta(q)}
 \prod_{q\in F_+}S_q
 \prod_{q\in F_-}S_q^\dagger,
 \label{eq:fold-D}
\end{equation}
where the first product includes one representative of each two-cycle of $\eta$. The circuit consists of $119$ disjoint $\mathrm{CZ}$ gates, $34$ $S$ gates, and $34$ $S^\dagger$ gates and preserves the positive stabilizer group.

Let $M$ be the permutation matrix of $\eta$, acting on binary row supports. For any supports $v,w$, the Pauli action of $D$ is
\begin{equation}
\begin{aligned}
 DX(v)D^\dagger&=i^{Q(v)}X(v)Z(vM),\\
 DZ(w)D^\dagger&=Z(w),
\end{aligned}
\end{equation}
where
\begin{equation}
 Q(v)=
 \sum_{q\in F_+}v_q
 -\sum_{q\in F_-}v_q
 +2\sum_{q<\eta(q)}v_qv_{\eta(q)}
 \pmod4.
\end{equation}
\end{lemma}
\begin{proof}
By Lemma~\ref{lem:frobenius-factor-automorphism}, $\Phi_2$ is a physical code automorphism, as is the cyclic translation $\tau_2$. Composing these maps with the $ZX$-duality of Lemma~\ref{lemma:uq-zx-duality} therefore exchanges the two stabilizer spaces. Their composition acts as
\begin{equation}
 \eta(x^t e_I)=x^{17-16t}e_{\pi^2(I^c)}=x^{35t+17}e_{\pi^2(I^c)},
\end{equation}
where exponents are taken modulo $51$. The sector map $I\mapsto\pi^2(I^c)$ exchanges $13$ and $24$ and fixes $12,14,23,34$. Since this map is an involution and
\begin{equation}
 35^2=1,\qquad (35+1)17=0\pmod{51},
\end{equation}
we have $\eta^2=\mathrm{id}$. In each fixed sector, the fixed-point equation is
\begin{equation}
 35t+17=t\pmod{51},
\end{equation}
which is equivalent to $t\equiv1\pmod3$. Thus there are $17$ fixed points in each of the four fixed sectors, giving $|F_+|=|F_-|=34$. The remaining $238$ qubits form $119$ two-cycles. The gates defining $D$ consequently have disjoint supports and the stated counts. For each two-cycle $\{q,r\}$, conjugation by $\mathrm{CZ}_{q,r}$ sends $X_q$ to $X_qZ_r$ and $X_r$ to $Z_qX_r$. At a fixed point, conjugation by $S$ or $S^\dagger$ sends $X$ to $iXZ$ or $-iXZ$, respectively. Multiplying these identities gives
\begin{equation}
 DX(v)D^\dagger=i^{Q(v)}X(v)Z(vM).
\end{equation}
The quadratic term in $Q(v)$ accounts for the minus sign obtained when both endpoints of a two-cycle belong to the support of $v$. Since every gate in $D$ is diagonal, all $Z$ operators are fixed. It remains to verify the stabilizer phases. Since $\eta$ exchanges the stabilizer spaces,
\begin{equation}
 \operatorname{row}(H_XM)=\operatorname{row}(H_Z).
\end{equation}
A native $X$-check support has the form
\begin{equation}
 h=\partial_3(x^a e_J)=\sum_{i\in J}x^a g_i e_{J\setminus\{i\}},\qquad |J|=3.
\end{equation}
Among its three sectors, two are fixed by the sector map of $\eta$. One of these sectors is $12$ or $34$, where the circuit $D$ applies $S$ to each qubit fixed by \(\eta\). The other is $14$ or $23$, where $D$ applies $S^\dagger$ to each such qubit. Within each fixed sector, a qubit is fixed by $\eta$ precisely when its cyclic coordinate is $1$ modulo $3$. A term $x^s$ in $g_i$ contributes a qubit at coordinate $a+s$ to the check $h$, so this qubit is fixed precisely when $s\equiv1-a\pmod3$. Each defining polynomial has one exponent congruent to $0$, two congruent to $1$, and one congruent to $2$ modulo $3$. Thus, for every $i$,
\begin{align}
 \left|\{s\in\operatorname{supp}(g_i):a+s\equiv1\pmod3\}\right|
 = \\
 \begin{cases}
  2,&a\equiv0\pmod3,\\
  1,&a\equiv1,2\pmod3. \notag
 \end{cases}
\end{align}
This count is independent of $i$. Consequently, the two fixed sectors occupied by $h$ contain equal numbers of fixed-point qubits, and their contributions to $Q(h)$ cancel because they carry opposite phase signs. Moreover, no native $X$ check contains both endpoints of a two-cycle. Such a check cannot occupy both sectors $13$ and $24$, since their union contains all four factor indices. Within a fixed sector, the endpoints of any nontrivial two-cycle differ by $\pm17\pmod{51}$, whereas none of the defining polynomials has two exponents with this difference. Thus the quadratic contribution also vanishes, giving $Q(h)=0$ for every native $X$-check support $h$. It follows that
\begin{equation}
 DX(h)D^\dagger=X(h)Z(hM)
\end{equation}
is a product of positive stabilizers. Every $Z$ stabilizer is fixed, so $D$ preserves the positive stabilizer group.
\end{proof}
\begin{lemma}[Canonical $Y$ measurements]
\label{lem:uq-y-surgery}
For the $\llbracket306,54,18\rrbracket$ code, conjugating the $X$ gadgets by diagonal fold-transversal Cliffords gives measurements of $\overline Y_{I,j}=i\overline X_{I,j}\overline Z_{I,j}$ for
\begin{equation}
 (I,j)\in\{12,14,23,34\}\times\{1,7,9\}.
\end{equation}
Each measurement uses the corresponding $X$ gadget together with two fold layers.
\end{lemma}
\begin{proof}
Let $D$, $M$, and $Q$ be as in Lemma~\ref{lem:fold-D}, and write $\mathbf x_0=\mathbf x_{14,1}$ and $\mathbf z_0=\mathbf z_{14,1}$. Table~\ref{tab:canonical-logical-bases} gives
\begin{equation}
\begin{aligned}
 \mathbf x_0&=x^{40}p_{51}e_{14},\\
 \mathbf z_0&=x^{10}p_{51}^{\dagger}e_{14}.
\end{aligned}
\end{equation}
Using $p_{51}(x^{-16})=x^{21}p_{51}^{\dagger}$ in the coordinate action of $\eta$ gives $\mathbf x_0M=\mathbf z_0$. The support of $\mathbf x_0$ contains nine fixed points, all in $F_-$, and one complete two-cycle, with coordinates $8$ and $42$. Hence
\begin{equation}
 Q(\mathbf x_0)=-9+2=1\pmod4.
\end{equation}
The Pauli action established in Lemma~\ref{lem:fold-D} therefore gives
\begin{equation}
 D\overline X_{14,1}D^\dagger
   =i\overline X_{14,1}\overline Z_{14,1}
   =\overline Y_{14,1}.
\end{equation}
Since $D$ also fixes $\overline Z_{14,1}$, its encoded action factors as $D=\overline S_{14,1}\otimes W$, where $W$ acts on the remaining logical qubits. For $\Pi_r(P)=(I+(-1)^rP)/2$, with $r\in\mathbb F_2$, the chronological sequence $D^\dagger$, $X_{14,1}$ surgery, $D$ consequently has ideal branch operator
\begin{equation}
 D\Pi_r(\overline X_{14,1})D^\dagger
   =\Pi_r(\overline Y_{14,1}).
\end{equation}
Thus the spectator action cancels. A surgery Pauli frame $X(a)Z(c)$ is propagated through the final fold by updating its support to $(a,c+aM)$.

Finally, let $I_r=\pi^r(14)$ for $r=0,1,2,3$, so that $(I_0,I_1,I_2,I_3)=(14,12,23,34)$. The pure Frobenius automorphism and the canonical representatives satisfy
\begin{equation}
\begin{aligned}
 \Phi_2^r\mathbf x_0&=x^{e_r}\mathbf x_{I_r,1},\\
 \Phi_2^r\mathbf z_0&=x^{e_r}\mathbf z_{I_r,1},\\
 (e_0,e_1,e_2,e_3)&=(0,13,17,4).
\end{aligned}
\end{equation}
For $j\in\{1,7,9\}$, the canonical shifts obey $u_j=t_j$. Therefore the code automorphism
\begin{equation}
 T_{r,j}=\tau_2^{u_j-e_r}\Phi_2^r
\end{equation}
simultaneously maps $(\mathbf x_0,\mathbf z_0)$ to $(\mathbf x_{I_r,j},\mathbf z_{I_r,j})$. Relabeling both $D$ and the seed $X$ gadget by $T_{r,j}$ gives the asserted twelve measurements.
\end{proof}

\subsection{Surgery circuit construction}
The path-graph surgery construction can produce circuits which are quite dense, which can make it easy for a circuit implementation of the gadget to have low fault distance. We impose several heuristic conditions described below to mitigate this issue and produce surgery circuits which perform well under circuit-level depolarizing noise. We write $\mathcal Q_d$ and $\mathcal Q_c$ for the native data and carrier qubits, and $\widetilde H_X,\widetilde H_Z$ for the complete merged stabilizer presentation. For a candidate schedule, let $t_X(a,q)$ denote the layer of the CNOT between the ancilla measuring a merged $X$ check $a$ and a qubit $q$ in its support, and define $t_Z(b,q)$ analogously for a merged $Z$ check $b$. Here the checks include the added checks, and $q$ may be either a native data qubit or a carrier. We now describe these heuristic requirements which will be enforced in the circuit construction. 

\begin{enumerate}
    \item Since our surgery gadgets have nontransversal attachment, a single ancilla $X$ error can spread to many data qubits. We want to lower bound the minimum amount of syndrome that can be produced by such an error. For each added $X$ check $a$, order its support as $q_{a,1},\ldots,q_{a,w_a}$ according to $t_X(a,q)$. An ancilla $X$ error produces a hook support consisting of a suffix of this order, while two such errors can produce an internal interval. Consider the data-bearing supports
    \begin{equation}
        \mathcal H_a=
        \left\{
            h=\{q_{a,i},\ldots,q_{a,j}\}:
            2\leq i\leq j\leq w_a,\ 
            h\cap\mathcal Q_d\neq\varnothing
        \right\}.
    \end{equation}
    Fix a lower bound $\kappa$ on the syndrome weight of these errors and reject any order for which
    \begin{equation}
        |\widetilde H_Z\mathbf 1_h|<\kappa
        \qquad\text{for some }h\in\mathcal H_a.
        \label{eq:surgery_hook_exclusion}
    \end{equation}
    Equivalently, enumerate the data-bearing subsets $h\subsetneq\operatorname{supp}(a)$ with syndrome weight below $\kappa$ and forbid them from occupying consecutive positions strictly after the first contact. For every added $X$ check $a$ and dressed native $Z$ check $b$, also require
    \begin{equation}
        |\widetilde H_Z\mathbf 1_{\{q_{a,1}\}}|\geq\kappa,
        \qquad
        |\widetilde H_X\mathbf 1_{\{q_{b,1}\}}|\geq\kappa,
        \label{eq:surgery_first_contact}
    \end{equation}
    where the support of $b$ is ordered according to $t_Z(b,q)$. Our searches use $\kappa=8$. These weights refer to the complete stabilizer presentation, including inferred checks from the readout of the surgery gadget.

    \item  An ancilla $X$ error can propagate to several carriers that are absent from every measured native-$Z$ dressing. For example, two such carriers at the end of an added $X$ check's contact order can both acquire errors from one ancilla fault, while producing no native $Z$ syndrome. Although the carrier-only $Z$ checks can detect the resulting error, its weight exceeds the number of faults producing it. We therefore constrain the contact order to limit this form of correlated error propagation.  Let $\mathcal U$ contain the carriers that appear in no measured native-$Z$ dressing but occur in at least one carrier-only $Z$ check, and let $\mathcal V$ contain the native data qubits and the carriers that appear in at least one measured native-$Z$ dressing. For every consecutive support $h$ in an added $X$ ancilla's contact order, require
    \begin{equation}
        |h\cap\mathcal U|-|h\cap\mathcal V|
        \leq
        \begin{cases}
            1,& h\text{ is a prefix or suffix},\\
            2,& \text{otherwise}.
        \end{cases}
        \label{eq:surgery_carrier_hook_count}
    \end{equation}
    Carriers absent from both the native dressings and carrier-only $Z$ checks contribute to neither count.

    \item We also wish to constrain the ordering of interactions on each native data qubit. A $Z$ error on such a qubit can change several added-$X$ outcomes if their CNOTs occur without intervening native-$X$ interactions. Similarly, $X$ errors propagated onto data by added-check ancillas can appear and cancel without affecting native-$Z$ outcomes if no native-$Z$ interaction occurs between them. We therefore require added-$X$ interactions to be interspersed with interactions of each native check type separately. For a consecutive interval $I$ of layers within a merged round, let $A_q(I)$ count the added-$X$ CNOTs involving data qubit $q$, and let $N_{\sigma,q}(I)$ count its CNOTs with measured native checks of type $\sigma\in\{X,Z\}$. Require
\begin{equation}
    A_q(I)-N_{\sigma,q}(I)\leq
    \begin{cases}
        1,& I\text{ is a prefix or suffix of the round},\\
        2,& \text{otherwise},
    \end{cases}
    \label{eq:surgery_data_interleaving}
\end{equation}
for every $q\in\mathcal Q_d$, interval $I$, and $\sigma\in\{X,Z\}$. We consider the prefix/suffix cases separately because a single error can occupy a prefix or suffix of the round, while an error confined to an internal interval must be introduced and subsequently canceled.

 \item   All $r_i$ meters on packet-path $a$ of block $i$ have the same native-data attachment $p_{i,a}$. If $m_{i,a,j}\in\mathbb F_2$ is the outcome of the added $X$ check indexed by $e_{i,a,j}$, then
\begin{equation}
s_{i,j}=\sum_{a=1}^{k_i}m_{i,a,j}\pmod2
\end{equation}
gives the outcome for the representative $\ell_i$, since the carrier factors cancel when these checks are multiplied.  For the gadgets we consider, each carrier used here participates in zero or two of the checks contributing to a given $s_{i,j}$.

We require the interactions belonging to one pair of X checks associated with a given carrier to finish before either interaction belonging to another pair begins. A carrier error can then lie between the interactions of at most one pair. Equivalently, define
\begin{equation}
    \bigl(\lambda_c(\tau)\bigr)_{i,j}
    =
    \sum_{\substack{1\leq a\leq k_i\\(\partial_3^A)_{c,e_{i,a,j}}=1}}
    \mathbf 1\{t_X(e_{i,a,j},c)>\tau\}
    \pmod2,
\end{equation}
which records the changes to the parities $s_{i,j}$ caused by a $Z$ error on carrier $c$ at time $\tau$, and impose
\begin{equation}
    |\lambda_c(\tau)|\leq1
    \qquad\text{for every }c\text{ and }\tau.
    \label{eq:surgery_carrier_error}
\end{equation}

    \item A $Z$ error on the ancilla measuring a carrier-only $Z$ check propagates to every carrier with which it subsequently interacts. Although each resulting carrier error changes at most one parity $s_{i,j}$ under the preceding condition, different carrier errors may change different parities. Writing $h$ for such a proper suffix hook support of check $b$, the condition is
\begin{equation}
    \lambda_b(h)
    =
    \sum_{c\in h}\lambda_c\bigl(t_Z(b,c)\bigr),
    \qquad
    |\lambda_b(h)|\leq1,
    \label{eq:surgery_carrier_Z_hook}
\end{equation}
where the sum is over $\mathbb F_2$.
\end{enumerate}
We now present a procedure to solve for a surgery circuit which is capable of satisfying all of the above conditions.

\begin{procedure}[Construction of path-graph surgery circuit]
\leavevmode
\begin{enumerate}
    \item  Fix a desired surgery gadget, a previously constructed native memory schedule of depth $D_{\rm nat}$, and a desired merged-round CNOT depth $D\geq D_{\rm nat}$.
      \item Introduce the integer variables $t_X(a,q),t_Z(b,q)\in\{0,\ldots,D-1\}$ for the required CNOT layers, and write $\mathbf t$ for their collection. Initially fix the native CNOT layers by mapping native layer $t$ to
    \begin{equation}
\phi(t)=\operatorname{round}\left(\frac{D-1}{D_{\rm nat}-1}t\right).
    \end{equation}
    For each native data qubit $q$, enumerate sets of unoccupied layers whose cardinality equals the number of added-$X$ CNOTs on $q$. Retain the sets minimizing the largest positive excess over any bound in Eq.~\ref{eq:surgery_data_interleaving}.
    \item Use CP-SAT to assign a layer to every added-$X$ CNOT involving native data. At each data qubit, require these CNOTs to use the layer numbers from one of the choices retained in the preceding step. Require each data qubit and each measurement ancilla to participate in at most one CNOT per layer. Any assignment satisfying these requirements is sufficient. Next, keep all assigned layers fixed and use CP-SAT to assign layers to the CNOTs involving carriers. Require each carrier and each measurement ancilla to participate in at most one CNOT per layer, including the CNOTs whose layers are already fixed. Again, any satisfying assignment is sufficient.
    \item   Allow all CNOT layers to change, including those inherited from the native schedule, while still requiring every qubit to participate in at most one CNOT per layer. Impose Eq.~\ref{eq:surgery_data_interleaving}, require $K_{ab}$ as defined in Eq. \ref{Eq:commutation} to be zero for every native $X$ check $a$ and measured $Z$ check $b$, and impose the added-$X$ requirement in Eq.~\ref{eq:surgery_first_contact}. For each added $X$ check $a$ and measured $Z$ check $b$, introduce a binary variable $v_{ab}$ equal to one exactly when $K_{ab}$ is odd. For each subset $h$ of the support of an added $X$ check $a$ whose consecutive placement is forbidden by Eq.~\ref{eq:surgery_hook_exclusion}, introduce a binary variable $u_{a,h}$ equal to one when that forbidden placement occurs. For each measured native $Z$ check $b$, introduce a binary variable $f_b$ equal to one when its requirement in Eq.~\ref{eq:surgery_first_contact} fails. Solve
    \begin{equation}
        \min_{\mathbf t,v,u,f}
        \left(
            \sum_{a,b}v_{ab}
            +\sum_{a,h}u_{a,h}
            +\sum_b f_b
        \right)
    \end{equation}
    subject to the stated requirements and the defining conditions for these binary variables. Supply the preceding assignment as suggested values for the CNOT layers, without fixing them. Continue until the objective is zero or the search time is exhausted.

    \item After obtaining an objective value of zero, require every $v_{ab}$, $u_{a,h}$, and $f_b$ to remain zero while allowing the CNOT layers to change. Include the carrier conditions in Eqs.~\ref{eq:surgery_carrier_hook_count}, \ref{eq:surgery_carrier_error}, and \ref{eq:surgery_carrier_Z_hook}. Index their individual inequalities by $j$, writing $g_j(\mathbf t)$ for the left-hand side and $b_j$ for the required upper bound. Introduce nonnegative integer variables $s_j$ and solve
    \begin{equation}
        \min_{\mathbf t,s}\sum_j s_j
        \qquad\text{subject to}\qquad
        g_j(\mathbf t)\leq b_j+s_j,
    \end{equation}
    retaining all requirements from the preceding step. We include the additional variable $s_j$ to permit the corresponding bound to be exceeded during the search; an objective  value of zero must be reached to verify all of the carrier conditions.

    \item Identify the checks or carriers involved in any remaining violated condition. Allow changes to the CNOT layers of checks participating in violated conditions, as well as of opposite-type checks sharing its support. For a carrier, allow changes to all CNOT layers of checks containing it. Fix every other CNOT layer to its current value during this rescheduling. Repeat the relevant optimization above, additionally requiring the variable recording the selected violation to be zero. If necessary, allow changes to further opposite-type checks sharing qubits with the checks already selected. Return a schedule once all  constraints hold. 
\end{enumerate}

\end{procedure}
We produce one circuit using this method for one seed of each of the three types of surgery gadgets for the $[[306,54,18]]$ code, as well as for an additional gadget to perform a joint ZZ measurement between the $[[306,54,18]]$ and $[[210,6,16]]$ codes.

\subsection{Compiling Clifford gates}
We now discuss how one can use these surgery gadgets to compile universal Clifford gates. To enable this compilation, we reserve the following canonical logical qubits, expressed in the notation of Table~\ref{tab:canonical-logical-bases}
\begin{equation}
\begin{aligned}
 p&=(14,1),\qquad m=(12,9),\\
 a&=(24,4),\qquad b=(13,9).
\end{aligned}
\end{equation}
The qubit $p$ will be used to supply the phase-gate resource, $m$ will mediate the CNOT gates, and the pair $(a,b)$ will supply the Hadamard resource. The remaining $50$ logical qubits carry computational data. We let $\ket{P_r}$ denote the eigenstate of a single logical qubit Pauli $P$ with eigenvalue $(-1)^r$.  First, use the single-logical $X$ and $Z$ surgery gadgets to measure $\overline X_p$, $\overline X_m$, $\overline Z_a$, and $\overline X_b$. Recording their outcomes as $h_p,h_m,z_a,x_b$, respectively, prepares the known product state
\begin{equation}
 \ket{X_{h_p}}_p\ket{X_{h_m}}_m
 \ket{Z_{z_a}}_a\ket{X_{x_b}}_b.
\end{equation}
To complete the Hadamard resource, define the commuting logical operators
\begin{equation}
 A=\overline Z_a\overline X_b,\qquad
 B=\overline X_a\overline Z_b.
\end{equation}
The initial product state on $(a,b)$ is an eigenstate of $A$ with eigenvalue $(-1)^k$, where $k=z_a\oplus x_b$. Measuring $B$ with outcome $h$ therefore prepares the unique two logical qubit state $\ket{R_{k,h}}$ satisfying
\begin{equation}
\begin{aligned}
 A\ket{R_{k,h}}&=(-1)^k\ket{R_{k,h}},\\
 B\ket{R_{k,h}}&=(-1)^h\ket{R_{k,h}}.
\end{aligned}
\label{eq:hadamard-resource}
\end{equation}
This final measurement is available from the fold circuit of Lemma~\ref{lem:fold-D}. Indeed, the canonical representatives $\mathbf x_a=x^{47}p_{51}e_{24}$ and $\mathbf z_b=p_{51}^{\dagger}e_{13}$ satisfy $\mathbf x_aM=\mathbf z_b$ and $Q(\mathbf x_a)=0$. Consequently,
\begin{equation}
 D\overline X_aD^\dagger
   =\overline X_a\overline Z_b=B.
\end{equation}
We therefore can measure these operators by conjugating the relevant single X measurement by the fold-transversal Clifford.

We now describe the gate protocols. Write $\mathcal M_r(P)$ for a nondestructive measurement of the logical Pauli $P$ with decoded outcome $(-1)^r$. Measurement sequences below are written in chronological order. A branch $K\propto PU$ implements the desired logical gate $U$ with a known Pauli byproduct $P$, which we track classically.  We start with the $S$ gate. Suppose first that the phase ancilla is in $\ket{X_{h_p}}_p$. For any computational logical qubit $j$, perform
\begin{equation}
 \mathcal M_u(\overline Z_j\overline Z_p)
 \longrightarrow
 \mathcal M_v(\overline Y_p).
\end{equation}
The resulting data branch and final ancilla state are
\begin{equation}
\begin{aligned}
 K_{X\rightarrow Y}
   &\propto \overline Z_j^{1\oplus h_p\oplus u\oplus v}
             \overline S_j,\\
 p&:\ket{Y_v}.
\end{aligned}
\end{equation}
If instead the ancilla is in $\ket{Y_{h_p}}_p$, use
\begin{equation}
 \mathcal M_u(\overline Z_j\overline Z_p)
 \longrightarrow
 \mathcal M_v(\overline X_p),
\end{equation}
which gives
\begin{equation}
\begin{aligned}
 K_{Y\rightarrow X}
   &\propto \overline Z_j^{h_p\oplus u\oplus v}
             \overline S_j,\\
 p&:\ket{X_v}.
\end{aligned}
\end{equation}
Each protocol uses a two-round product measurement followed by a one-round single-logical measurement, giving three merged syndrome extraction rounds. The $Y$ readout uses the $Y$ measurement gadget of Lemma~\ref{lem:uq-y-surgery}, adding two physical fold layers. Alternating the variants allows repeated phase gates without preparing the ancilla again.

Moving on to the Hadamard, let the current state of $(a,b)$ be $\ket{R_{k,h}}$. Within the eigenspace $A=(-1)^k$, the resource constraint gives
\begin{equation}
 \overline X_b=(-1)^k\overline Z_a.
\end{equation}
Thus coupling the data to $\overline Z_a$ or $\overline X_b$ couples it to the same ancillary operator, up to the known sign $(-1)^k$. For a computational logical qubit $j$, perform
\begin{equation}
 \mathcal M_u(\overline Z_j\overline Z_a)
 \longrightarrow
 \mathcal M_v(\overline X_j\overline X_b)
 \longrightarrow
 \mathcal M_w(B).
\end{equation}
Every measured operator commutes with $A$, so its eigenvalue $(-1)^k$ is preserved. The final measurement therefore projects the ancillary pair onto $\ket{R_{k,w}}$. Writing $\Pi_r(P)=(I+(-1)^rP)/2$, the resulting operator on the data is
\begin{equation}
 K_H=
 \bra{R_{k,w}}
 \Pi_v(\overline X_j\overline X_b)
 \Pi_u(\overline Z_j\overline Z_a)
 \ket{R_{k,h}}.
\end{equation}
Since $\overline Z_a$ commutes with $A$ and anticommutes with $B$, we may choose the phases of the resource states so that $\overline Z_a\ket{R_{k,h}}=\ket{R_{k,h\oplus1}}$. Expanding the projectors and using $\overline X_b=(-1)^k\overline Z_a$ consequently gives
\begin{equation}
\begin{aligned}
 K_H=\frac14\bigl[&
 \delta_{w,h}
 \bigl(I+(-1)^\beta\overline X_j\overline Z_j\bigr)\\
 &+(-1)^u\delta_{w,h\oplus1}
 \bigl(\overline Z_j+(-1)^\beta\overline X_j\bigr)
 \bigr],
\end{aligned}
\end{equation}
where $\beta=k\oplus u\oplus v$. The Hadamard follows from the identities
\begin{equation}
\begin{aligned}
 I+XZ&=\sqrt2\,XH,\\
 I-XZ&=\sqrt2\,ZH,\\
 X+Z&=\sqrt2\,H.
\end{aligned}
\end{equation}
For $w=h$, the branch is therefore proportional to $X^{1\oplus\beta}Z^\beta H$, while for $w=h\oplus1$ it is proportional to $X^\beta Z^\beta H$. Combining these cases gives
\begin{equation}
\begin{aligned}
 K_H&\propto
 \overline X_j^{\alpha_H}\overline Z_j^{\beta_H}
 \overline H_j,\\
 \alpha_H&=1\oplus h\oplus k\oplus u\oplus v\oplus w,\\
 \beta_H&=k\oplus u\oplus v.
\end{aligned}
\end{equation}
The ancillary pair finishes in $\ket{R_{k,w}}$, decoupled from the data, so updating $h$ to $w$ leaves it ready for the next Hadamard. The protocol costs $2+2+1=5$ merged syndrome extraction rounds, together with two physical fold layers for the final readout.

Finally, for CNOT, we use the standard measurement-based construction \cite{Gottesman1999HigherDimensional}. Let $c$ and $t$ be distinct computational logical qubits in the same block. If the mediator is in $\ket{X_{h_m}}_m$, perform
\begin{equation}
 \mathcal M_u(\overline Z_c\overline Z_m)
 \longrightarrow
 \mathcal M_v(\overline X_t\overline X_m)
 \longrightarrow
 \mathcal M_w(\overline Z_m).
 \label{eq:uq-cnot-x-protocol}
\end{equation}
The data branch and final mediator state are
\begin{equation}
\begin{aligned}
 K_X&\propto
 \overline Z_c^{h_m\oplus v}
 \overline X_t^{u\oplus w}
 \overline{\mathrm{CNOT}}_{c\rightarrow t},\\
 m&:\ket{Z_w}.
\end{aligned}
\end{equation}
When the mediator is instead in $\ket{Z_{h_m}}_m$, reverse the order of the parity measurements and change the final readout:
\begin{equation}
 \mathcal M_u(\overline X_t\overline X_m)
 \longrightarrow
 \mathcal M_v(\overline Z_c\overline Z_m)
 \longrightarrow
 \mathcal M_w(\overline X_m).
 \label{eq:uq-cnot-z-protocol}
\end{equation}
This gives
\begin{equation}
\begin{aligned}
 K_Z&\propto
 \overline Z_c^{u\oplus w}
 \overline X_t^{h_m\oplus v}
 \overline{\mathrm{CNOT}}_{c\rightarrow t},\\
 m&:\ket{X_w}.
\end{aligned}
\end{equation}
Both variants cost $2+2+1=5$ merged rounds. Now, we let $c$ belong to block $1$ and $t$ to block $2$. Choose the mediator $m$ from block $1$ and use the same protocols, Eqs.~\eqref{eq:uq-cnot-x-protocol} and~\eqref{eq:uq-cnot-z-protocol}. The $ZZ$ measurement remains within block $1$, while the $XX$ measurement becomes $\overline X_t^{(2)}\overline X_m^{(1)}$.

\section{Magic State Preparation and Injection}
\label{sec:magic}
\subsection{Internal cup product CCZ circuits}
The first approach we take to produce tricycle codes with a logical CCZ implemented by few physical CCZ gates is based on the internal cup product construction developed in Ref.~\cite{Breuckmann2026CupsAndGatesII}. We now review this construction and compare it to the previously studied copy-cup gates. Let us assume that each input classical cochain complex for a three-dimensional lifted-product code satisfies the ILR.  In this case, one may hope to attain an internal logical CCZ circuit in the usual way, setting
\begin{equation}
    \Psi_{\cup,3}(x_1,x_2,x_3)=\int_3 x_1 \cup_R x_2 \cup_R x_3 \qquad (x_1,x_2,x_3) \in  (D^1)^3,
\end{equation}
and
\begin{equation}
\begin{aligned} b(x_1,x_2)&=\Psi_{\cup,3}(x_1,x_1,x_2)+\Psi_{\cup,3}(x_2,x_1,x_1)\\ &\quad+\Psi_{\cup,3}(x_1,x_2,x_1)+\Psi_{\cup,3}(x_2,x_2,x_1)\\ &\quad+\Psi_{\cup,3}(x_1,x_2,x_2)+\Psi_{\cup,3}(x_2,x_1,x_2),\\ c(x_1,x_2,x_3)&=\sum_{\pi\in S_3}\Psi_{\cup,3}(x_{\pi(1)},x_{\pi(2)},x_{\pi(3)}). \end{aligned}
\end{equation}
One may then define
\begin{equation}
\begin{aligned}
U_{CCZ}
&= \prod_{x\in\overline{D^1}}
   Z^{\Psi_{\cup,3}(x,x,x)} \\
&\quad \times
   \prod_{\{x_1,x_2\}\subset\overline{D^1}}
   CZ^{b(x_1,x_2)} \\
&\quad \times
   \prod_{\{x_1',x_2',x_3'\}\subset\overline{D^1}}
   CCZ^{c(x_1',x_2',x_3')}
\end{aligned}
\label{ccz_circuit}
\end{equation}
as a logical operator on the codespace, where $\overline{D^1}$ denotes the single-qubit basis. There is an issue with this construction, which is that in many cases, including the one we will subsequently consider with the standard preorientation on a tricycle code with weight-2 input factors,   $\widetilde{x}_1\cup_R \widetilde{x}_2=\widetilde{x}_2\cup_R \widetilde{x}_1$ over $\mathbb{F}_2$ where the $\widetilde{x}_i$ denote homology classes. Consequently, for these cases,  the logical CCZ action of our circuit will be trivial. In order to get around this problem, consider the chain maps
\begin{equation}
    D^\bullet\xrightarrow[]{F_i}D^\bullet \qquad i \in \{1,2,3\},
\end{equation}
and a corresponding trilinear map
\begin{equation}
    \Psi_{\cup,3}(x_1,x_2,x_3)=\int_3 F_1x_1 \cup_R F_2x_2 \cup_R F_3x_3.
\end{equation}
This will also be a cohomological invariant since the $F_i$ are chain maps and the ILR is satisfied in the top degree. However, since the $F_i$ can be different, the symmetry of the cup product no longer rules out nontrivial logical action.

The codes we are interested in discovering internal CCZ circuits for are tricycle codes over a lift group $G$ with input classical complexes defined by the polynomials $1+T_i$, for $T_i\in G$, which automatically satisfy the ILR. Going forward, we will use cochain complex notation rather than the chain complex notation used in the previous section in order to be consistent with previous magic code literature. The chain map ansatz we use for the search is given in the following lemma.
\begin{lemma}
Let $x_{s,h}$ denote a basis element of the qubit space $D^1$ of a tricycle code with input factors $1+T_i$ over a finite Abelian lift group $G$, where $s\in\{1,2,3\}$ denotes the sector and $h\in G$ labels the element within that sector. Write $G$ additively and read sector indices modulo three. Let $\rho\in\operatorname{Aut}(G)$ satisfy $\rho(T_i)=T_{i+1}$.

For $a\in\{1,2\}$, $\epsilon\in\{0,1\}$, and $t\in G$, define
\begin{equation}
\mathcal P_{a,\epsilon,t}x_{s,h} = x_{s+a,\, (-1)^\epsilon\rho^a(h)+\epsilon T_{s+a}+t}.
\end{equation}
Then, for independently chosen $\epsilon_2,\epsilon_3\in\{0,1\}$ and $t_2,t_3\in G$,
\begin{equation}
F_1=\mathrm{id},\qquad
F_2=\mathcal P_{a,\epsilon_2,t_2},\qquad
F_3=\mathcal P_{3-a,\epsilon_3,t_3}
\end{equation}
extend to cochain automorphisms of $D^\bullet$.
\end{lemma}
\begin{proof}
Fix $a,\epsilon,t$ and write $\mathcal P=\mathcal P_{a,\epsilon,t}$. In degree $r$, use basis elements $x_{S,h}$ with $|S|=r$, and extend $\mathcal P$ by
\begin{equation}
\mathcal P^{(r)}x_{S,h}=x_{S+a,\,(-1)^\epsilon\rho^a(h)+\epsilon\Theta_{S+a}+t},\qquad \Theta_S=\sum_{i\in S}T_i.
\end{equation}
The coboundary is
\begin{equation}
\delta_r x_{S,h}=\sum_{i\notin S}\left(x_{S\cup\{i\},h}+x_{S\cup\{i\},h+T_i}\right).
\end{equation}
Set $H=(-1)^\epsilon\rho^a(h)+\epsilon\Theta_{S+a}+t$ and $U_i=(S\cup\{i\})+a$. Using $\rho^a(T_i)=T_{i+a}$ and $\Theta_{U_i}=\Theta_{S+a}+T_{i+a}$, we obtain
\begin{equation}
\begin{aligned}
\delta_r\mathcal P^{(r)}x_{S,h}
&=\sum_{i\notin S}\left(x_{U_i,H}+x_{U_i,H+T_{i+a}}\right),\\
\mathcal P^{(r+1)}\delta_r x_{S,h}
&=\sum_{i\notin S}\left(x_{U_i,H+\epsilon T_{i+a}}+x_{U_i,H+(\epsilon+(-1)^\epsilon)T_{i+a}}\right).
\end{aligned}
\end{equation}
For $\epsilon=0$, the summands agree termwise; for $\epsilon=1$, the two terms in each summand are exchanged. Hence $\delta_r\mathcal P^{(r)}=\mathcal P^{(r+1)}\delta_r$ for $r=0,1,2$, so each $F_i$ is a cochain map. In each degree this map permutes sectors and acts by a bijection on group coordinates, so it is invertible. 
\end{proof}
We choose this cochain automorphism ansatz since it can be implemented on a wide class of tricycle codes with weight-2 input entries, only requiring that a suitable group automorphism $\rho$ exists.  Among tricycle codes with inputs $1+T_i$ and three logical qubits, we exhaustively enumerate all such input entries and all parameter choices within that ansatz, for $d\ge2$ and $|G|\le33$, and for $d\ge5$ and $|G|\le60$. A non-exhaustive random search was also performed for groups of order up to 100.  Promising results from this search are given in Table~\ref{tab:direct-internal-cup-ccz}. For the non-cyclic groups given in the table, the automorphisms are
\begin{equation}
\begin{aligned}
\rho_{81}(u,v)&=(u+v,\;3u+7v), &&(u,v)\in C_3\times C_9,\\
\rho_{240}(u,v)&=(3u+v,\;15u+16v), &&(u,v)\in C_4\times C_{20},\\
\rho_{300}(u,v)&=(2u+v,\;8u+17v), &&(u,v)\in C_5\times C_{20}.
\end{aligned}
\end{equation}
\begin{table}[htbp]
\centering
\small
\setlength{\tabcolsep}{4pt}
\renewcommand{\arraystretch}{1.2}
\begin{tabular}{@{}lccccc@{}}
\toprule
Code & $G,\rho$ & $t_2$ & $t_3$ & $N_{\mathrm{CCZ}}$ & $d_{\mathrm{CCZ}}$\\
\midrule
$[[9,3,2]]$~\cite{AasenEtAl2025GeometricallyEnhanced} & $C_3,\ h\mapsto h$ & $1$ & $2$ & $3$ & $1$\\
$[[21,3,3]]$\cite{AasenEtAl2025GeometricallyEnhanced} & $C_7,\ h\mapsto2h$ & $0$ & $0$ & $13$ & $1$\\
$[[27,3,3]]$ & $C_9,\ h\mapsto4h$ & $4$ & $5$ & $15$ & $2$\\
$[[42,3,4]]$ & $C_{14},\ h\mapsto9h$ & $3$ & $8$ & $26$ & $2$\\
$[[54,3,4]]$ & $C_{18},\ h\mapsto7h$ & $7$ & $8$ & $30$ & $2$\\
$[[81,3,5]]$\cite{li2026transversal} & $C_3\times C_9,\rho_{81}$ & $(0,7)$ & $(2,2)$ & $51$ & $3$\\
$[[114,3,6]]$\cite{AasenEtAl2025GeometricallyEnhanced} & $C_{38},\ h\mapsto11h$ & $31$ & $20$ & $74$ & $2$\\
$[[240,3,7]]$ & $C_4\times C_{20},\rho_{240}$ & $(1,16)$ & $(1,17)$ & $155$ & $5$\\
$[[300,3,8]]$ & $C_5\times C_{20},\rho_{300}$ & $(1,17)$ & $(1,18)$ & $196$ & $4$\\
\bottomrule
\end{tabular}
\caption{Direct internal cup-product CCZ circuits. In the basis-action convention of the lemma, all rows use $F_1=\mathrm{id}$, $F_2=\mathcal P_{2,0,t_2}$, and $F_3=\mathcal P_{1,0,t_3}$. The automorphisms for the noncyclic groups are defined above. All circuits have maximum CCZ participation two, except the $\llbracket9,3,2\rrbracket$ circuit, which has participation one. $d_{\mathrm{CCZ}}$ is the minimum number of CCZ locations whose combined support contains a nontrivial logical Pauli.}
\label{tab:direct-internal-cup-ccz}
\end{table}
\subsection{Sparse internal and external CCZ circuits via numerical search}
While the internal cup product approach does indeed produce circuits with smaller CCZ counts than those previously known, we seek to find further improvements by going beyond the cup product ansatz. To do this, we implement a numerical search method for sparse internal and external logical CCZ circuits on tricycle codes. Previous work \cite{WebsterEtAl2023DiagonalLogical,Bauer2026DiagonalGates} has studied the problem of searching for diagonal gates in CSS codes in great detail; our approach follows the algebraic frameworks of these results, with some additional modifications made to optimize for low CCZ count.

We now describe the formulation of the search. Let $S_X$ be an independent row basis of $H_X$, and choose logical $X$ representatives $L_X$ such that the rows of
\begin{equation}
M=\begin{bmatrix}S_X\\L_X\end{bmatrix}
\end{equation}
form a basis of $\ker H_Z$. We can then write a given computational basis state as $x=M^Tu$, where $u=(s,\ell)$ contains stabilizer coordinates $s$ and logical coordinates $\ell$.  A diagonal circuit preserves the codespace if and only if its phase is independent of $s$.

Let $\mathcal T$ be the set of allowed physical qubit triples on which we may implement a CCZ, and let $z_t\in\mathbb F_2$ indicate whether the CCZ on triple $t$ is applied. The selected gates act as
\begin{align}
    U_z\ket{M^Tu}&=(-1)^{f_z(u)}\ket{M^Tu}, \\
    f_z(u)&=\sum_{t\in\mathcal T}z_t\prod_{i\in t}(M^Tu)_i. \notag
\end{align}
To obtain a nontrivial logical CCZ circuit up to a physical $Z$/CZ correction, we require $f_z(s,\ell)=p_z(\ell)+q_z(s,\ell)$, where $p_z$ is a nonzero homogeneous cubic polynomial and $\deg q_z\le2$. To impose this condition, we collect the cubic coefficients of $f_z$ into a binary matrix $C$, with one column for each allowed physical triple and one row for each cubic monomial. For a physical triple $t=\{i,j,k\}$, the phase is a product of three linear forms,
\begin{equation}
    \prod_{q\in t}(M^Tu)_q
    =\left(\sum_a M_{ai}u_a\right)
     \left(\sum_b M_{bj}u_b\right)
     \left(\sum_c M_{ck}u_c\right).
\end{equation}
To obtain $u_\alpha u_\beta u_\gamma$, with $\alpha<\beta<\gamma$, each of these three variables must be chosen when expanding the above product exactly once. Adding these six contributions gives
\begin{equation}
\begin{aligned}
    C_{\alpha\beta\gamma,t}
    &=M_{\alpha i}M_{\beta j}M_{\gamma k}
      +M_{\alpha i}M_{\gamma j}M_{\beta k}\\
    &\quad+M_{\beta i}M_{\alpha j}M_{\gamma k}
      +M_{\beta i}M_{\gamma j}M_{\alpha k}\\
    &\quad+M_{\gamma i}M_{\alpha j}M_{\beta k}
      +M_{\gamma i}M_{\beta j}M_{\alpha k}\\
    &=\det\begin{pmatrix}
        M_{\alpha i}&M_{\alpha j}&M_{\alpha k}\\
        M_{\beta i}&M_{\beta j}&M_{\beta k}\\
        M_{\gamma i}&M_{\gamma j}&M_{\gamma k}
    \end{pmatrix}.
\end{aligned}
\end{equation}
 This is the expression given in Eq.~(30) of Ref.~\cite{Bauer2026DiagonalGates} for converting a CCZ circuit to the corresponding cubic coefficients.  We partition the rows according to whether the corresponding monomial contains a stabilizer coordinate,
\begin{equation}
    C=\begin{bmatrix}A\\B\end{bmatrix},
\end{equation}
where $Az$ collects all stabilizer-dependent cubic coefficients and $Bz$ collects the purely logical cubic coefficients. Thus, we require
\begin{equation}
    Az=0,\qquad Bz\neq0.
    \label{Eq:search_conditions}
\end{equation}
Notably, unlike in Ref.~\cite{Bauer2026DiagonalGates}, we do not enforce any condition on the $q_z(s,\ell)$ term of the decomposition of $f_z$ because it can always be removed without adding CCZ gates. To see this, first write
\begin{equation}
    q_z(u)=\sum_\alpha \lambda_\alpha u_\alpha
+\sum_{\alpha<\beta}\mu_{\alpha\beta}u_\alpha u_\beta,
\end{equation}
where $\lambda_\alpha$ and $\mu_{\alpha\beta}$ are known coefficients determined by the selected CCZ circuit. Since the rows of $M$ are independent, we can choose a matrix $R$ satisfying
\begin{equation}
    RM^T=I.
\end{equation}
Thus, we can write
\begin{equation}
    u_\alpha=\sum_i R_{\alpha i}x_i.
\end{equation}
Substituting these expressions into $q_z$ and reducing using $x_i^2=x_i$ gives
\begin{equation}
    q_z(Rx)=\sum_i a_i x_i+\sum_{i<j}b_{ij}x_ix_j,
\end{equation}
where
\begin{align}
    a_i
    &=\sum_\alpha\lambda_\alpha R_{\alpha i}
      +\sum_{\alpha<\beta}\mu_{\alpha\beta}R_{\alpha i}R_{\beta i},\\
    b_{ij}
    &=\sum_{\alpha<\beta}\mu_{\alpha\beta}
      \left(R_{\alpha i}R_{\beta j}+R_{\alpha j}R_{\beta i}\right).
\end{align}
 Each linear term specifies a physical $Z$ gate, and each quadratic term specifies a physical CZ gate, giving the correction circuit
\begin{equation}
    D_z=\prod_i Z_i^{a_i}\prod_{i<j}\mathrm{CZ}_{ij}^{b_{ij}}.
\end{equation}
We seek to find solutions to Eq. \ref{Eq:search_conditions} while minimizing
\begin{equation}
N_{\mathrm{CCZ}}(z)=\sum_{t\in\mathcal T}z_t,
\qquad
\Delta(z)=\max_q\sum_{\substack{t\in\mathcal T\\q\in t}}z_t.
\end{equation}
For the case of cyclic tricycle codes, each qubit can be assigned a label $(b,s,r)$, where $b \in \{1,2,3\}$ gives the block label for the external case or $b=1$ for the internal case, $s \in \{1,2,3\}$ gives the sector label, and $r \in C_{\ell} $ gives the cyclic label. For an allowed physical triple on which one may place a CCZ, $t=\{q_1,q_2,q_3\}$, define
\begin{equation}
O(t)=\left\{\{\tau^h q_1,\tau^h q_2,\tau^h q_3\}:h\in\mathbb Z_\ell\right\}.
\end{equation}
Let $O_1,\ldots,O_J$ be the distinct translation orbits of allowed triples for a given code. For each orbit, define
\begin{equation}
    \widehat A_{O_j}=\sum_{t\in O_j}A_t,
    \qquad
    \widehat B_{O_j}=\sum_{t\in O_j}B_t,
\end{equation}
where $A_t$ and $B_t$ are the corresponding columns of $A$ and $B$, and the sums are over $\mathbb F_2$. Collect these columns into the matrices
\begin{equation}
\begin{aligned}
    \widehat A&=\begin{bmatrix}\widehat A_{O_1}&\cdots&\widehat A_{O_J}\end{bmatrix},\\
    \widehat B&=\begin{bmatrix}\widehat B_{O_1}&\cdots&\widehat B_{O_J}\end{bmatrix}.
    \label{eq:coefficient_matrices}
\end{aligned}
\end{equation}
Assign a binary variable $y_j$ to each orbit $O_j$, with $y_j=1$ selecting every CCZ in that orbit. Writing $y=(y_1,\ldots,y_J)^T$, the consistency equations become
\begin{equation}
    \widehat Ay=0,
    \qquad
    \widehat By\neq0.
\end{equation}
We now present the algorithm used to search for CCZ circuits in this framework.
\begin{procedure}[Sparse CCZ circuit search]
\leavevmode
\label{proc:sparse_ccz_search}
\begin{enumerate}
    \item Fix a positive integer $T$ specifying the number of elimination trials. For internal circuits, allow all triples of distinct physical qubits. For external circuits, allow all triples containing one qubit from each block.

    \item Enumerate the distinct translation orbits of allowed triples. For each orbit $O$, compute its cubic coefficients, $\widehat A_O$ and $\widehat B_O $. Discard orbits for which both cubic columns vanish, and remove redundant rows of the stabilizer-dependent coefficient matrix. Construct a list of remaining orbits, with each entry storing its physical triples $O$ and coefficient columns $\widehat A_O,\widehat B_O$. Assign one binary variable to each entry such that selecting it applies every CCZ in that orbit.

    \item Label the remaining orbits $O_1,\ldots,O_J$, and let $\widehat A,\widehat B$ be the corresponding matrices from Eq. \ref{eq:coefficient_matrices}. Choose a uniformly random column permutation and perform Gaussian elimination on $\widehat A$ using this order. Let $\widetilde A$ be the row-reduced matrix, with pivot columns $p_1,\ldots,p_\rho$. For each nonpivot column $j$, construct
    \begin{equation}
        v_j=e_j+\sum_{a=1}^{\rho}\widetilde A_{aj}e_{p_a}.
    \end{equation}
    These vectors form a basis of $\ker\widehat A$.

    \item Fix a bank size $P$. Order the vectors $v_j$ by increasing support size, breaking ties by their order of construction. Form a bank $\mathcal K$ containing the first $P$ vectors and the first $P$ satisfying $\widehat Bv_j\neq0$, removing duplicates and using all available vectors if either list has fewer than $P$ entries. Generate the candidates
    \begin{equation}
        \mathcal V
        =\{v_j\}_j
        \cup
        \{v+v':v,v'\in\mathcal K,\ v\neq v'\}.
    \end{equation}
    We include the pairwise sums to search for sparser circuits, since an orbit selected by both vectors cancels. By construction, every candidate satisfies $\widehat Ay=0$; discard candidates for which $\widehat By=0$.

    \item Repeat the elimination and candidate generation with new column permutations until the search budget is exhausted. Collect the distinct surviving orbit selections from all trials. For each selection $y$, apply every CCZ in each orbit $O_j$ with $y_j=1$ to obtain $U_z$. Compute the lower-degree phase $q_z$ and construct the physical correction $D_z$ as above. Return the corrected circuits $D_zU_z$ together with their logical action $\widehat By$.
\end{enumerate}
\end{procedure}
We then run this search procedure on tricycle codes with all input polynomials of Hamming weights two or four, and cyclic lifts 3-18, using a bank size of 120, 20 elimination trials for external circuits, and 10 elimination trials for internal circuits. The results of this search are shown in Table~\ref{tab:sparse_ccz_results}. Notably, many of the internal and external circuits require fewer CCZs at a given $d_{\mathrm{CCZ}}$ than the cup product circuits do. As a consequence, all of the factory codes which we simulate arise from the CCZ circuits found via the numerical search.

One might notice that the $\llbracket 45,3,3 \rrbracket$ code in the table has the same parameters, CCZ count, and degree one would obtain by taking three copies of the $\llbracket 15,1,3 \rrbracket$ quantum Reed-Muller code and its associated CCZ circuit \cite{paetznick2013universal}. However, these codes are not equivalent, which can be seen from counting the number of weight-4 stabilizers. This provides a nice example of how structure beyond relevant code parameters can be important in a magic factory, as the lack of lifted structure present in three copies of a  $\llbracket 15,1,3 \rrbracket$ code would obstruct the dimension jump escape used in this work to produce high-fidelity, usable CCZ states.
\begin{table}[t]
    \centering
    \small
    \setlength{\tabcolsep}{3pt}
    \renewcommand{\arraystretch}{1.1}
    \begin{tabular}{@{}lcccccc@{}}
        \toprule
        Circuit & $[[n,k,d]]$ & $W_X$ & $W_Z$ & $N_{\mathrm{CCZ}}$ & $\Delta$ & $d_{\mathrm{CCZ}}$ \\
        \midrule
        Internal & $[[15,3,3]]$ & $8$  & $4,6$ & $5$   & $1$ & $1$ \\
        Internal & $[[15,3,3]]$ & $8$  & $4,6$ & $10$  & $3$ & $2$ \\
        Internal & $[[21,3,3]]$ & $8$  & $4,6$ & $14$  & $3$ & $2$ \\
        Internal & $[[24,3,3]]$ & $12$ & $8$   & $8$   & $1$ & $2$ \\
        Internal & $[[27,3,3]]$ & $8$  & $4,6$ & $27$  & $3$ & $3$ \\
        Internal & $[[27,3,4]]$ & $10$ & $6,8$ & $27$  & $3$ & $2$ \\
        Internal & $[[30,3,3]]$ & $12$ & $8$   & $20$  & $3$ & $3$ \\
        Internal & $[[30,3,4]]$ & $10$ & $6,8$ & $20$  & $3$ & $2$ \\
        Internal & $[[36,3,5]]$ & $10$ & $6,8$ & $52$  & $5$ & $2$ \\
        Internal & $[[45,3,3]]$ & $10$ & $6,8$ & $15$  & $1$ & $3$ \\
        \midrule
        External & $[[15,3,3]]$ & $8$  & $4,6$ & $30$  & $3$ & $3$ \\
        External & $[[21,3,3]]$ & $8$  & $4,6$ & $21$  & $3$ & $3$ \\
        External & $[[24,3,4]]$ & $8$  & $4,6$ & $64$  & $4$ & $4$ \\
        External & $[[33,3,5]]$ & $12$ & $8$   & $110$ & $5$ & $5$ \\
        External & $[[42,3,6]]$ & $12$ & $8$   & $168$ & $6$ & $6$ \\
        \bottomrule
    \end{tabular}
    \caption{CCZ circuits obtained from the numerical search. External code parameters are specified per block. $W_X$ and $W_Z$ list the distinct check weights, $N_{\mathrm{CCZ}}$ is the CCZ count, and $\Delta$ is the maximum CCZ participation of any physical qubit. $d_{\mathrm{CCZ}}$ is the minimum number of CCZ locations whose combined support contains a nontrivial logical Pauli.}
    \label{tab:sparse_ccz_results}
\end{table}
\subsection{Repetition and cube code concatenation} 
The internal CCZ circuits discovered through the previous methods are promising in that they require significantly fewer qubits to produce a logical CCZ than prior tricycle code constructions, but they tend to suffer from lower fault distance because single CCZ faults can create many of the physical Paulis needed for a logical operator. Furthermore, we wish ultimately to replace each CCZ with an $\llbracket 8,3,2 \rrbracket $ code in order to avoid having to apply physical CCZ gates, which requires that the CCZ circuits be made fully transversal. We now discuss methods to resolve these issues, as well as the details of the $ \llbracket 8,3,2 \rrbracket$ concatenation.

In order to increase the CCZ fault distance, we first apply an $X$-basis repetition encoding to selected physical qubits. We note that the idea of applying a CCZ with one qubit encoded in an $X$-basis repetition code appears in Ref.~\cite{JacintoEtAl2026CompactFactories} in the context of designing a $T$-to-CCZ distillation protocol starting from a single CCZ gate, whereas here we concatenate the repetition code with an existing code that supports a logical CCZ circuit. Our goal is to choose which qubits of the tricycle code to repeat, and the repetition length of each, such that the resulting circuit achieves a desired $d_{\mathrm{CCZ}}$ with as few physical CCZ gates as possible.

Let $\mathcal E$ be the set of CCZ triples in the original circuit. For each physical qubit $q$, choose a positive integer $r_q$ and replace it with qubits $(q,1),\ldots,(q,r_q)$. We add the repetition stabilizers
\begin{equation}
    X_{q,1}X_{q,a},\qquad a\in\{2,\ldots,r_q\},
\end{equation}
and represent the original single-qubit Pauli operators by
\begin{equation}
    \overline X_q=X_{q,1},
    \qquad
    \overline Z_q=\prod_{a=1}^{r_q}Z_{q,a}.
\end{equation}
The original $X$ and $Z$ checks are then encoded using these representatives. Each original computational-basis coordinate is the parity of its repetition qubits,
\begin{equation}
    x_q=\sum_{a=1}^{r_q}x_{q,a}\pmod2.
\end{equation}
Consequently, the encoded CCZ implementation is
\begin{equation}
    \overline{\mathrm{CCZ}}_{ijk}
    =
    \prod_{a=1}^{r_i}
    \prod_{b=1}^{r_j}
    \prod_{c=1}^{r_k}
    \mathrm{CCZ}_{(i,a),(j,b),(k,c)}.
\end{equation}
Applying this replacement to every gate and encoding the $Z$/CZ correction in the same way preserves the original logical action. The resulting CCZ count and number of added qubits are
\begin{equation}
\begin{aligned}
    N_{\mathrm{CCZ}}(r)&=\sum_{t\in\mathcal E}\prod_{q\in t}r_q,\\
    n_{\mathrm{add}}(r)&=\sum_q(r_q-1).
\end{aligned}
\end{equation}
 A $Z$ error commutes with the added $XX$ stabilizers only if it acts on every repetition qubit belonging to a given coordinate, or on none of them. Thus, a nontrivial logical $Z$ support $L$ of the original code becomes a logical operator occupying all $r_q$ copies of every $q\in L$. Increasing selected repetition lengths can therefore increase the number of faulty CCZ locations required to support such an operator.

We wish to exclude logical $Z$ errors supported on fewer than $d_\star$ faulty locations. Consider a multiset $F$ of original CCZ triples with $1\leq|F|<d_\star$.  Define
\begin{equation}
    c_q(F)=\sum_{t\in F}\mathbf 1_{\{q\in t\}},
\end{equation}
which counts how many of these triples contain coordinate $q$. Faults at the corresponding expanded locations can touch at most $c_q(F)$ copies of $q$. For every nontrivial logical $Z$ support $L$ contained in $\bigcup_{t\in F}t$, we therefore require
\begin{equation}
    \max_{q\in L}\bigl(r_q-c_q(F)\bigr)\geq1.
    \label{eq:xx-repetition-constraints}
\end{equation}
Imposing this condition for every multiset $F$ with $1\leq|F|<d_\star$ and every logical support $L$ contained in its union ensures that any set of fewer than $d_\star$ faulty CCZ locations leaves at least one repetition copy of every nontrivial logical $Z$ operator untouched. Such faults therefore cannot produce a logical $Z$ error, giving a $Z$-type CCZ fault distance of at least $d_\star$.

Let $\mathcal F_{<d_\star}$ denote the multisets considered above, and let $\mathcal L_Z(F)$ denote the nontrivial logical $Z$ supports contained in the union of $F$. We then use CP-SAT to solve the joint optimization
\begin{equation}
\begin{aligned}
    \min_{r\in\{1,\ldots,d_\star\}^n}
    &\quad \sum_{t\in\mathcal E}\prod_{q\in t}r_q\\
    \text{subject to}
    &\quad \max_{q\in L}\bigl(r_q-c_q(F)\bigr)\geq1\\
    &\quad \text{for every }F\in\mathcal F_{<d_\star},
    \ L\in\mathcal L_Z(F).
\end{aligned}
\end{equation}
 Any feasible solution excludes nontrivial logical $Z$ errors supported on fewer than $d_\star$ CCZ locations.

 We next make the CCZ gates disjoint by applying a $Z$-basis repetition encoding, following the fan-out construction of Ref.~\cite{Moore1998ParallelQuantum}. A distinction between the approach taken here and the approach simulated in Ref.~\cite{menon2026singleshotfactories} is that this repetition encoding is not performed after the base code has already been prepared, but is rather used to construct the factory itself. Let $\nu_q$ be the number of CCZ gates containing qubit $q$. For each participating qubit, introduce $\nu_q$ repetition qubits with stabilizers and encoded Pauli representatives
\begin{equation}
\begin{aligned}
    &Z_{q,1}Z_{q,a},\qquad a\in\{2,\ldots,\nu_q\},\\
    &\overline X_q=\prod_{a=1}^{\nu_q}X_{q,a},
    \qquad
    \overline Z_q=Z_{q,1}.
\end{aligned}
\end{equation}
The original checks are encoded using these representatives. We assign a distinct repetition qubit to each CCZ containing $q$, and apply each CCZ to its three assigned qubits. Since all copies of a coordinate have the same computational-basis value, this preserves the phase of every CCZ and hence the logical action of the circuit. Qubits absent from the CCZ circuit are left unchanged, so the resulting block size is
\begin{equation}
    n_{\mathrm{ZZ}}=3N_{\mathrm{CCZ}}+n_0,
\end{equation}
where $n_0$ counts these unused coordinates.

After the CCZ has been made transversal, we can replace each CCZ triple with an $\llbracket 8,3,2 \rrbracket$ code. Qubits which do not participate in any CCZ are paired and encoded in $\llbracket4,2,2\rrbracket$ blocks. Every nontrivial pure $Z$ logical class of either inner code has minimum weight two. Thus, a logical $Z$ occupying $b$ inner blocks has minimum encoded weight $2b$. When every outer qubit participates in a CCZ, the CCZ fault distance $d_{\mathrm{CCZ}}$ guarantees that any nontrivial logical $Z$ occupies at least $d_{\mathrm{CCZ}}$ blocks.

An important concern in this construction is controlling the Z-check weight. The X-check weight is not of great importance since the $X$ checks do not need to be physically measured and are instead inferred from the transversal readout associated with the teleportation. If we consider an original $Z$ check on a tricycle code which has support $h$ and weight $w_Z$, the weight of the corresponding check after applying the $XX$ repetition encoding is
\begin{equation}
w_{Z}^{XX}=\sum_{q \in h} r_q,
\end{equation} 
where $r_q$ is the number of repetitions of $q$. The ZZ repetition code has Z distance 1, so this does not increase the check weight. For the $\llbracket 8, 3, 2\rrbracket $ concatenation, the effect on the check weight depends on whether the CCZ circuit is internal or external. In the external case, each check measures at most one logical qubit of a given CCZ triple, and since the corresponding logical operator has weight 2, we obtain
\begin{equation}
w_{Z}^{\text{final}}=2\sum_{q \in h} r_q.
\end{equation} 
For an internal CCZ circuit, a given check can measure multiple qubits encoded in a single CCZ triple; since every nonzero product of $Z$ logical operators in the $\llbracket 8, 3,2 \rrbracket$ code has a weight-2 representative, these factors need not contribute separately to check weight.  For a fixed lift through the $ZZ$ repetition code, let $b(h)$ count the inner blocks on which the check has a nonzero logical $Z$ action. For this fixed lift, the minimum physical weight of a representative of the check is
\begin{equation}
w_Z^{\mathrm{final}}=2b(h)\leq2\sum_{q\in h}r_q.
\end{equation}
The key observation here is to note that the final check weight of the concatenated magic code depends not only on the check weight of the underlying tricycle code, but also on how the checks are distributed between the CCZ cells.

For cases such as the $\llbracket 224,9,6 \rrbracket$ code given in Table~\ref{tab:ccz-comparison}, no XX repetition is required, and the final Z check weights obtained by lifting the standard redundant check presentation are acceptable.  However, for the $\llbracket 120, 3,6 \rrbracket$ code given in the same table, such an approach would give an unacceptably high check-weight. To resolve this, we directly search for a lower-weight redundant check set of the concatenated code.

In particular, we seek a check set for which at least $\delta$ readout errors are required to change one ideal measurement record into another without violating the relations among outcomes. We impose this condition assuming ideal preparation of the inner $\llbracket 8,3,2 \rrbracket$ blocks, so that their $Z$ stabilizers have eigenvalue $+1$. The reason for this assumption is that during the preparation circuit, we will prepare the individual $\llbracket 8,3,2 \rrbracket$ blocks and postselect on them separately before connecting them with the outer checks.  For the following, we assume that all qubits participate in a single CCZ, so all qubits are contained in an inner $\llbracket 8,3,2 \rrbracket$ code.  First, we briefly discuss the logical representatives for the $\llbracket 8,3,2 \rrbracket$ code.  Labeling the eight physical qubits by $u\in\mathbb F_2^3$, we can write
\begin{equation}
    \overline Z_a=Z_0Z_{e_a},
    \qquad a\in\{1,2,3\}.
\end{equation}
For any nonzero $v=(v_1,v_2,v_3)\in\mathbb F_2^3$, the corresponding logical product has weight-two representatives
\begin{equation}
    \overline Z(v):=\prod_{a=1}^{3}\overline Z_a^{v_a}
    \equiv Z_uZ_{u+v},
    \qquad u\in\mathbb F_2^3.
    \label{eq:representatives}
\end{equation}
We can write an outer stabilizer  of the code after XX and ZZ repetition, but before $\llbracket 8,3,2 \rrbracket$ concatenation, in the form $g=(g_1,\ldots,g_m)\in \mathbb{F}_2^{3m}$ where $g_c\in\mathbb F_2^3$ specifies the action of the given stabilizer on an identified CCZ triple.  Let $Q\subseteq\mathbb F_2^{3m}$ denote the outer $Z$-stabilizer support space. After $\llbracket 8,3,2 \rrbracket$ concatenation, the code has $n=8m$ physical qubits, labeled by $(c,u)$ for $u \in  F_2^3$. In each $\llbracket 8,3,2 \rrbracket$ block, an outer stabilizer component $g_c$ is then physically realized by one of four choices of weight-two representatives from Eq. \ref{eq:representatives}. Choosing one such pair in each block with $g_c\neq0$ gives a physical $Z$ stabilizer for the concatenated code of weight
\begin{equation}
    w_g=2|\{c:g_c\neq0\}|.
\end{equation}

Fix a basis $q_1,\ldots,q_r$ of $Q$, and write each candidate as
\begin{equation}
    g=\sum_{\alpha=1}^{r}(a_g)_\alpha q_\alpha.
\end{equation}
Since the inner blocks ideally have eigenvalue $+1$, different physical representatives of the same $g$ have the same ideal outcome. A change $s\in\mathbb F_2^r$ in the independent basis outcomes changes the outcome of check $g$ by $a_g^Ts$. For selected checks $g_1,\ldots,g_J$, we therefore require
\begin{equation}
    N(s):=\sum_{j=1}^{J}(a_{g_j}^Ts)\geq\delta
    \qquad\text{for every }s\neq0,
\end{equation}
where the binary inner products are interpreted as integers zero or one. This ensures that at least $\delta$ readout errors are required to change one ideal measurement record into another. We now describe the procedure we use to find a low-weight redundant check set in this framework.
\begin{procedure}[Redundant check selection]
\leavevmode
\begin{enumerate}
    \item Fix a maximum number $B$ of occupied inner blocks per check, a target $\delta$, and a maximum physical-qubit participation $D$. Enumerate
    \begin{equation}
        \mathcal G_B
        =\{g\in Q:1\leq|\{c:g_c\neq0\}|\leq B\},
    \end{equation}
    the set of outer checks which involve fewer than or exactly $B$ cells.

    \item Order the candidates by increasing outer weight and greedily select an independent basis of $Q$.

    \item For the current selection, find up to 300 nonzero vectors $s$ satisfying $N(s)<\delta$, and denote them by $\mathcal W$. To find these violations, compute the binary dependencies among the selected checks and search for outcome-error patterns of weight below $\delta$ satisfying all dependencies. Matching equal sums of subsets of the dependency-matrix columns avoids enumerating all $2^r$ basis-outcome changes.

    If $\mathcal W$ is nonempty, add a (potentially duplicated) candidate $g$ from the enumerated list which maximizes the objective function
    \begin{equation}
        \frac{\sum_{s\in\mathcal W}(a_g^Ts)}
        {(w_g+2)(1+\nu_g/4)},
    \end{equation}
    where $\nu_g$ is its current multiplicity. Require each addition to leave at most $4D$ checks acting non-trivially on a given cell. Return failure if no admissible candidate has positive score.

    \item Once no violation remains, try deleting each selected occurrence in decreasing weight order. Retain each deletion when $N(s)\geq\delta$ continues to hold for every nonzero $s$ and the checks span $Q$.

    \item Jointly choose the physical pair representatives using CP-SAT. Require distinct physical check supports and participation at most $D$ on each physical qubit.
\end{enumerate}
\end{procedure}
We use this procedure to produce the check weights given in Table~\ref{tab:ccz-comparison}. Finally, we note that for cases where the Clifford corrections are within an $\llbracket 8,3,2 \rrbracket$ code, the logical CZs can be implemented via physical S gates \cite{ChenEtAl2022LogicalGates}, which can be absorbed into the applied T/T$^\dag$ layer.

\subsection{Encoded dimension jump}
In Ref.~\cite{menon2026singleshotfactories}, a dimension jump from tricycle codes to quadracycle codes is constructed to escape magic states to a higher-distance code. This procedure requires that the lift groups of the source and receiver codes are the same; for our case this is not suitable since the base tricycle codes underlying the lifted cube code factories have very small lifts, and thus the 4D codes over such a lift would not be able to achieve the desired distance. Consequently, we construct a generalization of the dimension jump procedure which facilitates dimension jump teleportation between codes of different lifts.
\begin{lemma}
\label{lem:different-lift-dimension-jump}
Let $L=m\ell$, and identify
\begin{equation}
R_\ell=\mathbb F_2[x]/(x^\ell-1),\qquad R_L=\mathbb F_2[y]/(y^L-1).
\end{equation}
Let $g_1,g_2,g_3\in R_\ell$, and define
\begin{equation}
\widetilde g_i(y)=g_i(y^m),\qquad i\in\{1,2,3\}.
\end{equation}
Let $\widetilde g_4\in R_L$ be arbitrary. Consider the total cochain complexes
\begin{equation}
{D'}^\bullet=\bigotimes_{i=1}^3\left(R_\ell\xrightarrow{g_i}R_\ell\right)
\end{equation}
and
\begin{equation}
D^\bullet=\bigotimes_{i=1}^4\left(R_L\xrightarrow{\widetilde g_i}R_L\right),
\end{equation}
where the source and receiver tensor products are taken over $R_\ell$ and $R_L$, respectively.

In degree $r$, use source basis elements $x'_{S,h}$, where $S\subseteq\{1,2,3\}$, $|S|=r$, and $h\in C_\ell$. Similarly, use receiver basis elements $x_{U,H}$, where $U\subseteq\{1,2,3,4\}$, $|U|=r$, and $H\in C_L$. Write both groups additively. Then the maps
\begin{equation}
\gamma_r:{D'}^r\longrightarrow D^{r+1},\qquad \gamma_r x'_{S,h}=x_{S\cup\{4\},\,mh}
\end{equation}
define an injective degree-one cochain map over $\mathbb F_2$.
\end{lemma}
\begin{proof}
For $i\in\{1,2,3\}$, write
\begin{equation}
g_i(x)=\sum_{t\in C_\ell}g_{i,t}x^t,\qquad \widetilde g_i(y)=\sum_{t\in C_\ell}g_{i,t}y^{mt},
\end{equation}
where $g_{i,t}\in\mathbb F_2$. Fix a source basis element $x'_{S,h}\in {D'}^r$, and set $I=\{1,2,3\}\setminus S$ and $U_i=S\cup\{i,4\}$. The source coboundary is
\begin{equation}
\delta'_r x'_{S,h}=\sum_{i\in I}\sum_{t\in C_\ell}g_{i,t}x'_{S\cup\{i\},\,h+t}.
\end{equation}
The fourth tensor factor of $\gamma_r x'_{S,h}$ is already in degree one, so the fourth factor contributes nothing to its coboundary. Therefore,
\begin{equation}
\begin{aligned}
\delta_{r+1}\gamma_r x'_{S,h}&=\sum_{i\in I}\sum_{t\in C_\ell}g_{i,t}x_{U_i,\,mh+mt},\\
\gamma_{r+1}\delta'_r x'_{S,h}&=\sum_{i\in I}\sum_{t\in C_\ell}g_{i,t}x_{U_i,\,m(h+t)}.
\end{aligned}
\end{equation}
Since $L=m\ell$, the map $h\mapsto mh$ from $C_\ell$ to $C_L$ is well defined, and $m(h+t)=mh+mt$ in $C_L$. The two expressions consequently agree termwise. Thus
\begin{equation}
\delta_{r+1}\gamma_r=\gamma_{r+1}\delta'_r.
\end{equation}

Finally, suppose two source basis elements have the same image. Their sector labels satisfy $S\cup\{4\}=T\cup\{4\}$, which implies $S=T$. Their group coordinates satisfy $mh\equiv mk\pmod L$. Because $L=m\ell$, this implies $h\equiv k\pmod\ell$. Distinct source basis elements therefore map to distinct receiver basis elements, so every $\gamma_r$ is injective.
\end{proof}
We now give a sufficient condition for this jump to be logically injective.
\begin{lemma}
\label{lem:different-lift-logical-injectivity}
With the notation of Lemma~\ref{lem:different-lift-dimension-jump}, assume $L$ is odd and
\begin{equation}
\gcd(g_1,g_2,g_3,x^\ell-1)=x+1,\qquad \widetilde g_4(1)=0.
\end{equation}
Then $\overline\gamma_r:H^r({D'}^\bullet)\to H^{r+1}(D^\bullet)$ is injective for every $r$.
\end{lemma}
\begin{proof}
By the argument of Lemma~\ref{lem:cyclic-scalar-middle-degree-homology}, the classes $[z_S]$, where $z_S=\sum_{h\in C_\ell}x'_{S,h}$ and $|S|=r$, form a basis of $H^r({D'}^\bullet)$.

Let $P_U(w)$ denote the parity of a receiver cochain $w$ in sector $U$. Since all four receiver factors vanish at $1$, every coboundary satisfies
\begin{equation}
P_U(\delta_r v)=\sum_{i\in U}\widetilde g_i(1)P_{U\setminus\{i\}}(v)=0.
\end{equation}
The image $\gamma_r z_S$ contains $\ell$ distinct coordinates in sector $S\cup\{4\}$ and none elsewhere. Since $\ell$ is odd,
\begin{equation}
P_{T\cup\{4\}}(\gamma_r z_S)=\delta_{S,T}.
\end{equation}
Suppose $\sum_S c_S\gamma_r z_S=\delta_r v$ for some $c_S\in\mathbb F_2$. Applying $P_{T\cup\{4\}}$ to both sides gives $c_T=0$ for every $T$. Thus the image classes are linearly independent, proving injectivity.
\end{proof}
We wish to further broaden the space of possible receivers beyond those available by inclusion. To do this, we compose this inclusion map with a non-basis preserving cochain isomorphism to a different presentation of the receiver complex to obtain a different, low-degree but non-transversal dimension jump. Proposition 1 in Section IX of Ref.~\cite{menon2026singleshotfactories} gives an approach for generating related cochain automorphisms, which are used in their work to facilitate performing measurements on UQ codes. We use a subcase of this proposition, expressed in the following lemma, to produce CNOT circuits which can be used to directly jump into a broader class of receiver codes, at the cost of transversality.
\begin{lemma}
\label{lem:two-factor-shear}
Let $R_L=\mathbb F_2[y]/(y^L-1)$, and consider the two-term cochain complexes
\begin{equation}
C_i^\bullet:R_L\xrightarrow{\widetilde g_i}R_L,\qquad C_4^\bullet:R_L\xrightarrow{\widetilde g_4}R_L.
\end{equation}
For any $u_i\in R_L$, let
\begin{equation}
\widehat C_i^\bullet:R_L\xrightarrow{\widetilde g_i+u_i\widetilde g_4}R_L.
\end{equation}
Then there is a degree-zero cochain isomorphism
\begin{equation}
C_i^\bullet\otimes_{R_L}C_4^\bullet
\cong\widehat C_i^\bullet\otimes_{R_L}C_4^\bullet.
\end{equation}
\end{lemma}
\begin{proof}
Order the degree-one summands as $C_i^1\otimes_{R_L}C_4^0$ and $C_i^0\otimes_{R_L}C_4^1$. The original tensor product is
\begin{equation}
R_L\xrightarrow{\binom{\widetilde g_i}{\widetilde g_4}}R_L\oplus R_L\xrightarrow{(\widetilde g_4\;\;\widetilde g_i)}R_L.
\end{equation}
Define $T_0=T_2=I$ and
\begin{equation}
T_1=\begin{pmatrix}1&u_i\\0&1\end{pmatrix}.
\end{equation}
Then
\begin{equation}
T_1\begin{pmatrix}\widetilde g_i\\\widetilde g_4\end{pmatrix}
=\begin{pmatrix}\widetilde g_i+u_i\widetilde g_4\\\widetilde g_4\end{pmatrix},
\end{equation}
and
\begin{equation}
\begin{pmatrix}\widetilde g_4&\widetilde g_i+u_i\widetilde g_4\end{pmatrix}T_1
=\begin{pmatrix}\widetilde g_4&\widetilde g_i\end{pmatrix}.
\end{equation}
Thus $T$ intertwines the original and sheared coboundaries. Since $R_L$ has characteristic two, $T_1^2=I$, so $T$ is invertible.
\end{proof}

\begin{corollary}
\label{cor:receiver-factor-shear}
Let
\begin{equation}
D^\bullet=\bigotimes_{i=1}^4\left(R_L\xrightarrow{\widetilde g_i}R_L\right).
\end{equation}
Choose $s_1,s_2,s_3\in C_L$ and $u_1,u_2,u_3\in R_L$, and define
\begin{equation}
\begin{aligned}
\widehat g_i&=y^{s_i}\widetilde g_i+u_i\widetilde g_4,\qquad i\in\{1,2,3\},\\
\widehat g_4&=\widetilde g_4.
\end{aligned}
\end{equation}
Then there is a degree-zero cochain isomorphism
\begin{equation}
T:D^\bullet\longrightarrow\widehat D^\bullet,\qquad
\widehat D^\bullet=\bigotimes_{i=1}^4\left(R_L\xrightarrow{\widehat g_i}R_L\right).
\end{equation}
Consequently, for any degree-one cochain map $\gamma$ with components $\gamma_r:{D'}^r\to D^{r+1}$, the maps
\begin{equation}
\widehat\gamma_r=T_{r+1}\gamma_r
\end{equation}
define a degree-one cochain map into $\widehat D^\bullet$, with
\begin{equation}
\ker\overline{\widehat\gamma}_r=\ker\overline\gamma_r.
\end{equation}
\end{corollary}
\begin{proof}
For each $i\in\{1,2,3\}$, the identity in degree zero and multiplication by $y^{s_i}$ in degree one give a cochain isomorphism
\begin{equation}
\left(R_L\xrightarrow{\widetilde g_i}R_L\right)
\cong\left(R_L\xrightarrow{y^{s_i}\widetilde g_i}R_L\right).
\end{equation}
After performing these shifts, apply Lemma~\ref{lem:two-factor-shear} successively to the pairs of factors $(1,4)$, $(2,4)$, and $(3,4)$, tensoring with the identity on the remaining factors. Their composition gives the required isomorphism $T$.

Since $\widehat\delta_rT_r=T_{r+1}\delta_r$ and $\delta_{r+1}\gamma_r=\gamma_{r+1}\delta'_r$, we obtain
\begin{equation}
\widehat\delta_{r+1}\widehat\gamma_r
=T_{r+2}\delta_{r+1}\gamma_r
=\widehat\gamma_{r+1}\delta'_r.
\end{equation}
Finally, $\overline{\widehat\gamma}_r=\overline T_{r+1}\,\overline\gamma_r$, and $\overline T_{r+1}$ is an isomorphism. The two induced maps therefore have the same kernel.
\end{proof}
The source and receiver qubits index the bases of ${D'}^1$ and $\widehat D^2$, respectively, so the component of the cochain map acting on qubits is $\widehat\gamma_1=T_2\gamma_1$. Let $J_0\in\mathbb F_2^{6L\times 3\ell}$ denote its binary matrix. For any such qubit map $J$, each entry $J_{pq}=1$ specifies a CNOT controlled by source qubit $q$ and targeting receiver qubit $p$. The resulting circuit acts as
\begin{equation}
    U_J\ket{x}_S\ket{y}_R=\ket{x}_S\ket{y+Jx}_R.
\end{equation}
The cochain map identities ensure that $U_J$ preserves the joint stabilizer group. In particular, the source qubits controlling each receiver qubit $p$ can be read off from the conjugation
\begin{equation}
    U_J^\dagger Z_{R,p}U_J=Z_{R,p}\prod_{q:J_{pq}=1}Z_{S,q}.
    \label{eq:dimension-jump-controls}
\end{equation}

All internal CCZ circuits discussed in this work act on codes with three logical qubits, and the homomorphic CNOT generated by the inclusion and shear maps teleports a single CCZ state on these three logical qubits into one receiver. For the case of the external circuits, the natural dimension jump will target three copies of a receiver code, with the CCZ state spread between them. Notably, not all original factory qubits carry the CCZ phase in this case. For the external circuit on the $\llbracket 21,3,3 \rrbracket$ code which underlies the $\llbracket 224,9,6 \rrbracket$ factory, we consider an additional modification to dimension jump where we teleport only the logical qubits which carry the CCZ phase, implemented as a means to improve the sparsity properties of the dimension jump circuit.

The mechanism used to achieve this is expressed in the following lemma.  The idea of this lemma is that we want to apply a projection map which annihilates the qubits not in the target sector, but to make it respect the $X$ stabilizer group, we postcompose it with a sparse map $M$ which sends the projection of the $X$ stabilizer group in the third sector to stabilizers in the other two sectors. To make this map sparse, we require a technical condition on the rows of the generator matrices for the projection of the stabilizer group onto the third sector and the stabilizer group restricted to the other two sectors.
\begin{lemma}
\label{lem:lp-sector-restriction}
Consider a tricycle code over $C_\ell$, where $\ell$ is odd and
\begin{equation}
    \gcd(g_1,g_2,g_3,x^\ell-1)=x+1.
\end{equation}
Let $\mathcal S_X=\operatorname{im}H_X^T$ and let $\pi_3:\mathbb F_2^{3\ell}\to\mathbb F_2^\ell$ denote restriction to the third sector. Let the rows of $Q$ form a basis of $\pi_3(\mathcal S_X)$, and write $\rho=\operatorname{rank}Q$. Choose $\rho$ linearly independent stabilizers in $\mathcal S_X\cap\ker\pi_3$ as the rows of $Y$. Write the columns of the two matrices as
\begin{equation}
\begin{aligned}
    Q&=\begin{bmatrix}q_0&\cdots&q_{\ell-1}\end{bmatrix}
       \in\mathbb F_2^{\rho\times\ell},\\
    Y&=\begin{bmatrix}y_1&\cdots&y_{3\ell}\end{bmatrix}
       \in\mathbb F_2^{\rho\times3\ell}.
\end{aligned}
\end{equation}
Suppose every nonzero column of $Y$ occurs in $Q$. For each $j$ with $y_j\neq0$, choose $h(j)$ such that $q_{h(j)}=y_j$. Define
\begin{equation}
    M\in\mathbb F_2^{3\ell\times\ell},
    \qquad
    M_{jh}=
    \begin{cases}
        1,&y_j\neq0\text{ and }h=h(j),\\
        0,&\text{otherwise}.
    \end{cases}
\end{equation}
Then
\begin{equation}
    MQ^T=Y^T,
    \qquad
    P_3=M\pi_3\in\mathbb F_2^{3\ell\times3\ell}.
\end{equation} 
Recalling from the proof of Lemma~\ref{lem:different-lift-logical-injectivity} that the classes $[z_i]$, where $z_i=z_{\{i\}}$ for $i\in\{1,2,3\}$, form a logical $X$ basis, if
\begin{equation}
    w:=P_3z_3\in\ker H_Z\setminus\mathcal S_X,
\end{equation}
then $P_3$ preserves $X$ stabilizers and cocycles, and induces
\begin{equation}
    \overline P_3[z_{1}]=\overline P_3[z_2]=0,
    \qquad
    \overline P_3[z_{3}]=[w].
    \label{eq:restriction_action}
\end{equation}
Thus $J_0P_3$ retains only the third logical whenever the native jump map $J_0$ is logically injective.
\end{lemma}
\begin{proof}
We first show that $MQ^T=Y^T$. Fix $a\in\mathbb F_2^\rho$. For each $j \in \{1,\dots 3\ell\}$ with $y_j\neq0$,
\begin{equation}
\begin{aligned}
    (MQ^Ta)_j
    &=\sum_{h=0}^{\ell-1}M_{jh}(Q^Ta)_h=\sum_{h=0}^{\ell-1}M_{jh}\sum_{b=1}^\rho Q_{bh}a_b\\
    &=\sum_{b=1}^\rho Q_{b,h(j)}a_b =\sum_{b=1}^\rho Y_{bj}a_b =(Y^Ta)_j.
\end{aligned}
\end{equation}
The third equality uses the fact that the only nonzero entry in row $j$ of $M$ is $M_{j,h(j)}=1$. The fourth uses the chosen match $q_{h(j)}=y_j$, which gives $Q_{b,h(j)}=Y_{bj}$ for every $b$. When $y_j=0$, row $j$ of $M$ is zero, so both sides vanish. Thus $MQ^Ta=Y^Ta$ for every $a\in\mathbb F_2^\rho$, proving $MQ^T=Y^T$.

Now let $s\in\mathcal S_X$. Since the rows of $Q$ form a basis of $\pi_3(\mathcal S_X)$, there is an $a\in\mathbb F_2^\rho$ such that $\pi_3s=Q^Ta$. Therefore,
\begin{equation}
    P_3s=M\pi_3s=MQ^Ta=Y^Ta\in\mathcal S_X,
\end{equation}
where the last inclusion follows because the rows of $Y$ are $X$ stabilizers. Thus $P_3$ preserves $\mathcal S_X$.

The representatives $z_1,z_2$ are supported on the first and second sectors, respectively, so $\pi_3z_1=\pi_3z_2=0$. Consequently,
\begin{equation}
    P_3z_1=P_3z_2=0,
    \qquad
    P_3z_3=M\pi_3z_3=w.
\end{equation}
This shows Eq. \ref{eq:restriction_action}. The assumption $w\notin\mathcal S_X$ ensures $[w]\neq0$, and logical injectivity of $J_0$ then gives $[J_0 w]\neq0$. Hence $J_0P_3$ annihilates the first two logical classes and retains a nonzero image of the third.
\end{proof}
For the relevant $\llbracket 21,3,3 \rrbracket$ code, letting the three blocks be labeled by $(A,B,C)$, the CCZ is supported on $\overline{Z_3^A}, \overline{Z_1^B}\overline{Z_2^B}\overline{Z_3^B},\overline{Z_3^C}$. We find such a column matching which produces a restriction $P_3$ that annihilates the first two logical coordinates, and apply it before the inclusion and shear maps for the factory blocks A and C.  For the dimension jump from the underlying tricycle code, this precomposition with the restriction actually increases the maximum source degree from three to six, while decreasing the total number of CNOTs. After concatenation, however, it enables a realization with maximum source degree two rather than four for the unrestricted jump, since it allows the qubits encoded in the $\llbracket 4,2,2 \rrbracket$ blocks to not participate in the jump.

With these tools at hand, we then directly search for a receiver for the factory codes of interest. First, we fix an admissible lift group of order 45 or lower. We then randomly search over weight-two and weight-four polynomials for the choice of fourth factor, choices of the shear factor $u_i$, and the shift factors $s_i$, such that the final receiver has check weight at most 12. We estimate the distance of each proposed receiver using sQetch, accumulating instances which pass a specified distance threshold. For the $d>4$ factories, we set this distance threshold to be 18 on the logical subspace holding the CCZ state, which can in general be different from the code distance.

Once we have identified the candidate receivers, we set $J=J_0P_3$ on blocks $A,C$ of the external factory and $J=J_0$ otherwise. For each receiver qubit $p$, we choose an encoded representative of the source $Z$ product in Eq.~\eqref{eq:dimension-jump-controls}. Its support gives the physical CNOT controls for $p$. Under $XX$ repetition, a source $Z$ is represented by a product over all copies, while under $ZZ$ repetition we may choose any one copy. Within each $\llbracket 8,3,2\rrbracket$ or $\llbracket 4,2,2\rrbracket$ block, any nontrivial product of logical $Z$ operators has a weight-two representative. Thus each block contributes at most two CNOTs to a given receiver qubit, even when several logical $Z$ operators in that block occur in the product.

For receiver candidates satisfying a specified distance condition, we optimize the physical CNOT implementation on the concatenated code in order to minimize circuit depth.  We then select the receiver which minimizes source degree, receiver degree, and qubit count, in that order.  For the simulated factories given in Table~\ref{tab:magic_performance}, this search produces receiver candidates which have CNOT circuits of source and receiver degrees of at most two and six, respectively. In order to further reduce the depth and make the fault tolerance of the jump easier to achieve, we apply $XX$ repetition to the receiver, so that the implemented CNOT circuit has degree one on the receiver side. If receiver coordinate $p$ has $\nu_p$ incoming CNOTs, we replace it by
\begin{equation}
    r_p=\max\{1,\nu_p\}
\end{equation}
qubits, with stabilizers $X_{p,1}X_{p,j}$ for $j=2,\ldots,r_p$, and assign its incoming CNOTs to distinct copies. After the transfer, we return to the native receiver by measuring every added copy in the $Z$ basis. Writing its outcome as $(-1)^{b_{p,j}}$, we retain qubit $(p,1)$ and update its Pauli frame by
\begin{equation}
    X_{p,1}^{f_p},
    \qquad
    f_p=\sum_{j=2}^{r_p}b_{p,j}\pmod2.
\end{equation}

\subsection{Simulation and preparation circuit construction}
We first describe how the exact non-Clifford CCZ preparation is simulated once a circuit has been fixed. We use the Clifford-stabilizer simulation method of Ref.~\cite{Takada2026ExactSimulation}. The method represents a magic state using Clifford operators that fix the state, extending the usual description of stabilizer states by Pauli operators. For each fixed configuration of circuit-level Pauli faults, it constructs a Clifford circuit reproducing the joint measurement-outcome distribution of the noisy non-Clifford circuit. This permits exact simulation using stabilizer tableaux.

In our case, the ideally prepared source is a Pauli stabilizer state. Conjugating its stabilizers by the transversal $T/T^\dagger$ layer gives Clifford operators stabilizing the resulting magic state. The propagation of faults through this layer also produces Clifford operators. Explicitly, writing $t_q$ for the signed power of $T$ on qubit $q$, and $X^aZ^b$ for the propagated Pauli immediately before the layer,
\begin{equation}
    D=\prod_q T_q^{t_q},
    \qquad
    DX^aZ^b
    =e^{i\theta(a)}X^aZ^b
    \left(\prod_q S_q^{-t_qa_q}\right)D,
\end{equation}
where $\theta(a)$ is an overall phase. The additional operator is Clifford, and the method tracks its effect on subsequent measurements while retaining the exact probabilities associated with the signed $T$ gates. The target logical CCZ state is characterized by the three commuting Clifford operators
\begin{equation}
    K_i=\overline{\mathrm{CCZ}}\,\overline X_i\,
    \overline{\mathrm{CCZ}}^\dagger
    =\overline X_i\,\overline{\mathrm{CZ}}_{jk},
    \qquad \{i,j,k\}=\{1,2,3\},
\end{equation}
whose simultaneous $+1$ eigenspace is spanned by $\ket{\mathrm{CCZ}}_L$.

To evaluate the output, we append fictitious noiseless rounds measuring both the $X$ and $Z$ stabilizers of the receiver, after the noisy removal of any receiver repetition encoding. These syndromes are supplied to the decoder and are not used for postselection. Let $\rho_R$ denote the recovered logical state of the receiver. We trace out the logical qubits outside the three-qubit CCZ subsystem and evaluate
\begin{equation}
\rho_L=\operatorname{Tr}_{\mathrm{other\ logicals}}\rho_R,
    \qquad
    F=\operatorname{Tr}\left[
        \rho_L\prod_{i=1}^{3}\frac{I+K_i}{2}
    \right].
\end{equation}
The output is correct precisely when all three $K_i$ have deterministic outcome $+1$.

We now discuss how we construct the preparation circuit, which breaks down into three components. The first prepares the inner $\llbracket 8, 3,2 \rrbracket$ codes in $|+++\rangle$ and postselects on certain detector outcomes, while the second measures the outer checks of these verified $\llbracket 8, 3,2 \rrbracket$  cells to prepare the source in $|+\rangle^{\otimes k}$, and the third prepares the receiver in $|0\rangle^{\otimes k}$. For the $\llbracket 8, 3,2 \rrbracket$ verification, we begin with a 10-CNOT Clifford circuit preparing the encoded state $\ket{+++}_L$, and measure a weight-four $X$ operator and a weight-four $Z$ operator which stabilize this state. To detect correlated errors arising during preparation, we introduce two additional flag ancillas, each making two CNOT contacts with the data at different points in the circuit. The $X$-type flag is prepared in $\ket{+}$, controls its two CNOTs, and is measured in $X$, while the $Z$-type flag is prepared in $\ket{0}$, receives its two CNOTs from the data, and is measured in $Z$.

We retain the cell only if both flag and verification measurements are unflipped.  The contact orders and flag positions are chosen so that every accepted single fault produces an error equivalent to a Pauli of weight at most one on the prepared state. Explicitly, letting $\mathcal S_+$ denote the stabilizer group of $\ket{+++}_L$, including its logical $X$ stabilizers, we verify by enumeration that
\begin{equation}
    \min_{S\in\mathcal S_+}\operatorname{wt}(ES)\leq1
\end{equation}
for the output error $E$ of every accepted single fault. The chosen preparation circuit uses 22 CNOTs, four ancillas, and 13 elementary circuit layers.

Before describing the construction of the source and receiver circuits, we give a procedure to evaluate the fault distance of the complete magic state preparation and teleportation circuit.

\begin{procedure}[Fault-distance verification]
\leavevmode
\label{proc:factory_fault_verification}
\begin{enumerate}
\item Take the assembled circuit and target fault distance $d_f$ as inputs. Append perfect receiver $X$- and $Z$-syndrome measurements after the noisy repetition unencoding. Retain their outcomes and the receiver flags for recovery, without postselection on these outcomes or the unencoding measurements.

\item For each elementary source-preparation fault $\nu$, write its error immediately before the transversal $T$ layer, including the preparation corrections, as $X^{a_\nu}Z^{b_\nu}$. Retain
\begin{equation}
    (\delta_\nu,h_\nu,\beta_\nu),
    \qquad
    h_\nu=H_Za_\nu,
    \qquad
    \beta_\nu=Gb_\nu,
\end{equation}
where $\delta_\nu$ records flips in the source preparation postselection parities, and $G$ consists of an independent source $X$-stabilizer basis followed by one logical $X$ representative per encoded qubit. Merge identical responses. Let $\mathcal G_\delta$ contain the error pairs $(h_\nu,\beta_\nu)$ with $\delta_\nu=\delta$.

\item For each $1\leq r<d_f$, enumerate the set $\mathcal L_r$ of lists of available group labels satisfying
\begin{equation}
    \sum_{i=1}^{r}\delta_i=0,
    \qquad
    \sum_{i\in I}\delta_i\neq0
    \quad
    \text{for every }
    \varnothing\neq I\subsetneq\{1,\ldots,r\}.
\end{equation}
Allow repeated labels and identify lists differing only by permutation. Generate these lists by matching equal sums of partial lists of lengths $\lfloor r/2\rfloor$ and $\lceil r/2\rceil$, then imposing the proper-subset condition above. Define
\begin{equation}
\resizebox{\linewidth}{!}{$\displaystyle
    \mathcal C_r=
    \bigcup_{(\delta_1,\ldots,\delta_r)\in\mathcal L_r}
    \left\{
    \left(\sum_{i=1}^{r}h_i,\ \sum_{i=1}^{r}\beta_i\right):
    (h_i,\beta_i)\in\mathcal G_{\delta_i}
    \text{ for }1\leq i\leq r
    \right\}.
$}
\end{equation}
Compute each inner set by adding one group at a time and retaining only distinct partial sums.

\item Starting from the sets $\mathcal C_r$, enumerate combinations of several cancelling lists. Initialize a table containing only the error pair $(0,0)$ with fault count zero.

In each pass, consider every pair $v=(h,\beta)$ and its recorded count $c$ present at the start of the pass. For each $u\in\mathcal C_r$ satisfying $c+r<d_f$, form the pair $v+u$ with count $c+r$. Add this pair to the table if it is absent. If it is already present, replace its recorded count only when $c+r$ is smaller.

Repeat until a complete pass adds no pair and lowers no count. Let $\mathcal E_c$ contain the pairs whose final recorded count is $c$. Every list with vanishing total $\delta$ partitions into lists used to construct the sets $\mathcal C_r$, so this procedure obtains all relevant source-error pairs at their minimum fault counts.

\item For elementary faults outside source preparation, retain
\begin{equation}
    \zeta_\nu=(m_\nu,x_\nu,z_\nu),
\end{equation}
where $m_\nu$ records flips of the remaining measurements and $X^{x_\nu}Z^{z_\nu}$ is the final receiver Pauli error, including the prescribed measurement-dependent corrections. These faults include receiver preparation, Pauli errors after the transversal $T/T^\dagger$ gates, transfer, source readout, and receiver unencoding.

Group these responses by their flips in the receiver preparation postselection parities. Repeat Steps~3 and~4 using these parity flips as $\delta$ and $\zeta$ in place of $(h,\beta)$. Denote the resulting minimum-fault-count sets by $\mathcal F_j$.

\item Combine entries from $\mathcal E_c$ and $\mathcal F_j$ whenever $c+j<d_f$. For each combination, use the equivalent-Clifford calculation of Ref.~\cite{Takada2026ExactSimulation} to compute the probability that the final source $X$ readout has trivial source stabilizer syndrome and evaluate the receiver logical state conditioned on that event. Apply the remaining postselection conditions, including the final source $X$-readout condition. Reuse the source calculation for repeated $(h,\beta)$.

\item Group the accepted branches by the actual measurement record supplied to recovery, including receiver flags and the final perfect receiver syndromes. For each record, require one Pauli correction on the original receiver that restores the logical CCZ state for every compatible branch, after tracing out the other logical qubits. The lower bound $d_f$ is achieved if this condition can be satisfied. Otherwise, reconstruct either an accepted history admitting no such Pauli correction, or accepted histories with the same recovery record requiring incompatible corrections.
\end{enumerate}
\end{procedure}
This procedure still has asymptotically exponential complexity, but for the relatively small circuits we consider, it is capable of providing the circuit distance lower bounds that we seek. Corresponding upper bounds come either from code distance or from performing this procedure again with a higher target fault distance and finding a counterexample.

Next, we describe the procedure used to construct the source and receiver preparation circuits used in simulation for the CNOT-native circuits; the CZ-native circuit is obtained by replacing the CNOTs and adding $H$ gates appropriately. As inputs to this procedure, we provide the verified cell construction, a redundant Z check bank for the source either arising from the chain complex presentation or generated as in the previous section, and an X check bank for the receiver arising from the chain complex presentation, extended to the XX repetition. All syndrome extraction measurements are made using bare ancillas and additional flag qubits are used to detect mid-measurement faults.

\begin{procedure}[Source and receiver preparation]
\leavevmode
\label{proc:factory_preparation}
\begin{enumerate}
\item Fix initial physical source and receiver Z and X check banks, respectively, and the transversal $T/T^\dagger$ circuit and dimension jump map. Specify bounds on check weight, data degree, CNOT count, flag count, and preparation depth, together with a target fault distance $d_f$, and positive integers $T$ and $R$ bounding the number of proposals per round and refinement rounds, respectively.

\item Initialize the source using the verified cells. Initialize each original receiver qubit in $\ket{0}$ and its added repetition qubits in $\ket{+}$. Starting with the original qubit, attach each added qubit by a CNOT controlled by the added qubit and targeting an already attached qubit. At each stage, use distinct existing targets to attach as many new qubits in parallel as possible.

\item \label{step:factory_check_measurements} Construct each X and Z check in the standard way with a syndrome ancilla initialized in $\ket{0}$ for a Z check and initialized in $\ket{+}$ for an X check. Initially include one flag bracketing the complete data-CNOT sequence of each source check and each receiver check involving more than one receiver repetition set. For a source check, include a $\ket{+}$ flag controlling two CNOTs onto the syndrome ancilla, followed by an $X$ measurement. For a receiver check, include a $\ket{0}$ flag receiving two CNOTs from the syndrome ancilla, followed by a $Z$ measurement. 

For a check with $w$ data CNOTs, describe each flag by an interval $(a,b)$, with $0\leq a<b\leq w$, placing its contacts after the first $a$ and first $b$ data CNOTs. Here $a=0$ means before the first data CNOT, and $(0,w)$ brackets the complete sequence.

\item\label{step:factory_source_choices} Construct candidate CNOT orders and flag placements for the source checks using the following rule. Generate $T$ trials. For each source check, sample a fixed number of data-CNOT orders uniformly at random. Retain the flag $(0,w)$ and allow up to a fixed number of additional flags. For each additional flag count, sample a fixed number of sets of other intervals uniformly, using a fixed order for flag contacts sharing a gap.

The flag $(0,w)$ ensures that any single fault leaving the flags unflipped has a $Z$ component equivalent, modulo source $Z$ stabilizers, to at most one physical $Z$. In what follows, we therefore treat these errors as single-qubit errors on the data. Assuming that the source $Z$ distance is at least $d_f$, combinations consisting only of these errors cannot produce a nontrivial logical $Z$ with fewer than $d_f$ faults. Every remaining check-generated pattern requires at least two faults, leaving at most $d_f-3$ additional single-qubit $Z$ errors.

Letting $n_S$ be the number of source qubits, for each choice and each $v\in\mathbb F_2^{n_S}$ supported on the measured check, compute $\kappa(v)$, the smallest number of faults in the individual check-measurement circuit producing output $Z$ component $Z^v$ with all flags unflipped. Discard the choice if
\begin{equation}
    \kappa(v)+\operatorname{wt}(u)<d_f,
    \qquad
    \operatorname{wt}(u)\leq d_f-3,
\end{equation}
for some $v,u$ such that $Z^{v+u}$ is a nontrivial logical $Z$. Here $Z^u$ is a product of $\operatorname{wt}(u)$ additional single-qubit $Z$ errors. Retain a fixed number of passing choices per check, divided as evenly as possible among flag counts. Discard a trial if any check has no passing choice.

\item  Select one retained CNOT order and flag placement per source check, minimizing total flag count subject to the flag bound and excluding pairs of choices that permit a nontrivial logical $Z$ with fewer than $d_f$ faults. For each pair of different checks, consider one $Z$ error pattern from each measurement, each requiring at least two faults with unflipped flags, supplemented by single-qubit $Z$ errors. Solve this selection problem using CP-SAT, iteratively testing the selected choices and adding a constraint forbidding each violating pair found. Repeat up to a fixed number of selections, discarding the trial if none passes.

For each passing selection, introduce an integer layer $t_g$ for every elementary operation and use CP-SAT to minimize
\begin{equation}
    D=\max_g t_g.
\end{equation}
Require distinct layers for operations sharing a qubit and enforce the chosen CNOT orders and flag positions, ancilla initialization and readout precedences, and source data contacts after cell verification. Keep the verified-cell circuit fixed. For each proposal retain one schedule satisfying the specified resource bounds, and discard the proposal if no such circuit can be found. If no source proposal survives, return unresolved.

\item\label{step:factory_receiver_schedule} For the receiver, try preparation depths in increasing order up to the specified bound, with $T$ seeded trials at each depth. We consider the Tanner graph of the receiver $X$-check bank, begin with all edges unscheduled, and schedule the CNOTs layer by layer. Reserve time for ancilla initialization, flag contacts, and readout, thereby determining the allowed CNOT layers for each check. In the current layer, allow only unscheduled edges whose data qubits have completed their repetition-encoding operations and whose checks are within their allowed contact layers.

Assign each allowed edge $e$ a weight
\begin{equation}
    w_e=(K+1)p_e+1+\frac{\xi_e}{K+1},
\end{equation}
where $K$ is the larger of the numbers of check and data vertices, and $\xi_e$ is sampled uniformly from $[0,1)$ using the seed. The value $p_e\in\{0,1,2\}$ counts endpoints whose remaining contacts require this edge to be scheduled now. Count a check endpoint when its unfinished contacts fill all remaining allowed layers. For a data endpoint, count the unfinished contacts due by each incident check's last allowed CNOT layer. Find the earliest such layer for which these contacts fill all remaining layers available to that data qubit, and count the endpoint only for edges whose checks must finish by that layer. Discard a trial if any of these contact counts exceeds the available number of layers.

Choose a maximum-weight matching of these allowed edges. Assign the selected CNOTs to the current layer, remove their edges, and continue. Discard trials whose remaining contacts cannot fit within the proposed depth, accounting for encoding completion and check deadlines.

If no receiver schedule is found, return unresolved. Retain the first completed schedule at the first successful depth. Keeping the order of operations on each qubit fixed, minimize the schedule depth. At that depth, optimize operation times to minimize the sum of live qubit counts over all layers.

\item\label{step:factory_evaluate} Select the source proposal with the smallest preparation depth, breaking ties by proposal order, and use the receiver schedule retained above. Assemble the complete preparation and dimension jump circuit, including the transversal $T$ layer, dimension jump CNOTs, and noisy receiver repetition unencoding measurements with the required corrections onto the original receiver qubits. Require the cell verification and source flag measurements to have their expected outcomes, the source and receiver preparation records to satisfy the metacheck detectors, and the final source $X$ readout to have trivial source stabilizer syndrome. Retain receiver flag and unencoding outcomes for recovery, without postselecting on them.

Apply Procedure~\ref{proc:factory_fault_verification} with target fault distance $d_f$. Repeat for the other source proposals in increasing preparation depth, breaking ties by proposal order, until one is validated or all proposals have been exhausted. Return the first circuit with the target fault distance. Otherwise use the first proposal in this ordering and its counterexamples for refinement.

\item Form a candidate set containing the currently measured source $Z$ checks, the physical source code's $Z$-check generators, and all $Z$ stabilizers supported within individual inner blocks. Include products of pairs from this set, retain operators satisfying the check-weight bound, and exclude already measured operators from the selectable additions.

For each fault history returned for the source proposal selected in Step~\ref{step:factory_evaluate}, let $X^aZ^b$ be its source error immediately before the transversal $T$ layer, including the preparation correction, and let $c<d_f$ count all faults in the history. Require at least $d_f-c$ added measurements that anticommute with $X^a$, counting only measurements added after this history was first returned and crediting such additions from previous rounds. If every selectable check commutes with $X^a$, impose no added check requirement for that history; the source CNOT orders and flag placements will still be reselected when Step~\ref{step:factory_source_choices} is repeated.

Use added CNOT count as the objective. Each new check $h$ initially costs $\operatorname{wt}(h)+2$ CNOTs, including its flag. Select checks greedily by the number of still-required detections they supply per added CNOT, respecting the participation bound. Remove a selected check only if the remaining selection still satisfies every detection requirement. Add the selected checks to the source bank and retain the detection requirements for later rounds. If no feasible selection is found, leave the source bank unchanged.

\item Consider the returned pairs of accepted histories with the same recovery record that admit no common Pauli correction. For histories that are individually Pauli-correctable, compare the logical $X$ and $Z$ components of their required corrections. Try the following receiver modifications in order, each starting from the receiver circuit used to obtain these counterexamples. Skip a modification if there are no pairs of the specified type. Adopt the first resulting receiver schedule satisfying the resource bounds, then proceed to the next item. If none is found, leave the receiver unchanged.

\noindent\textit{(a)} For pairs requiring different logical $X$ corrections, consider an additional flag at every interval $(a,b)$ of every receiver check, including occupied intervals. For each candidate flag, propagate the receiver-preparation faults in each history through the receiver-preparation circuit with that flag to calculate its measurement outcome. Select additional flags minimizing their number, requiring different outcomes on at least one selected flag for every pair, and solve using CP-SAT. Reschedule while preserving the existing operation orders on each qubit. Retain the added flag outcomes for recovery.

\noindent\textit{(b)} For pairs requiring different protected logical $Z$ components, form a candidate set of receiver $X$ stabilizers containing the operators in the receiver check bank, the original code's lifted $X$-check generators, and all $X_qX_{q'}$ within repetition sets. Construct one alternative physical representative of each lifted check or generator by choosing which copy carries its $X$ in each occupied repetition set. For this choice, order receiver qubits by increasing layer of their last existing check--data CNOT, breaking ties by the fewest existing check--data CNOTs and then using the seed. Place the $X$ on the first qubit in each occupied repetition set. Use this same qubit order for the data contacts of added checks. Retain distinct nonidentity candidates satisfying the check-weight bound.

Determine each history's receiver $Z$ error at the end of preparation, including its preparation correction. Select additional measurements minimizing added CNOT count, requiring every pair to have at least one selected check anticommuting with the preparation $Z$ error of at least one history. Include the flag CNOTs specified in Step~\ref{step:factory_check_measurements} in the cost, and solve using CP-SAT. Construct a schedule satisfying the resource bounds, preserving existing operation orders on each qubit and placing new data contacts after the existing receiver-preparation operations on that qubit. Postselect the added outcomes on their metacheck relations with the existing preparation record.

\noindent\textit{(c)} If no such schedule is found, optionally try changing the original receiver CNOT orders. Generate $T$ trials. In each trial, for every counterexample pair, uniformly choose two consecutive check--data CNOTs on the same data qubit, belonging to different checks, with at least one being a fault location that inserts a data $Z$ component in either history. Discard a trial if any counterexample pair has no such contacts or the same data qubit is selected for two different counterexample pairs.

\noindent\textit{(d)} For chosen contacts belonging to checks $A$ then $B$ on qubit $q$, move $q$ to the end of $A$'s CNOT order and the start of $B$'s, preserving their other contact orders, and require $B$'s contact on $q$ to precede $A$'s. Discard a trial if the chosen contact pairs require two different qubits to occupy the first position of one check's data-CNOT sequence, two different qubits to occupy its last position, or the same qubit to occupy both positions. Use the preceding CP-SAT scheduling formulation to assign new layers to the same receiver-preparation operations, minimizing depth subject to these CNOT-order constraints and the resource bounds. Preserve the repetition encoder's operation order on each qubit, and require its encoding operations to finish before that qubit's check contacts. Retain all existing flags and their intervals $(a,b)$, placing their contacts after the first $a$ and first $b$ data CNOTs in the modified check order and preserving the order of flag contacts sharing a gap. Discard trials for which no schedule satisfying these constraints is found.

\noindent\textit{(e)} For each scheduled trial, replay the counterexample histories using the source schedule that produced them and the proposed receiver. Discard the trial if both histories in any counterexample pair pass postselection, have the same recovery record, and require incompatible corrections. Among trials not discarded, select the receiver schedule with the smallest preparation depth, breaking ties by trial order, and use it in the next refinement round. If all $T$ trials are discarded, retain the receiver circuit used at the start of this step.

\item Return to Step~\ref{step:factory_source_choices} with the updated banks and receiver schedule, reselecting the contact orders and additional flag configurations of every source check. After source scheduling, proceed directly to Step~\ref{step:factory_evaluate}. Repeat for at most $R$ refinement rounds, evaluating the final round before returning unresolved if no circuit of the desired fault distance is produced.
\end{enumerate}
\end{procedure}

Finally, we discuss how we calculate the spacetime volume given in Table~\ref{tab:magic_performance} by explicitly going through the calculation for the $\llbracket 120,3,6 \rrbracket$ factory for the native CNOT circuit.  We sum the number of live qubits over elementary circuit layers, including idle qubits between initialization and final use. A reset, gate, or $Z$ measurement occupies one layer and $X$ measurements require separate Hadamard and measurement layers. Rejected preparations terminate as soon as a failed postselection condition can be evaluated.

For a preparation stage, let $n(\ell)$ denote its scheduled number of live qubits in layer $\ell$, and let $s(\ell)$ be the probability that the attempt has not been rejected before that layer. Its mean attempted volume is
\begin{equation}
    \overline V=\sum_\ell n(\ell)s(\ell).
\end{equation}
This includes the layer in which rejection is detected. The source contains fifteen $\llbracket 8,3,2\rrbracket$ cells. For one cell, the live qubit counts over its thirteen preparation layers are
\begin{equation}
\begin{aligned}
    (n_c(1),\ldots,n_c(13))
    =\bigl(&4,9,10,10,11,12,12,\\
           &12,12,12,12,11,9\bigr).
\end{aligned}
\end{equation}
Their sum is $136$ for an uninterrupted attempt. The first verification outcome is measured in layer $11$, two more in layer $12$, and the final outcome in layer $13$. Let $p_{11}$ be the probability that the first outcome passes, and $p_{12}$ the joint probability that all three outcomes available through layer $12$ pass. The mean attempted volume is therefore
\begin{equation}
    \overline V_c
    =116+11p_{11}+9p_{12}
    \simeq135.723,
\end{equation}
where $116$ is the volume incurred through layer $11$. Each cell passes all four verification measurements with probability $p_c=0.966$ and is retried independently. Supplying the fifteen verified cells consumed by one source-preparation attempt consequently costs
\begin{equation}
    V_{\mathrm{cells}}
    =15\frac{\overline V_c}{p_c}
    \simeq2106.34.
\end{equation}
Using the layer numbering of the complete source schedule, the nonzero live qubit counts for the source checks and transversal $T/T^\dagger$ layer are
\begin{equation}
\begin{aligned}
    (n_S(11),\ldots,n_S(30))
    =\bigl(&35,94,124,247,264,\\
           &271,274,274,275,266,\\
           &248,234,224,212,202,\\
           &196,185,171,142,120\bigr).
\end{aligned}
\end{equation}
These counts exclude cell verification. They include check-ancilla preparation before the first data contacts, with each verified cell entering this accounting when it first participates in an outer check. Their sum is $4058$ for an uninterrupted attempt. Conditional on supplied verified cells, weighting each layer by the probability that no source-preparation postselection condition has failed earlier gives
\begin{equation}
    \overline V_S
    =\sum_{\ell=11}^{30}n_S(\ell)s_S(\ell)
    \simeq3428.608.
\end{equation}

The receiver contains $318$ data qubits during preparation, including $108$ temporary repetition qubits. Including syndrome and flag ancillas during their respective lifetimes, its twenty-layer preparation has live qubit counts
\begin{equation}
\begin{aligned}
    (n_R(1),\ldots,n_R(20))
    =\bigl(&187,410,494,531,543,\\
           &548,552,554,560,570,\\
           &579,583,587,590,585,\\
           &507,410,358,324,320\bigr).
\end{aligned}
\end{equation}
The uninterrupted volume is $9792$. Accounting for early rejection gives
\begin{equation}
    \overline V_R
    =\sum_{\ell=1}^{20}n_R(\ell)s_R(\ell)
    \simeq9045.916.
\end{equation}
Receiver preparation succeeds with probability $P_R\simeq0.231$, so supplying one prepared receiver costs $\overline V_R/P_R$ on average. The remaining circuit has live qubit counts
\begin{equation}
    (438,438,438,120).
\end{equation}
The first two layers perform the transfer CNOTs with all $120+318$ data qubits present. The third measures the $108$ added receiver qubits and applies the source Hadamards. The fourth measures the $120$ source qubits in $Z$. Thus,
\begin{equation}
    V_J=3(120+318)+120=1434.
\end{equation}
This includes noisy unencoding to the original $210$-qubit receiver. Storage of that output after unencoding, including during the final source measurement, and the fictitious perfect syndrome rounds used for evaluation are excluded.

Source preparation succeeds with probability $P_S\simeq0.379$, while the final acceptance probability per supplied set of verified cells is $P_{\mathrm{out}}\simeq0.244$. The latter already includes source-preparation rejection and assumes a supplied prepared receiver. There are therefore $1/P_{\mathrm{out}}$ source attempts and $P_S/P_{\mathrm{out}}$ transfers per accepted output. Cells are consumed on every source attempt, while receiver production is charged only for attempts reaching transfer. The expected volume per accepted logical CCZ state is consequently
\begin{equation}
\begin{aligned}
    V_{\mathrm{CCZ}}
    &=
    \frac{V_{\mathrm{cells}}+\overline V_S}
         {P_{\mathrm{out}}}
    +
    \frac{P_S}{P_{\mathrm{out}}}
    \left(\frac{\overline V_R}{P_R}+V_J\right)\\
    &\simeq8644.98+14071.92\\
    &\quad+60967.19+2229.64
    \simeq85\,914
\end{aligned}
\end{equation}
qubit-layers. For this equation to hold, we assume sufficient parallel preparation capacity to supply verified cells and receivers without additional waiting time.

\subsection{Magic state injection}
The most straightforward method for magic state injection is to use path-graph surgery. We construct path-graph ZZ surgery seed gadgets following the procedure of Appendix \ref{sec:surgery} Section \ref{subsec:gadget_construction} to enable addressable injection from three copies of the $\llbracket 210,6,16 \rrbracket$ receiver to three copies of the $\llbracket 306,54,18 \rrbracket$ UQ code. The three receiver blocks use the same code, but the logical $Z$ operators used for injection are equivalent modulo stabilizers in blocks $A,C$, while block $B$ uses a different logical class. We construct four seeds, one for each of these two cases and each of the two orbits of the canonical basis representatives. Each uses four representative blocks with $r_i=3$ and $k_i=8$, giving $d_A=12$ and, in the notation of Table~\ref{tab:surgery_gadgets},  $(n_c,m_Z,m_X^c,n_{\rm add})=(112,96,84,292)$. All native checks are measured, with $w_q=15$, $w_m =35$, $\Delta_d=22$, and $\Delta_c=19$. We simulate and decode the $B$-receiver seed for the $36$-element target orbit; the results are shown in Fig.~\ref{fig:numerics}.  Applying these surgery gadgets in parallel across the three $\llbracket 210,6,16 \rrbracket$  code blocks storing CCZ and the three $\llbracket 306,54,18 \rrbracket$ code blocks receiving the CCZ, followed by X-basis readout, implements the injection in two rounds of syndrome extraction.

We also construct six $ZZ$ surgery seed gadgets connecting the $\llbracket210,6,18\rrbracket$ receiver of the $\llbracket120,3,6\rrbracket$ magic factory to the $\llbracket306,54,18\rrbracket$ code, one for each of the three CCZ-carrying receiver logical $Z$ operators and each target orbit of size $36$ or $18$. The parameters of these surgery gadgets are the same as in the prior case, except that the carrier degree is bounded above by 21 instead of 19.  Since in this case the logical CCZ is confined to a single block, the surgery measurements must be undertaken in series, requiring a total of 6 rounds of syndrome extraction for the injection. The attachment degree of these gadgets and the confinement profiles in Table~\ref{tab:uq-combined-profiles} leave only receiver errors of reduced weight two or three to check in the argument of Theorem~\ref{thm:fault-distance}. We checked these cases directly for every seed gadget, establishing a phenomenological fault distance of at least $18$ with perfect boundary rounds. The receiver violates the stronger soundness condition of Theorem~\ref{thm:exrec-correction}. We argue that this latter fact is not an issue, since in simulation the intervening native rounds do not appear to be necessary. Assuming that equal-depth circuits can be constructed for the seeds which were not simulated, the spacetime volume cost associated with both injection approaches in the CNOT-native circuit model is 147,384 qubit-layers, including the surgery gadgets and CCZ storage codes, but not the $\llbracket 306,54,18 \rrbracket$ data blocks or subsequent Clifford corrections. For the $\llbracket120,3,6\rrbracket$ factory pipeline, this is nearly twice the spacetime volume cost of producing the CCZ itself, and a substantial fraction of the cost for the $\llbracket 224,9,6\rrbracket$ factory pipeline.

Ideally, we would prefer to use the lower-overhead factory-receiver circuits which produce CCZs encoded in a single receiver block, such as the $\llbracket120,3,6\rrbracket$ factory,  without needing to serialize entangling measurements which each require one or more syndrome extraction rounds as would be required by path-graph surgery. While we do not have a complete construction to achieve this while also offering arbitrary addressability and compatibility with the canonical basis, we do present an approach which sacrifices these properties in order to enable magic state injection via a low-depth CNOT circuit, and find a concrete example of this approach for the $\llbracket306,54,18\rrbracket$ code.

One key ingredient we will need for this approach is the ability to transfer CCZ states between different UQ codes without using surgery. We show that this can be achieved in the noiseless case for certain pairs of UQ codes by directly measuring the stabilizers of the destination code on the qubits of the source. We show this with the following.
\begin{corollary}
\label{cor:shared-logicals}
Let $D_\bullet^F$ and $D_\bullet^P$ be the chain complexes corresponding to
\begin{equation}
F=\operatorname{UQ}(g_1^F,g_2^F,g_3^F,g_4^F,\ell),
\qquad
P=\operatorname{UQ}(g_1^P,g_2^P,g_3^P,g_4^P,\ell),
\end{equation}
for $g_i^P,g_j^F \in \mathbb{F}_2[C_\ell]$, where $\ell$ is odd. Suppose
\begin{align}
\gcd(g_1^F,g_2^F,g_3^F,g_4^F,x^\ell+1)&=x+1,\\
\gcd(g_1^P,g_2^P,g_3^P,g_4^P,x^\ell+1)&=(x+1)q,
\end{align}
where $\deg q\geq1$. Then, for
\begin{equation}
h_\ell=1+x+\cdots+x^{\ell-1},
\end{equation}
the operators
\begin{equation}
\left\{X(h_\ell e_{ij}),Z(h_\ell e_{ij}):1\leq i<j\leq4\right\}
\end{equation}
form a logical Pauli basis for $F$ and six independent conjugate logical pairs for $P$.
\end{corollary}
\begin{proof}
By Lemma \ref{lem:cyclic-scalar-middle-degree-homology},
\begin{align}
H_2(D_\bullet^F)
&\cong\left(\mathbb F_2[x]/(x+1)\right)^6,\\
H_2(D_\bullet^P)
&\cong
\left(\mathbb F_2[x]/(x+1)\right)^6
\oplus
\left(\mathbb F_2[x]/(q)\right)^6,
\end{align}
where the classes $[h_\ell e_{ij}]$ form a basis of the first summand. Since $h_\ell^\dagger=h_\ell$, the corresponding dual statement gives the same six common $Z$ representatives for $F$ and $P$. Finally, since $\ell$ is odd,
\begin{equation}
\left\langle h_\ell e_{ij},h_\ell e_{kl}\right\rangle_{\mathbb F_2}
=\delta_{\{i,j\},\{k,l\}},
\end{equation}
so the displayed $X$ and $Z$ operators form conjugate logical pairs.
\end{proof}
\begin{lemma}
    \label{lem:gauge-fixing-factorization}
Let
\begin{equation}
    \overline X_1,\ldots,\overline X_6,\qquad \overline Z_1,\ldots,\overline Z_6
\end{equation}
be the six common logical Pauli pairs identified in Corollary~\ref{cor:shared-logicals}, and let $\Pi_\sigma^P$ be the projector onto a stabilizer-syndrome sector $\sigma$ of $P$ having nonzero overlap with the $F$ codespace. Then there is a state $|\phi_\sigma\rangle$ of the remaining logical qubits corresponding to the $ (\mathbb{F}_2[x]/(q))^6$ direct summand of $H_2(D_\bullet^P)$ such that for every $F$ logical state $|\psi\rangle$,
\begin{equation}
    \frac{\Pi_\sigma^P|\psi\rangle}
    {\|\Pi_\sigma^P|\psi\rangle\|} =
    |\psi\rangle_{\mathrm{com}}
    \otimes |\phi_\sigma\rangle_{\mathrm{extra}}.
\end{equation}
Here the equality is understood after identifying the six common logical qubits of F and P. Returning the syndrome sector $\sigma$ to the standard P codespace may introduce a known Pauli frame on the common logicals.
\end{lemma}

\begin{proof}
Choose the logical computational basis of $F$, $\{|u\rangle_F:u\in\mathbb F_2^6\}$, such that
\begin{equation}
    \overline Z_i|u\rangle_F  =
    (-1)^{u_i}|u\rangle_F,
    \qquad \overline X_i|u\rangle_F=
    |u+e_i\rangle_F.
\end{equation}
Every common logical Pauli commutes with every $P$ stabilizer and therefore with $\Pi_\sigma^P$. Since $\Pi_\sigma^P$ commutes with every $\overline Z_i$, the projected state $\Pi_\sigma^P|u\rangle_F$ has the same six common logical $Z$-eigenvalues as $|u\rangle_F$. It can therefore be written as
\begin{equation}
    \Pi_\sigma^P|u\rangle_F = |u\rangle_{\mathrm{com}} \otimes|\widetilde\phi_{\sigma,u}\rangle_{\mathrm{extra}}
\end{equation}
for some possibly unnormalized state $|\widetilde\phi_{\sigma,u}\rangle$. Now use the common logical $\overline X_i$. Since $\Pi_\sigma^P\overline X_i=\overline X_i\Pi_\sigma^P$, one has
\begin{align}
    \Pi_\sigma^P|u+e_i\rangle_F &=
    \Pi_\sigma^P\overline X_i|u\rangle_F\\
  &=
    \overline X_i\Pi_\sigma^P|u\rangle_F\\
  &=
    |u+e_i\rangle_{\mathrm{com}}
    \otimes |\widetilde\phi_{\sigma,u}\rangle_{\mathrm{extra}}.
\end{align}
Comparing this with the definition of $|\widetilde\phi_{\sigma,u+e_i}\rangle$ gives
\begin{equation}
    |\widetilde\phi_{\sigma,u+e_i}\rangle =|\widetilde\phi_{\sigma,u}\rangle.
\end{equation}
Since any two vectors in $\mathbb F_2^6$ differ by a sequence of such bit flips, the extra state is independent of $u$. Write it as $|\widetilde\phi_\sigma\rangle$. For an arbitrary factory logical state
\begin{equation}
    |\psi\rangle =  \sum_{u\in\mathbb F_2^6}c_u|u\rangle_F,
\end{equation}
linearity gives
\begin{equation}
    \Pi_\sigma^P|\psi\rangle=
    \sum_u c_u
    |u\rangle_{\mathrm{com}}
    \otimes |\widetilde\phi_\sigma\rangle_{\mathrm{extra}}= |\psi\rangle_{\mathrm{com}} \otimes|\widetilde\phi_\sigma\rangle_{\mathrm{extra}}.
\end{equation}
In particular,
\begin{equation}
    \|\Pi_\sigma^P|\psi\rangle\|^2 =
    \langle\widetilde\phi_\sigma
    \mid\widetilde\phi_\sigma\rangle
\end{equation}
is independent of the encoded factory state. Normalizing $|\widetilde\phi_\sigma\rangle$ gives the claimed state $|\phi_\sigma\rangle$. Finally, any Pauli correction used to return the measured $P$ syndrome to the standard $P$ codespace is determined by $\sigma$. Its action on the common logicals is therefore known and may be included in the logical Pauli frame.
\end{proof}
Thus, logical information stored in $F$ will, in the absence of noise, be preserved when we measure the stabilizers of $P$ on the same physical qubits which originally composed $F$. This can be understood as an extension of the idea underlying the direct code growth procedure presented in Ref.~\cite{menon2026singleshotfactories}.  Let us now consider the noisy case.
\begin{lemma}
Let  $ B_X^F,\ B_Z^F \subseteq  \mathbb F_2^{6\ell}$ be the binary stabilizer spaces for $F$. Let $p_X,p_Z$ denote the ideal stabilizer outcomes in the absence of errors of the $X$ and $Z$ stabilizers of $P$ after measuring the $F$ codespace. Let
\begin{equation}
        \mathcal{K}_X=\{a \in \mathbb{F}_2^{4\ell}\mid a^TH_X^P\in B^F_X\},
\end{equation}

\begin{equation}
        \mathcal{K}_Z=\{a \in \mathbb{F}_2^{4\ell}\mid a^TH_Z^P\in B^F_Z\},
\end{equation}
and let $K_X,K_Z$ be matrices whose rows form bases of $\mathcal{K}_X,\mathcal{K}_Z$, respectively. Then
\begin{equation}
    K_Xp_X=0, \qquad  K_Zp_Z=0.
\end{equation}
Define
\begin{equation}
    G^\partial_X=K_XH_X^P,   \qquad G^\partial_Z=K_ZH_Z^P,
\end{equation}
and
\begin{equation}
L_X^{\mathrm{com}},L_Z^{\mathrm{com}}  \in \mathbb F_2^{6\times 6\ell},
\end{equation}
where the rows of $L_X^{\mathrm{com}},L_Z^{\mathrm{com}}$ give the supports of the common $X,Z$ logical operators, respectively. The weight of a data error occurring between the last $F$ and the first $P$ stabilizer measurement capable of producing an undetected logical error on the common logical qubit sector must be at least
\begin{align}
    d_X^{\mathrm{gauge}} &=
    \min\{|e_X|\mid G_Z^\partial e_X=0 \text{ and } L_Z^{\mathrm{com}}e_X\neq0\},
    \\
    d_Z^{\mathrm{gauge}} &= \min\{|e_Z|\mid G_X^\partial e_Z=0 \text{ and } L_X^{\mathrm{com}}e_Z\neq0\}.
\end{align}
\end{lemma}
\begin{proof}
For every $a\in\mathcal K_X$, the product of the $X$ stabilizers of $P$ selected by $a$ has support $a^TH_X^P\in B_X^F$. This product is therefore a factory stabilizer and has ideal outcome zero on the factory codespace, so $a^Tp_X=0$. Applying this to every row of $K_X$ gives  $ K_Xp_X=0.$ The same argument gives $K_Zp_Z=0.$ If an $X$ error $e_X$ occurs between the last $F$ and first $P$ stabilizer measurements, then the $Z$ stabilizer outcomes of $P$ become $p_Z+H_Z^Pe_X.$ Consequently, we have that
\begin{equation}
    K_Z(p_Z+H_Z^Pe_X)=G_Z^\partial e_X.
\end{equation}
Thus, $e_X$ is invisible to every deterministic boundary constraint when
\begin{equation}
    G_Z^\partial e_X=0.
\end{equation}
It acts nontrivially on the common logical qubit sector when
\begin{equation}
    L_Z^{\mathrm{com}}e_X\neq0.
\end{equation}
Its weight is therefore at least $d_X^{\mathrm{gauge}}$. The proof for $Z$ errors is identical, with $X$ and $Z$ exchanged.
\end{proof}

 Thus, assuming that the gauge fixing distance is sufficiently high, this procedure can be robust to noise on the data qubits. We now discuss this gauge fixing under an adversarial phenomenological noise model.

 We first determine the phenomenological distance with perfect boundary measurements, following the analysis we did for the surgery setting. The closed model we consider is one perfect round of syndrome extraction of the low-rate code, one noisy round of syndrome extraction of the low-rate code, one round of noisy syndrome extraction of the high-rate code, and one perfect round of syndrome extraction in the high-rate code.  Choose $J_Z$ such that $J_ZH^F_Z=G^\partial_Z$. After accounting for the input frame,
\begin{equation}
\begin{aligned}
    r_0&=0,\\
    r_1&=H_Z^Fa+m_F,\\
    r_2&=p_Z+H_Z^P(a+e_X)+m_P,\\
    r_3&=p_Z+H_Z^P(a+e_X+b),
\end{aligned}
    \label{eq:gf-four-round-records}
\end{equation}
where $a,e_X,b$ are the data errors in the three intervals. We use the temporal detectors $r_0+r_1$ and $r_2+r_3$, the boundary detector $J_Zr_1+K_Zr_2$, and the metachecks. Processor syndrome corrections are chosen to have zero common-logical action, which is possible by adding common logical Paulis to any syndrome correction.
\begin{lemma}[Closed gauge-fixing distance]
\label{thm:gf-closed-distance}
With the perfect boundary rounds specified above, the gauge-fixing procedure has phenomenological fault distance
\begin{equation}
    d_{\mathrm{phen}}^{\mathrm{gauge}}
    =\min\{d_X^{\mathrm{gauge}},d_Z^{\mathrm{gauge}}\}
\end{equation}
on the common logical subsystem.
\end{lemma}
\begin{proof}
In the $X$-error sector, a silent history of total weight $W$ satisfies
\begin{equation}
\begin{aligned}
    H_Z^Fa+m_F&=0,\\
    G_Z^\partial e_X+J_Zm_F+K_Zm_P&=0,\\
    H_Z^Pb+m_P&=0.
\end{aligned}
\end{equation}
Consequently, $w=a+e_X+b$ satisfies $G_Z^\partial w=0$. Its common-logical action after the final perfect round is $L_Z^{\mathrm{com}}w$. If this action is nontrivial, then
\begin{equation}
\begin{aligned}
    W&\geq |a|+|e_X|+|b|+|m_F|+|m_P|\\
     &\geq |w|\geq d_X^{\mathrm{gauge}}.
\end{aligned}
\end{equation}
Clearly, the phenomenological distance will be upper bounded by the static distance, so we obtain equality as claimed.
\end{proof}
We now give a noisy-input rectangle statement for the two noisy measurement rounds. At the input, let $\Phi_F$ denote reduction modulo the factory stabilizers. At the output, we reduce modulo the processor stabilizers and Pauli operators on the unprotected logicals. Equivalently, let
\begin{equation}
\begin{aligned}
    \mathcal G_P^{\mathrm{com}}
    =\{X(x)Z(z):\;&H_Z^Px=H_X^Pz=0,\\ &L_Z^{\mathrm{com}}x=L_X^{\mathrm{com}}z=0\},
\end{aligned}
\end{equation}
and write
\begin{equation}
    \Phi_{\mathrm{com}}(E)
    =\min_{g\in\mathcal G_P^{\mathrm{com}}}|E+g|.
    \label{eq:gf-common-reduced-weight}
\end{equation}
This reduction leaves the state of the additional processor logicals unrestricted, while controlling the physical error affecting the common logical subsystem.
\begin{theorem}
\label{thm:gf-rectangle}
Let
\begin{equation}
    d=\min\{d_X^{\mathrm{gauge}},d_Z^{\mathrm{gauge}}\},
    \qquad t=\left\lfloor\frac{d-1}{2}\right\rfloor.
\end{equation}
Complete the metachecks as in Lemma~\ref{lem:metacheck_extension}. Suppose, for $\alpha\in\{X,Z\}$ and $0\leq u\leq d-1$, that
\begin{equation}
    2F_{H_\alpha^P}(u)\leq u.
    \label{eq:gf-processor-half-soundness}
\end{equation}
Then gauge fixing with one noisy factory round followed by one noisy processor round admits a decoder such that every history $g$ satisfying
\begin{equation}
    \Phi_F(e_{\mathrm{in}}(g))+|F(g)|\leq t
\end{equation}
implements the ideal transfer on the common logical subsystem, relative to ideal decoding of the input and output, and leaves a residual satisfying
\begin{equation}
    \Phi_{\mathrm{com}}(e_{\mathrm{out}}^{\mathrm{dec}}(g))
    \leq |F_{\mathrm{out}}(g)|.
    \label{eq:gf-rectangle-output-bound}
\end{equation}
Here $F(g)$ includes data faults before the factory measurement, between the measurements, and after the processor measurement, as well as measurement faults in either round. The set $F_{\mathrm{out}}(g)$ contains the faults in the outgoing processor round, including its terminal data fault location.
\end{theorem}
\begin{proof}
For an observed record $\rho$, consider all compatible histories of weight $\omega(g)=\Phi_F(e_{\mathrm{in}}(g))+|F(g)|\leq t$. When this set is nonempty, choose $\widehat g$ minimizing the total processor measurement-error weight over both CSS sectors. Take $\widehat g$ to have no terminal data fault, since deleting this fault does not change the observed record. If the set is empty, the decoder may act arbitrarily.

In the $X$-error sector, write $a_g$ for the incoming error together with any data error before the factory measurement, and $e_g$ for the data error between the two measurements. Write $m_B(g)=(m_B^X(g),m_B^Z(g))$ for the readout errors of history $g$ in round $B\in\{F,P\}$ and $r_P^Z$ for the observed processor $Z$-check record. The decoder applies a processor syndrome correction $c$ such that
\begin{equation}
\begin{aligned}
    H_Z^Pc&=r_P^Z+m_P^Z(\widehat g),\\
    L_Z^{\mathrm{com}}c
       &=L_Z^{\mathrm{com}}(a_{\widehat g}+e_{\widehat g}).
\end{aligned}
    \label{eq:gf-rectangle-frame}
\end{equation}
Both constraints can be met: the first is a valid syndrome, and common logical Paulis set the second without changing the first. The other sector is handled simultaneously.

Let $g$ be the actual history, and compare it with $\widehat g$. Choose minimum-weight representatives of their incoming errors. Denote their data-error differences before and between the measurements by $A,E$, and their measurement-error differences by $k_B=m_B(g)+m_B(\widehat g)$ for $B\in\{F,P\}$. Excluding the actual terminal data fault, the comparison satisfies
\begin{equation}
    |A|+|E|+|k_F|+|k_P|\leq2t\leq d-1.
\end{equation}
In the $X$-error sector, let $p_Z(g),p_Z(\widehat g)$ be the ideal processor branches, which satisfy $K_Zp_Z(g)=K_Zp_Z(\widehat g)=0$. Equality of the processor records implies
\begin{equation}
    H_Z^P(A_X+E_X)+k_P^Z=p_Z(g)+p_Z(\widehat g).
\end{equation}
Applying $K_Z$ gives
\begin{equation}
    G_Z^\partial(A_X+E_X)=K_Zk_P^Z.
    \label{eq:gf-processor-comparison}
\end{equation}
Similarly, $G_X^\partial(A_Z+E_Z)=K_Xk_P^X$.

Each processor measurement-error difference is a valid syndrome, since it is the sum of the two true processor outcome vectors. By Eq.~\ref{eq:gf-processor-half-soundness}, there are fillings $q_{P,X},q_{P,Z}$ satisfying
\begin{equation}
\begin{aligned}
    H_Z^Pq_{P,X}&=k_P^Z,
    &2|q_{P,X}|&\leq|k_P^Z|,\\
    H_X^Pq_{P,Z}&=k_P^X,
    &2|q_{P,Z}|&\leq|k_P^X|.
\end{aligned}
\end{equation}
Thus the physical Pauli $Q_P=X(q_{P,X})Z(q_{P,Z})$ obeys
\begin{equation}
    2|Q_P|\leq2|q_{P,X}|+2|q_{P,Z}|\leq|k_P|.
\end{equation}
Equation~\ref{eq:gf-processor-comparison} and $G_Z^\partial=K_ZH_Z^P$ imply
\begin{equation}
\begin{aligned}
    G_Z^\partial(A_X+E_X+q_{P,X})&=0,\\
    G_X^\partial(A_Z+E_Z+q_{P,Z})&=0.
\end{aligned}
\end{equation}
Moreover,
\begin{equation}
    |A+E+Q_P|\leq|A|+|E|+\tfrac12|k_P|\leq2t<d.
\end{equation}
The definitions of the static gauge-fixing distances therefore give
\begin{equation}
\begin{aligned}
    L_Z^{\mathrm{com}}(A_X+E_X+q_{P,X})&=0,\\
    L_X^{\mathrm{com}}(A_Z+E_Z+q_{P,Z})&=0.
\end{aligned}
    \label{eq:gf-comparison-common-trivial}
\end{equation}
Let $R$ be the corrected output residual before the actual terminal data fault, relative to the ideal transfer for the actual processor branch with a reference syndrome correction of zero common-logical action. By Eq.~\ref{eq:gf-rectangle-frame}, its processor syndrome is $k_P$, and its common-logical signature in this sector is $L_Z^{\mathrm{com}}(A_X+E_X)$. Consequently, Eq.~\ref{eq:gf-comparison-common-trivial} implies $R+Q_P\in\mathcal G_P^{\mathrm{com}}$. The choice of $\widehat g$ gives
\begin{equation}
    |k_P|
    \leq |m_P(g)|+|m_P(\widehat g)|
    \leq 2|m_P(g)|.
\end{equation}
It follows that
\begin{equation}
    \Phi_{\mathrm{com}}(R)
    \leq |Q_P|\leq |m_P(g)|.
\end{equation}
Adding the actual terminal data error $b_g$ yields
\begin{equation}
\begin{aligned}
    \Phi_{\mathrm{com}}(R+b_g)
    &\leq |m_P(g)|+|b_g|\\
    &\leq |F_{\mathrm{out}}(g)|,
\end{aligned}
\end{equation}
proving Eq.~\ref{eq:gf-rectangle-output-bound}.

Finally, the common-logical distances of both $F$ and $P$ are at least $d$, since their zero-syndrome errors lie in the respective static boundary kernels. The incoming error and the outgoing residual each have reduced weight at most $t$. Ideal minimum-weight decoding therefore removes them without a common-logical error. By Lemma~\ref{lem:gauge-fixing-factorization}, the decoded transfer is the ideal one on the common subsystem.
\end{proof}
The application of this procedure is that if we can inject a CCZ state into a receiver which possesses a high gauge fixing distance with a high-rate code with sufficient single-shot properties, we then can fault-tolerantly transfer this CCZ state into the high-rate code. One may then hope to use a transversal CNOT to do gate teleportation. One potential issue with this is that naively, this transversal CNOT will couple the randomly initialized additional logicals which do not hold the CCZ, the states of which are not known robustly under noise. Consequently, we wish to apply a CNOT circuit which does not couple to these additional logicals. The following lemma gives such a construction.
\begin{lemma}
\label{lem:general-bus-selective-homomorphic-CNOT}
Let $D_\bullet^P$ be the chain complex corresponding to $P$, and recall that
\begin{equation}
H_2(D_\bullet^P)
\cong
\left(\mathbb F_2[x]/(x+1)\right)^6
\oplus
\left(\mathbb F_2[x]/(q)\right)^6,
\end{equation}
where $\gcd(x+1,q)=1$. Let $m\in R$ satisfy
\begin{equation}
q\mid m,
\qquad
m(1)=1.
\end{equation}
For every degree $r$, define
\begin{equation}
\mu_{m,r}:D_r^P\longrightarrow D_r^P
\end{equation}
by multiplication by $m$ in every $R$-module sector. Then $\mu_{m,\bullet}$ is a chain map, and its induced actions on the $X$ and $Z$ logical spaces satisfy
\begin{equation}
\overline{\mu}_{m,X}
=
I_6\oplus0_{6\deg q},
\qquad
\overline{\mu}_{m,Z}
=
I_6\oplus0_{6\deg q}.
\end{equation}
\end{lemma}
\begin{proof}
Since every boundary map is represented by a matrix over $R$, multiplication by $m$ commutes with each boundary map:
\begin{equation}
\partial_r^P\mu_{m,r}
=
\mu_{m,r-1}\partial_r^P.
\end{equation}
Thus $\mu_{m,\bullet}$ is a chain map. Since $m(1)=1$, multiplication by $m$ acts as the identity modulo $x+1$, while $q\mid m$ implies that it vanishes modulo $q$. Hence its induced action on $H_2(D_\bullet^P)$ is
\begin{equation}
\overline{\mu}_{m,X}
=
I_6\oplus0_{6\deg q}.
\end{equation}
The algebraic dual of $\mu_{m,\bullet}$ acts by multiplication by
\begin{equation}
m^\dagger(x)=m(x^{-1}).
\end{equation}
Since $q^\dagger\mid m^\dagger$ and $m^\dagger(1)=m(1)=1$, its induced action on $H^2((D_{\mathrm{dual}}^P)^\bullet)$ is likewise
\begin{equation}
\overline{\mu}_{m,Z}
=
I_6\oplus0_{6\deg q}.
\end{equation}
\end{proof}
The chain map component $\mu_{m,2}$ therefore defines a homomorphic CNOT of physical degree $\operatorname{wt}(m)$ between two copies of $P$.  Its logical action consists of CNOT gates between the six shared logicals of one block and their counterparts in the other and does not couple the additional logical sectors. Suppose that a low-rate UQ code $F$ can receive a CCZ state from a lifted cube code factory, and one then performs the gauge fixing procedure into a high-rate UQ code $P$. As a result, a CCZ state is supported in the shared logical sector of the gauge-fixed resource block. The standard gate-teleportation circuit using the selective CNOT controlled by the data block and targeted at the resource block can therefore teleport the CCZ gate into the data block without propagating errors from the additional logical qubits not belonging to the shared subspace in the resource block. We note that the existence of such CNOT gates generated by polynomial multiplication was first identified in Ref.~\cite{maskara2026efficient}, although in their setting it was used for constructing surgery gadgets rather than logically selective magic state injection.

We now describe a concrete construction using this framework to facilitate magic state injection into the $\llbracket 306,54, 18 \rrbracket$ code. We begin with the $\llbracket 9,3, 2 \rrbracket$ code of Table~\ref{tab:direct-internal-cup-ccz}, which can then be expanded via repetition and $\llbracket 8,3,2 \rrbracket$ concatenation as described in Table~\ref{tab:factory-repetition-modifications} to give the $\llbracket168,3,6\rrbracket$ code. The dimension jump given in Table~\ref{tab:magic-jump-parameters} then allows one to escape the  CCZ state produced by this code to a $\llbracket 306,6,15 \rrbracket$ code. We then estimate using sQetch that this code has a gauge fixing distance with the $\llbracket 306,54,18 \rrbracket$ code upper bounded by 15. One can then verify that, for the polynomial $m=1+x^{17}+x^{34}$ and with $q$ defined for the $\llbracket 306,54,18 \rrbracket$ code as in Lemma \ref{lem:general-bus-selective-homomorphic-CNOT}, $q |m$, and thus Lemma \ref{lem:general-bus-selective-homomorphic-CNOT} gives a degree-3 logical CNOT circuit which can couple only the 6 protected logicals to a copy of a $\llbracket 306,54,18 \rrbracket $ code containing computational data.

The CNOT couples the six logical qubits identified in Corollary~\ref{cor:shared-logicals}. Their Pauli operators are products of the canonical logical operators, so this procedure does not provide arbitrarily addressed CCZ injection in the canonical basis. Only three of the six resource logicals contain the CCZ state, while the remaining three are in $\ket{0}$. Their final $Z$ readout measures the corresponding data logicals, requiring these three to be reserved as scratch and leaving 51 logical qubits available for computation. This approach may be favorable assuming that the processor is equipped with an extractor architecture, as in this case the relevant logical basis change and SWAPs necessary to make this construction addressable would come at no extra spacetime cost. We leave further analysis and simulation of this approach to future work.

\section{Details of Numerical Simulations}
For all stabilizer circuits discussed in this work, we sample noisy shots using Stim \cite{Gidney2021Stim}. All of the circuits considered and decoders used can be found in Ref. \cite{Gill2026Numerics}. 
\label{sec:numerics}
\subsection{$d$-round memory}
In the $Z$-basis experiment, all data qubits are initialized in $\ket{0}$; the $X$-basis experiment instead initializes them in $\ket{+}$. Each round measures the full set of redundant $X$ and $Z$ checks  using the depth-16 interleaved CNOT schedule constructed in Appendix \ref{sec:UQ_codes}. After the final round, all data qubits are measured in the initialization basis. We apply two-qubit depolarizing noise of strength $p$ after each CNOT and single-qubit depolarizing noise of strength $p$ after preparation and before measurement, with no idle noise. Logical measurement outcomes are obtained from the readout parities on the supports of the logical operators. We decode using the hierarchical decoder of Ref.~\cite{BhardwajEtAl2026Mitten}, including a Gurobi \cite{Gurobi2026} stage,  and count a block failure whenever any of the $k$ corrected logical outcomes differs from its expected value.
\subsection{Window decoding}
We evaluate sliding-window decoding using 40 rounds of the $\llbracket 306,54,18 \rrbracket$ memory circuit per shot, with the same noise model at $p=0.001$ and initialization and final readout in the $X$ basis. The decoder uses windows of $W=3$ syndrome extraction rounds and advances by $W$ rounds at each step, so successive windows cover disjoint sets of rounds. Each full window contains $X$-check detector outcomes at four successive times, the last of which is the first detector time of the following window. At each nonfinal step, we retain the logical correction from inferred faults whose first affected detectors occur at one of the first three times in the window. We remove their contribution from the detector outcomes at the shared boundary before decoding the following window, where faults first affecting that boundary are reconsidered. Accepted candidates must reproduce all detector outcomes in the window, including those at its final boundary. The final window, which covers the last round and final readout, determines the remaining logical correction. Within each window, we use a hierarchical BP decoder. 

\subsection{Surgery}
We use the memory noise model at $p=10^{-3}$, including noise in physical product-state preparation and readout in the $X$ or $Z$ basis. Each shot includes one native syndrome extraction round before and one after the full surgery sequence.

Within the $\llbracket306,54,18\rrbracket$ code, each shot contains 18 single-logical $X$ measurements or nine $XX$ measurements, with the two logical qubits in the same or different qubit sectors. Each $X$ measurement uses one merged round and each $XX$ measurement uses two. Consecutive surgeries have no intervening native rounds and are decoded jointly.

Between the $\llbracket210,6,16\rrbracket$ and $\llbracket306,54,18\rrbracket$ codes, each shot contains one logical $ZZ$ measurement with two merged rounds. We monitor the unmeasured logical information and the measurement outcome when determined by the preparation basis, excluding logical qubits of the $\llbracket210,6,16\rrbracket$ code which are not relevant to the CCZ injection.

For logical $Y$ measurement, the gadget uses one merged round and is bracketed by ideal $D^\dagger$ and $D$ circuits before and after it, respectively, with $D$ defined in Lemma~\ref{lem:fold-D}. Applying these ideal $D^\dagger$ and $D$ circuits converts $X$-basis initialization into a logical $Y$ eigenstate and rotates back for $X$-basis readout, making the $Y$ outcome deterministic in the absence of noise. The $X$-basis test checks this outcome and 53 other logical observables; the $Z$-basis test checks 53 preserved logical observables. Within the noisy gadget, two-qubit depolarizing noise is applied with probability $p$ after $CZ$ gates and single-qubit depolarizing noise is applied with probability $p/10$ after $S$ and $S^\dagger$ gates.

Decoding uses a hierarchical BP approach, with a few key modifications which we now describe. In some experiments, we review individual surgery regions whose proposed corrections have unusually low likelihood under the circuit noise model. For each selected region, we subtract the detector contributions of the inferred faults outside it and redecode only that region, keeping the outside correction fixed. We replace the regional correction if redecoding produces a more likely alternative. In other experiments, ordered-statistics decoding (OSD) supplies a correction when BP does not converge \cite{Panteleev2021BPOSD}, after which the same regional review is applied. A shot fails if any monitored logical observable or deterministic surgery outcome is decoded incorrectly.

\subsection{Magic-state preparation}
\label{subsec:magic-numerics}
We estimate the mean infidelity in Table~\ref{tab:magic_performance} by sampling the complete preparation and dimension-jump circuits, using the exact simulation method, postselection rules, and final round of perfect receiver syndrome extraction described in Appendix~\ref{sec:magic}. We implement $X$-basis readout by applying $H$ before $Z$-basis measurement. We apply independent two-qubit depolarizing noise with probability $p=10^{-3}$ after each CNOT or CZ and single-qubit depolarizing noise with probability $p/10$ after applying $T$, $T^\dagger$, and $H$ gates.  Resets prepare the incorrect computational-basis state and measurement outcomes are flipped with probability $p$. We include no idle noise, nor the noise associated with applying Pauli operators to complete the preparation before the $T/T^\dagger$ layer.

We now describe how we sample from this noise model and decode the non-Clifford circuit. For a fixed configuration of circuit faults, let $X^aZ^b$ be the error immediately before the transversal $T/T^\dagger$ layer. Propagation through each signed $T$ gate gives
\begin{equation}
T_q^{t_q}X_q^{a_q}Z_q^{b_q}T_q^{-t_q}
\propto X_q^{a_q}Z_q^{b_q}S_q^{-t_qa_q},
\qquad t_q\in\{+1,-1\}.
\end{equation}
The additional Clifford phase errors can make the source $X$-check readout nondeterministic. The other detector parities and receiver recovery observations are fixed by the faults once the prescribed measurement-dependent corrections are included. We therefore sample the physical Pauli faults first, then sample whether all source $X$-check readout parities are zero using their joint conditional probability from the equivalent-Clifford calculation of Ref.~\cite{Takada2026ExactSimulation}. The same calculation gives the state of the three receiver logical qubits carrying the CCZ, conditioned on the sampled fault configuration and the source $X$-check outcomes, with the other receiver logical qubits traced out.

We first decode accepted shots using the results of the fault-distance verification of Procedure~\ref{proc:factory_fault_verification}, which groups accepted branches with fewer than $d_f$ circuit faults by their receiver syndromes and flags and associates each group with a common Pauli recovery. For speed, we cap this catalogue lookup at four circuit faults for the $d_f>4$ factories and three circuit faults for the $d_f=4$ factory. For the 80- and 224-qubit sources, we determine the logical $X$ and $Z$ corrections by matching the full receiver record. For the 120- and 160-qubit sources, we separately perform this matching for the two Pauli sectors. Within their four-fault catalogues, for these two codes, the receiver $Z(X)$-check syndrome and flags uniquely determine the logical $X(Z)$ correction. If both components are found in the catalogues, decoding is complete. Otherwise, we use both receiver syndromes and all flags in the BP search described below to determine the missing components, retaining any component already found.

To formulate the BP problem, we condition on a hypothesized source syndrome $h=H_Za(e)$ for a candidate fault configuration $e$, where $H_Z$ is the source $Z$-check matrix. If $H_Za=H_Za'$, then $X^{a+a'}$ is a product of source $X$ stabilizers and logical $X$ operators. These stabilize the prepared state $\ket{+}_L^{\otimes k}$, so $X^a$ and $X^{a'}$ produce the same source state. We can therefore compute the source $X$-check readout distribution for one representative of $h$, with the pre-layer $Z$ error and all faults outside source preparation omitted.

Let $H_X$ contain an independent basis of source $X$ checks, and let $y$ denote their outcomes in this reference readout. The equivalent-Clifford calculation gives a uniform distribution over an affine subspace $C_hy=d_h$. Each allowed pattern has probability $2^{-(n_X-r_h)}$, where $n_X$ is the number of checks and $r_h=\operatorname{rank}C_h$. Restoring the proposed faults changes the readout to $s=y+H_Xb(e)+m_X(e)$, where $m_X(e)$ records the flips of these check outcomes caused by faults outside source preparation. Since accepted shots have $s=0$, the candidate must satisfy
\begin{equation}
C_h\bigl[H_Xb(e)+m_X(e)\bigr]=d_h.
\end{equation}
For fixed $h$, this equation is linear in the binary fault variables. We impose it together with $H_Za(e)=h$ and the parity equations for the observed detector and recovery record. We apply the BP hierarchy to this system with priors derived from the circuit noise model.

We first run the BP hierarchy with $h=0$. If it produces no valid candidate, we run up to four BP searches without fixing $h$ or imposing the source-readout constraints $C_h[H_Xb(e)+m_X(e)]=d_h$. From each proposed configuration $e$, we compute $h=H_Za(e)$. For each distinct nonzero value, we restore the corresponding source-readout constraints and rerun BP with $h$ fixed. This search can revise any of the proposed faults. We stop at the first value of $h$ yielding a valid candidate and use a Gurobi fallback if BP fails.

For a correction output by the decoder, we evaluate the recovered state on the three target logical qubits using the fidelity $F$ defined in Appendix~\ref{sec:magic}, after tracing out the remaining logical qubits. An accepted output is counted as a failure whenever $F<1$. We report the mean infidelity \(\overline{1-F}=N_{\mathrm{acc}}^{-1}\sum_i(1-F_i)\), where $N_{\mathrm{acc}}$ is the number of accepted shots.

\FloatBarrier
\onecolumngrid
\begingroup
\raggedbottom
\setlength{\intextsep}{6pt}
\captionsetup[table]{skip=4pt}
\section{Tables of Code Constructions}
\label{app:C}
\nopagebreak[4]
\begin{table}[H]
\centering
\scriptsize
\setlength{\tabcolsep}{4pt}
\renewcommand{\arraystretch}{1.2}
\resizebox{\textwidth}{!}{%
\begin{tabular}{c|c|l|l|l|l}
\hline
Code parameters & $r$ & $A(x)$ & $B(x)$ & $C(x)$ & $D(x)$ \\
\hline
$[[306,66,15]]$ & $2$
& $1+x^{19}+x^{37}+x^{39}$
& $1+x^{23}+x^{27}+x^{38}$
& $1+x^{3}+x^{25}+x^{46}$
& $1+x^{6}+x^{41}+x^{50}$ \\

$[[306,54,18]]$ & $4$
& $1+x+x^7+x^{44}$
& $1+x^{4}+x^{23}+x^{28}$
& $1+x^{10}+x^{16}+x^{41}$
& $1+x^{11}+x^{13}+x^{40}$ \\

$[[378,42,23]]$ & ---
& $1+x^2+x^{16}+x^{36}$
& $1+x^7+x^{38}+x^{51}$
& $1+x+x^{48}+x^{53}$
& $1+x^3+x^{44}+x^{52}$ \\

$[[510,54,d]]$ & ---
& $1+x^2+x^{35}+x^{38}$
& $1+x^7+x^{20}+x^{34}$
& $1+x^6+x^{60}+x^{75}$
& $1+x^5+x^{42}+x^{73}$ \\

$[[546,96,16]]$ & $2$
& $1+x^{23}+x^{27}+x^{47}$
& $1+x^{3}+x^{46}+x^{54}$
& $1+x+x^{6}+x^{17}$
& $1+x^{2}+x^{12}+x^{34}$ \\

$[[510,54,24]]$ & $4$
& $1+x^2+x^{20}+x^{26}$
& $1+x^{8}+x^{19}+x^{80}$
& $1+x^{32}+x^{65}+x^{76}$
& $1+x^5+x^{43}+x^{49}$ \\

$[[210,24,15]]$ & $8$
& $1+x^2+x^{10}+x^{18}$
& $1+x^4+x^{10}+x^{16}$
& $1+x^{10}+x^{23}+x^{32}$
& $1+x^{9}+x^{10}+x^{11}$ \\

$[[378,36,14]]$ & ---
& $1+x+x^8$
& $1+x^{11}+x^{51}$
& $1+x^{15}+x^{44}$
& $1+x^{10}+x^{35}+x^{52}$ \\

$[[378,48,13]]$ & ---
& $1+x^7+x^{44}$
& $1+x^{11}+x^{49}$
& $1+x^{13}+x^{41}$
& $1+x^{31}+x^{48}+x^{58}$ \\

$[[210,18,15]]$ & $8$
& $1+x+x^3$
& $1+x^8+x^{24}$
& $1+x^{17}+x^{29}$
& $1+x^{22}+x^{31}$ \\

$[[510,48,13]]$ & $2$
& $1+x+x^{16}$
& $1+x^2+x^{32}$
& $1+x^4+x^{64}$
& $1+x^8+x^{43}$ \\

$[[510,144,15]]$ & $2$
& $1+x+x^{25}+x^{41}+x^{72}$
& $1+x^2+x^{50}+x^{59}+x^{82}$
& $1+x^4+x^{15}+x^{33}+x^{79}$
& $1+x^8+x^{30}+x^{66}+x^{73}$ \\
\hline
\end{tabular}%
}
\caption{Defining polynomials of the four-factor 4D codes over $\mathbb{F}_2[x]/(x^\ell-1)$, with $\ell=n/6$. For Frobenius-type rows, $(A,B,C,D)=(A,A^r,A^{r^2},A^{r^3})$. For the row $[[510,54,d]]$, the bounds are $25\le d\le28$.}
\label{tab:4d-defining-polynomials}
\end{table}

\begin{table}[H]
\centering
\small
\setlength{\tabcolsep}{8pt}
\renewcommand{\arraystretch}{1.35}
\begin{tabular}{c c l l}
\toprule
Code & $\kappa$ & Ordered $X$ coefficients $(a_{I,j})_{j=1}^{\kappa}$
& Ordered $Z$ coefficients $(b_{I,j})_{j=1}^{\kappa}$ \\
\midrule
$\llbracket210,24,15\rrbracket$ & $4$
& $x^{c_I}\bigl(p_{35},\,(1+x)p_{35},\,x^5p_{35},\,x^6p_{35}\bigr)$
& $x^{c_I}\bigl(p_{35}^{\dagger},\,xp_{35}^{\dagger},\,x^2p_{35}^{\dagger},\,x^3p_{35}^{\dagger}\bigr)$ \\
$\llbracket306,54,18\rrbracket$ & $9$
& $\bigl(x^{u_j-\beta_I}p_{51}\bigr)_{j=1}^{9}$
& $\bigl(x^{21+t_j-\beta_I}p_{51}^{\dagger}\bigr)_{j=1}^{9}$ \\
\bottomrule
\end{tabular}

\medskip
\begin{minipage}{\textwidth}
All coefficients are in $R_{\ell}=\mathbb F_2[x]/(x^{\ell}-1)$, with $\ell=n/6$, and $f^{\dagger}(x)=f(x^{-1})$. The polynomials and shifts are
\begin{align*}
p_{35}(x)
&=(1+x^2+x^3)(1+x^7+x^{14}+x^{21}+x^{28}),\\
p_{51}(x)
&=x^2+x^4+x^9+x^{10}+x^{12}+x^{19}+x^{20}+x^{23}+x^{24}\\
&\quad+x^{28}+x^{30}+x^{32}+x^{33}+x^{34}+x^{35}+x^{36}+x^{39}+x^{42}+x^{48},\\
(c_{12},c_{13},c_{14},c_{23},c_{24},c_{34})
&=(0,3,28,7,31,0),\\
(\beta_{12},\beta_{13},\beta_{14},\beta_{23},\beta_{24},\beta_{34})
&=(0,10,11,10,11,21),\\
(t_1,\ldots,t_9)&=(0,2,9,10,11,15,20,33,40),\\
(u_1,\ldots,u_9)&=(0,29,25,7,38,31,20,30,40).
\end{align*}
\end{minipage}
\caption{Canonical logical bases for two high-rate UQ codes. For every physical sector $I\in\{12,13,14,23,24,34\}$, the logical representatives are $\mathbf{x}_{I,j}=a_{I,j}e_I$ and $\mathbf{z}_{I,j}=b_{I,j}e_I$, where $j=1,\ldots,\kappa$ and $k=6\kappa$. Their binary overlap satisfies $\mathbf{x}_{I,j}\cdot\mathbf{z}_{J,k'}=\delta_{I,J}\delta_{j,k'}$. For the $210$-qubit code, the ordered $X$ weights in each sector are $(15,20,15,15)$ and all $Z$ weights are $15$. For the $306$-qubit code, all representatives have weight $19$.}
\label{tab:canonical-logical-bases}
\end{table}

\begin{table}[H]
\centering
\scriptsize
\setlength{\tabcolsep}{3pt}
\renewcommand{\arraystretch}{1.1}
\begin{tabular}{@{}lccllll@{}}
\toprule
Code & Parameters & Lift group & $g_1$ & $g_2$ & $g_3$ & $g_4$\\
\midrule
\multicolumn{7}{@{}l}{\emph{Sources}}\\
$S_1$ & $\llbracket15,3,3\rrbracket$ & $C_5$
& $1+x$ & $1+x^2$ & $1+x+x^2+x^3$ & ---\\
$S_2$ & $\llbracket30,3,3\rrbracket$ & $C_{10}$
& $1+x+x^2+x^4$ & $1+x+x^3+x^6$ & $1+x+x^5+x^6$ & ---\\
$S_3$ & $\llbracket27,3,3\rrbracket$ & $C_9$
& $1+x$ & $1+x^2$ & $1+x+x^3+x^4$ & ---\\
$S_4$ & $\llbracket30,3,4\rrbracket$ & $C_{10}$
& $1+x+x^3+x^5$ & $1+x+x^3+x^7$ & $1+x+x^3+x^8$ & ---\\
$S_5$ & $\llbracket21,3,3\rrbracket$ & $C_7$
& $1+x$ & $1+x^3$ & $1+x+x^2+x^4$ & ---\\
$S_6$ & $\llbracket9,3,2\rrbracket$ & $C_3$
& $1+x$ & $1+x$ & $1+x$ & ---\\
\midrule
\multicolumn{7}{@{}l}{\emph{Receivers}}\\
$R_1$ & $\llbracket90,6,10\rrbracket$ & $C_{15}$
& $1+y^4$ & $1+y+y^3+y^9$ & $1+y^4+y^7+y^{13}$ & $1+y$\\
$R_2$ & $\llbracket210,6,18\rrbracket$ & $C_{35}$
& $y^3+y^7+y^9+y^{12}$ & $y^3+y^{14}+y^{15}+y^{18}$ & $1+y^{10}+y^{14}+y^{21}$ & $1+y^3$\\
$R_3$ & $\llbracket210,6,16\rrbracket$ & $C_{35}$
& $y^2+y^5+y^6+y^7$ & $y+y^{15}+y^{29}+y^{31}$ & $y^4+y^{10}+y^{20}+y^{33}$ & $1+y^4+y^5+y^{33}$\\
$R_4$ & $\llbracket240,6,18\rrbracket$ & $C_{40}$
& $1+y^8+y^{20}+y^{35}$ & $y^4+y^8+y^{15}+y^{27}$ & $1+y^{16}+y^{24}+y^{35}$ & $1+y^{15}+y^{24}+y^{36}$\\
$R_5$ & $\llbracket306,6,15\rrbracket$ & $C_{51}$
& $\begin{gathered}1+y^3+y^{13}\\{}+y^{18}+y^{29}+y^{38}\end{gathered}$ & $y^{19}+y^{20}$ & $y^{11}+y^{15}+y^{23}+y^{39}$ & $y^5+y^{40}$\\
\bottomrule
\end{tabular}

\smallskip
\begin{tabular}{@{}lcccll@{}}
\toprule
Factory & Source & Receiver & $(\Delta_S,\Delta_R)$ & $(s_1,s_2,s_3)$ & $(u_1,u_2,u_3)$\\
\midrule
$\llbracket80,3,4\rrbracket$ & $S_1$ & $R_1$ & $(2,2)$ & $(1,3,13)$ & $(1,1,1)$\\
$\llbracket120,3,6\rrbracket$ & $S_1$ & $R_2$ & $(2,6)$ & $(0,0,0)$ & $(1+y^9,\,1+y^{15},\,y^7)$\\
$\llbracket224,9,6\rrbracket$ & $S_5$ & $R_3$ & $(2,2)$ & $(0,0,0)$ & $(y^2,\,y^{31},\,1)$\\
$\llbracket160,3,6\rrbracket$ & $S_2$ & $R_4$ & $(2,4)$ & $(0,0,0)$ & $(y^{20},\,1+y^{12},\,y^{20})$\\
$\llbracket168,3,6\rrbracket$ & $S_6$ & $R_5$ & $(2,6)$ & $(34,3,49)$ & $(y^{24}+y^{29}+y^{49},\,y^{14},\,y^6+y^9+y^{25}+y^{34}+y^{41})$\\
\bottomrule
\end{tabular}
\caption{Defining polynomials of the base tricycle codes and the UQ receivers used for the lifted cube code magic factories, together with the shear parameters needed to specify the dimension jump. The sources $S_1,S_2,S_3,S_4,S_5$ underlie, respectively, the 80- and 120-qubit factories, the 160-qubit factory, the 216-qubit factory, the 320-qubit factory, and the 224-qubit factory in Table~\ref{tab:ccz-comparison}. All four source--receiver pairs in Table~\ref{tab:magic_performance} are listed below the polynomials. For the external 224-qubit construction, parameters are specified per block and the inclusion and shear component is common to all three blocks. Source $S_6$ is the $\llbracket9,3,2\rrbracket$ code in Table~\ref{tab:direct-internal-cup-ccz}. The pair $(\Delta_S,\Delta_R)$ gives the maximum CNOT participation degrees of the listed factory source and native receiver before adding repetition qubits for the transfer.}
\label{tab:magic-lp-polynomials}
\label{tab:magic-receiver-polynomials}
\label{tab:magic-jump-parameters}
\end{table}

\begin{table}[H]
\centering
\small
\setlength{\tabcolsep}{5pt}
\renewcommand{\arraystretch}{1.2}
\begin{tabular}{@{}cclll@{}}
\toprule
Parameters & Lift group & $g_1$ & $g_2$ & $g_3$\\
\midrule
$\llbracket9,3,2\rrbracket$ & $C_3$
& $1+x$ & $1+x$ & $1+x$\\
$\llbracket21,3,3\rrbracket$ & $C_7$
& $1+x$ & $1+x^2$ & $1+x^4$\\
$\llbracket27,3,3\rrbracket$ & $C_9$
& $1+x$ & $1+x^4$ & $1+x^7$\\
$\llbracket42,3,4\rrbracket$ & $C_{14}$
& $1+x$ & $1+x^9$ & $1+x^{11}$\\
$\llbracket54,3,4\rrbracket$ & $C_{18}$
& $1+x$ & $1+x^7$ & $1+x^{13}$\\
$\llbracket81,3,5\rrbracket$ & $C_3\times C_9$
& $1+y$ & $1+xy^7$ & $1+x^2y^7$\\
$\llbracket114,3,6\rrbracket$ & $C_{38}$
& $1+x$ & $1+x^{11}$ & $1+x^7$\\
$\llbracket240,3,7\rrbracket$ & $C_4\times C_{20}$
& $1+y$ & $1+xy^{16}$ & $1+x^3y^{11}$\\
$\llbracket300,3,8\rrbracket$ & $C_5\times C_{20}$
& $1+y$ & $1+xy^{17}$ & $1+x^4y^{17}$\\
\bottomrule
\end{tabular}
\caption{Defining polynomials for the internal cup-product codes in Table~\ref{tab:direct-internal-cup-ccz}.}
\label{tab:cup-ccz-polynomials}
\end{table}

\begin{table}[H]
\centering
\small
\setlength{\tabcolsep}{4pt}
\renewcommand{\arraystretch}{1.2}
\begin{tabular}{@{}lcclll@{}}
\toprule
Circuit & Parameters & $\ell$ & $g_1(x)$ & $g_2(x)$ & $g_3(x)$\\
\midrule
Internal & $\llbracket24,3,3\rrbracket$ & $8$
& $1+x+x^2+x^4$ & $1+x+x^2+x^6$ & $1+x+x^4+x^5$\\
Internal & $\llbracket27,3,4\rrbracket$ & $9$
& $1+x$ & $1+x+x^2+x^4$ & $1+x+x^2+x^7$\\
Internal & $\llbracket30,3,4\rrbracket$ & $10$
& $1+x$ & $1+x+x^4+x^6$ & $1+x+x^5+x^7$\\
Internal & $\llbracket36,3,5\rrbracket$ & $12$
& $1+x+x^2+x^4$ & $1+x+x^6+x^7$ & $1+x^2$\\
Internal & $\llbracket45,3,3\rrbracket$ & $15$
& $1+x$ & $1+x+x^3+x^4$ & $1+x+x^6+x^7$\\
\midrule
External & $\llbracket24,3,4\rrbracket$ & $8$
& $1+x$ & $1+x^3$ & $1+x+x^2+x^4$\\
External & $\llbracket33,3,5\rrbracket$ & $11$
& $1+x+x^2+x^4$ & $1+x+x^3+x^5$ & $1+x+x^4+x^9$\\
External & $\llbracket42,3,6\rrbracket$ & $14$
& $1+x+x^3+x^5$ & $1+x+x^5+x^9$ & $1+x+x^6+x^{10}$\\
\bottomrule
\end{tabular}
\caption{Additional defining polynomials for the codes in Table~\ref{tab:sparse_ccz_results}, over $\mathbb F_2[x]/(x^\ell-1)$. The codes already listed as $S_1,S_2,S_3,S_5$ in Table~\ref{tab:magic-lp-polynomials} are not repeated. External parameters are specified per block. }
\label{tab:sparse-ccz-polynomials}
\end{table}

\begin{table}[H]
\centering
\footnotesize
\setlength{\tabcolsep}{4pt}
\renewcommand{\arraystretch}{1.25}
\begin{adjustbox}{max width=\textwidth}
\begin{tabular}{@{}lclccccc@{}}
\toprule
Factory & Source & Native CCZ triples & $XX$ lengths $r_q$ & $ZZ$ lengths $\nu_q$ & $n_{XX}$ & $n_{ZZ}$ & $(N_8,N_4)$\\
\midrule
$\llbracket80,3,4\rrbracket$ & $S_1$
& $\begin{gathered}(A_h,A_{h+1},C_{h+1}),\\(A_h,B_h,C_{h+1})\end{gathered}$
& $1$ & $(3,1,2)$ & 15 & 30 & $(10,0)$\\
\midrule
$\llbracket120,3,6\rrbracket$ & $S_1$
& $(A_h,B_{h+3},C_{h+1})$
& $3$ on $E$ & $1$ on $E$, $3$ otherwise & 25 & 45 & $(15,0)$\\
\midrule
$\llbracket160,3,6\rrbracket$ & $S_2$
& $\begin{gathered}(A_h,A_{h+3},C_h),\\(A_h,B_{h+5},C_h)\end{gathered}$
& $1$ & $(3,1,2)$ & 30 & 60 & $(20,0)$\\
\midrule
$\llbracket168,3,6\rrbracket$ & $S_6$
& $(A_h,B_h,C_{2h})$
& $(3,3,3;1,1,1;3,2,2)$ & $(3,2,2;9,6,6;3,3,3)$ & 19 & 63 & $(21,0)$\\
\midrule
$\llbracket216,3,6\rrbracket$ & $S_3$
& $\begin{gathered}(A_h,B_{h+2+3j},C_{h+1-3j}),\\j=0,1,2\end{gathered}$
& $1$ & $3$ & 27 & 81 & $(27,0)$\\
\midrule
$\llbracket320,3,8\rrbracket$ & $S_4$
& $\begin{gathered}(A_h,B_{h+7},B_{h+8}),\\(A_h,B_{h+7},C_{h+3})\end{gathered}$
& $(2,1,1)$ & $(2,6,2)$ & 40 & 120 & $(40,0)$\\
\midrule
$\llbracket224,9,6\rrbracket$ & $3\times S_5$
& $\begin{gathered}(C_h^{(1)},Q_{h+\sigma_Q}^{(2)},C_{h+2}^{(3)}),\\Q\in\{A,B,C\}\end{gathered}$
& $1$ & $3$ on $C^{(1)},C^{(3)}$ & 63 & 91 & $(21,14)$\\
\midrule
$\llbracket432,9,6\rrbracket$ & $3\times S_{\rm ref}$
& \shortstack[l]{54-gate circuit in Table~IV\\of Ref.~\cite{menon2026singleshotfactories}}
& $1$ & $2$ & 81 & 162 & $(54,0)$\\
\bottomrule
\end{tabular}
\end{adjustbox}
\caption{Native CCZ circuits and repetition modifications. Sources $S_1,\ldots,S_6$ are defined in Table~\ref{tab:magic-lp-polynomials}; $S_{\rm ref}$ is the $\llbracket27,3,3\rrbracket$ code from Ref.~\cite{menon2026singleshotfactories}. The labels $A_h,B_h,C_h$ denote native sectors, superscripts label code blocks, and each displayed triple is included for every $h$ in the lift group. For the 224-qubit construction, $(\sigma_A,\sigma_B,\sigma_C)=(6,3,0)$. Scalar lengths apply uniformly, while three-entry tuples specify lengths in sectors $(A,B,C)$.  For source $S_1$, $i\in\mathbb Z_5$, and $E=\{A_0,A_1,A_2,A_3,B_2\}$. For the 168-qubit construction, source $S_6$ has $i\in\mathbb Z_3$, and the repetition vectors are ordered as $(A_0,A_1,A_2;B_0,B_1,B_2;C_0,C_1,C_2)$. $\nu_q$ applies to each $XX$ copy of coordinate $q$. The counts $n_{XX},n_{ZZ}$ give the total data qubits after each repetition step, including all three blocks for external constructions. The numbers $N_8,N_4$ count $\llbracket8,3,2\rrbracket$ and $\llbracket4,2,2\rrbracket$ cells, respectively.}
\label{tab:factory-repetition-modifications}
\end{table}
\endgroup
\twocolumngrid

\bibliographystyle{unsrt}
\bibliography{references}

\end{document}